\documentclass[reqno]{amsart}

\usepackage{iftex}
\ifXeTeX
  \usepackage[no-math]{fontspec}
  \usepackage{xeCJK}
  \setCJKsansfont[BoldFont=FandolHei-Bold.otf]{FandolHei-Regular.otf}
  \setCJKmonofont{FandolFang-Regular.otf}
  
  \AtBeginDocument{}

\else
\usepackage[T1]{fontenc}
\usepackage{lmodern}
\fi
\usepackage{amsmath,amssymb,mathtools,bm,enumitem,booktabs,xcolor,graphicx}
\usepackage[letterpaper,textwidth=6.23in,textheight=9.00in,centering,headheight=14pt,headsep=16pt]{geometry}
\ifXeTeX
\usepackage[protrusion=true,expansion=false]{microtype}
\else
\usepackage[protrusion=true,expansion=true]{microtype}
\AtBeginDocument{\begingroup\footnotesize\fontencoding{OT1}\selectfont\endgroup}
\fi
\definecolor{linkink}{RGB}{17,75,103}
\usepackage[unicode,colorlinks,linkcolor=linkink,citecolor=linkink,urlcolor=linkink,bookmarksnumbered]{hyperref}
\usepackage{bookmark}
\hypersetup{pdftitle={The string hypothesis for the XXZ chain},
  pdfauthor={Yuguan Li and Murray T. Batchelor}}
\ifdefined\pdfliteral
  \makeatletter
  \renewcommand{\@tocpagenum}[1]{\hss{\mdseries\pdfliteral direct{ }#1}}
  \makeatother
\fi
\bookmarksetup{depth=3}
\numberwithin{equation}{section}
\newcommand{\appendixwithnumericequations}{%
  \edef\lastmainsection{\arabic{section}}%
  \appendix
  \renewcommand{\theequation}{\number\numexpr\lastmainsection+\value{section}\relax.\arabic{equation}}%
}
\ifXeTeX
\newtheorem{mainresult}{定理}

\newtheorem{maincorollary}{推论}[mainresult]
\newtheorem{theorem}{定理}[section]
\newtheorem{proposition}[theorem]{命题}
\newtheorem{corollary}[theorem]{推论}
\newtheorem{lemma}[theorem]{引理}
\newtheorem*{lemma*}{引理}
\newtheorem{toollemma}{引理}

\theoremstyle{definition}
\newtheorem{definition}[theorem]{定义}
\newtheorem{example}[theorem]{例}
\theoremstyle{remark}
\newtheorem{remark}[theorem]{注}
\else

\newtheorem{theorem}{Theorem}[section]
\newtheorem{proposition}[theorem]{Proposition}
\newtheorem{corollary}[theorem]{Corollary}
\newtheorem{lemma}[theorem]{Lemma}
\newtheorem*{lemma*}{Lemma}

\theoremstyle{definition}
\newtheorem{definition}[theorem]{Definition}

\theoremstyle{remark}

\fi
\newcommand{\C}{\mathbb C}
\newcommand{\R}{\mathbb R}

\newcommand{\Z}{\mathbb Z}

\newcommand{\ii}{\mathrm i}
\newcommand{\ee}{\mathrm e}
\newcommand{\dd}{\mathrm d}
\DeclareMathOperator{\Tr}{Tr}
\DeclareMathOperator{\Res}{Res}

\DeclareMathOperator{\diag}{diag}

\DeclareMathOperator{\dist}{dist}

\DeclareMathOperator{\id}{id}
\allowdisplaybreaks[2]
\usepackage{mathrsfs}

\begin{document}
\title[The string hypothesis for the XXZ chain]{The string hypothesis for the XXZ chain}
\author{Yuguan Li}
\author{Murray T. Batchelor}
\address{Mathematical Sciences Institute, Australian National University, Canberra, 2601, ACT, Australia}
\email[Yuguan Li]{yuguan.li@anu.edu.au}
\email[Murray T. Batchelor]{murray.batchelor@anu.edu.au}
\begin{abstract}
The usual count of Bethe solutions by string type can fail already
for two down spins in the periodic Heisenberg chain. We prove the
string hypothesis for typical eigenstates of the homogeneous spin-$1/2$
XXZ chain at every fixed real anisotropy. We choose a joint eigenbasis and the corresponding projective
Baxter polynomials simultaneously, including at resonant parameters.
At fixed positive temperature we sample this basis with Gibbs weights.
Let $h_L\to\infty$ be deterministic with $h_L=o(L)$.
With probability tending to one, disjoint strings cover all but
$o(L)$ physical roots with maximum deviation at most $\ee^{-h_L}$,
for example $\ee^{-\sqrt L}$.
For fixed $0<\varepsilon<1$ one can cover a fraction $1-\varepsilon$
with deviation at most $\ee^{-c_\varepsilon L}$ for some
$c_\varepsilon>0$ independent of $L$. Under uniform sampling at
infinite temperature the fraction of the $2^L$ basis vectors
satisfying both conclusions tends to one. Both also hold under Gibbs
sampling in sectors with positive limiting densities of both spins.
From the spin trace we derive the thermodynamic Bethe ansatz and
the Yang--Yang variational principle and identify the limiting
densities of string centres, including both terminal types at roots of unity. We treat open chains
with real longitudinal end fields and periodic chains with a diagonal twist.
\end{abstract}

\maketitle
\begingroup
\newcommand{\E}{\mathbb E}
\newcommand{\Prob}{\mathbb P}
\newcommand{\tr}{\operatorname{tr}}
\newcommand{\divi}{\operatorname{div}}
\renewcommand{\id}{\mathbf 1}
\newcommand{\Vv}{\mathcal V}
\newcommand{\kk}{\mathcal K}
\newcommand{\ddc}{\mathcal D}
\newcommand{\bH}{\mathsf H}
\newcommand{\bQ}{\mathbf Q}
\newcommand{\bT}{\mathbf T}
\newcommand{\bP}{\mathbf P}
\newcommand{\one}{\boldsymbol\delta}
\newcommand{\sym}{\operatorname{Sym}}
\newcommand{\sech}{\operatorname{sech}}
\newcommand{\cyl}{\mathrm{cyl}}
\newcommand{\qtm}{\mathfrak t}
\newcommand{\HH}{\mathcal H}
\newcommand{\M}{\mathcal M}
\newcommand{\sA}{s_{\alpha}}
\newcommand{\pr}{\mathrm p}
\newcommand{\hp}{\mathrm h}
\newcommand{\tot}{\mathrm t}
\newcommand{\per}{\mathrm{per}}
\newcommand{\im}{\operatorname{Im}}
\newcommand{\re}{\operatorname{Re}}
\newcommand{\Var}{\operatorname{Var}}
\newcommand{\eeq}{\mathbf e}
\newcommand{\targ}{\vartheta}
\newcommand{\br}{\operatorname{br}}
\newcommand{\eeone}{\mathbf e_1}
\newcommand{\bb}{\mathfrak b}
\newcommand{\td}{\mathsf d}
\newcommand{\pp}{\mathfrak p}
\newcommand{\cK}{\mathcal K}
\newcommand{\ep}{\varepsilon}
\newcommand{\sh}{\operatorname{sh}}
\newcommand{\bI}{\mathbf I}
\newcommand{\Lop}{\mathcal L}
\newcommand{\fl}[1]{\left\langle#1\right\rangle}
\newcommand{\zz}{\zeta}
\newcommand{\bW}{\mathbf W}
\newcommand{\bE}{\mathcal E}
\newcommand{\bS}{\mathbf S}
\newcommand{\sss}{\mathfrak s}
\newcommand{\la}{\lambda}

\par\medskip
\tableofcontents
\par\medskip
\section{The string hypothesis}\label{sec:introduction}
\subsection{From individual solutions to typical eigenstates}\label{intro:strings}
For the periodic spin-$1/2$ XXZ chain, Takahashi used the string
hypothesis at $\Delta=1$ and Takahashi and Suzuki extended it to
$|\Delta|<1$~\cite{Takahashi71,TS72}.
At $\Delta=1$ Takahashi conjectured that a nonreal Bethe root
``always'' belongs to a string of the form
\[
 w_k=x+\ii(2k-j-1)+\delta_k,\qquad
 1\le k\le j,\qquad \delta_k=O(\ee^{-cL}),\quad c>0 .
\]
Here $L$ is the chain length and $x$ is real. For $\Delta\ge0$,
$\Delta\ne1$, a string of type $U$, length $u$ and parity
$\ee^{\ii\phi_U}=\pm1$ takes the form
\[
 w_k=x+\ii\bigl(\phi_U+(2k-1-u)t\bigr)+\delta_k,\qquad 1\le k\le u .
\]
For $0\le\Delta<1$, $t=\arccos\Delta$ and negative parity adds
$\ii\pi$ modulo $2\pi\ii$. For $\Delta>1$, $t=\operatorname{arcosh}\Delta$
and $\phi_U=0$. The $\delta_k$ should decay exponentially in
$L$~\cite{DCDN17,ISD19}.

In 1931 Bethe described bound states of two spin waves by complex
conjugate pairs~\cite{Bethe1931}. In 1969 Yang and Yang derived a
variational principle for the repulsive one-dimensional Bose gas
by counting occupied and vacant positions for real rapidities~\cite{YY69}.
In 1971 Gaudin ($\Delta\ge1$) and Takahashi ($\Delta=1$) applied
this idea to the spin chain, counting positions for string
centres~\cite{Gaudin71,Takahashi71}. For $0<\Delta<1$ Takahashi
and Suzuki showed in 1972 how the continued fraction of $t/\pi$
determines the allowed lengths and parities~\cite{TS72,Tak99}.

Two down spins in the periodic isotropic chain suffice to explain
the quotation marks around ``always''. In 1984 Vladimirov found pairs
$x_L\pm\ii y_L$ with $y_L\sim\sqrt L/\pi$, whereas a two-string
requires $y_L\to1$~\cite{Vlad84,FKT03}. Even the count by type can
fail. For $25$ sites the usual count predicts $22$ nonreal conjugate
pairs and $253$ real pairs among solutions with two finite roots.
In 1992 Essler, Korepin and Schoutens found $20$ and $255$,
respectively, with the same total of $275$~\cite{EKS92}.

Destri and de Vega derived a nonlinear integral equation for the
free energy without the string hypothesis~\cite{DdV92}. For
$0<\Delta<1$ with rational $t/\pi$, Kuniba, Sakai and Suzuki
recovered the thermodynamic equations
under a conjecture on zeros of fused quantum transfer matrix
eigenvalues~\cite{KSS98}. For generic $-1<\Delta<1$ and positive
field, G\"ohmann and coauthors proved an integral formula for the
free energy at sufficiently high temperature~\cite{GGKS}.

Free energy alone does not locate the roots of a typical eigenstate.
For $\Delta>1$ Ilievski and coauthors related string densities to
quasilocal charges~\cite{IDWCEP15,IQDB}. The usual formulation of
generalized hydrodynamics for the XXZ chain uses the string hypothesis
to identify the quasiparticle species~\cite{BCDF16,ID17,DBD19}.

Under uniform sampling the two-down-spin sector has probability
$\binom{L}{2}/2^L\to0$. Ilievski and coauthors state the hypothesis
for a \emph{typical eigenstate}~\cite{IMPZ16}. Ilievski applies it
to the \emph{vast majority of rapidities}~\cite{Ilievski22}.

At each fixed positive temperature we prove that, with Gibbs
probability tending to one, disjoint strings cover all but $o(L)$
roots with deviations at most $\ee^{-\sqrt L}$. Consider first
uniform sampling on the open chain at infinite temperature.

Fix the real anisotropy and longitudinal fields. Choose an orthonormal
joint eigenbasis $\mathcal B_L$ of the Hamiltonian, the number $N$
of down spins and the double-row transfer matrices. We select the
basis and Baxter polynomials together as in Lemma~\ref{lem:Q} and Proposition~\ref{p:selection},
also in degenerate eigenspaces.
For $\varepsilon>0$ let $\mathcal G_L(\varepsilon)$ consist of those
vectors in $\mathcal B_L$ for which, after omitting at most
$\varepsilon L$ roots, the rest form disjoint strings with maximum
deviation at most $\ee^{-\sqrt L}$. Count roots with multiplicity,
one per reflected pair. Omit roots on dividing lines and count
losses of degree as omissions (Section~\ref{sec:statement}). Theorems~\ref{thm:main}
and~\ref{thm:strong} give $\varepsilon_L\downarrow0$ with
\[
 \lim_{L\to\infty}\frac{|\mathcal G_L(\varepsilon_L)|}{2^L}=1 .
\]
Under uniform sampling $N$ is binomial with parameters $L$ and $1/2$.
Hence restricting the set above to vectors with at least
$L/3$ minority spins preserves the limit. In each such vector the
strings cover at least a fraction $1-3\varepsilon_L$ of the
$\min(N,L-N)$ roots.

Weak convergence alone cannot give this accuracy. Moving two rows $x_j\pm\ii a$ to
$x_j\pm\ii(a+1/L)$ preserves their weak limits whenever these exist.
Even if the heights are exact, matching can fail. For example, put
$L$ points on each of two rows at $j/L\pm\ii a$, $1\le j\le L$,
where $a>0$ is fixed. Shift just the upper row by half a spacing,
$1/(2L)$, along the real axis. Neither limiting measure changes.
Yet any pair drawn from different rows has real parts at least
$1/(2L)$ apart. Its maximum deviation from a pair with common
centre is at least $1/(4L)$. For actual eigenstates we count zeros
of several translates of the same polynomial on a common contour.

At positive temperature the Gibbs weights of two eigenstates can
differ by a factor exponential in $L$. A set of vanishing relative
cardinality could therefore carry most of the Gibbs measure. Working
with the Gibbs weights from the outset, we prove that for every
fixed positive temperature and every fixed $\varepsilon>0$ the Gibbs
probability of $\mathcal G_L(\varepsilon)$ tends to one. We also
identify the limiting densities of the string centres, both in the
full Gibbs state and in sectors with a limiting fraction of down
spins in $(0,1)$. For example, at $\Delta=1$ the two-string density
in the thermodynamic Bethe ansatz counts actual pairs near
$x\pm\ii$ in the resulting family of disjoint strings.
At infinite temperature \eqref{eq:axisNL} and \eqref{eq:refholes}
give $\int_{\R}\rho_2(x)\,\dd x=1/24$. With two roots per pair
and asymptotically $1/2$ roots per site, these pairs account for
one sixth of the roots in the limit.

\subsection{The chain and the sampling law}\label{sec:statement}

On $(\C^2)^{\otimes L}$, $L\ge2$, put $S^a=\sigma^a/2$ and
$S^\pm=S^x\pm\ii S^y$. The number of down spins is
$N=L/2-\sum_{j=1}^L S_j^z$. For real parameters with $J\ne0$ the
Hamiltonian is
\begin{equation}\label{eq:model}
\begin{aligned}
 H&=J\sum_{j=1}^{L-1}H_{j,j+1}(0)+H_\partial+h(N-L/2),\\
 H_{j,k}(\phi)&=\tfrac12(\ee^{-\ii\phi}S_j^+S_k^-+
       \ee^{\ii\phi}S_j^-S_k^+)+\Delta(S_j^zS_k^z-\tfrac14),\\
 H_\partial&=
 \begin{cases}
 JH_{L,1}(\phi)&\text{for a periodic chain},\\
 -h_-S_1^z-h_+S_L^z&\text{for an open chain}.
 \end{cases}
\end{aligned}
\end{equation}
Write $g_\pm=h_\pm/J$. Removing the field term, which is constant
in each sector $N=M$, gives the dimensionless Hamiltonian
\[
 \bH_L=-\frac{2}{J}\bigl(H-h(N-L/2)\bigr).
\]
We use $\bH_L^0$ for free ends without end fields and $\bH_L^{\per,0}$
for periodic ends with zero twist.

Choose an orthonormal basis of joint eigenvectors of $N,\bH_L$
and the transfer matrices of Section~\ref{sec:spectrum}. To each
basis vector attach a Baxter polynomial $Q$ by Lemma~\ref{lem:Q}
and Proposition~\ref{p:selection}, allowing any of the limiting
choices specified there.

Sample the vectors with weights $\ee^{-b\bH_L+z(N-L/2)}$.
At inverse temperature $\beta$ the parameters are $b=-\beta J/2$
and $z=-\beta h$. We allow $b,z$ to vary independently. Write
$\omega_{b,z,L}$ for the normalized Gibbs state and
\begin{equation}\label{eq:prob}
 Z_L(b,z)=\Tr\ee^{-b\bH_L+z(N-L/2)},\qquad
 p(b,z)=\lim_{L\to\infty}\frac{\log Z_L(b,z)}L .
\end{equation}
Conditioning on $N=M$ cancels the common factor $\ee^{z(M-L/2)}$.
We can therefore choose $z$ to make the prescribed sector typical.
Proposition~\ref{prop:pressure} gives the cost of this conditioning.

Put $r=1$ for periodic ends and $r=2$ for open ends.
For $M>L/2$ reverse all spins first, replacing $\phi$ by $-\phi$
or $g_\pm$ by $-g_\pm$. In the coordinate $w=2u+\eta$ the list of
roots of $Q$ has $r\min(M,L-M)$ entries, counted with multiplicity.
For open ends it includes both $w$ and $-w$.

The site weight $\varphi$ and the space $\mathcal X$ of real centres
depend on the anisotropy. At $\Delta=1$ take $t=1$, $\varphi(u)=u$,
$w\in\C$ and $\mathcal X=\R$. For $\Delta>1$ take
$t=\operatorname{arcosh}\Delta$ and $\varphi(u)=\sin u$. Both the
root coordinate $w\in\C/2\pi\Z$ and the centres in
$\mathcal X=\R/2\pi\Z$ are then taken modulo $2\pi$.
For $-1<\Delta<1$ take $t=\arccos\Delta$ and $\varphi(u)=\sinh u$,
so $w\in\C/2\pi\ii\Z$ and $\mathcal X=\R$. Throughout we write
$\eta=\ii t$, $c=\varphi'$ and $[j]=\varphi(j\eta)$.

A finite root $w_i$ contributes $\varphi((w-w_i)/2)$ to $Q$.
A root can escape to infinity when parameters are specialized.
Each lost degree counts as a root at infinity. At $\Delta=1$ its
factor is $1$. For $\Delta>1$ the factor at $\Im w=\pm\infty$ is
$\ee^{\pm\ii w/2}$, and for $-1<\Delta<1$ the factor at
$\Re w=\pm\infty$ is $\ee^{\mp w/2}$. The measure
\begin{equation}\label{eq:measure}
 \mu_L=\frac1{rL}\sum_i\delta_{w_i}
\end{equation}
includes these ends. The factor $r$ makes its mass the same for
both boundary conditions.

For matching we count a reflected string only once. All finite
periodic roots are physical. For open ends take the roots and
centres with positive real part, in $(0,\pi)$ on the circle.
Distances are taken modulo the period.

Conjugation by $V=\prod_{2\mid j}\sigma_j^z$ reverses the sign
of each interior spin exchange. By Lemma~\ref{lem:negative} it
takes $\bH_L$ to the negative of the operator at $-\Delta$ with
twist $\phi+\pi L$ or end fields $-g_\pm$. Since $V$ commutes with $N$, for $\Delta<0$ we may work at
$(-\Delta,-b,z)$ and reverse the sign of the reduced energy on
returning to the original chain. For $\Delta\le-1$ we use the
coordinates at $-\Delta$. For $-1<\Delta<0$ the change of coordinate
is $w\mapsto\ii\pi-w$ by \eqref{eq:negtau}.

\subsection{String types and the main theorem}\label{sec:strings}

For an ideal string of type $j$ and centre $x\in\mathcal X$ the
prescribed positions are $x+\ii\theta_{j,k}$, $1\le k\le n_j$.
Assign one physical root to each position. The largest of the resulting
distances is the deviation. A family of strings is disjoint if the
assignment on all its positions is injective, with separate indices
for equal roots.

For $\Delta\ge1$ take $n_j=j$, $\theta_{j,k}=(2k-j-1)t$ for
$j\ge1$. In the easy plane the step $2t$ is read modulo $2\pi$.
Follow successive multiples of this step, keeping the closest
approach to zero on each side of the circle. Adding the two step
counts subtracts the two distances, measured here in turns. This
gives the following version of the Takahashi--Suzuki
rule~\cite{TS72,Tak99}.

\begin{definition}\label{def:rows}
For $\alpha=t/\pi\in(0,1/2]$ start with $(1,1-\alpha,+1)$ and
$(1,\alpha,-1)$. Write the current pair in the form
\[
 (n,\delta,\sigma),\quad(\tilde n,\tilde\delta,-\sigma),
 \qquad \delta\ge\tilde\delta .
\]
The entries are length, distance and sign. Record the first triple.
If $\delta>\tilde\delta$, replace it by
$(n+\tilde n,\delta-\tilde\delta,\sigma)$, interchanging the two
triples only if the new distance is smaller than $\tilde\delta$.
At equality record the second triple as well and stop. The two
types recorded at this last step are called $+$ and $-$ in that order.
For type $j$ the recorded triple $(n_j,\delta_j,\sigma_j)$ gives
\begin{equation}\label{intro:angles}
 \theta_{j,k}=(2k-1)t-\pi(1-\sigma_j\delta_j),\qquad 1\le k\le n_j .
\end{equation}
For $\alpha>1/2$ use the list for $1-\alpha$, reverse the order of
the members of each string and add $\pi$ to their heights modulo $2\pi$.
\end{definition}

For $\alpha=3/7$ the successive pairs of lengths are
$(1,1),(1,2),(3,2),(5,2)$, with distances in units of $1/7$
given by $(4,3),(3,1),(2,1),(1,1)$. Thus the five types have
lengths $1,1,3,5,2$. The last two
share a single equation. In units of $\pi/7$ the five heights for
length five are $-5,1,7,-1,5$ modulo $14$. The height $7$ occurs
also for the second length-one type. Even the exact density on
this line need not tell us the density of either type by itself.

\begin{theorem}[The string hypothesis]\label{thm:main}
Let $b\in\R$ and $0<\nu\le1/2$. There is a unique $z\le0$ with
$\partial_z p(b,z)=\nu-1/2$. The following assertions hold for the Gibbs law
at $(b,z)$ and also for its conditioning on $N=M_L$ along any
sequence with $M_L/L\to\nu$.

\smallskip
\noindent\textup{(1)} There is a vector $\rho=(\rho_j)_j$ of even densities,
indexed by string type, such that, weakly in probability,
\begin{equation}\label{eq:target}
 \mu_L\longrightarrow\sum_j\sum_{k=1}^{n_j}
 \int_{\mathcal X}\delta_{x+\ii\theta_{j,k}}\rho_j(x)\,\dd x,
 \qquad \sum_j n_j\int_{\mathcal X}\rho_j(x)\,\dd x=\nu .
\end{equation}
The number of roots at infinity is $o(L)$ in probability.

\smallskip
\noindent\textup{(2)} Let $(\mathsf h_L)$ be any deterministic sequence with $\mathsf h_L\to\infty$ and $\mathsf h_L=o(L)$.
There is a choice of disjoint strings and a deterministic sequence
$\varepsilon_L\to0$ such that, with probability tending to one,
at most $\varepsilon_L L$ physical roots are left over and every selected
string has deviation at most $\ee^{-\mathsf h_L}$. For this choice
the counting measure of the centres of each type $j$, divided by $L$,
converges weakly in probability to $\rho_j(x)\,\dd x$ for periodic
ends and to $2\rho_j(x)\,\dd x$ on the positive half of $\mathcal X$
for open ends.

\smallskip
\noindent\textup{(3)} The vector $T=(T_j)_j$ of densities of available
positions and the occupied densities $\rho$ are the unique equilibrium
solution of the thermodynamic Bethe ansatz. For $\Delta\ge1$ the
equations are \eqref{eq:axisNL} and \eqref{eq:axislin} in the class
of Lemma~\ref{lem:halfline}. For $0\le\Delta<1$ use
\eqref{eq:planeNL} and Lemma~\ref{lem:plane}, with \eqref{eq:endtheta}
at the terminal pair and \eqref{eq:irrclass} for an infinite list.
For negative $\Delta$ use Lemma~\ref{lem:negative}.

Let $e=-\partial_b p(b,z)$ and
$H_{\rm bin}(u)=-u\log u-(1-u)\log(1-u)$, with $0\log0=0$. Then
\begin{equation}\label{eq:therm}
\begin{aligned}
 \lim_{L\to\infty}\frac1L\log\Tr_{N=M_L}\ee^{-b\bH_L}
 &=p(b,z)-z(\nu-\tfrac12)\\
 &=\sum_j\int_{\mathcal X} T_j H_{\rm bin}(\rho_j/T_j)\,\dd x-be .
\end{aligned}
\end{equation}
The integrand is zero where $T_j=0$ and the series converges absolutely.
For every admissible trial family in Sections~\ref{sec:inftba}
and~\ref{sec:plane} with mass $\nu'$, Yang--Yang entropy $S'_{\rm YY}$
and reduced energy $e'$ as in \eqref{eq:energyaxis} or \eqref{eq:planeenergy},
\[
 S'_{\rm YY}-be'+z(\nu'-1/2)\le p(b,z).
\]
Equality holds only for the equilibrium densities up to null sets.
Under either law the sampled eigenvalues of $\bH_L/L$ and $N/L$
converge in probability to $e$ and $\nu$.
\end{theorem}

Spin reversal treats densities above $1/2$. One can retain a fixed
exponential rate by prescribing the fraction to be discarded.

\begin{corollary}[Exponential accuracy at fixed discarded fraction]\label{cor:fraction}
For each $0<\varepsilon<1$ there is a $c_\varepsilon>0$ such that, with
probability tending to one, disjoint strings of deviation at most
$\ee^{-c_\varepsilon L}$ cover at least a fraction $1-\varepsilon$ of
the physical roots.
\end{corollary}
For example, one rate works for $99\%$ of the roots at all sufficiently
large lengths on events of probability tending to one. The exponential
bound concerns root positions. We assert no rate for the probability
of failure. The proof in Section~\ref{sec:limits} gives no uniform
positive lower bound on $c_\varepsilon$ as $\varepsilon\downarrow0$.

\subsection{Outline of the proof and related work}\label{sec:sketch}\label{sec:related}

Taking the Gibbs trace averages over eigenvectors, whereas matching
requires information about the roots of one eigenvector at a time.
We therefore express a function of the roots as an eigenvalue before
taking the trace. A second loss of information occurs on passing to
the weak limit of the root measures, as the two rows in
Section~\ref{intro:strings} illustrate. To retain the relative positions of the
roots we compare the numbers of zeros at different heights before
taking this limit.

Fix a sector $N=M$ and a joint eigenvector. For $u_i=u_0+i\eta$
and $Q_i=Q(2u_i-\eta)$ the Baxter equation gives the determinants
\[
 F_{ij}=Q_i Q_j\sum_{k=i}^{j-1}\frac{\varpi_k}{Q_kQ_{k+1}},
 \qquad
 F_{0D}F_{1,D+1}=\varpi_0\varpi_D+F_{1D}F_{0,D+1}
\]
of Lemma~\ref{lem:determinant}. The weights $\varpi_i$ in
\eqref{eq:edge} are independent of the eigenvector.
Proposition~\ref{p:fusion} realizes all the $F_{ij}$ as eigenvalues
of fused transfer matrices on that vector. The construction remains
valid at repeated roots and at roots of unity.

The first term on the right can be isolated one site at a time.
Pairing the auxiliary spaces of the two factors on the left gives
an action by conjugation on matrices. It fixes the identity matrix.
On the quotient by the scalar matrices the product decays
exponentially in Gibbs mean square by Lemma~\ref{lem:product}.
Conditioning on $N=M$ costs only a power of $L$ at the matching
field, by the local central limit theorem in
Proposition~\ref{prop:pressure}. Consequently, on the strips of
Section~\ref{sec:inversion}, Proposition~\ref{prop:p} gives
\[
 \E_M\left|\frac{F_{0D}F_{1,D+1}}{\varpi_0\varpi_D}-1\right|
 \le C\ee^{-\gamma L},
\]
where $\E_M$ is conditional expectation. This determines the sum of
the two normalized log moduli. Moving the two rapidities in opposite
directions by $\lambda/2$ and differentiating gives the difference
of the logarithmic derivatives. The same contraction on the quotient
reduces this difference to the bulk expectation $d_D$ of a local
insertion, up to an exponentially small truncation error
(Lemma~\ref{lem:insertion}). Integration from the line of reflection
symmetry separates the two limits. The resulting harmonic correction
$\mathcal I_D$ and its normal derivative $\pi X_D$ are given in
Proposition~\ref{prop:separation}.

A transfer matrix acting in the other direction of the lattice
provides a way of computing the pressure~\cite{DdV92,KW03,Araki69,Koma89,Kl93}.
Here the same calculation must give $d_D$. For a derivative of
order $k$ at $b=0$ we use $k$ double-row transfer matrices with
independent shifts whose squares are zero, and an additional pair
of auxiliary spaces for the insertion. Interchanging the traces
leaves a column transfer matrix of dimension independent of $L$.
Propositions~\ref{prop:column} and~\ref{prop:columnfusion} express
the required derivatives in terms of its dominant eigenvalue and
give the fusion relations on its eigenline. The strip formula
\eqref{eq:shift} converts these relations into the integral equations
of Section~\ref{therm:5}. Analyticity in $b$ identifies the microscopic
pressure with the pressure of the thermodynamic Bethe ansatz.
The same equations give the Yang--Yang variational principle and
express $X_D$ in terms of the particle and hole densities.

To recover the roots, let $V$ be the logarithmic potential of a
subsequential limiting measure $\mu$, so that $\Delta_w V=2\pi\mu$.
When the two end weights dominate the interior weights, the
determinant formula gives a comparison at different heights,
\[
 V(2u_j-\eta)-V(2u_i+\eta)=\mathcal I_{j-i}(x,y).
\]
Here $u_i+u_j=x+\ii(\phi_D+y)$ with $D=j-i$, as in
\eqref{eq:diff}. In the easy plane the proof subdivides the
interval of indices. In the easy-axis and isotropic cases a lower
bound on the hole densities excludes the other possible limit.
The jumps of the normal derivatives give the masses on the horizontal
lines. At a rational angle a complete orbit can be invisible in
a difference of potentials. Varying the boundary parameter and
introducing an additional site in the column transfer matrix
separate the two terminal densities in
Sections~\ref{sec:res} and~\ref{sec:endpoints}.

For the second count we translate the heights of a proposed string
to the real axis. The ratio of the two competing end terms in the
fusion sum is approximated by a nonvanishing holomorphic function
$\Psi_U$. The derivative of its normalized phase in
\eqref{eq:position} gives the density $T_j$ of available positions.
These positions are separated by at least $c/L$ on compact interior
intervals. A zero of $1+\Psi_U$ alone does not decide occupancy.
The argument principle on a common contour, as in
Lemmas~\ref{lem:local-count} and~\ref{lem:phase-zeros}, gives the
integer inequalities needed to allocate the roots without using
any occurrence twice (Theorem~\ref{thm:strong}).
For infinitely many types the extra site also shows that the total
densities $T_j$ of two different types cannot be proportional on any
open interval (Lemma~\ref{lem:different}). This controls near coincidences
between types and yields exponential accuracy for each fixed type
by Theorem~\ref{thm:fixed}.

Concentration of $N/L$ then gives the full Gibbs law.
Section~\ref{sec:limits} completes the proof, counts typical eigenstates
and recovers the energy with a cutoff at the poles of the bare
energy. Inverting the nearest-neighbour equations gives the
Bethe--Takahashi equations in terms of scattering phases in
Theorem~\ref{thm:coupled}.

For the finite periodic chain Yang and Yang proved Bethe's hypothesis
for the ground state at a fixed number of down spins~\cite{YY66ground}.
For $\Delta>-1$ Kozlowski proved existence and condensation of the real
roots for the ground state and a class of particle--hole excitations
specified by their quantum numbers~\cite{Koz}. For bound-state form
factors in the massless regime, part of his analysis assumes separation
of the prescribed strings, including a power-law lower bound on the
distance between centres of distinct strings of lengths of the same
parity~\cite{KozBound}. Babelon, de Vega and Viallet studied the equations
for finitely many excitations~\cite{BdVV83}. Hagemans and Caux studied
deviations from ideal strings of arbitrary length~\cite{HC07}. For $\Delta>1$ Imoto and Deguchi studied
the Bethe quantum numbers of real solutions and the collapse of
two-strings in the sector with two down spins~\cite{ID25}.

At roots of unity complete strings can make the choice of the
polynomial for an eigenline ambiguous~\cite{FM01a,FM01b,Baxter02,MLP}.
For closed chains Hou, Jiang and Miao constrained the rational
$Q$-system to isolate primitive solutions without complete
Fabricius--McCoy strings and then constructed their descendants~\cite{HJM24}.
In generalized XXZ chains, counts of states with prescribed string
multiplicities use vacancy numbers under the string hypothesis~\cite{KL97}.
Theorem~\ref{thm:main} starts with a Gibbs sample and derives the
populations of the different types.

Completeness and the passage from Bethe equations to limiting
distributions have also been studied for the Bose gas~\cite{DLP89,Dorlas93}.
For the six-vertex model, the coordinate Bethe ansatz and the
condensation of real roots enter the calculation of the free
energy~\cite{DGHMT,DKKMT22}.

The quantum transfer matrix has been used to derive integral equations
in several temperature regimes~\cite{TSK01,GGKS,FGK25}. At rational
angles the finite systems reflect the continued fraction and the
fusion relations~\cite{KSS98,TW83}. The associated $Y$-systems have
periodicity properties~\cite{FZ03,Keller13}. Logarithmic derivatives
of transfer matrices enter the construction of quasilocal charges
and string-charge duality~\cite{P14,IDWCEP15,IMPZ16,IQDB}.
The same densities occur in the study of currents, transport and
diffusion~\cite{CADY16,BCDF16,DCDN17,ID17,Ilievski22,BPP20,BPP21,DBD18,DBD19}.
Here we obtain the relation between the Gibbs trace and the
densities before assigning any roots to strings.

An extension to generalized Gibbs ensembles involving quasilocal
conserved charges would require additional estimates. In particular,
the exponential decay of the local densities in the normalized
Hilbert--Schmidt norm does not by itself yield the operator-norm
bounds used in our comparison across a cut. For an infinite family
of charges, one would also need estimates uniform in the truncation.
We are not aware of results establishing these bounds in the
generality required here.

\section{The finite chain and the Baxter equation}\label{therm:0}
The Gibbs estimates in Section~\ref{therm:2} concern operators on
the spin chain, whereas the roots are specified by the Baxter
polynomial $Q$. The connection is furnished by the determinants
$F_{ij}$ of Lemma~\ref{lem:determinant}. Their expression in terms of
$Q$ gives the Pl\"ucker identity \eqref{eq:finite}. The same
three-term recurrence holds for the determinants and the eigenvalues
of the fused transfer matrices. Thus all the $F_{ij}$ are realized
on the vector to which $Q$ is attached (Proposition~\ref{p:fusion}).
This identification must persist at multiple roots and repeated
eigenvalues, in particular at roots of unity.

\subsection{The Baxter equation and fusion determinants in a fixed sector}\label{sec:spectrum}

With the conventions of Section~\ref{sec:statement} we have
$\eta=\ii t$, $[j]=\varphi(j\eta)$ and $c(\eta)=\Delta$.
The change of sign of $\Delta$ is treated in Lemma~\ref{lem:negative}.
On two copies of $\C^2$, in the order
$|\uparrow\uparrow\rangle,|\uparrow\downarrow\rangle,
 |\downarrow\uparrow\rangle,|\downarrow\downarrow\rangle$, put
\begin{equation}\label{eq:R}
 R(u)=\begin{pmatrix}
 \varphi(u+\eta)&0&0&0\\
 0&\varphi(u)&[1]&0\\
 0&[1]&\varphi(u)&0\\
 0&0&0&\varphi(u+\eta)
 \end{pmatrix},\qquad R(0)=[1]P_{\rm flip},
\end{equation}
where $P_{\rm flip}$ interchanges the two spins. We allow real
inhomogeneities $\boldsymbol\xi=(\xi_1,\ldots,\xi_L)$ to distinguish
the sites in the Bethe ansatz~\cite{Vega84}. We set them equal to zero
after constructing the eigenvectors. With $a$ denoting a copy of $\C^2$,
the two row products are
\[
 \begin{aligned}
 U^\to(u)&=R_{aL}(u-\xi_L)\cdots R_{a1}(u-\xi_1),\\
 U^\leftarrow(u)&=R_{a1}(u+\xi_1)\cdots R_{aL}(u+\xi_L).
 \end{aligned}
\]
For a twist put $\kappa_\phi=\ee^{-\ii\phi}$. For open ends put
$g_\pm=h_\pm/J$, $b_\pm(u)=c(u)-2g_\pm\varphi(u)/[1]$,
$B=b_-b_+$ and
\[
 K_-(u)=\diag(b_-(u),b_-(-u)),\qquad
 K_+(u)=\diag(b_+(u+\eta),b_+(-u-\eta)).
\]
The transfer matrix of the twisted chain and the double-row transfer
matrix of the open chain are
\begin{equation}\label{eq:tau}
 \begin{aligned}
 \tau^{\per}(u)&=\tr_a\bigl(\diag(1,\kappa_\phi)U^\to(u)\bigr),\\
 \tau^{\rm op}(u)&=\tr_a\bigl(K_+(u)U^\to(u)K_-(u)U^\leftarrow(u)\bigr).
 \end{aligned}
\end{equation}
The horizontal electric field in the six-vertex model gives an early
example of a multiplicative factor in the Bethe equations~\cite{Yang67,SYY67}.
De Vega constructed commuting transfer matrices from symmetries of
the Yang--Baxter algebra~\cite{Vega84}. Here $R$ commutes with the tensor
square of the diagonal twist. Alcaraz, Barber and Batchelor studied the
finite XXZ chain with an arbitrary boundary angle~\cite{ABB87,ABB88}.
For open ends reflection takes the auxiliary spin through each site
twice, coupling it to $g_-$ at site $1$ and $g_+$ at site
$L$~\cite{Sklyanin,KKMNST}.

In the sector $N=M$ the boundary condition determines both the
site factor $\Phi$ in the Baxter equation and the $(M+1)$-dimensional
space of polynomials $Q(w)$, where $w=2u+\eta$. For periodic ends,
\[
 \Phi(u)=\prod_{k=1}^L\varphi(u-\xi_k),\qquad
 Q(w)\in\operatorname{span}\{\varphi(w/2)^j c(w/2)^{M-j}:0\le j\le M\}.
\]
For open ends the return passage gives
\[
 \Phi(u)=\prod_{k=1}^L\varphi(u-\xi_k)\varphi(u+\xi_k),\qquad
 Q(w)\in\operatorname{span}\{\varphi(w/2)^{2j}:0\le j\le M\}.
\]
We allow the leading coefficient to vanish since a solution may lose
a finite root upon specialization~\cite{Baxter02}.

\begin{lemma}[A common eigenbasis and Baxter's $T$--$Q$ equation]\label{lem:Q}
In each sector $N=M$ the family $\{\tau(u)\}_{u\in\C}$ has a common
orthonormal eigenbasis. To each joint eigenvalue $\Lambda(u)$ there
corresponds a nonzero $Q$, real up to a scalar factor, satisfying
\begin{equation}\label{eq:TQ}
\begin{aligned}
 \Lambda^{\per}(u)Q(w)
 &=\Phi(u+\eta)Q(w-2\eta)+\kappa_\phi\Phi(u)Q(w+2\eta),\\
 \varphi(w)\Lambda^{\rm op}(u)Q(w)
 &=\varphi(w+\eta)B(u)\Phi(u+\eta)Q(w-2\eta)\\
 &\quad+\varphi(w-\eta)B(-u-\eta)\Phi(u)Q(w+2\eta).
\end{aligned}
\end{equation}
A whole basis and its polynomials $[Q]\in\mathbb{CP}^M$ can be obtained
as a simultaneous limit of normalized regular Bethe vectors and their
projective polynomials. At $\boldsymbol\xi=0$ this basis also
diagonalizes the reduced Hamiltonian $\bH_L$.
\end{lemma}

\begin{proof}
\emph{Step 1. Regular Bethe vectors.}
First take $\varphi=\sinh$ and allow complex parameters. In
$b_\pm(u)=\cosh u+p_\pm\sinh u$ take $p_\pm$ independent. In the
auxiliary spin basis write the monodromy matrix as
\[
 \bT(u)=
 \begin{pmatrix}\mathcal A(u)&\mathcal B(u)\\
                 \mathcal C(u)&\mathcal D(u)\end{pmatrix}
 =\begin{cases}
 U^\to(u)&(\per),\\
 U^\to(u)K_-(u)U^\leftarrow(u)&({\rm op}).
 \end{cases}
\]
Thus, for example, $\mathcal C(u)=
\langle\downarrow\rvert\bT(u)\lvert\uparrow\rangle$.
We construct vectors $\prod_j\mathcal B(v_j)|0\rangle$,
where $|0\rangle=|\uparrow\cdots\uparrow\rangle$.
Each factor introduces one down spin by \eqref{eq:R}.
Set $w_j=2v_j+\eta$ for the Bethe parameters, and take
\[
 Q(2u+\eta)=\prod_{j=1}^M\varphi(u-v_j)
 \begin{cases}
 1&(\per),\\
 \displaystyle\prod_{j=1}^M\varphi(u+v_j+\eta)&({\rm op}).
 \end{cases}
\]
The paired factor is $\varphi(w/2)^2-\varphi(w_j/2)^2$, so the open
polynomial has the required form.
Write $Q_{\widehat{\jmath}}$ for the product omitting the $j$th root or pair.
The equations to be solved are
\[
 \frac{\Phi(v_j+\eta)Q_{\widehat{\jmath}}(w_j-2\eta)}
      {\Phi(v_j)Q_{\widehat{\jmath}}(w_j+2\eta)}
 =\begin{cases}\kappa_\phi&(\per),\\
 B(-v_j-\eta)/B(v_j)&({\rm op}).
 \end{cases}
\]
A solution is regular if its Bethe vector is nonzero, the above ratios
are defined and no denominator in the exchange relations vanishes
for $j\ne k$. For open ends we also require $\varphi(2v_j+\eta)\varphi(2v_j+2\eta)\ne0$
for each $j$, excluding $v_j=-v_j-\eta$. Only the approximating
solutions need be regular.

For a regular solution the algebraic Bethe ansatz gives a common
eigenvector of the transfer matrices. For periodic ends the vacuum
eigenvalues of $\mathcal A(u)$ and $\mathcal D(u)$ are $\Phi(u+\eta)$
and $\Phi(u)$. With twist $\kappa_\phi$, the eigenvalue formula
multiplied by $Q(w)$ gives the first line of \eqref{eq:TQ}~\cite{KMTthermal}.
The exchange relations used to obtain it are independent of the parity of $L$.

For open ends we use the eigenvalue formula for diagonal boundary
matrices~\cite{KKMNST}. In that convention the spectral parameter,
Bethe roots and inhomogeneities are $u+\eta/2$, $v_j+\eta/2$ and
$\xi_k+\eta/2$, respectively. With $\coth\zeta_\pm=p_\pm$, dividing
the two boundary matrices by $\sinh\zeta_\pm$ gives our normalization,
since $b_\pm(u)=\sinh(\zeta_\pm+u)/\sinh\zeta_\pm$.
The normalized entries extend to all $p_\pm$ by continuity.
The two terms then contain $B(u)$ and $B(-u-\eta)$, respectively.
Multiplication by $\varphi(w)Q(w)$ gives the open equation in
\eqref{eq:TQ}. Both identities extend in $u$ by analyticity.

\emph{Step 2. Independent regular vectors for small $\eta$.}
We next obtain $\binom LM$ independent vectors. Choose distinct positive
$\xi_k$, and take $\kappa_\phi\ne0,1$ or choose the boundary coefficients
so that $B(\xi_k),B(-\xi_k)$ are nonzero and unequal for every $k$.
For each $M$-subset of the sites solve the cleared equations near
$v_j=\xi_j$ at $\eta=0$, indexing the variables by this subset.
Each equation contains the factors $\varphi(v_j+\eta-\xi_j)$ and
$\varphi(v_j-\xi_j)$ on its two sides. At the proposed point all
other factors on the two sides coincide apart from the boundary
weights. Thus the Jacobian is diagonal with nonzero entries proportional
to $1-\kappa_\phi$ or $B(\xi_j)-B(-\xi_j)$. The implicit function
theorem gives regular roots for small nonzero $\eta$. Indeed neither
of the two distinguished factors can then vanish, since the other
would have to vanish too. For open ends both additional factors
tend to $\sinh(2\xi_j)\ne0$. Moreover $\mathcal B(v_j)/[1]$ tends
to a nonzero multiple of $|\downarrow\rangle_j\langle\uparrow|_j$.
Only a spin exchange at site $j$ on the forward row avoids the factor
$\varphi(0)$, and every additional exchange costs another $[1]$.
The limiting products are nonzero multiples of the
configuration basis.
The $\binom LM$ vectors are therefore independent for small nonzero
$\eta$ and have distinct root sets.

\emph{Step 3. Specialization to the physical parameters.}
To allow homogeneous chains and multiple eigenvalues we eliminate the
roots. In $\ee^\eta,\ee^{\xi_k},\ee^{v_j}$ and $\kappa_\phi$ or $p_\pm$,
clearing monomial denominators makes the Bethe equations, exclusions,
independence of the vectors and pairwise nonproportionality of the $Q$'s
polynomial conditions. We also impose \eqref{eq:TQ} on each Bethe
vector with $\tau(u)$ in place of $\Lambda(u)$, equating Laurent
coefficients in $\ee^u$. By Chevalley's theorem the projection to
parameter space is constructible. It contains a complex open ball by
Steps 1 and 2, hence a nonempty Zariski open set.

On a smaller such set each eigenvalue determines $Q$ up to scale.
Indeed two independent solutions would allow cancellation of the
highest exponential in the regular solution. For the periodic chain
the exponents of $Q(2u+\eta)$ are $2j-M$, and for open ends the
highest exponent is $2j$ for some $0\le j\le M$. Comparing leading
terms in \eqref{eq:TQ}, with $q=\ee^\eta$ and
the boundary coefficients of Step 1, gives, apart from a common factor,
\[
 q^{L+M-2j}+\kappa_\phi q^{2j-M},\qquad
 (1+p_-)(1+p_+)q^{2L-2j}+(1-p_-)(1-p_+)q^{2j},
\]
respectively. The value at $j=M$ differs generically from every value
at $j<M$, as is seen by varying the twist or one $p_\pm$.
Thus the joint eigenvalues of the constructed vectors are distinct.

Now use $\varphi(u)=\sinh(\lambda_{\rm sc} u)/\lambda_{\rm sc}$, with the value $u$ at
$\lambda_{\rm sc}=0$. For $\lambda_{\rm sc}=1,\ii$ the argument applies after scaling
$u,\eta,\boldsymbol\xi$ by $\lambda_{\rm sc}$ and taking
$p_\pm=-2g_\pm/\sinh(\lambda_{\rm sc}\eta)$. The physical parameters are dense
in the Zariski topology even in any small real box. For fixed $t$ the
shifts and each boundary variable range independently over infinite
sets. Varying $t$ then lets $\ee^{\lambda_{\rm sc}\eta}$ range over an arc or interval.
Successive univariate polynomial identities prove the assertion.
At $\lambda_{\rm sc}=0$ first take $\lambda_{\rm sc}=\ii r$ with $r>0$ tending to zero.

For real parameters the adjoints satisfy
\[
 \tau^{\per}(\bar u-\eta)^*=\kappa_\phi^{-1}\tau^{\per}(u),
 \qquad \tau^{\rm op}(u)^*=\tau^{\rm op}(-\bar u).
\]
For the first identity, taking the adjoint of each auxiliary entry
interchanges the two diagonal entries and changes the sign of both
off-diagonal entries after interchanging their indices. In the auxiliary
trace these signs cancel. For the second use
$R(x)^*=-R(-\bar x)$, which reverses the order of the rows and
interchanges their shifts. The open equation itself gives
$\Lambda(-u-\eta)=\Lambda(u)$ by evenness of $Q$.
Consequently the regular vectors are orthogonal, and conjugating
\eqref{eq:TQ} at $\bar u-\eta$ gives another solution with conjugate
coefficients. Uniqueness makes the projective coefficients real.
Fix $L$ and $N=M$. For $n=\binom LM$, take a sequence of generic physical
parameters tending to the prescribed point. The entire basis and its
polynomials admit a common convergent subsequence in
$U(n)\times(\mathbb{CP}^{M})^n$. At each $u$, the eigenvalues converge
by $\Lambda(u)=\langle\psi\rvert\tau(u)\lvert\psi\rangle$. Thus
\eqref{eq:TQ} passes to the limit, even for repeated joint eigenvalues.

\emph{Step 4. Recovery of $\bH_L$ at $\boldsymbol\xi=0$.}
Write $x=u/[1]$. By \eqref{eq:R},
$P_{\rm flip}R(u)/[1]=\id+x\mathsf C_{\rm bond}+O(x^2)$.
Here $\mathsf C_{\rm bond}$ has value $\Delta$ on parallel spins
and exchanges antiparallel spins. Thus $\Delta\id-\mathsf C_{\rm bond}$
is the reduced bond Hamiltonian.

For a periodic chain $[1]^{-L}\tau^{\per}(0)$ is the twisted shift.
Differentiating one factor and cancelling the shift inserts
$\mathsf C_{\rm bond}$ on the corresponding bond, conjugated by the twist
at the seam. Hence $[1](\tau^{\per})'(0)\tau^{\per}(0)^{-1}
=L\Delta\id-\bH_L$.

For an open chain the interior bonds occur twice and $[1]K_-'(0)$
inserts $-2g_-\sigma_1^z$. On each pass the last site contributes
$\tr_a(K_+(0)\mathsf C_{{\rm bond},aL})=\Delta(\Delta\id-2g_+\sigma_L^z)$
and $[1]\tr K_+'(0)=2(\Delta^2-1)$. Thus
\[
 [1]^{-2L}\tau^{\rm op}(u)=2\Delta\id+
 x\bigl((4L\Delta^2-2)\id-4\Delta\bH_L\bigr)+O(x^2).
\]
At $\Delta=0$ the coefficient of $\bH_L$ vanishes. Let $P_{\rm eq}$
project onto parallel spins and $X_{\rm sw}$ exchange antiparallel
spins and vanish on parallel ones. Removing the permutations leaves
$\id+xX_{\rm sw}-x^2P_{\rm eq}/2+O(x^3)$ on either side of
$\id-2x(\bH_L-g_+\sigma_L^z)+O(x^2)$ acting on the chain.
Trace against $K_+=-\sin x\,\id-2g_+\cos x\,\sigma_a^z$.
A single $X_{\rm sw}$ has zero diagonal in $a$, and
$\tr_a\sigma_a^z(X_{\rm sw}^2-P_{\rm eq})=-2\sigma_L^z$. This gives
$\tau^{\rm op}(u)=(-1)^L(2\ii u\,\id-4u^2\bH_L)+O(u^3)$.
In all cases the common eigenbasis diagonalizes $\bH_L$.
\end{proof}

Factoring the homogeneous form in $\varphi(w/2),c(w/2)$ counts, with multiplicity, $M$
roots for the periodic chain and $2M$ for open ends. In the latter
case homogenize to degree $2M$ by
$c^2-\lambda_{\rm sc}^2\varphi^2=1$, where $\lambda_{\rm sc}=1,\ii,0$
for $\varphi(u)=\sinh u,\sin u,u$, respectively. For $\lambda_{\rm sc}\ne0$
the two ends of the cylinder correspond to $0$ and $\infty$ in the
coordinate $\ee^{\lambda_{\rm sc} w}$. In the rational case a missing
degree gives a root at infinity. Conjugation preserves the
multiset, and reflection $w\mapsto-w$ does so for open ends.

\begin{lemma}[Fusion determinants, recurrence and Pl\"ucker relation]\label{lem:determinant}
Take $\boldsymbol\xi=0$, fix $w_0\in\C$ and put
$u_i=w_0/2+i\eta$, $Q_i=Q(2u_i-\eta)$ for $i\in\Z$.
The edge weights, independent of the eigenvector, are
\begin{equation}\label{eq:edge}
 \varpi_i^{\per}=\kappa_\phi^{-i}\varphi(u_i)^L,\qquad
 \varpi_i^{\rm op}=\mathfrak b_i\,\frac{\varphi(2u_i)\varphi(u_i)^{2L}}{B(-u_i)},
 \qquad \mathfrak b_i=\prod_{k=0}^{i-1}\frac{B(u_k)}{B(-u_k)}.
\end{equation}
For $i<0$ use the inverse product so that
$\mathfrak b_{i+1}/\mathfrak b_i=B(u_i)/B(-u_i)$ for all $i$.
At $u_i$, \eqref{eq:TQ} reads
$\Lambda(u_i)Q_{i+1}=a_iQ_i+d_iQ_{i+2}$, with
\[
\begin{aligned}
 a_i^{\per}&=\varphi(u_{i+1})^L,&
 d_i^{\per}&=\kappa_\phi\varphi(u_i)^L,\\
 a_i^{\rm op}&=\frac{\varphi(2u_{i+1})B(u_i)\varphi(u_{i+1})^{2L}}
                  {\varphi(2u_i+\eta)},&
 d_i^{\rm op}&=\frac{\varphi(2u_i)B(-u_{i+1})\varphi(u_i)^{2L}}
                  {\varphi(2u_i+\eta)}.
\end{aligned}
\]
Define the fusion determinants by
\[
 F_{ij}=Q_iQ_j\sum_{k=i}^{j-1}\frac{\varpi_k}{Q_kQ_{k+1}}
 \quad(i<j),\qquad F_{ii}=0 .
\]
All calculations here are identities of meromorphic functions of $w_0$.
\begin{enumerate}[label=\textup{(\arabic*)},leftmargin=*,nosep]
\item The weights satisfy $d_i\varpi_{i+1}=a_i\varpi_i$.
\item The determinants satisfy
\[
 F_{i,i+1}=\varpi_i,\qquad
 d_j F_{i,j+2}=\Lambda(u_j)F_{i,j+1}-a_jF_{ij}\quad(j\ge i).
\]
No zero of a $Q_k$ gives a pole where the initial weight and all
coefficients used in this recurrence are regular and the divisors $d_j$
are nonzero.
\item The Pl\"ucker relation gives
\begin{equation}\label{eq:finite}
 F_{0D}F_{1,D+1}=\varpi_0\varpi_D+F_{1D}F_{0,D+1}\qquad(D\ge1).
\end{equation}
In particular the remainder vanishes for $D=1$.
\end{enumerate}
\end{lemma}

\begin{proof}
The factor $\mathfrak b_i$ in \eqref{eq:edge} ensures \textup{(1)} for open
ends. In the recurrence, the terms with $i\le k<j$ cancel by
\eqref{eq:TQ}. The last two give
$Q_i(d_j\varpi_{j+1}-a_j\varpi_j)/Q_{j+1}=0$ by \textup{(1)}. The assertion
about poles now follows by induction.

For \textup{(3)}, let $S_j=\sum_{k=0}^{j-1}\varpi_k/(Q_kQ_{k+1})$ for $j\ge0$.
Then $F_{ij}$ is the determinant of the two columns
$(Q_i,Q_iS_i)^{\mathsf t}$ and $(Q_j,Q_jS_j)^{\mathsf t}$.
Take $(i,j,k,\ell)=(0,1,D,D+1)$ in
$F_{ik}F_{j\ell}=F_{ij}F_{k\ell}+F_{i\ell}F_{jk}$ and use
$F_{01}=\varpi_0$, $F_{D,D+1}=\varpi_D$.
\end{proof}

\subsection{Selection at a root of unity and negative anisotropy}\label{sec:selection}

We continue with the homogeneous chain $\boldsymbol\xi=0$. In the easy-plane regime with rational $\alpha=t/\pi$, the shifts in the Baxter equation close
up after finitely many steps. We must still determine $Q$ from $\Lambda$,
exclude common zeros of adjacent shifts off the imaginary axis, and
choose eigenvectors and polynomials through crossings.
At resonance the polynomial is selected by a limit from
nonresonant boundaries (Proposition~\ref{p:selection}).

We now fix $\varphi=\sinh$ and $\alpha=t/\pi=p_\alpha/s$ in lowest
terms, $0<t<\pi$. Each shift by $s$ steps multiplies $Q_i$ by
$\epsilon_Q=(-1)^{p_\alpha M}$ for a twist and by
$\epsilon_Q=1$ for open ends, since $2s\eta=2\pi\ii p_\alpha$.
The multiplier of $\varpi_i$ is
\begin{equation}\label{eq:multiplier}
 \mathfrak m=\frac{\varpi_{i+s}}{\varpi_i}=
 \begin{cases}
 (-1)^{p_\alpha L}\kappa_\phi^{-s}&(\per),\\
 \displaystyle\prod_{k=0}^{s-1}\frac{B(u_k)}{B(-u_k)}&({\rm op}).
 \end{cases}
\end{equation}
The boundary is \emph{resonant} if $\mathfrak m\equiv1$ as a function
of $u_0$, and \emph{nonresonant} otherwise.
For the periodic chain resonance is the commensurability condition on the
twist~\cite{MLP}. The following argument obtains the open condition
from the discrete Wronskian with boundary parameters~\cite{NepomechieQSystems}.

\begin{proposition}[Selection of the Baxter polynomial]\label{p:selection}
Let $\varphi=\sinh$ and $t_0/\pi=p_\alpha/s$ in lowest terms,
$0<t_0<\pi$. Fix the sector $N=M$.
\begin{enumerate}[label=\textup{(\arabic*)},leftmargin=*,nosep]
\item At a nonresonant boundary, $\Lambda$ determines $[Q]$ uniquely
and $Q_i,Q_{i+1}$ have no common zero with $\re u_i\ne0$.
The eigenbasis and real polynomials at $t_0$ in Lemma~\ref{lem:Q}
can be chosen to extend to real analytic branches of eigenvectors
and solutions of \eqref{eq:TQ} in $t$ near $t_0$, even at a crossing.
\item At resonance one can first take these branches at $t=t_0$
for nearby nonresonant values of $\phi$ or $g_-$ and then pass to a
common limit as the perturbation tends to zero. The basis and polynomials
so obtained are still simultaneous limits of normalized regular Bethe
vectors and their projective polynomials.
\end{enumerate}
\end{proposition}

\begin{proof}
\emph{Step 1. Spin reversal and the discrete Wronskian.}
Reversing every spin in \eqref{eq:tau} changes $\phi$ to $-\phi$ or
$g_\pm$ to $-g_\pm$, and changes the eigenvalue to
$\Lambda/\kappa_\phi$ or $\Lambda$, respectively. Choose a polynomial
$\widehat Q$ for this joint eigenvalue in the sector $L-M$ by
Lemma~\ref{lem:Q}. With $u=u_i$, eliminating $\Lambda$ between
the two Baxter equations gives, for a constant $C_{\rm W}$,
\begin{equation}\label{eq:wrons}
 \begin{aligned}
 \widehat Q_{i+1}Q_i-\kappa_\phi\widehat Q_i Q_{i+1}
     &=C_{\rm W}\sinh^L u &&(\per),\\
 B(u)\widehat Q_{i+1}Q_i-B(-u)\widehat Q_i Q_{i+1}
     &=C_{\rm W}\sinh(2u)\sinh^{2L}u &&({\rm op}).
 \end{aligned}
\end{equation}
Indeed subtraction first shows that the quotient of the left side
by the indicated hyperbolic factors is invariant under $u\mapsto u+\eta$.
It is rational in $\ee^{2u}$ and bounded at zero and infinity by the
degree bounds $M,L-M$. In the open case the numerator is odd and
$\ii\pi$-periodic, so it vanishes at $\ii\pi/2$. The only remaining
possible pole is at $\ee^{2u}=1$, which the shift moves to a different
point. Thus the quotient is constant.

\emph{Step 2. Uniqueness and adjacent zeros.}
If $C_{\rm W}=0$, the ratio $\widehat Q_i/Q_i$ is multiplied at each
step by $\kappa_\phi$ or $B(-u_i)/B(u_i)$. After $s$ steps the multiplier
must equal the ratio of the two signs of quasi-periodicity,
$(-1)^{p_\alpha(L-M)}/(-1)^{p_\alpha M}=(-1)^{p_\alpha L}$ for a twist
and $1$ for open ends. In either case $\mathfrak m\equiv1$ by
\eqref{eq:multiplier}. Thus at nonresonance $C_{\rm W}\ne0$ for every
nonzero solution $Q$. For fixed $\widehat Q$ the linear functional
$Q\mapsto C_{\rm W}$ is injective, so the solution space is one-dimensional.
Off the imaginary axis the right side of \eqref{eq:wrons} is nonzero,
excluding common zeros.

\emph{Step 3. Real analytic branches at crossings.}
The Hermitian real and imaginary parts of the transfer matrices at
all spectral parameters commute and are real analytic in $t$.
If they are not all scalar, apply Rellich's theorem to a member that
is not identically scalar and group its analytic eigenvectors by
identical eigenvalue branches. Every other member preserves these
subspaces away from crossings and hence also at crossings by continuity.
Induction on the dimension gives a common real analytic orthonormal
eigenbasis near $t_0$.
For each branch, $M$ independent linear equations on the coefficients
of $Q$ can be selected from \eqref{eq:TQ} at $t_0$ by uniqueness.
The corresponding $M\times M$ minor remains nonzero nearby. Fixing
the remaining coefficient to one gives a real analytic solution with
real coefficients, since Lemma~\ref{lem:Q} gives a real solution at
every point.

\emph{Step 4. Approximation by regular vectors and the resonant limit.}
To see that such a choice is attainable, approach $t_0$ by distinct
angles and at each take a limiting basis of regular vectors as in
Lemma~\ref{lem:Q}. Pass to a common subsequence. A limiting vector
can have nonzero components only on branches with identical eigenvalue
functions near $t_0$. Indeed each such component remains nonzero
along the subsequence, so the eigenvalues agree there and hence agree
identically. A constant unitary change within each such block realizes
the limiting basis at $t_0$. Uniqueness identifies all its polynomial
limits. A diagonal sequence now gives the asserted regular approximation.

Finally, a change of twist avoids resonance except at isolated values.
For open ends fix $u_0=1$ and clear the denominator in
$\mathfrak m-1$. The resulting polynomial in $g_-$ is nonzero.
Indeed at the complex test value $g_-=[1]\coth(u_0)/2$ the numerator
product in \eqref{eq:multiplier} vanishes and the denominator product
does not, since $\sinh(u_0+u_k)\ne0$ and real $g_+$ gives no zero of
$b_+$ off the imaginary axis. Thus arbitrarily small real perturbations
of $g_-$ suffice.
At each perturbed boundary take the branches at $t=t_0$ first.
Keeping $t_0$ fixed, let the perturbation tend to zero along one
subsequence in $U(n)\times(\mathbb{CP}^{M})^n$, $n=\binom LM$.
The equations pass to the limit as before, and a second diagonal
sequence gives regular approximants. No independence of the path
of approach is needed.
\end{proof}

\begin{lemma}[Negative anisotropy]\label{lem:negative}
Let $V=\prod_{2\mid j}\sigma_j^z$ be the staggered unitary involution. Then
$V\bH_L(\Delta)V=-\bH_L(-\Delta)$, with $\phi$ replaced by
$\phi+\pi L$ or $g_\pm$ by $-g_\pm$ on the right.
Put $\eta'=\ii\pi-\eta$ for $\varphi=\sinh$ and
$\eta'=\pi-\eta$ for $\varphi=\sin$. On the sector $N=M$,
\begin{equation}\label{eq:negtau}
 \begin{aligned}
 V\tau^{\per}_{\eta',\phi}(-u)V
   &=(-1)^M\tau^{\per}_{\eta,\phi+\pi L}(u),\\
 V\tau^{\rm op}_{\eta',g_-,g_+}(-u)V
   &=-\tau^{\rm op}_{\eta,-g_-,-g_+}(u).
 \end{aligned}
\end{equation}
The case $\Delta=-1$ follows by scaling from the sine case.
If necessary, a subsequent reversal of all spins with the corresponding
change of boundary parameters replaces $M$ by $L-M$ and preserves the
reduced energy.
\end{lemma}

\begin{proof}
Conjugation by $V$ reverses the sign of each interior spin exchange.
At the closing bond there is an additional factor $(-1)^L$.
For the transfer matrices, oddness and the half-period shift give
$R_{\eta'}(-u)=\sigma_a^zR_\eta(u)\sigma_j^z$ at site $j$.
If $a_j\in\{0,1\}$ records whether the outgoing auxiliary spin is down on the
forward pass, the product acquires the sign $(-1)^{M+\sum_j a_j}$.
The change of down-spin number at site $j$ is $a_{j-1}-a_j$, so
conjugation by $V$ contributes $(-1)^{\sum_{j<L}a_j+(L-1)a_L}$.
Only $(-1)^{M+La_L}$ remains, giving the shifted twist in
\eqref{eq:negtau}. In the open trace the return pass starts with
$M+a_0-a_L$ down spins on the chain and ends with auxiliary spin $a_0$.
Its sign is therefore $(-1)^{M+a_0-a_L+a_0+(L-1)a_L}$, cancelling
the first one. Both boundary fields change sign, and $K_+$ supplies
the overall minus sign.
\end{proof}

\subsection{Fusion, exchange of auxiliary spaces and the operators for
\texorpdfstring{$F_{ij}$}{the determinants}}\label{sec:exchange}

We now seek operators with the eigenvalues $F_{ij}$ of
Lemma~\ref{lem:determinant}. Since the recurrence determines these
functions, it suffices to construct fused transfer matrices satisfying
the same recurrence with the same initial values. To allow $[s]=0$
at roots of unity we shall carry out the fusion without dividing
by any $[k]$~\cite{NepomechieFusion}.

For $m\ge0$ put $V_m=\sym^m\C^2$. In this $(m+1)$-dimensional space
let $\lvert k\rangle$ be the sum of all spin configurations with $k$
down spins, $0\le k\le m$, and let $\langle k\rvert$ be the dual
coordinate functional. Thus a coordinate is the coefficient of any
one such configuration. On $V_m\otimes\C^2$ put
\begin{equation}\label{eq:L}
 \begin{aligned}
 \langle k,\uparrow|L_m(v)&=
 \varphi(v+(m-k)\eta)\langle k,\uparrow|+[k]\langle k-1,\downarrow|,\\
 \langle k,\downarrow|L_m(v)&=
 \varphi(v+k\eta)\langle k,\downarrow|+[m-k]\langle k+1,\uparrow|.
 \end{aligned}
\end{equation}
Terms outside $0\le k\le m$ are zero. In particular $L_0(v)=\varphi(v)\id$
and $L_1(v)=R(v)$.

For use in Lemma~\ref{lem:product}, note the block structure of
\eqref{eq:L}. The total number of down spins is preserved.
On the two extreme vectors $\lvert0,\uparrow\rangle$ and
$\lvert m,\downarrow\rangle$ the entry is $\varphi(v+m\eta)$.
The $m$ two-dimensional blocks, in the order
$\lvert k,\uparrow\rangle,\lvert k-1,\downarrow\rangle$, are
\[
 \begin{pmatrix}
 \varphi(v+(m-k)\eta)&[k]\\
 {}[m-k+1]&\varphi(v+(k-1)\eta)
 \end{pmatrix},\qquad 1\le k\le m .
\]
The homogeneous row products are
\[
 U_m^\to(v)=L_{m,aL}(v)\cdots L_{m,a1}(v),\qquad
 U_m^\leftarrow(v)=L_{m,a1}(v)\cdots L_{m,aL}(v).
\]
For $m=1$ these are $U^\to(v),U^\leftarrow(v)$ at $\boldsymbol\xi=0$.

\begin{lemma}[Inversion, fusion and exchange]\label{lem:auxiliary}
The following identities hold for $m\ge0$, $\ell\ge1$, including at
roots of unity.
\begin{enumerate}[label=\textup{(\arabic*)},leftmargin=*,nosep]
\item The inversion identity is
\begin{equation}\label{eq:fus-invL}
 L_m(-v-(m-1)\eta)L_m(v)=-\varphi(v+m\eta)\varphi(v-\eta)\id .
\end{equation}
\item For $m\ge1$ embed a vector $h\in V_{m+1}$ as the vector
$f\in V_m\otimes\C^2$ with coordinates
$f_{k,\uparrow}=h_k$, $f_{k,\downarrow}=h_{k+1}$. The quotient map
to $V_{m-1}$ is $f\mapsto(f_{k,\downarrow}-f_{k+1,\uparrow})_{k<m}$.
Let $a,b$ denote $V_m,\C^2$ respectively and $j$ a physical site.
The following product preserves $V_{m+1}$ and acts on this subspace
and the quotient $V_{m-1}$, respectively, as indicated.
\begin{equation}\label{eq:fus-split}
 L_{m,aj}(v)R_{bj}(v+m\eta)
 \quad\longmapsto\quad
 \varphi(v+m\eta)L_{m+1}(v),\qquad
 \varphi(v+(m+1)\eta)L_{m-1}(v).
\end{equation}
\item Define the exchange matrix $\mathsf R_{m\ell}(x)$ by restricting
\[
 L_{m,a\ell}(x-(\ell-1)\eta)\cdots L_{m,a1}(x)
 \quad\text{to } V_m\otimes V_\ell .
\]
Then on the two auxiliary spaces and one site,
\begin{equation}\label{eq:fus-RLL}
 \mathsf R_{m\ell}(v-y)L_m(v)L_\ell(y)
 =L_\ell(y)L_m(v)\mathsf R_{m\ell}(v-y).
\end{equation}
If $\varphi(x+k\eta)\ne0$ for all $k\in\Z$, then $\mathsf R_{m\ell}(x)$
and its partial transpose in $V_m$ are invertible.
\item For rows in opposite directions put
$\mathsf X_{\rm ex}=\mathsf R_{m\ell}(v+y+(\ell-1)\eta)$.
Then
\[
 \begin{aligned}
 L_m(v)\mathsf X_{\rm ex}L_\ell(y)&=L_\ell(y)\mathsf X_{\rm ex}L_m(v),\\
 U_m^\to(v)\mathsf X_{\rm ex}U_\ell^\leftarrow(y)
 &=U_\ell^\leftarrow(y)\mathsf X_{\rm ex}U_m^\to(v).
 \end{aligned}
\]
For fixed outer indices $i,l$, the coefficient of
$(U_m^\to)_{ip}(U_\ell^\leftarrow)_{ql}$ in entry $(i,j),(k,l)$
is $(\mathsf X_{\rm ex})_{pj,kq}$. Thus the matrix of this system
with rows $(k,j)$ and columns $(p,q)$ is precisely the partial
transpose in $V_m$.
\end{enumerate}
\end{lemma}

\begin{proof}
\emph{Step 1. Inversion.}
By the addition formula each two-dimensional block of \eqref{eq:L}
has determinant $\varphi(v+m\eta)\varphi(v-\eta)$. Replacing $v$ by
$-v-(m-1)\eta$ gives the negative of its adjugate. This proves
\eqref{eq:fus-invL}, the extreme entries giving the same scalar.

\emph{Step 2. The subspace and quotient.}
With $s_k=\varphi(v+k\eta)$, substitution of $h$ in the two
rows for spin up uses
\[
 s_ks_{m+1}+[m-k][1]=s_{k+1}s_m,\qquad
 s_{m-k}[1]+[k]s_{m+1}=[k+1]s_m .
\]
The same equations with $k$ replaced by $m-k$ give the other spin.
Subtracting the two rows of equal total down spin on a general input
leaves, for site spin up, $s_{m+1}$ times the quotient coordinates
at $k,k-1$ with coefficients $s_{m-1-k},[k]$. Reversing spins gives
the second row in \eqref{eq:L}. This proves \eqref{eq:fus-split}
without dividing by any $[k]$.

\emph{Step 3. Exchange and the partial transpose.}
For $m\ge1$, repeated use of \eqref{eq:fus-split} gives
$L_m(v)\prod_{k=1}^{m-1}\varphi(v+k\eta)$ on restricting the ordered
product of fundamental matrices at $v,\ldots,v+(m-1)\eta$ to $V_m$.
We now fuse the Yang--Baxter equations in both auxiliary spaces~\cite{RSVFusion}.
Since $\ker R(-\eta)=V_2$, the product defining $\mathsf R_{m\ell}$
preserves symmetry in each adjacent pair of spins in $V_\ell$.
Cancelling the common scalar factors for generic parameters gives
\eqref{eq:fus-RLL}. By \eqref{eq:L} the identity extends to roots of
unity by analyticity and to the rational case by scaling.
For $m=0$ it is scalar.

Both $\mathsf R_{m\ell}(x)$ and its partial transpose in $V_m$
are invertible if $\varphi(x+k\eta)\ne0$ for every integer $k$.
For the first use \eqref{eq:fus-invL} before restriction. For the
second, transposing in $V_m$ still preserves $V_m\otimes V_\ell$,
since each block in the first index preserves $V_\ell$. Before
restriction the result is the full transpose of the ordered product
with each factor transposed in its own two-dimensional spin.
By \eqref{eq:L} this last transpose is
$J_0 L_m(-v-m\eta)J_0$ at argument $v$, where $J_0$ acts on the
spin by $J_0|\downarrow\rangle=|\uparrow\rangle$,
$J_0|\uparrow\rangle=-|\downarrow\rangle$. This proves invertibility
also in the rational case.

\emph{Step 4. Oppositely directed rows.}
Replacing $y$ by $-y-(\ell-1)\eta$ in \eqref{eq:fus-RLL} and using
\eqref{eq:fus-invL} gives the one-site identity of \textup{(4)}.
Applying it successively along the chain gives the row identity.
The assertion about the coefficients follows by taking matrix entries.
\end{proof}

\begin{proposition}[Fused transfer matrices]\label{p:fusion}
For integers $i<j$ let $m=j-i-1$, $v=u_i$ and $y=u_{i+m}$.
Put
$K_{\pm,m}(v)=\diag(K_{\pm,m}(v;k))_{0\le k\le m}$, where
\[
 \begin{aligned}
 K_{-,m}(v;k)&=\prod_{p=0}^{k-1} b_-(-v-p\eta)
                 \prod_{p=0}^{m-k-1} b_-(v+p\eta),\\
 K_{+,m}(v;k)&=\prod_{p=m-k+1}^{m} b_+(-v-p\eta)
                 \prod_{p=k+1}^{m} b_+(v+p\eta).
 \end{aligned}
\]
Empty products are one. On every joint eigenvector in
Lemma~\ref{lem:Q}, the following fused transfer matrices for periodic
and open ends, respectively, have eigenvalue $F_{ij}$.
\begin{equation}\label{eq:fuse}
 \begin{aligned}
 \mathcal T^{\per}_{ij}
 &=\kappa_\phi^{-i-m}\tr_{V_m}
   \bigl(\diag(\kappa_\phi^k)_{k=0}^m U_m^\to(v)\bigr),\\
 \mathcal T^{\rm op}_{ij}
 &=\frac{\mathfrak b_i\varphi(v+y)}{\prod_{p=0}^{m}B(-u_{i+p})}
 \tr_{V_m}\bigl(K_{+,m}(v)U_m^\to(v)K_{-,m}(v)U_m^\leftarrow(v)\bigr).
 \end{aligned}
\end{equation}
For fixed chain parameters these matrices depend only on $w_0,i,j$.
At $m=0$, i.e., $j=i+1$, both give the scalar operator $\varpi_i\id$.
\end{proposition}

\begin{proof}
Denote either trace before its scalar prefactor by $T_m(v)$.
For $m=0,1$ the formulas give $\varpi_i\id$ and $\varpi_i\tau(v)/d_i$,
respectively. These have eigenvalues $F_{i,i+1}$ and $F_{i,i+2}$
by Lemma~\ref{lem:determinant}. For the induction it remains to
obtain the three-term recurrence of that lemma.

\emph{Step 1. Periodic ends.}
In $T_m(v)\tau^{\per}(y)$, where $y=v+m\eta$, the tensor product of the
twist matrices has weight $\kappa_\phi^k$ on $V_{m+1}$ and
$\kappa_\phi^{k+1}$ on $V_{m-1}$, since the $k$th quotient coordinate
has $k+1$ down spins. Multiplying \eqref{eq:fus-split} over the sites
and taking the trace gives
\[
 T_m(v)\tau^{\per}(y)=\varphi(y)^LT_{m+1}(v)
        +\kappa_\phi\varphi(y+\eta)^LT_{m-1}(v).
\]
Multiplying by $\kappa_\phi^{-i-m}$ gives the coefficients
$d_{i+m}^{\per}$ and $a_{i+m}^{\per}$ of
$\mathcal T^{\per}_{i,i+m+2}$ and $\mathcal T^{\per}_{i,i+m}$,
as required.

\emph{Step 2. Contraction at the open ends.}
For open ends we give the boundary computation since the scalar
factors in boundary fusion depend on the normalization~\cite{RSVFusion}.
Put $u_+=v+y=2v+m\eta$. On $V_m\otimes\C^2$ let
\[
 \mathsf X_{\rm bdy}=L_m(u_+),\qquad
 \mathsf Y_{\rm bdy}=-L_m(-u_+-(m+1)\eta).
\]
Writing $\mathsf t_b$ for transposition in the second spin, we have
\[
 \mathsf Y_{\rm bdy}^{\mathsf t_b}\mathsf X_{\rm bdy}^{\mathsf t_b}
 =\varphi(u_+)\varphi(2y+\eta)\id .
\]
Indeed each two-dimensional block of $\mathsf X_{\rm bdy}^{\mathsf t_b}$
has determinant
$\varphi(u_++(k+1)\eta)\varphi(u_++(m-k)\eta)-[k+1][m-k]$
equal to this scalar, and the extreme entries give the same product.
On the two auxiliary spaces put
\[
 \mathsf E_-=K_{-,m}(v)\mathsf X_{\rm bdy}K_-(y),\qquad
 \mathsf E_+=K_+(y)\mathsf Y_{\rm bdy}K_{+,m}(v).
\]
Writing $U^\to,U^\leftarrow$ at $y$ and $U_m^\to,U_m^\leftarrow$ at $v$,
we claim
\[
 \tr_{a,b}\bigl(\mathsf E_+U_m^\to U^\to\mathsf E_-
                   U_m^\leftarrow U^\leftarrow\bigr)
  =\varphi(u_+)\varphi(2y+\eta)T_m(v)\tau^{\rm op}(y).
\]
Move $K_{-,m}(v)$ past $U^\to$ and $K_-(y)$ past $U_m^\leftarrow$.
By Lemma~\ref{lem:auxiliary}\textup{(4)}, with $\ell=1$ and the rows reversed,
$U^\to\mathsf X_{\rm bdy}U_m^\leftarrow
=U_m^\leftarrow\mathsf X_{\rm bdy}U^\to$.
Cyclically moving only numerical auxiliary matrices in the trace,
we can now contract $\mathsf Y_{\rm bdy}$ and $\mathsf X_{\rm bdy}$
by the partial transpose identity. This leaves the two traces
$T_m(v)\tau^{\rm op}(y)$ with the physical operators in their original order.

\emph{Step 3. Restriction, quotient and recurrence for open ends.}
Take the same trace on the two spaces in \eqref{eq:fus-split}.
All fused boundary matrices in the following table are evaluated at $v$.
\[
 \begin{array}{c|c|c}
 & V_{m+1}\ \text{(restriction)}& V_{m-1}\ \text{(quotient)}\\ \hline
 \mathsf E_-&\varphi(2y)K_{-,m+1}&
 \varphi(u_+-\eta)b_-(y)b_-(-y)K_{-,m-1}\\
 \mathsf E_+&\varphi(u_++\eta)K_{+,m+1}&
 \varphi(2y+2\eta)b_+(y)b_+(-y)K_{+,m-1}
 \end{array}
\]
To verify the table take the block $(k,\uparrow),(k-1,\downarrow)$,
$1\le k\le m$. In $\mathsf E_-$ the middle matrix is the block of
\eqref{eq:L} at $u_+$. The two row sums agree after multiplication
by the diagonal factors. For instance the first sum, divided by
$K_{-,m}(v;k)$, is
\[
 \varphi(2y-k\eta)b_-(y)+[k]b_-(-y)
 =\varphi(2y)b_-(y-k\eta).
\]
For $\mathsf E_+$ the first row sum divided by $b_+(y+\eta)$ is
$\varphi(u_++(k+1)\eta)K_{+,m}(v;k)-[k]K_{+,m}(v;k-1)$.
Using
$\varphi(a+b)b_\pm(a)+\varphi(a-b)b_\pm(-a)=
\varphi(2a)b_\pm(b)$
or the addition formula gives the displayed first column in both rows,
including the two extreme weights. The second column follows by
dividing each block determinant by its row sum. The determinants of
the middle blocks of $\mathsf E_-,\mathsf E_+$ are respectively
$\varphi(2y)\varphi(u_+-\eta)$ and
$\varphi(u_++\eta)\varphi(2y+2\eta)$. The calculation holds
meromorphically even at a zero of a row sum.

By \eqref{eq:fus-split} the two passages supply the factors
$\varphi(y)^{2L}$ and $\varphi(y+\eta)^{2L}$, respectively.
Multiply the two entries in each column, divide by
$\varphi(u_+)\varphi(2y+\eta)$ and restore the prefactors in
\eqref{eq:fuse}. The coefficients of $\mathcal T^{\rm op}_{i,i+m+2}$
and $\mathcal T^{\rm op}_{i,i+m}$ are then
\[
 \frac{\varphi(2y)B(-y-\eta)\varphi(y)^{2L}}{\varphi(2y+\eta)}
 =d_{i+m}^{\rm op},\qquad
 \frac{\varphi(2y+2\eta)B(y)\varphi(y+\eta)^{2L}}{\varphi(2y+\eta)}
 =a_{i+m}^{\rm op}.
\]
Thus the same recurrence holds on each joint eigenvector. Induction
proves the proposition and realizes both terms on the right of
\eqref{eq:finite} on that vector.
\end{proof}

\section{Fused eigenvalues in a Gibbs sample}\label{therm:2}

For a joint eigenvector sampled with the Gibbs weights of
Section~\ref{sec:statement} conditional on $N=M$, we seek the limits of
\[
 \frac{\log|F_{0D}|}{rL}\qquad\text{and}\qquad
 \frac{\log|F_{1,D+1}|}{rL}.
\]
In the identity \eqref{eq:finite} the term $\varpi_0\varpi_D$ is
independent of the eigenvector. Even if the other term is negligible,
this determines only the sum of the two limits. The additional
information comes from differentiating the product after shifting
the two rapidities in opposite directions.

\subsection{Gibbs estimates for a one-dimensional spin chain}\label{sec:gibbs}

Let $\Pi_M$ project orthogonally onto $N=M$. On its range
$\ee^{z(N-L/2)}$ is a scalar, so the conditional Gibbs law is the same
at every real field $z$. At zero field the probability of a sector
away from half filling is exponentially small. We shall choose $z_L$
to make this probability of order $L^{-1/2}$. This will allow us to
estimate conditional expectations in terms of the Gibbs state with
free ends.

In the notation of \eqref{eq:prob}, write
\[
 \mathcal G_L=-b\bH_L+z(N-L/2),\quad
 \varrho_{b,z,L}=\ee^{\mathcal G_L}/Z_L(b,z),\quad
 \omega_{b,z,L}(\mathsf A)=\Tr(\varrho_{b,z,L}\mathsf A).
\]
A superscript $0$ on $\bH_L,\mathcal G_L,Z_L,\varrho_{b,z,L}$ or
$\omega_{b,z,L}$ indicates free ends without end fields. Unless stated
otherwise, positive constants $c,C$ in this subsection are uniform on
compact sets of real $(b,z,\Delta,g_\pm)$, independently of $L$ and
the twist $\phi$. Subscripts as in $C_\delta,C_d$ indicate additional
dependence, still independent of $L$.

\begin{lemma}[Cutting bonds and locality in imaginary time]\label{lem:cut}
Remove the boundary terms and cut a bounded number of bonds. Write
$\mathcal G_{\rm cut}$ for the sum of the Gibbs exponents of the
resulting intervals with free ends.
\begin{enumerate}[label=\textup{(\arabic*)},leftmargin=*]
\item In operator order, with $C\ge1$ depending also on the number of cuts,
\begin{equation}\label{eq:cut}
 \begin{gathered}
 C^{-1}\ee^{\mathcal G_{\rm cut}}\le\ee^{\mathcal G_L}\le C\ee^{\mathcal G_{\rm cut}},\\
 C^{-1}\frac{\ee^{\mathcal G_{\rm cut}}}{\Tr\ee^{\mathcal G_{\rm cut}}}
 \le\varrho_{b,z,L}\le
 C\frac{\ee^{\mathcal G_{\rm cut}}}{\Tr\ee^{\mathcal G_{\rm cut}}}.
 \end{gathered}
\end{equation}
\item Group the one-site terms of $\mathcal G_{\rm cut}$ with adjacent
bonds, keeping isolated sites separate. Let $J_{\rm loc}$ bound the
norm of each term. Suppose $\mathsf A$ is supported on $k$ intervals of
total length $d$, and retain in $\mathcal G_{\rm cut}^{(\ell)}$ the terms
within their $\ell$-neighbourhood. For $\tau\in\C$,
\begin{equation}\label{eq:comm-tail}
 \begin{aligned}
 &\bigl\|\ee^{\tau\mathcal G_{\rm cut}}\mathsf A\ee^{-\tau\mathcal G_{\rm cut}}
 -\ee^{\tau\mathcal G_{\rm cut}^{(\ell)}}\mathsf A\ee^{-\tau\mathcal G_{\rm cut}^{(\ell)}}\bigr\|\\
 &\hspace{12mm}\le\|\mathsf A\|\ee^{2dJ_{\rm loc}|\tau|}
 \sum_{j>\ell}\frac{(4kJ_{\rm loc}|\tau|\ee^{2J_{\rm loc}|\tau|})^j}{j!}.
 \end{aligned}
\end{equation}
Summing from $j=0$ bounds the full conjugate.
\end{enumerate}
\end{lemma}

\begin{proof}
For one-dimensional finite-range interactions, locality extends to
complex time~\cite{Araki69,PGPH23}. To obtain \eqref{eq:comm-tail} for
$k$ intervals, note that in a nested commutator of order $n$ each new
bond must meet the set already reached. Each enlargement adds one site without increasing
the number of components. With $j$ enlargements there are at most
$\binom nj(2k)^j(d+j)^{n-j}$ choices. Each commutator costs
$2J_{\rm loc}$, so summing the exponential series over $n\ge j$ gives
the bound
\[
 \|\mathsf A\|\frac{(4kJ_{\rm loc}|\tau|)^j}{j!}\ee^{2(d+j)J_{\rm loc}|\tau|}.
\]
A term lost on truncation requires at least $\ell+1$ enlargements.

For \eqref{eq:cut} put $\Theta(\tau)=\ee^{-\tau\mathcal G_{\rm cut}}\ee^{\tau\mathcal G_L}$.
Then
\[
 \Theta'(\tau)=
 \bigl(\ee^{-\tau\mathcal G_{\rm cut}}(\mathcal G_L-\mathcal G_{\rm cut})
 \ee^{\tau\mathcal G_{\rm cut}}\bigr)\Theta(\tau),\qquad \Theta(0)=I .
\]
Since $\mathcal G_L-\mathcal G_{\rm cut}$ is supported on the cut
bonds and the ends, the preceding estimate bounds the coefficient
on $[0,1/2]$, even for a twisted bond joining the two ends.
Gronwall's inequality bounds $\Theta=\Theta(1/2)$ and its inverse. Now
$\ee^{\mathcal G_L}=\ee^{\mathcal G_{\rm cut}/2}\Theta\Theta^*\ee^{\mathcal G_{\rm cut}/2}$
gives \eqref{eq:cut}, with normalization by taking traces.
\end{proof}

Araki proved that the pressure and the infinite-volume expectations of
local observables depend analytically on the finite-range interaction
in one dimension~\cite{Araki69}. To condition on $N=M$ we also need a
local central limit theorem. We derive it from the finite-volume
partition function at complex fields.

\begin{proposition}[Pressure, bulk state and local central limit theorem]\label{prop:pressure}
\begin{enumerate}[label=\textup{(\arabic*)},leftmargin=*]

\item In a complex neighbourhood of each real pair $(b,z)$, independent
of $L$, we have
\begin{equation}\label{eq:free-pressure}
 Z_L^0(b,z)=\ee^{Lp(b,z)}\bigl(a_{\rm free}(b,z)+O(\ee^{-cL})\bigr),
\end{equation}
where $p,a_{\rm free}$ are holomorphic and $a_{\rm free}>0$ at real
parameters. The pressure is independent of the boundary conditions,
even in $z$, and strictly convex in $z$. In fact,
\[
 \partial_z^2p(b,z)=\lim_{L\to\infty}L^{-1}\Var_{\omega^0_{b,z,L}}(N)>0,
 \qquad \partial_zp(b,\R)=(-1/2,1/2).
\]
\item For $M/L\to\nu\in(0,1)$ the matching fields are uniquely determined by
\[
 \partial_zp(b,z)=\nu-1/2,\qquad \partial_zp(b,z_L)=M/L-1/2
\]
for all large $L$, with $z_L\to z$ and $z\le0$ if $\nu\le1/2$.
Uniformly for $M/L$ in a compact subinterval of $(0,1)$, $z_L$ stays
bounded and
\begin{equation}\label{eq:localclt}
 \omega^0_{b,z_L,L}(\Pi_M)=\frac{1+o(1)}{\sqrt{2\pi L\,\partial_z^2p(b,z_L)}},
 \qquad
 \frac c{\sqrt L}\le\omega_{b,z_L,L}(\Pi_M)\le\frac C{\sqrt L}.
\end{equation}
Also $\sup_k\omega^0_{b,z_L,n}(\Pi_k)\le C/\sqrt n$ for all $n\ge1$.
\item In these sectors,
\[
 \log\Tr(\Pi_M\ee^{-b\bH_L})
 =L\bigl[p(b,z_L)-z_L(M/L-1/2)\bigr]-\tfrac12\log L+O(1).
\]
If $|M/L-1/2|\ge\delta>0$, then $\omega_{b,0,L}(\Pi_M)\le C\ee^{-cL}$
with constants depending on $\delta$. Write $\E_M$ for expectation
when the basis vector $\lvert\psi\rangle$ is sampled conditionally on
$N=M$. For a positive operator $\mathsf A$ supported on an interval of
length $n$ with $L-n\ge\delta L$,
\[
 \E_M\langle\psi\rvert\mathsf A\lvert\psi\rangle
 \le C_\delta\,\omega^0_{b,z_L,n}(\mathsf A).
\]
\item There is a translation-invariant bulk state $\omega_{b,z}$.
If $\mathsf A$ acts on $d$ consecutive sites with at least $m$ sites
on each side, then
\begin{equation}\label{eq:cluster}
 |\omega^0_{b,z,L}(\mathsf A)-\omega_{b,z}(\mathsf A)|
 \le C^{d+1}\|\mathsf A\|\ee^{-cm}.
\end{equation}
For $m\ge1$ this holds in a common complex neighbourhood, where
$\omega_{b,z}(\mathsf A)$ is holomorphic and bounded by $C^{d+1}\|\mathsf A\|$. For the corresponding covariance estimate at real parameters see \eqref{eq:covariance}.
\end{enumerate}
\end{proposition}

\begin{proof}
\emph{Step 1. Duhamel expansion and the transfer operator.}
Label the spin basis by the occupation vector
$\boldsymbol{\mathsf n}=(\mathsf n_1,\ldots,\mathsf n_L)\in\{0,1\}^L$,
counting a down spin as one. In $\mathcal G_L^0$ the matrix element
for exchanging unequal neighbours is $b$, and the diagonal is
\[
 z\Bigl(\sum_j\mathsf n_j-L/2\Bigr)
 -b\Delta\sum_{j<L}(\mathsf n_j-\mathsf n_{j+1})^2 .
\]
Expand $\Tr\ee^{\mathcal G_L^0}$ in the exchanges. The history
$\mathfrak h$ of a bond records the times $0<\tau_1<\cdots<\tau_k<1$
with sign $+1$ for motion of a down spin to the right and $-1$ to
the left. Put $|\mathfrak h|=k$, and let $\mathfrak h(\tau)$ be
the sum of signs up to $\tau$. The trace requires each occupation
to return to its initial value. The net flows on adjacent bonds are
therefore equal, and vanish since the exterior histories are empty.
Thus $|\mathfrak h|$ is even and $b^{|\mathfrak h|}\ge0$ for either
sign of $b$.

On histories of zero net flow let $\mu_{\rm bond}$ be Lebesgue
measure on the ordered simplices, summed over signs and lengths,
with unit mass at the empty list. The bound
$\int R^{|\mathfrak h|}\dd\mu_{\rm bond}(\mathfrak h)
\le\sum_{k\ge0}(2R)^k/k!=\ee^{2R}$ for $R\ge0$
justifies integration separately on each bond. Sorting the lists
recovers the time order uniquely apart from ties of measure zero.

For each site form the triple $\mathsf x_j=(\mathfrak h_{j-1},
\mathfrak h_j,\mathsf n_j)$, with
$\mathsf n_j(\tau)=\mathsf n_j+\mathfrak h_{j-1}(\tau)-\mathfrak h_j(\tau)$.
Restrict the product measure $\dd\mathsf x_j$ (counting measure on
occupations) to triples with $\mathsf n_j(\tau)\in\{0,1\}$ throughout.
On the $L^2$ space of admissible triples set
\[
 (\mathcal T f)(\mathsf x_1)=
 \sum_{\mathsf n_2=0}^1\int b^{|\mathfrak h_2|}
 \exp\!\left(z\mathsf n_2-b\Delta\int_0^1
 (\mathsf n_1(\tau)-\mathsf n_2(\tau))^2\dd\tau\right)
 f(\mathsf x_2)\dd\mu_{\rm bond}(\mathfrak h_2).
\]
The field is counted at time zero since the total occupation is conserved.
To impose empty histories at the two ends and supply the weight of
the first site, take
\[
 \langle\phi_{\rm L},f\rangle=
 \int_{\mathfrak h_0=\varnothing}b^{|\mathfrak h_1|}\ee^{z\mathsf n_1}
 f(\mathsf x_1)\dd\mathsf x_1,\qquad
 \phi_{\rm R}(\mathsf x_1)=\mathbf1_{\mathfrak h_1=\varnothing}.
\]
Then
$Z_L^0(b,z)=\ee^{-zL/2}\langle\phi_{\rm L},\mathcal T^{L-1}\phi_{\rm R}\rangle$.
The moment bound and Cauchy--Schwarz give boundedness. In two steps,
given $\mathsf x_1,\mathsf x_3$, only $\mathsf n_2$ is undetermined.
The kernel of $\mathcal T^2$ is bounded by
$C|b|^{|\mathfrak h_2|+|\mathfrak h_3|}$, so $\mathcal T^2$ is
Hilbert--Schmidt. The bounds on larger polydiscs give norm holomorphy
of $\mathcal T$ and the left functional by Cauchy's formula.

\emph{Step 2. Positivity and the spectral gap at complex fields.}
For real $b\ne0$ every admissible transition has positive weight.
From a nonempty $\mathfrak h_1$ delete two consecutive events of
opposite signs. Choose $\mathsf n_2$ so that the first changes it to
$1-\mathsf n_2$ and the second restores it. Copy the remaining events
to $\mathfrak h_2$ slightly earlier or later, in the order keeping
$\mathsf n_2(\tau)$ in $\{0,1\}$. The new times can vary in disjoint
open intervals, giving a positive measure of shorter successors.
Iteration reaches the empty list, then either atom
$(\varnothing,\varnothing,0)$ or $(\varnothing,\varnothing,1)$.
Exchanging the lists and complementing the occupation gives the
backward construction. Waiting at an atom for any number of steps
shows that for almost every pair of triples the kernel of
$\mathcal T^n$ is positive for all sufficiently large $n$.

The loop at the first atom gives spectral radius $\lambda_{\max}\ge1$.
Apply the Krein--Rutman theorem to $\mathcal T^2$ and its adjoint.
Adding to a nonnegative eigenvector at $\lambda_{\max}^2$ its image
under $\mathcal T/\lambda_{\max}$ or $\mathcal T^*/\lambda_{\max}$
gives right and left eigenvectors at $\lambda_{\max}$, strictly
positive almost everywhere by the kernel property.

Write $\mathcal T_\theta$ for the operator at $z+\ii\theta$. If
$\mathcal T_\theta f=\lambda_\theta f$ with $f\ne0$, pairing
$|\lambda_\theta||f|\le\mathcal T|f|$ with the positive left
eigenvector gives $|\lambda_\theta|\le\lambda_{\max}$. Equality
forces $\mathcal T|f|=\lambda_{\max}|f|$. Thus $|f|$ is positive
at both atoms, and equality in the triangle inequality on their
loops forces $\lambda_\theta/\lambda_{\max}=1=\ee^{\ii\theta}$.
At $\theta=0$ two independent eigenvectors would give a nonzero
combination vanishing at one atom. Pairing with the left eigenvector
excludes a Jordan chain. Since $\mathcal T_\theta^2$ is compact, this
proves simplicity and a spectral gap at zero, and a strictly smaller
spectral radius for $0<|\theta|\le\pi$. For $b=0$, $\mathcal T_\theta^2$
has rank at most one and
$\mathcal T_\theta^3=(1+\ee^{z+\ii\theta})\mathcal T_\theta^2$.
The same conclusions follow from
$|1+\ee^{z+\ii\theta}|<1+\ee^z=\lambda_{\max}$ on this punctured arc.

A resolvent contour around $\lambda_{\max}$ gives a holomorphic
rank-one projection $\mathcal P_{\max}$ in a complex neighbourhood.
Enclosing the remaining spectrum in a smaller circle about zero gives
$\lambda_{\max}^{-n}\mathcal T^n=\mathcal P_{\max}+O(\ee^{-cn})$
locally uniformly. This proves \eqref{eq:free-pressure} with
\[
 p=\log\lambda_{\max}-z/2,\qquad
 a_{\rm free}=\langle\phi_{\rm L},\mathcal P_{\max}\phi_{\rm R}\rangle/
 \lambda_{\max}.
\]
The denominator accounts for the $L-1$ transfers. At real parameters
the pairing is positive by the atoms, with $a_{\rm free}=1$ at $b=0$.
Equation \eqref{eq:cut} gives the same pressure for either boundary.
On $\delta\le|\theta|\le\pi$ a finite cover in the resolvent formula
gives $\|\mathcal T_\theta^n\|\le C\lambda_{\max}^n\ee^{-cn}$.

\emph{Step 3. Strict convexity and the matching field.}
By $[N,\bH_L^0]=0$, differentiation of \eqref{eq:free-pressure}
gives the variance formula and $\partial_z^2p\ge0$.
Step 2 gives $\re p(b,w)<p(b,\re w)$ for nonreal $w$ near $z$.
After subtracting the tangent at $z$ the first nonzero Taylor term
therefore exists, and by convexity it is $c_k(w-z)^k$ with
$c_k>0$ and $k$ even. If $k>2$, taking $w-z=\epsilon\ee^{2\pi\ii/k}$
gives $\re((w-z)^k)=\epsilon^k>(\re w-z)^k$, contrary to the strict
inequality for small $\epsilon$. Hence $k=2$.

Spin reversal makes $p$ even. Since $\|\bH_L^0\|=O(L)$ independently
of $z$, we have $p(b,z)=\log(2\cosh(z/2))+O(1)$. Thus $\partial_zp$
increases from $-1/2$ to $1/2$, giving the unique fields and $z_L\to z$.
Evaluating the supporting tangent at $z_L$ at the origin bounds $z_L$
uniformly for the stated densities.

\emph{Step 4. Fourier inversion and restriction to an interval.}
Since $\Pi_M=(2\pi)^{-1}\int_{-\pi}^\pi\ee^{\ii\theta(N-M)}\dd\theta$,
\[
 \omega^0_{b,z_L,L}(\Pi_M)=\frac1{2\pi}\int_{-\pi}^\pi
 \ee^{-\ii\theta(M-L/2)}
 \frac{Z_L^0(b,z_L+\ii\theta)}{Z_L^0(b,z_L)}\,\dd\theta.
\]
Outside a small arc about zero Step 2 gives exponential decay. Inside,
the choice of $z_L$ cancels the linear term, leaving exponent
$-L\theta^2\partial_z^2p(b,z_L)/2+O(L|\theta|^3)$ and amplitude
$1+O(|\theta|+\ee^{-cL})$. With $\theta=x/\sqrt L$ the integrand is
bounded by $C\ee^{-cx^2}$. Dominated convergence and \eqref{eq:cut}
give \eqref{eq:localclt}. Taking absolute values before integration
gives the uniform $C/\sqrt n$ bound for every sector of a free chain.

Taking logarithms in
$\Tr(\Pi_M\ee^{-b\bH_L})=\ee^{-z_L(M-L/2)}Z_L(b,z_L)\omega_{b,z_L,L}(\Pi_M)$
gives the sector asymptotic. Away from half filling use a small field
$z'$ of the sign of $M/L-1/2$ and $p(b,z')-p(b,0)=O((z')^2)$
to obtain the exponential bound at zero field.

For $\mathsf A\ge0$ cut out its interval of length $n$ by
\eqref{eq:cut}. If necessary use the same comparison in reverse to
join the two complementary pieces into one free chain.
Compress by $\Pi_M=\sum_k\Pi_k\otimes\Pi_{M-k}$ and trace over the
complement. Since the free densities commute with the corresponding
particle numbers,
\[
 \begin{aligned}
 \E_M\langle\psi\rvert\mathsf A\lvert\psi\rangle
 &=\frac{\Tr(\Pi_M\varrho_{b,z_L,L}\Pi_M\mathsf A)}
 {\omega_{b,z_L,L}(\Pi_M)}\\
 &\le C\frac{\sup_j\omega^0_{b,z_L,L-n}(\Pi_j)}{\omega_{b,z_L,L}(\Pi_M)}
 \omega^0_{b,z_L,n}(\mathsf A)
 \le C_\delta\,\omega^0_{b,z_L,n}(\mathsf A).
 \end{aligned}
\]

\emph{Step 5. The bulk limit \eqref{eq:cluster}.}
Leave $m_-+1,m_++1\ge m\ge1$ sites on either side of the $d$ sites
of $\mathsf A$. In $\Tr(\ee^{\mathcal G_L^0}\mathsf A)$ only the
$d-1$ internal bonds can carry nonzero net flow. Between the adjacent
exterior triples replace $\mathcal T^{d+1}$ by $\mathcal T[\mathsf A]$,
summing the initial occupations inside and inserting
$\langle\boldsymbol{\mathsf n}\rvert\mathsf A\lvert\boldsymbol{\mathsf n}'\rangle$
with initial row and final column. The moment bound $\ee^{2R}$ still
holds without the zero-flow restriction. Counting $2^d$ initial states
and using the same square-integrable bound on the final two lists as
in Step 1 gives holomorphy and
$\|\mathcal T[\mathsf A]\|\le C^{d+1}\|\mathsf A\|$. Thus by Step 2,
\[
 \begin{aligned}
 \omega^0_{b,z,L}(\mathsf A)&=
 \frac{\langle\phi_{\rm L},\mathcal T^{m_-}\mathcal T[\mathsf A]
 \mathcal T^{m_+}\phi_{\rm R}\rangle}
 {\langle\phi_{\rm L},\mathcal T^{L-1}\phi_{\rm R}\rangle}\\
 &\longrightarrow\omega_{b,z}(\mathsf A)=
 \frac{\langle\phi_{\rm L},\mathcal P_{\max}\mathcal T[\mathsf A]
 \mathcal P_{\max}\phi_{\rm R}\rangle}
 {\lambda_{\max}^{d+1}\langle\phi_{\rm L},\mathcal P_{\max}\phi_{\rm R}\rangle}
 \end{aligned}
\]
with the error in \eqref{eq:cluster}. Shrink the neighbourhood to
exclude denominator zeros for the finitely many small $L$. At real
parameters $m=0$ follows by positivity. The limits agree on overlaps
and are independent of position, giving the translation-invariant state.
\end{proof}

\begin{proposition}[Decay of correlations and partial traces]\label{prop:cluster}
Write $\omega^0=\omega^0_{b,z,L}$ and $\varrho^0=\varrho^0_{b,z,L}$.
\begin{enumerate}[label=\textup{(\arabic*)},leftmargin=*]
\item For arbitrary $\mathsf A,\mathsf B$ on disjoint intervals with
$m$ intervening sites, without assuming particle number conservation,
\begin{equation}\label{eq:covariance}
 |\omega^0(\mathsf A\mathsf B)-\omega^0(\mathsf A)\omega^0(\mathsf B)|
 \le C\|\mathsf A\|\|\mathsf B\|\ee^{-cm}.
\end{equation}
\item On an interval $I$ of fixed length $d$ replace the state by the
maximally mixed state, keeping tensor factors in place. Thus
$\mathcal R_I(\varrho^0)=2^{-d}I_I\otimes\Tr_I\varrho^0$. In trace norm,
\begin{equation}\label{eq:refresh}
 \left\|\frac1{L-d+1}\sum_{|I|=d}\mathcal R_I(\varrho^0)-\varrho^0\right\|_1
 \le\frac{C_d}{\sqrt{L-d+1}} .
\end{equation}
\end{enumerate}
\end{proposition}

\begin{proof}
For \eqref{eq:covariance} we apply the exponential clustering theorem
for finite chains~\cite{BCPH22}. With the field included in the one-site
terms, $-\mathcal G_L^0$ is the restriction of a translation-invariant
interaction of uniformly bounded range and strength. Extending the
operators by identities to the respective ends leaves the $m$
intervening sites unchanged.

For \eqref{eq:refresh}, averaging conjugation by the $4^d$ Pauli products $\sigma_I$ on $I$,
including identities, gives $\mathcal R_I$. Hence
\[
 \begin{aligned}
 \mathsf A_I&=(\varrho^0)^{-1/2}\mathcal R_I(\varrho^0)(\varrho^0)^{-1/2}\\
 &=4^{-d}\sum_{\sigma_I}
 (\ee^{-\mathcal G_L^0/2}\sigma_I\ee^{\mathcal G_L^0/2})
 (\ee^{-\mathcal G_L^0/2}\sigma_I\ee^{\mathcal G_L^0/2})^* .
 \end{aligned}
\]
Each $\mathsf A_I$ has mean one and, by \eqref{eq:comm-tail}, bounded
norm and truncation error at most $C'_d2^{-\ell}$ at distance $\ell$.
For a gap $m$ take $\ell=\lfloor m/3\rfloor$ in \eqref{eq:covariance}.
The covariances are summable uniformly in $L$, so the spatial average
$\overline{\mathsf A}$ has variance at most $C''_d/(L-d+1)$.
Cauchy--Schwarz for the Hilbert--Schmidt norm gives
\[
 \|(\varrho^0)^{1/2}(\overline{\mathsf A}-I)(\varrho^0)^{1/2}\|_1
 \le \omega^0((\overline{\mathsf A}-I)^2)^{1/2}
 \le \frac{\sqrt{C''_d}}{\sqrt{L-d+1}}.
\]
The left side is precisely the trace norm in \eqref{eq:refresh}.
\end{proof}

\begin{corollary}[Conditional Cauchy--Schwarz inequality]\label{cor:CS}
Use the free state at the matching field of Proposition~\ref{prop:pressure},
so $\|\mathsf A\|_{2,0}^2=\omega^0_{b,z_L,L}(\mathsf A^*\mathsf A)$.
On a separate free chain of length $n$ at fixed $(b,z)$ the same notation
uses $\omega^0_{b,z,n}$. For the sectors of that proposition,
\begin{equation}\label{eq:CS}
 \E_M|\langle\psi\rvert\mathsf A\mathsf B\lvert\psi\rangle|
 \le CL^{1/4}\min\{\|\mathsf A^*\|_{2,0}\|\mathsf B\|,
                   \|\mathsf A\|\|\mathsf B\|_{2,0}\}.
\end{equation}
\end{corollary}

\begin{proof}
Since $\varrho_{b,z_L,L}$ commutes with $\Pi_M$, compression can only
decrease it in operator order. By \eqref{eq:cut} and \eqref{eq:localclt},
$\E_M\|\mathsf B\lvert\psi\rangle\|^2\le C\sqrt L\,\|\mathsf B\|_{2,0}^2$,
and likewise for $\mathsf A^*$. Apply Cauchy--Schwarz to
$\langle\mathsf A^*\psi\mid\mathsf B\psi\rangle$, bounding either vector
by the operator norm.
\end{proof}

\subsection{Separation of two adjacent fused eigenvalues}\label{sec:inversion}

In the fusion identity \eqref{eq:finite}, whose first nontrivial case is
$F_{02}F_{13}=\varpi_0\varpi_2+\varpi_1 F_{03}$, centre $u_0,u_D$
at $\zeta/2$ by taking $w_0=\zeta-D\eta$ in \eqref{eq:edge}. Normalize the product by the term independent of the eigenvector,
\begin{equation}\label{eq:pD}
 \pp_D=\frac{F_{0D}F_{1,D+1}}{\varpi_0\varpi_D}
       =1+\frac{F_{1D}F_{0,D+1}}{\varpi_0\varpi_D}.
\end{equation}
For the periodic XXX chain the error in the asymptotic inversion
relation is measured in the normalized Hilbert--Schmidt norm~\cite{IMP15,FP20}.
Even at infinite temperature, restricting a mean square to $N=M$ by
positivity alone costs a factor $2^L/\binom{L}{M}$, exponential in $L$
away from half filling. For the Gibbs law conditioned on $N=M$, we
first estimate the individual auxiliary matrix entries in the free
Gibbs state, before taking the auxiliary trace.

Pairing the two auxiliary spaces identifies the first term on the
right of \eqref{eq:pD} with the contribution of an invariant line.
The estimate on the quotient in Lemma~\ref{lem:product} controls
both the remainder and the error made by truncating a differentiated
product to a neighbourhood of the insertion.

Write $\zeta=x+\ii y+\ii\phi_D$. Exclude $x=0$ and, on the circle,
also $x=\pi$. Throughout this subsection the auxiliary dimension $D$
is fixed. The constants may depend on $D$ but are uniform on compact
subsets of the resulting regions and on compact sets of real Gibbs
parameters. Section~\ref{sec:axisid} gives separate bounds uniform in
$D$ at each fixed Taylor order.
For $\Delta\ge1$ take any $D\ge2$, $\phi_D=0$ and $|y|<t$.
For $0\le\Delta<1$ take the pair
$(n,\delta,\sigma),(\tilde n,\tilde\delta,-\sigma)$ at any step
of Definition~\ref{def:rows} and put
\[
 D=n+\tilde n,\qquad
 \phi_D=\pi(1-\sigma(\delta-\tilde\delta))-Dt\in\pi\Z,
 \qquad |y|<\pi\tilde\delta .
\]
The two properties of the angles used in the local estimates are
\begin{equation}\label{eq:cond}
 -\cos(\phi_D)[j][D-j]>0,\qquad
 \varphi(j\eta+\ii y')\ne0
 \quad(1\le j<D,\ |y'|\le |y|).
\end{equation}
For $\Delta\ge1$ these follow directly from the site weights.
In the easy plane the two vectors of step counts and signed remainders
$(n,\delta),(\tilde n,-\tilde\delta)$ form a basis of the lattice
of pairs $(k,\sigma(l-k\alpha))$, $k,l\in\Z$. Indeed the corresponding
integer pairs have determinant $\pm1$ initially and after each addition
or interchange. A vector with $k>0$ in the open gap
$(-\tilde\delta,\delta)$ must have both coefficients positive in this
basis, so $k\ge D$. Hence $\dist(jt,\pi\Z)\ge\pi\tilde\delta>|y|$
for $0<j<D$. Moving $Dt$ to $\pi-\phi_D$ inside the same gap
modulo $\pi$ crosses no residue $jt$. Thus $\sin((D-j)t)$ has the
sign of $\sin(\pi-\phi_D-jt)=\cos(\phi_D)\sin(jt)$, proving
\eqref{eq:cond}.

Let $m=D-1$. The progression in \eqref{eq:edge} now reads
\[
 u_k=u_0+k\eta=\frac{\zeta+(2k-D)\eta}{2}\qquad(k\in\Z).
\]
In particular $u_0=(\zeta-D\eta)/2$, $u_1=u_0+\eta$ and
$u_D=(\zeta+D\eta)/2$. The $u_j$ below, including $u_s=u_0+s\eta$
in the last row $D=s$, are all terms of this progression.

On $V_m^{(1)}\otimes V_m^{(2)}$ and one physical spin put
\begin{equation}\label{eq:K}
 \mathsf K(\lambda)=
 \frac{L_m^{(1)}(u_1+\lambda/4)L_m^{(2)}(u_0-\lambda/4)}
 {G_D(\zeta)},\qquad G_D(\zeta)=\varphi(u_0)\varphi(u_D).
\end{equation}
Pairs with shifted spectral parameters also occur in the construction
of quasilocal charges~\cite{IMP15,IMPZ16}.
We omit a zero argument and use a dot for $\partial_\lambda$ at zero.
On a chain of $n$ sites write $\mathsf K_j(\lambda)$ for $\mathsf K(\lambda)$
acting on the two common auxiliary spaces and spin $j$, trivially on all
other spins. The $L$-operators commute when both their auxiliary and
their physical labels differ, so the two rows of Section~\ref{sec:exchange} give
\[
 \mathbf M_n(\lambda)=\mathsf K_n(\lambda)\cdots\mathsf K_1(\lambda)
 =G_D(\zeta)^{-n}
 U_m^{\to,(1)}(u_1+\lambda/4)\,U_m^{\to,(2)}(u_0-\lambda/4).
\]

The advantage of the pairing is that $\mathsf K$ fixes a line at
each site. Identify a matrix $Y$ of order $D$ with the auxiliary
vector of coordinates $\upsilon_{m-j}Y_{i,m-j}$ at $(i,j)$, where
$\upsilon_0=1$ and $\upsilon_{j+1}/\upsilon_j=-[j+1]/[m-j]$.
The second factor now acts on the right. Reversal gives the diagonal
entries of the adjugate in each block of \eqref{eq:L}, and the
ratio of consecutive weights supplies the off-diagonal entries
in \eqref{eq:fus-invL}. Thus
\begin{equation}\label{eq:fus-K}
 \mathsf K[Y]=L_m(u_1)(Y\otimes I_2)L_m(u_1)^{-1}.
\end{equation}
In particular $\mathbf e=I_D$ is fixed, with the identity acting on
the spin. Write $\mathbf e^*Y=D^{-1}\tr Y$. A bar, as in
$\overline{\mathbf M}_n$, denotes the action on the quotient by
$\C\mathbf e$, represented on traceless matrices by subtracting
the scalar part $\mathbf e\mathbf e^*$ at the output.

\begin{lemma}[Uniform bound and contraction on the quotient]\label{lem:product}
In either direction of passage, for every auxiliary entry $\mathsf A$
of $\overline{\mathbf M}_n$ we have, with $C,\gamma>0$,
\begin{equation}\label{eq:boundK}
 \|\mathbf M_n\|\le C,\qquad
 \|\mathsf A\|_{2,0}+\|\mathsf A^*\|_{2,0}\le C\ee^{-\gamma n}.
\end{equation}
The mean squares may be taken in the free Gibbs state on the $n$
spins or on a longer chain containing the interval.
\end{lemma}

\begin{proof}
\emph{Step 1. Rescaling the basis and taking adjoints.}
By \eqref{eq:L}, $L_m(u_1)$ preserves total spin in the $z$ direction.
On $\lvert0,\uparrow\rangle$ and $\lvert m,\downarrow\rangle$ it
acts by $\varphi(u_D)$. On the pair $\lvert j,\uparrow\rangle$,
$\lvert j-1,\downarrow\rangle$ the diagonal entries are
$\varphi(u_{D-j}),\varphi(u_j)$ and the off-diagonal entries are
$[j],[D-j]$ for $1\le j\le m$. By \eqref{eq:cond} their product
has sign $-\cos\phi_D$. Rescale successive auxiliary basis vectors
so that the two entries have equal modulus. Each is now
$-\cos\phi_D$ times the conjugate of the other. Taking adjoints gives
\begin{equation}\label{eq:adjoint}
 L_m(u_1)^*=\cos(\phi_D)\overline{G_D(\zeta)}\,L_m(u_1-\ii y)^{-1}.
\end{equation}

\emph{Step 2. A positive definite form and the isometry.}
At $y=0$ conjugation in \eqref{eq:fus-K} is unitary. To treat
$y\ne0$ use the exchange matrix $\mathsf R_{mm}(\ii y)$ of
Lemma~\ref{lem:auxiliary} in this basis, normalized to have highest
weight entry one. Put
\[
 \mathsf S=\mathsf R_{mm}(\ii y)P_{\rm flip},\qquad
 \mathsf V=L_m^{(2)}(u_1-\ii y)L_m^{(1)}(u_1).
\]
By \eqref{eq:fus-RLL} and \eqref{eq:adjoint},
$\mathsf V\mathsf S\mathsf V^*=|G_D|^2\mathsf S$.

We show that $\mathsf S>0$. By \eqref{eq:fus-invL} and \eqref{eq:cond}
the factors defining $\mathsf R_{mm}(\ii y)$ are invertible all the
way from $0$ to $y$. Conservation of total spin in the $z$ direction
makes both $\mathsf S$ and $\mathsf S^*$ fix $\lvert0,0\rangle$.
The last identity and its adjoint show that $\mathsf S^*\mathsf S^{-1}$
commutes with every spin block of $\mathsf V$ for all $x$. In the
original basis $\langle\uparrow\rvert\mathsf V\lvert\downarrow\rangle$
takes $\lvert j,i\rangle$ to
\[
 [j+1]\varphi(u_{D-i}-\ii y)\lvert j+1,i\rangle
 +[i+1]\varphi(u_{j+1})\lvert j,i+1\rangle ,
\]
omitting absent vectors. At $j=0$, evaluation at $u_0$ and
$u_0+\delta_u$ gives two independent combinations for $i<m$.
Apart from the bracket factors the determinant is
$\varphi(\delta_u)\varphi((m-i)\eta-\ii y)\ne0$ for small real
$\delta_u\ne0$. This generates the first row from $\lvert0,0\rangle$.
Once row $j$ is known, the first coefficient generates row $j+1$.
Thus $\mathsf S^*\mathsf S^{-1}=I$. At $y=0$ the same argument
applied to $\mathsf S$ itself gives $\mathsf S=I$, since then
$\mathsf V\mathsf V^*=|G_D|^2 I$. Invertibility along the segment
now gives positivity.

For $Y_2=I_D\otimes Y$ use the norm
\[
 \|Y\|_{\mathsf S}^2
  =\tr_{12}(Y_2^*\mathsf S Y_2\mathsf S^{-1})
  =\|\mathsf S^{1/2}Y_2\mathsf S^{-1/2}\|_{\rm HS}^2 .
\]
The inner product against $\mathbf e$ is $D\tr Y$, so the orthogonal
projection onto the scalars is still $\mathbf e\mathbf e^*$.
Write $Y^{(n)}=\mathbf M_n[Y]$ and
$\mathbf V_n=\mathsf V_n\cdots\mathsf V_1$. At each site
$P_{\rm flip}$ interchanges the copies, \eqref{eq:fus-RLL} exchanges
the two rows and the adjoint in \eqref{eq:adjoint} supplies the
reflected argument. Hence
\begin{equation}\label{eq:isometry}
 (Y^{(n)}_2)^*\mathsf S Y^{(n)}_2\mathsf S^{-1}
   =\mathbf V_n(Y_2^*\mathsf S Y_2\mathsf S^{-1})\mathbf V_n^{-1}.
\end{equation}
Since $\mathbf V_n\mathsf S\mathbf V_n^*=|G_D|^{2n}\mathsf S$,
the condition number of $\mathbf V_n$ is at most
$\|\mathsf S\|\|\mathsf S^{-1}\|$. Taking only the auxiliary trace
in \eqref{eq:isometry} therefore bounds the positive definite
quadratic form on the left in the entries of $Y^{(n)}$. This gives
$\|\mathbf M_n\|\le C$. Taking also the normalized spin trace
$2^{-n}\Tr$ gives exactly $\|Y\|_{\mathsf S}^2$.

\emph{Step 3. Recovery from traces in $3m$ sites and contraction at infinite temperature.}
For one site the four spin blocks have squared $\mathsf S$-norms
whose sum with weights $1/2$ is $\|Y\|_{\mathsf S}^2$.
Projection onto the quotient subtracts the corresponding sum for
the scalar parts. Since scalars remain scalar, equality after $n$
sites for a traceless $Y$ requires every spin block of
$\mathbf M_k[Y]$ to have zero auxiliary trace for $0\le k\le n$.
We show that $n=3m$ then forces $Y=0$.

We recover the main diagonal in at most $2m$ sites.
For input and output both $\lvert\uparrow\rangle$, the vector of
diagonal entries $\mathbf f=(Y_{00},\ldots,Y_{mm})^{\mathsf T}$
is transformed by the lower bidiagonal matrix
$\mathsf K_{\uparrow\uparrow}$ given by
\[
 (\mathsf K_{\uparrow\uparrow}\mathbf f)_0=f_0,\qquad
 (\mathsf K_{\uparrow\uparrow}\mathbf f)_j
 =f_j-\frac{[j][D-j]}{G_D}(f_{j-1}-f_j),\quad 1\le j\le m.
\]
Apply $I-\frac{G_D}{[j][D-j]}(\mathsf K_{\uparrow\uparrow}-I)$
successively for $j=1,\ldots,m$. Each operation copies entry $j-1$
into position $j$ and preserves the constant initial segment.
The final sum $Df_0$ vanishes, being a linear combination of traces
through at most $m$ sites. For two down spins the matrix is upper
bidiagonal with superdiagonal $-[j+1][D-j-1]/G_D$.
Precede the same trace operation by $k$ such blocks. The first
entry now involves $f_0,\ldots,f_k$ with nonzero coefficient of
$f_k$. Thus $f_1,\ldots,f_m$ vanish in turn.

The other diagonals require at most $m$ more sites.
The preceding argument applies after any prescribed sequence of at
most $m$ spin blocks. If the $(k-1)$st diagonal below the main one
vanishes after $\lvert\uparrow\rangle\to\lvert\downarrow\rangle$,
the entry at $(i-1,j)$ in the original basis gives
\[
 [D-i]\varphi(u_j)Y_{ij}=[D-j]\varphi(u_i)Y_{i-1,j-1},\qquad i=j+k.
\]
For the corresponding upper diagonal the reverse transition at
$(i,j-1)$ gives
\[
 [j]\varphi(u_{D-i})Y_{ij}=[i]\varphi(u_{D-j})Y_{i-1,j-1},\qquad j=i+k.
\]
Start at $j=0$ or $i=0$, where the right side is zero.
The left coefficients never vanish by \eqref{eq:cond} and the
exclusions on $x$. Induction along each diagonal and then on $k$
gives $Y=0$.

By compactness of the unit sphere the mean square on the quotient
after $3m$ sites is at most a fixed fraction less than one of the
initial value. Iteration gives
$2^{-n}\Tr(\mathsf A^*\mathsf A)\le C\ee^{-\gamma n}$, also for
$\mathsf A^*$ by cyclicity.

\emph{Step 4. Passage to the free Gibbs state.}
Use \eqref{eq:refresh} to replace the state on $d$ consecutive
sites by the maximally mixed state, averaging over the position
of the interval. The cost in $\omega^0(\mathsf A^*\mathsf A)$ is
at most $\|\mathsf A\|^2 C_d(n-d+1)^{-1/2}$. Split $\mathsf A$ at
both ends of that interval. In each of a bounded number of tensor
products the outer factors are bounded in operator norm independently
of $n,d$, and the middle factor has mean square $O(\ee^{-\gamma d})$
by Step~3. Let $\mathcal N_n$ be the maximum of
$\|\mathsf A\|_{2,0},\|\mathsf A^*\|_{2,0}$ over all entries and
directions on the free chain of length $n$. The preceding estimate
and a single cut in \eqref{eq:cut}, respectively, give
\[
 \mathcal N_n^2\le C\ee^{-\gamma d}+\widetilde C_d(n-d+1)^{-1/2},
 \qquad
 \mathcal N_{n+k}\le C_0\mathcal N_n\mathcal N_k .
\]
Only $\widetilde C_d$ depends on $d$. In the first bound let
$n\to\infty$ for fixed $d$ and then $d\to\infty$. Thus
$\mathcal N_n\to0$. Fix $n_0$ with $C_0\mathcal N_{n_0}<1/2$
and iterate the second bound with $k=n_0$. By continuity
the strict inequality holds in a neighbourhood, so finitely many
choices suffice on compact sets. Two cuts give the assertion for
a subinterval.
\end{proof}

\begin{proposition}[Exponential estimates for the product and the last row]\label{prop:p}
Let $M/L$ stay in a compact subinterval of $(0,1)$. On each compact
set $K$ in the regions specified above, there are $C,\gamma>0$ with
\[
 \E_M\sup_{\zeta\in K}|\pp_D(\zeta)-1|\le C\ee^{-\gamma L}.
\]
In the last row $D=s$ for $\alpha=p_\alpha/s$ in lowest terms we have
also
\[
 \E_M\sup_{\zeta\in K}|F_{1s}(\zeta)/\varpi_0(\zeta)|
 \le C\ee^{-\gamma L}.
\]
\end{proposition}

\begin{proof}
It suffices to prove pointwise estimates uniform on slightly larger
compact neighbourhoods. Integrating there and using the submean
inequality for holomorphic functions puts the suprema inside the
expectations.

\emph{Step 1. Periodic ends.}
By \eqref{eq:fuse} the first quotient in \eqref{eq:pD} is the
eigenvalue of the twisted auxiliary trace of $\mathbf M_L$.
In matrix coordinates the twist acts by conjugation by
$\diag(\kappa_\phi^j)_{j=0}^m$. The scalar line contributes $1$.
The rest is a fixed linear combination of entries of
$\overline{\mathbf M}_L$, exponentially small in absolute mean by
\eqref{eq:CS} and \eqref{eq:boundK}.

\emph{Step 2. Open ends with $[D]\ne0$.}
Use the remainder $F_{1D}F_{0,D+1}/(\varpi_0\varpi_D)$ in
\eqref{eq:pD}. In the original basis write an auxiliary vector as
$\lvert\Upsilon\rangle=\sum_{i,j}\Upsilon_{ij}\lvert i,j\rangle$.
Splitting one spin from the first symmetric power and joining it to
the second gives the map
$\Pi_{\rm fus}:V_m\otimes V_m\to V_{m-1}\otimes V_{m+1}$,
\[
 (\Pi_{\rm fus}\lvert\Upsilon\rangle)_{ij}
  =[D-j]\Upsilon_{ij}+[j]\Upsilon_{i+1,j-1}
 \qquad(0\le i<m,\ 0\le j\le D),
\]
with entries outside the array taken to be zero. This intertwines
$\mathsf K$ and $L_{m-1}^{(1)}(u_1)L_{m+1}^{(2)}(u_0)/G_D$.
Indeed in \eqref{eq:L} the two contributions combine by
$[j+1]\varphi(u)-[j]\varphi(u+\eta)=[1]\varphi(u-j\eta)$.
Since $[D]\ne0$, the equations at $j=0,D$ force the outer columns
of any vector in the kernel to vanish except at opposite corners.
The recursion leaves only the antidiagonal $i+j=m$, in the ratios
defining $\mathbf e$. As $m(m+2)=D^2-1$, the target is isomorphic
to the quotient.

In the product of open double-row traces in \eqref{eq:fuse}, use
$\mathsf X_{\rm ex}$ of Lemma~\ref{lem:auxiliary} to exchange the
middle two rows running in opposite directions. For fixed outer
indices the coefficients in
$(E_{ij}\otimes I)\mathsf X_{\rm ex}(I\otimes E_{kl})$
form a partial transpose of $\mathsf X_{\rm ex}$, invertible since
the argument has real part $x$ with the stated exclusions.
For $m=1$ the row on $V_0$ is scalar and no exchange is needed.
After cancellation of $G_D^{2L}$ against $\varpi_0\varpi_D$ we
obtain a finite sum with locally bounded coefficients. Each term
is a forward quotient entry times a backward quotient entry.
Use \eqref{eq:CS} and \eqref{eq:boundK} with the operator norm on
one side and the free mean square on the other.

\emph{Step 3. The last row $D=s$.}
Here $[s]=0$, so the two outer columns in the image of $\Pi_{\rm fus}$
vanish. We use its kernel instead. Since $[s-j]=(-1)^{p_\alpha+1}[j]$,
the kernel consists of the arrays
\[
 \Upsilon_{ij}=(-1)^{p_\alpha i}\Upsilon^{\rm diag}_{i+j}.
\]
Read the first column without its last entry and the last column
without its first. The two lists are arbitrary and determine the
array modulo the coefficient $\Upsilon^{\rm diag}_m$, that is,
modulo $\C\mathbf e$. By \eqref{eq:L}, using
$\Upsilon_{i+1,j}=(-1)^{p_\alpha}\Upsilon_{i,j+1}$ at the two edges,
each list evolves by $L_{m-1}(u_1)/G_D$ times a diagonal matrix on the
input spin. Its entries are $\varphi(u_s),\varphi(u_0)$ for the first
column and in reverse order for the last.

Now $u_s=u_0+s\eta$ and
$\varphi(u_s)=\sinh(u_0+\ii\pi p_\alpha)=(-1)^{p_\alpha}\varphi(u_0)$.
Thus the diagonal matrix is $\varphi(u_0)$ times a sign depending
only on the spin at that site. Over the chain the signs give a
unitary function of $N$, which commutes with the free Gibbs weight.
Both norms in \eqref{eq:boundK} are unchanged. Consequently one
passage or two in \eqref{eq:fuse}, together with \eqref{eq:CS},
gives the exponential estimate for $F_{1s}/\varpi_0$.

Under translation by $2s\eta$ each of the $rM$ Baxter factors
acquires the sign $(-1)^{p_\alpha}$, including those at infinity.
Here $M$ counts the minority spins. Thus $Q_{i+s}=\epsilon_Q Q_i$
with $\epsilon_Q=(-1)^{p_\alpha rM}$.
Separating the first and last terms in the sum gives
$F_{0,s+1}=F_{1s}+\epsilon_Q(\varpi_0+\varpi_s)$, whence
\begin{equation}\label{eq:cycle}
 \pp_s=\left(1+\epsilon_Q\frac{F_{1s}}{\varpi_0}\right)
       \left(1+\epsilon_Q\frac{F_{1s}}{\varpi_s}\right).
\end{equation}
By \eqref{eq:multiplier}, $\varpi_s/\varpi_0=\mathfrak m$ is
locally bounded and bounded away from zero. The operator bound
for $F_{1s}/\varpi_0$ from the same passages and the absolute mean
estimate thus control also the quadratic term.
\end{proof}

Proposition~\ref{prop:p} determines the product to exponential
accuracy. To separate its factors, increase the rapidity of
$F_{1,D+1}$ by $\lambda/2$ and decrease that of $F_{0D}$ by
$\lambda/2$. Twice the logarithmic derivative of the shifted product
at $\lambda=0$ is the difference of the two logarithmic derivatives
with respect to $\zeta$.
The effect of differentiating at a single site can be estimated
locally because the undifferentiated factors fix $\mathbf e$.

\begin{lemma}[Localization of the shift derivative]\label{lem:insertion}
Number the sites in the direction of passage. For the insertion
on $\ell+1$ spins and its bulk expectation put
\begin{equation}\label{eq:local}
 \mathcal O_\ell=\mathbf e^*\mathsf K_\ell\cdots\mathsf K_1
      \dot{\mathsf K}_0\mathbf e,\qquad
 d_D(x+\ii y;b,z)=\lim_{\ell\to\infty}\omega_{b,z}(\mathcal O_\ell).
\end{equation}
\begin{enumerate}[label=\textup{(\arabic*)},leftmargin=*,itemsep=2pt]
\item The convergence is exponential. The limit is holomorphic in
$x+\ii y=\zeta-\ii\phi_D$, real analytic in $(b,z)$ and independent
of the direction of passage.
\item With $d_D$ evaluated at the parameters of the free state,
on a single passage of length $n\ge2$ we have entry by entry
\begin{equation}\label{eq:der}
 \left\|n^{-1}\dot{\mathbf M}_n-d_D\mathbf M_n\right\|_{2,0}
 +\left\|(n^{-1}\dot{\mathbf M}_n-d_D\mathbf M_n)^*\right\|_{2,0}
 \le C\sqrt{\frac{\log n}{n}}.
\end{equation}
\end{enumerate}
\end{lemma}

\begin{proof}
\emph{Step 1. Convergence and analyticity.}
Since $\mathsf K_{\ell+1}\mathbf e=\mathbf e$, the scalar part
drops out of $\mathcal O_{\ell+1}-\mathcal O_\ell$, leaving the
factor $(I-\mathbf e\mathbf e^*)\mathbf M_\ell\dot{\mathsf K}_0\mathbf e$.
Cutting next to site zero and applying \eqref{eq:boundK} bounds
the absolute value of the expectation by $C\ee^{-\gamma\ell}$.
This proves exponential convergence and holomorphy in $x+\ii y$.

On a common complex neighbourhood of $(b,z)$ the differences of
expectations are bounded by $C^{\ell+1}$ by \eqref{eq:cluster}.
Along any real unit direction apply the two-constants theorem in the
half discs above and below a real diameter. Near the midpoint the
harmonic measure of the semicircle is uniformly small. The exponential
decay on the diameter thus persists in a smaller complex neighbourhood,
giving real analyticity. Reflection of the free chain gives the same
limit in both directions.

\emph{Step 2. Localization in \eqref{eq:der}.}
Take $\ell=\lceil C_1\log n\rceil$ with $C_1$ sufficiently large.
Expand $\dot{\mathbf M}_n$ as a sum over the site of differentiation.
\begin{itemize}[leftmargin=*,itemsep=2pt]
\item Omit sites within $C_2\ell$ of either end, for a sufficiently
large constant $C_2$. A single insertion has uniformly bounded
operator norm by \eqref{eq:boundK}, so this costs $O(\ell/n)$
in the average.
\item In each remaining term insert $\mathbf e\mathbf e^*$ after
the first $\ell$ sites and again after the $\ell$ sites following
the insertion. Each discarded term contains a passage of length
$\ell$ on the quotient. Cutting at its ends and using \eqref{eq:boundK}
bounds the error in both norms by $O(\ee^{-\gamma\ell})=O(n^{-2})$.
What remains is the initial factor $\mathbf e\mathbf e^*\mathbf M_\ell$
times the translate of $\mathcal O_\ell$ at the insertion. The first
projection alone replaces $\mathbf M_n$ by the same initial factor
to this accuracy.
\item By \eqref{eq:cluster} the means of these translates differ
from $d_D$ by $O(n^{-1})$. Their average has variance $O(\ell/n)$.
Indeed for each translate there are $O(\ell)$ nearby translates, and
beyond a sufficiently large multiple of $\ell$ the exponential bound
in \eqref{eq:covariance} absorbs the dependence on the support length
and is summable. One cut separates the initial factor from the
average. Taking square roots gives \eqref{eq:der}, with the same
argument in reverse order for adjoints.\qedhere
\end{itemize}
\end{proof}

\begin{proposition}[Separate limits for the two fused eigenvalues]\label{prop:separation}
Let $M/L\to\nu\in(0,1)$ and let $z_L\to z$ be the matching fields.
Primes denote $\zeta$ derivatives and $d_D$ is evaluated at
$(x+\ii y;b,z)$. The following limits hold locally uniformly in
probability on the regions above.
\begin{enumerate}[label=\textup{(\arabic*)},leftmargin=*,itemsep=3pt]
\item \emph{Logarithmic derivatives.}
\begin{equation}\label{eq:split}
 \frac{F'_{0D}}{rL F_{0D}}\longrightarrow\frac{G_D'}{2G_D}-d_D,
 \qquad
 \frac{F'_{1,D+1}}{rL F_{1,D+1}}\longrightarrow\frac{G_D'}{2G_D}+d_D .
\end{equation}
After multiplication by $\pp_D$ to cancel the poles, the left sides
converge locally uniformly in absolute mean to the same limits and
are bounded in operator norm on compact sets.
\item \emph{Logarithms of the moduli.}
With $H_i^{\rm edge}=\log|\varphi(u_i)|$ we have
\begin{equation}\label{eq:limitAB}
 \frac{\log|F_{0D}|}{rL}\longrightarrow H_0^{\rm edge}+\mathcal I_D(x,y),
 \qquad
 \frac{\log|F_{1,D+1}|}{rL}\longrightarrow H_D^{\rm edge}-\mathcal I_D(x,y),
\end{equation}
where the harmonic function
\[
 \mathcal I_D(x,y)=\tfrac12(H_D^{\rm edge}-H_0^{\rm edge})
     +\int_0^y\Im d_D(x+\ii y';b,z)\,\dd y'
\]
is odd in $y$. We put $\mathcal I_1=0$.
\item \emph{Normal derivative on the central line.}
The function $\mathcal I_D$ is uniquely determined by
\begin{equation}\label{eq:normal}
 X_D(x)=\frac1\pi\partial_y\mathcal I_D(x,0)
       =\left.\frac1\pi\partial_y H_D^{\rm edge}\right|_{y=0}+f_D(x),
 \qquad f_D(x)=\frac1\pi\Im d_D(x;b,z).
\end{equation}
For $D=1$ the factors are the edge weights themselves. Put
$X_1=0$ and $f_1=-\pi^{-1}\partial_y H_1^{\rm edge}|_{y=0}$.
\end{enumerate}
\end{proposition}

\begin{proof}
In \eqref{eq:K} the rapidities of $F_{1,D+1}$ and $F_{0D}$ shift
by $\lambda/2$ and $-\lambda/2$, respectively. Their sum is unchanged,
so for open ends we can use the same exchange matrix for the middle
two rows as in Proposition~\ref{prop:p}. Divide the shifted product
by the unshifted $\varpi_0\varpi_D$ and differentiate at $\lambda=0$.
There is one contribution $Ld_D$ per passage, hence $r$ in all.
The boundary coefficients and their first derivatives stay bounded.
By \eqref{eq:der} and \eqref{eq:CS},
\[
 \E_M\left|
 \frac{F_{0D}F'_{1,D+1}-F'_{0D}F_{1,D+1}}{2rL\varpi_0\varpi_D}
     -\pp_D d_D(x+\ii y;b,z_L)\right|
 \le C L^{-1/4}\sqrt{\log L}.
\]
For the sum, differentiate \eqref{eq:pD} in $\zeta$ and apply
Cauchy's formula to Proposition~\ref{prop:p}. By \eqref{eq:edge},
$\varpi_0\varpi_D$ is $G_D^{rL}$ times a boundary factor with bounded
logarithmic derivative. Thus the sum of the normalized derivatives
multiplied by $\pp_D$ tends to $G_D'/G_D$ in absolute mean.
Adding and subtracting, then using the submean inequality,
$\pp_D\to1$ and $z_L\to z$, gives \eqref{eq:split}. The asserted
operator bounds follow from Cauchy's formula for the sum and the
first bound in \eqref{eq:boundK} on either side of the insertion
for the difference.

On $y=0$ we have $u_{D-i}=\bar u_i+\ii\phi_D$. By \eqref{eq:edge}
the ratio $\overline{\varpi_i}/\varpi_{D-i}$ is independent of $i$
and has modulus one by reflecting twice. Likewise conjugation takes
$Q_i$ to $Q_{D+1-i}$ up to a common factor. Thus the sum in
Lemma~\ref{lem:determinant} gives $|F_{0D}|=|F_{1,D+1}|$ there.
Their normalized log moduli have the common limit
$\tfrac12\log|G_D|=H_0^{\rm edge}=H_D^{\rm edge}$. Equality of the
tangential derivatives in \eqref{eq:split} makes $d_D$ purely
imaginary on the central line.

Using $\partial_y\log|F|=-\Im(F'/F)$, integrate \eqref{eq:split}
vertically from $0$ to $y$ to obtain \eqref{eq:limitAB}.
Reflection interchanges the two edge terms and makes $\Im d_D$
even in $y$. Thus $\mathcal I_D$ is odd. Its value on the central
line is zero, so its normal derivative \eqref{eq:normal} supplies
the remaining Cauchy data.
\end{proof}

\subsection{Taylor coefficients from a finite-dimensional column transfer matrix}\label{sec:column}

In \eqref{eq:normal} the first term
$\pi^{-1}\partial_y H_D^{\rm edge}|_{y=0}$ is explicit.
It remains to evaluate the bulk expectation $d_D(x+\ii y;b,z)$
and the pressure $p(b,z)$. Both are real analytic on the real
$b$-axis, so their derivatives of all orders at zero suffice.
Logarithmic derivatives of fused transfer matrices give the
quasilocal charges used to determine string densities~\cite{IMPZ16,IQDB}.

At $d=2$ and $\zeta=0$ the double-row transfer matrix equals
$I$ at zero displacement. Its derivative with respect to
$\lambda/(2[1])$ there is $L\Delta I-\bH_L^{\per,0}$.
Multiplying $k$ copies with independent shifts and retaining
only the terms of degree at most one in each shift gives
$\exp((\sum_i\mathsf b_i)(L\Delta I-\bH_L^{\per,0}))$ modulo the
squares of $\mathsf b_i=\lambda_i/(2[1])$. The scalar term
$L\Delta I$ accounts for the addition of $b\Delta$ to the pressure
in \eqref{eq:cumulant}. Interchanging the physical and auxiliary traces
in the quantum transfer matrix construction leaves a trace $\Tr W^L$
with $W$ of dimension independent of $L$~\cite{AeSakai}. This permits us to compute the derivatives of $p$ and
$d_D$ from the simple dominant eigenvalue of $W$.

\begin{proposition}[The Hamiltonian and the Taylor coefficients]\label{prop:column}
For dimension $d$ and centre $\zeta$ use \eqref{eq:K} with $D=d$
and form the double-row transfer matrix
\[
 T^{\rm DR}_{d,L}(\lambda;\zeta)=
 \tr_{12}\bigl(\mathsf K_L(\lambda)\cdots\mathsf K_1(\lambda)\bigr).
\]
\begin{enumerate}[label=\textup{(\arabic*)},leftmargin=*]
\item For $L\ge2$,
\begin{equation}\label{eq:pair}
 T^{\rm DR}_{2,L}(0;0)=I,\qquad
 2[1]\partial_\lambda T^{\rm DR}_{2,L}(0;0)=L\Delta I-\bH_L^{\per,0}.
\end{equation}
\item For real $z$ let $\mathsf Z_z=\diag(\ee^{-z/2},\ee^{z/2})$.
Take a finite ordered list of pairs of dimensions $d_i$,
centres $\zeta_i$ and displacements $\lambda_i$. Their auxiliary
spaces are
$\mathcal A_i=V_{d_i-1}^{(i,1)}\otimes V_{d_i-1}^{(i,2)}$,
with $\mathcal A_{\rm col}=\bigotimes_i\mathcal A_i$.
The superscript in $\mathsf K^{(i)}(\lambda_i)$ specifies the pair.
This operator in \eqref{eq:K} acts on $\mathcal A_i$ and one common
physical spin $\C^2$, and as the identity on every other pair.
Thus the factors in $\prod_i\mathsf K^{(i)}(\lambda_i)$ use separate
auxiliary spaces but multiply in the prescribed order on the same
physical spin. Taking its partial trace gives the column transfer matrix
\begin{equation}\label{eq:W}
 \begin{aligned}
 W&=\tr_{\C^2}\Bigl(\mathsf Z_z\prod_i\mathsf K^{(i)}(\lambda_i)\Bigr)
     \in\operatorname{End}(\mathcal A_{\rm col}),\\
 \Tr_{\mathcal A_{\rm col}} W^L
 &=\Tr\Bigl(\ee^{z(N-L/2)}\prod_i T^{\rm DR}_{d_i,L}(\lambda_i;\zeta_i)\Bigr).
 \end{aligned}
\end{equation}
\item Use either of the following configurations.
\begin{enumerate}[label=\textup{(\roman*)},leftmargin=*]
\item Take $k\ge0$ temperature pairs with $d_i=2,\ \zeta_i=0$.
Use independent variables $\mathsf b_i=\lambda_i/(2[1])$ and
put $\mathsf b_\Sigma=\sum_{i=1}^k\mathsf b_i$.
\item Append to \textup{(i)} a test pair as in Lemma~\ref{lem:product}
with $d_{\rm test}=D$, centre $\zeta=x+\ii y+\ii\phi_D$ and
displacement $\lambda$.
\end{enumerate}
In either case, at zero displacements $W$ has an algebraically simple
eigenvalue $2\cosh(z/2)$ strictly larger in modulus than all the others.
Denote its analytic continuation by $\Lambda_{\rm col}$. Put
$\partial_{[k]}=\partial_{\mathsf b_1}\cdots\partial_{\mathsf b_k}$,
with $\partial_{[0]}$ the identity. Configurations \textup{(i)} and
\textup{(ii)} give respectively
\begin{equation}\label{eq:cumulant}
 \begin{aligned}
 \left.\partial_{[k]}\log\Lambda_{\rm col}\right|_0
 &=\left.\partial_b^k\bigl(p(b,z)+b\Delta\bigr)\right|_{b=0},\\
 \left.\partial_{[k]}\partial_\lambda\log\Lambda_{\rm col}\right|_0
 &=\left.\partial_b^k d_D(x+\ii y;b,z)\right|_{b=0}.
 \end{aligned}
\end{equation}
\end{enumerate}
\end{proposition}

\begin{proof}
\emph{Step 1. The two traces \eqref{eq:pair} and \eqref{eq:W}.}
For $d=2,\ \zeta=0$ the two arguments of $L_1$ are $\lambda/4$
and $-\eta-\lambda/4$. At zero each physical matrix element of
$\mathsf K(0)$ has range in the singlet line, on which the physical
spin is unchanged. Hence $T^{\rm DR}_{2,L}(0;0)=I$, and one derivative
couples only the differentiated site to the next one in cyclic order.
By \eqref{eq:L}, the derivative of
$\tr_{12}(\mathsf K_2(0)\mathsf K_1(\lambda))$ at zero, multiplied by
$2[1]$, acts by $\Delta$ on parallel spins and exchanges antiparallel
spins with coefficient one. Summing over bonds gives \eqref{eq:pair}.

For \eqref{eq:W}, interchange the row and column traces~\cite{AeSakai}.
Factors in distinct rows and distinct columns commute, and
$\ee^{z(N-L/2)}=\bigotimes_j\mathsf Z_{z,j}$.

\emph{Step 2. The simple eigenvalue and its logarithm.}
At zero displacements the range in the first $k$ pairs lies on the
tensor product of the singlet lines. On this subspace, \textup{(i)} gives the
scalar $2\cosh(z/2)$. In \textup{(ii)} there remains
$\tr_{\C^2}(\mathsf Z_z\mathsf K(0))$, with the same eigenvalue on
$\mathbf e$. Dividing by this eigenvalue and taking the $n$th power
gives $\omega^0_{0,z,n}(\mathbf M_n)$ since the state at $b=0$ is a
product. On the quotient these powers decay exponentially by
Lemma~\ref{lem:product} and Cauchy--Schwarz. This proves simplicity
and strict dominance.

In a small polydisc the remaining eigenvalues have moduli at most
$\ee^{-\gamma}|\Lambda_{\rm col}|$. For large $L$,
\[
 L^{-1}\log\Tr W^L=\log\Lambda_{\rm col}
 +L^{-1}\log(1+O(\ee^{-\gamma L})).
\]
Take the first logarithm on the right real at zero and the second
near $1$. For $y=0$ the trace at zero displacements is real, hence
positive for large $L$. Indeed, by \eqref{eq:L}, conjugating the
diagonal physical blocks of $\mathsf K(0)$ amounts to the same
change of auxiliary basis
$\lvert i,j\rangle\mapsto(-\cos\phi_D)^{i+j}
\lvert D-1-j,D-1-i\rangle$, which cancels in the trace.
All fixed derivatives converge exponentially by Cauchy's estimates.

\emph{Step 3. Stabilization of local derivatives at $b=0$.}
Modulo $(\mathsf b_1^2,\ldots,\mathsf b_k^2)$, the first $k$
double-row transfer matrices have product
$\exp(\mathsf b_\Sigma(L\Delta I-\bH_L^{\per,0}))$
by \eqref{eq:pair}. Thus $\partial_{[k]}|_0$ amounts to replacing
$\mathsf b_\Sigma$ by $b$ and applying $\partial_b^k|_{b=0}$, also
after taking logarithms of traces with nonzero constant term. The
coefficient $k!$ of $\mathsf b_1\cdots\mathsf b_k$ in
$\mathsf b_\Sigma^k$ cancels the factorial in the exponential.

Give each bond an independent coupling in the exponent. In a normalized
expectation of an operator on $\ell+1$ consecutive sites, a monomial
of degree $j$ uses at most $j$ bonds. Set all other couplings to zero.
Every component disjoint from the support cancels between numerator
and denominator by the product structure at $b=0$. For $L>\ell+2j+2$
the $j$th derivative is therefore unchanged on retaining only $j$
sites to either side with free ends. By enlarging the margins and
using \eqref{eq:cluster} and Cauchy's formula it equals the derivative
in the bulk state $\omega_{b,z}$.

\emph{Step 4. The two identities in \eqref{eq:cumulant}.}
In \textup{(i)} at $k=0$ both sides equal $\log(2\cosh(z/2))$. For $k\ge1$,
one derivative in $b$ gives the expectation of $L\Delta I-\bH_L^{\per,0}$.
By Step 3 with $j=k-1$, opening the ring changes only the bounded
contribution of bonds near the cut. Divide by $L$ and use
\eqref{eq:free-pressure}.

In \textup{(ii)} write $T^{\rm DR}_{D,L}$ at centre $\zeta$, evaluated at
$\lambda=0$ after any indicated differentiation. Differentiating
in $\lambda$ first gives
\[
 \frac{\omega^0_{0,z,L}(\ee^{b(L\Delta I-\bH_L^{\per,0})}
       \dot T^{\rm DR}_{D,L}/L)}
 {\omega^0_{0,z,L}(\ee^{b(L\Delta I-\bH_L^{\per,0})}T^{\rm DR}_{D,L})}.
\]
Here $T^{\rm DR}_{D,L}-I$ is the trace on the quotient, so
\eqref{eq:boundK} gives $\|T^{\rm DR}_{D,L}-I\|_{2,0}\le C\ee^{-\gamma L}$
and $\|\dot T^{\rm DR}_{D,L}\|\le CL$ by single insertions. On
$|b|\le c/L$ with $c$ small, the exponential differs from $I$ by
at most $1/4$ in norm. Replacing $T^{\rm DR}_{D,L}$ in the denominator
by $I$ thus costs $O(\ee^{-\gamma L})$ by Cauchy--Schwarz, or
$O_k(L^k\ee^{-\gamma L})$ in the $k$th derivative.

By translation invariance fix the differentiated site at zero and
omit $1/L$. Write $L=1+\ell+n$. In
$\tr_{12}(\mathbf M_n\mathbf M_\ell\dot{\mathsf K}_0)$ insert
$I=\mathbf e\mathbf e^*+(I-\mathbf e\mathbf e^*)$ first to the left
of $\mathbf M_n$, then to the left of $\mathbf M_\ell$ in the retained
term. The term with both projections is $\mathcal O_\ell$, since
$\mathbf M_n\mathbf e=\mathbf e$. By \eqref{eq:boundK} and factorization
on disjoint intervals at $b=0$, the remainders have $\|\cdot\|_{2,0}$
at most $C(\ee^{-\gamma n}+\ee^{-\gamma\ell})$.
Take $\ell=\lceil(k+1)\gamma^{-1}\log L\rceil$ to absorb the factor
$O_k(L^k)$ from the same Cauchy estimate. For each such $\ell$,
$L>\ell+2k+2$ eventually, so Step 3 applies with $j=k$.
The locally uniform holomorphic convergence in \eqref{eq:local} now
allows $\ell\to\infty$ after differentiation. This proves the second
identity.
\end{proof}

The fusion relations for quantum transfer matrices enter the
thermodynamics of the XXZ chain~\cite{KSS98,AeSakai}. Here some
scalar factors from the test pair can vanish at the point where
$\Lambda_{\rm col}$ is needed. We shall exhibit these factors before
evaluating the eigenvalue.

\begin{proposition}[Fused column transfer matrices]\label{prop:columnfusion}
Write
\[
 Q_l^*(w)=\prod_{j=0}^{l-1}\varphi\!\left(\frac{w+(2j+1-l)\eta}{2}\right),
 \quad Q_0^*=1,\qquad
 \chi_D(z)=\sum_{j=0}^{D-1}\ee^{z(j-(D-1)/2)}.
\]
In either configuration of Proposition~\ref{prop:column}, put
$m_i=d_i-1$ and $2M'=2\sum_i m_i$, the total number of elementary
spins. Use a column spectral parameter $v$ on the same rapidity scale
as $\zeta_i$. Each pair gives two sites in the order $+,-$, with
parameters
\[
 w_{i,\pm}(v)=\zeta_i-v\pm(\eta+\lambda_i/2).
\]
At a site with parameter $w$ and $m=m_i$, realize $V_m$ as the
symmetric subspace of $m$ spins with parameters
$w+(2j+1-m)\eta$, $0\le j<m$. For auxiliary dimension $D=l+1\ge1$
form the ordered product
\[
 \mathcal M_l(w)=\prod_{j=0}^{m-1}
 L_l^{(j)}\!\left(\frac{w+(2j+1-m-l)\eta}{2}\right).
\]
Multiply these products over the sites and trace over $V_l$ with
diagonal weights $\ee^{z(j-l/2)}$, $0\le j\le l$.

For all $D\ge1$ and $v\in\C$ the resulting fused matrices preserve
the symmetric subspaces and the dominant eigenline of $W$. Write
$\qtm_D(v)$ for their eigenvalues on this line, with $\qtm_0=0$.
\begin{enumerate}[label=\textup{(\arabic*)},leftmargin=*]
\item With $w$ running over the site parameters above,
\begin{equation}\label{eq:columnnormal}
 \begin{aligned}
 \qtm_1(v)&=\prod_{\rm sites} Q_m^*(w),\\
 \qtm_2(v)&=\Bigl(\prod_{\rm sites} Q_{m-1}^*(w)\Bigr)
 \left.\tr_{\C^2}\Bigl(\mathsf Z_z\prod_{\rm sites}
 L_m((w-m\eta)/2)\Bigr)\right|_{\rm line},\\
 \Lambda_{\rm col}&=\lim_{v\to0}\frac{\qtm_2(v)}
 {\displaystyle\prod_{\rm sites}Q_{m-1}^*(w)\prod_i G_{d_i}(\zeta_i)}.
 \end{aligned}
\end{equation}
\item The reduced functions $\widetilde{\qtm}_D(v)$ in
\begin{equation}\label{eq:red}
 \qtm_D(v)=\widetilde{\qtm}_D(v)
 \prod_{\substack{\rm sites\\m\ge D}}Q_{m+1-D}^*(w),
 \qquad
 \Lambda_{\rm col}=\frac{\widetilde{\qtm}_2(0)}{\prod_iG_{d_i}(\zeta_i)}
\end{equation}
are entire in $v$ and analytic in the displacements on a common
neighbourhood of zero.
\item The $T$-system for $1\le j<D$ and the three-term recurrence for
$D\ge1$ are
\begin{equation}\label{eq:plucker}
 \qtm_D(v+j\eta)\qtm_D(v-j\eta)=
 \qtm_{D+j}(v)\qtm_{D-j}(v)+\qtm_j(v+D\eta)\qtm_j(v-D\eta),
\end{equation}
\begin{equation}\label{eq:threeterm}
 \begin{aligned}
 \qtm_D(v-\eta)\qtm_2(v+(D-1)\eta)
 ={}&\qtm_{D+1}(v)\qtm_1(v+(D-2)\eta)\\
    &+\qtm_{D-1}(v-2\eta)\qtm_1(v+D\eta).
 \end{aligned}
\end{equation}
\item At zero displacements,
\begin{equation}\label{eq:vac}
 \left.\qtm_D(v)\right|_0=\chi_D(z)
 \prod_i Q_{d_i-1}^*(\zeta_i-v+D\eta)Q_{d_i-1}^*(\zeta_i-v-D\eta).
\end{equation}
\item For $\varphi=\sin$ or $\sinh$, $\qtm_D$ has period $2\pi$ or
$2\pi\ii$, respectively. In particular $2s\eta$ is a period when
$\eta=\ii\pi p_\alpha/s$ in the latter case. For $\varphi=\sinh$,
$\qtm_D(v)$ is a Laurent polynomial in $\ee^{v/2}$ with exponents
between $-2M'$ and $2M'$. Its two extreme coefficients are independent
of the displacements.
\end{enumerate}
\end{proposition}

\begin{proof}
\emph{Step 1. Site fusion for $l=0,1$ and normalization.}
For $l=0$, $\mathcal M_0(w)=Q_m^*(w)I$. For $l=1$ the $m$ arguments
start at $(w-m\eta)/2$ and increase by $\eta$. Repeated application of
\eqref{eq:fus-split} on the symmetric subspace gives
$\mathcal M_1(w)=Q_{m-1}^*(w)L_m((w-m\eta)/2)$.
By \eqref{eq:fus-RLL} on the elementary spins, the traces in the
second line of \eqref{eq:columnnormal} commute for different $v$.
Indeed the intertwining matrix commutes with
$\mathsf Z_z\otimes\mathsf Z_z$. Invert it and cancel the scalar
factors at generic parameters, then continue analytically.
At $v=0$ this trace is $W\prod_iG_{d_i}(\zeta_i)$, so all traces
preserve the dominant eigenline. This proves \eqref{eq:columnnormal},
where the scalar factors are cancelled before setting $v=0$.

\emph{Step 2. Higher spins, the common line and the entire factors.}
Group $\mathcal M_l(w-\eta)\mathcal M_1(w+l\eta)$ by elementary spins
for $l\ge1$. At each spin the arguments differ by $l\eta$. By
\eqref{eq:fus-split} the actions on the subspace $V_{l+1}$ and the
quotient $V_{l-1}$ of $V_l\otimes V_1$ are respectively
\[
 Q_m^*(w+(l-1)\eta)\mathcal M_{l+1}(w),\qquad
 Q_m^*(w+(l+1)\eta)\mathcal M_{l-1}(w-2\eta).
\]
The first formula proves preservation of the symmetric site subspace
by induction, initially off the discrete zero set of the scalar.
For $l<m$ the factors already extracted on the left satisfy
\[
 Q_{m-1}^*(w+l\eta)Q_{m-l}^*(w-\eta)
 =Q_m^*(w+(l-1)\eta)Q_{m-l-1}^*(w),
\]
by counting arguments. Cancelling the common factor therefore leaves
$Q_{m-l-1}^*(w)$ times an entire matrix in $\mathcal M_{l+1}(w)$.
This proves the divisibility in \eqref{eq:red} before taking traces.

Taking weighted traces gives the following identity at the matrix
level, displayed in terms of the eigenvalues once restricted to the
line ($D=l+1$).
\[
 \begin{aligned}
 \qtm_D(v+\eta)\qtm_2(v-(D-1)\eta)
 ={}&\qtm_{D+1}(v)\qtm_1(v-(D-2)\eta)\\
 &+\qtm_{D-1}(v+2\eta)\qtm_1(v-D\eta).
 \end{aligned}
\]
Indeed height $j$ in the quotient has total height $j+1$ and thus
exactly the weight of $V_{l-1}$. In the matrix identity the factor
$\qtm_1(v-(D-2)\eta)$ is scalar. Solving for the next matrix wherever
it is nonzero and continuing proves inductively that all fused matrices
preserve the line and commute. Normalize a vector on this line to one
in a fixed nonzero coordinate. Reading off that coordinate after each
application gives entireness in $v$ and analyticity in the displacements
on one neighbourhood for every $D$.

\emph{Step 3. Determinants and the Pl\"ucker relations.}
Set $\mathfrak d_{ij}(v)=\qtm_{j-i}(v-(i+j)\eta)$ for $i\le j$.
On any finite index range and for generic $v$, the adjacent
$\mathfrak d_{j,j+1}$ are nonzero. We can therefore choose vectors
$\mathbf v_i\in\C^2$ successively with
$\det(\mathbf v_i,\mathbf v_j)=\mathfrak d_{ij}$ for $j-i=1,2$.
The Pl\"ucker relation for $(i,j,j+1,j+2)$ gives these determinants
the same recurrence as above~\cite{FZ03II}. Thus the equality holds
for all $i<j$, and the Pl\"ucker relations for $\mathfrak d_{ij}$
extend to all $v$ by analyticity. Using $(0,j,D,D+j)$ at $v+(D+j)\eta$
gives \eqref{eq:plucker}. Using $(0,1,2,D+1)$ at $v+(D+1)\eta$
reverses the shift direction and gives \eqref{eq:threeterm}.

\emph{Step 4. Initial values and periods.}
For $D=1$, \eqref{eq:vac} is \eqref{eq:columnnormal}. For $D=2$,
at zero displacements the trace in \eqref{eq:columnnormal} acts on
the product of scalar vectors by
$\chi_2(z)\prod_iG_{d_i}(\zeta_i-v)$ by \eqref{eq:fus-K} and
continuation. The two factors of $G_{d_i}(\zeta_i-v)$ complete
$Q_{d_i-2}^*(\zeta_i-v\pm\eta)$ to $Q_{d_i-1}^*(\zeta_i-v\pm2\eta)$.
Substituting \eqref{eq:vac} into \eqref{eq:threeterm} gives the same
site factors in all three terms, leaving
$\chi_D\chi_2=\chi_{D+1}+\chi_{D-1}$. This proves the formula inductively.

Translation by $2\pi$ for $\sin$ or $2\pi\ii$ for $\sinh$ changes
the sign of every diagonal weight. A closed auxiliary path has an
even number of spin exchanges, hence also an even number of diagonal
weights since there are $2M'$ spins. This gives the periods. For
$\sinh$ only diagonal weights contribute to $\ee^{\pm M'v}$.
Their dependence on the shifts is through the sum of site parameters
with multiplicities, in which $\pm\lambda_i/2$ cancel in each pair.
\end{proof}

\begin{lemma}[Boundary values in a strip and Fourier convention]\label{lem:strip}
Let $a>0$ and let $f$ be bounded and continuous on $|\im v|\le a$
and holomorphic in the interior. Then
\begin{equation}\label{eq:shift}
 f(x)=\int_{\R}s_a(x-v)\bigl(f(v+\ii a)+f(v-\ii a)\bigr)\dd v,
 \qquad s_a(x)=\frac1{4a\cosh(\pi x/(2a))}.
\end{equation}
For $2\pi$-periodic $f$ fold the integral onto $[0,2\pi]$ and use
$\sum_{j\in\Z}s_a(x+2\pi j)$, again denoted by $s_a$.
On the line or circle $\mathcal X$ our convention is
\[
 \widehat f(\kappa)=\int_{\mathcal X}f(x)\ee^{-\ii\kappa x}\dd x,
 \qquad \widehat{s_a}(\kappa)=\frac1{2\cosh(a\kappa)}.
\]
Here $\kappa\in\R$ on the line and $\kappa\in\Z$ on the circle,
where integration is over one period without a factor $1/(2\pi)$
in the convolution.
\end{lemma}

\begin{proof}
Apply the Poisson formula on the midline of the strip $|\im v|<a'$
with $0<a'<a$, then let $a'\uparrow a$ by dominated convergence to
obtain \eqref{eq:shift}. Taking $f(v)=\ee^{\ii\kappa v}$ gives the multiplier.
\end{proof}

In Section~\ref{therm:5} we apply \eqref{eq:shift} to changes in
the logarithms of the reduced functions $\widetilde{\qtm}_D$ in
\eqref{eq:red}. The shift relations \eqref{eq:plucker} then give
integral equations for the pressure and the data $X_D(x)$ on the
central line.

\section{Thermodynamic Bethe ansatz equations}\label{therm:5}
The pressure $p$ and the normal derivatives $X_D$ in \eqref{eq:normal}
are defined by the Gibbs trace. We shall express both in terms of
the equilibrium particle and hole densities. The link is the
Pl\"ucker relation \eqref{eq:plucker} for the fused column transfer
matrices.

\subsection{Equilibrium and the variational principle for the easy-axis
and isotropic chains}\label{sec:inftba}

For $\Delta\ge1$ there is one string type of each length $j\ge1$.
We use the Fourier convention of Lemma~\ref{lem:strip} and the same
notation for a multiplier and its operator. Put
\begin{equation}\label{eq:axisK}
 C_y(\kappa)=\cosh(y\kappa),\quad C=C_t,\quad
 \widehat s=(2C)^{-1},\quad \widehat a_j=\ee^{-jt|\kappa|},
 \quad a_0=\delta_0 .
\end{equation}
On the line, $t=1$ and
\[
 s(x)=\frac{1}{4\cosh(\pi x/2)},\qquad
 a_j(x)=\frac{j}{\pi(x^2+j^2)} .
\]
On the circle, $s$ is the $2\pi$-periodization of
$1/(4t\cosh(\pi x/(2t)))$ and
$a_j(x)=\sinh(jt)/[2\pi(\cosh(jt)-\cos x)]$.
Thus $s$ and $a_j$ are strictly positive with integrals $1/2$ and $1$,
respectively.

Let $h=(h_j)_{j\ge1}$ be a vector of functions of rapidity indexed
by string type. We use the same indexing for the vectors $l,T,H,\rho$
below. Write $\eeq_j$ for the $j$th coordinate vector and set
$(\kk h)_j=s*(h_{j-1}+h_{j+1})$, with $h_0=0$. The logarithm $l_j$
of the hole-to-particle ratio determines the filling $\targ_j$.
The total density $T_j$ of available positions, the hole density
$H_j$ and the particle density $\rho_j$ then satisfy a linear equation.
We use the Gaudin--Takahashi equations and the corresponding
density equations~\cite{Gaudin71,Takahashi71,TSK01}. In our normalization they read
\begin{align}
 l&=-4\pi\ii b\varphi(\eta)\,\eeone s+\kk h,\quad
 h_j=\log(1+\ee^{l_j}),\quad
 q_j=1-\targ_j=\partial_{l_j}h_j=\frac{\ee^{l_j}}{1+\ee^{l_j}},
 \label{eq:axisNL}\\
 T&=\eeone s+\kk H,\qquad H=qT,\qquad
 \rho=T-H=\targ T .\label{eq:axislin}
\end{align}
We incorporate the source in \eqref{eq:axislin} into the recurrence
by taking $H_0=\delta_0$. The field $z$ enters through the condition
at infinity. With the characters $\chi_j(z)$ of \eqref{eq:vac}, put
\begin{equation}\label{eq:asym}
 l_j^0=\log(\chi_j\chi_{j+2}),\qquad
 \sup_{j\ge1}\|l_j-l_j^0\|_\infty<\infty .
\end{equation}
Indeed, $1+\chi_j\chi_{j+2}=\chi_{j+1}^2$ gives
$h_j^0=2\log\chi_{j+1}$ and $l^0=\kk h^0$ at $b=0$.

\begin{lemma}\label{lem:halfline}
Equation~\eqref{eq:axisNL} has a unique real solution satisfying
\eqref{eq:asym}, and \eqref{eq:axislin} has a unique bounded solution.
Both are even in $x$. The functions $l-l^0$ and $T$ are real analytic
in $b$ in the uniform norm, and
\begin{equation}\label{eq:bounds}
 0<H_j<T_j\le a_j,\qquad
 |l_j-l_j^0|\le4\pi|b|\,|\varphi(\eta)|\,a_j,\qquad
 \partial_b l=-4\pi\ii\varphi(\eta)T .
\end{equation}
\end{lemma}

\begin{proof}
On sequences constant in $x$, $\kk$ is the transition operator of
the simple symmetric random walk killed at zero. The probability
of reaching $N$ before zero from $j<N$ is $j/N$, whence
$(\kk^n\mathbf1)_j\to0$ for each $j$. Since $0<q_j<1$, the
difference $v$ of two nonlinear solutions satisfies $|v|\le\kk|v|$.
The same holds for the linear equation with fixed $q$. Iteration
forces every bounded such difference to vanish. Reflection in $x$
then gives evenness.

By \eqref{eq:axisK}, $(I-\kk)a=\eeone s$. Since $a$ is bounded,
the same absorption argument gives $\sum_{n\ge0}\kk^n\eeone s=a$.
Starting at zero, iterate the equation for $l-l^0$. The iterates
are monotone in the direction of $\operatorname{sign} b$ since
$-4\pi\ii\varphi(\eta)>0$, and bounded in modulus by
$4\pi|b|\,|\varphi(\eta)|\,a$. Passage to the limit in each row
gives the nonlinear solution. Iterating with $\kk q$ gives
$T\le a$, with strict positivity propagating from the first row.

Absorption is not uniform in the initial row. For analyticity it
suffices to use the series $G=\sum_{n\ge0}(\kk q)^n$ on the inputs
\[
 G\eeone s=T,\qquad \|G\kk(1-q)\|_{\infty\to\infty}\le1 .
\]
Indeed $\kk(1-q)\mathbf1\le\mathbf1-\kk q\mathbf1$, so the first $n$
terms applied to $\mathbf1$ sum to at most
$\mathbf1-(\kk q)^n\mathbf1$. For a complex increment $v$ set
$R_{\rm rem}(v)=\log(1+\ee^{l+v})-h-qv$. For $|v|\le r<\pi/2$,
the bound $|1+\ee^{l+v}|\ge c_r(1+\ee^l)$ shows that
$R_{\rm rem}(v)/(1-q)$ vanishes to second order at zero with
uniformly bounded second derivative. Thus
\[
 v\longmapsto -4\pi\ii\varphi(\eta)\,\delta b\,T+G\kk R_{\rm rem}(v)
\]
is an analytic contraction on a small ball in the uniform norm for
small complex $\delta b$. Applying $I-\kk q$ to the fixed point
equation recovers the increment of \eqref{eq:axisNL}. Its linear
term gives the derivative in \eqref{eq:bounds}, hence also the
analyticity of $T$.
\end{proof}

\begin{lemma}\label{lem:lower}
For all sufficiently large $j$, one has $H_j\ge c_K/j^2$ on each
compact rapidity interval $K$ at $\Delta=1$, and $H_j\ge c_K/j$
on the whole circle at $\Delta>1$, with $c_K>0$.
\end{lemma}

\begin{proof}
At $b=z=0$ we use the following hole densities, known for
$\Delta>1$~\cite{GVW19}.
\begin{equation}\label{eq:refholes}
 B_j^{\rm ref}=\frac{(j+2)a_j-ja_{j+2}}{2(j+1)},\qquad
 B_0^{\rm ref}=\delta_0 .
\end{equation}
For both $\Delta=1$ and $\Delta>1$, \eqref{eq:axisK} gives
$B_j^{\rm ref}=(1-(j+1)^{-2})s*(B_{j-1}^{\rm ref}+B_{j+1}^{\rm ref})$,
and Lemma~\ref{lem:halfline} gives uniqueness.
On the circle $B_j^{\rm ref}=1/[2\pi(j+1)]+O(\ee^{-jt})$,
whereas on the line
\[
 B_j^{\rm ref}(x)=\frac{2j(j+2)}{\pi(x^2+j^2)(x^2+(j+2)^2)} .
\]
For general $b,z$, take $m\ge1$ such that $l_{m+1}\ge\log3$ by
\eqref{eq:bounds} and $\chi_j\ge j$. The positive part of
$\log(k(k+2))-l_{m+k}$ is bounded, vanishes at $k=1$ and satisfies
the walk inequality of Lemma~\ref{lem:halfline} for $k>1$.
It vanishes identically, so $q_{m+k}\ge1-(k+1)^{-2}$.
Positive iteration with boundary value $H_m$ yields
$H_{m+k}\ge B_k^{\rm ref}*H_m$. Restricting this convolution to a
compact set of positive $H_m$-mass gives the stated bounds.
\end{proof}

The boundary condition for the variational problem concerns the
hole masses $m_j=\int H_j$, with $m_0=1$. An admissible family
satisfies
\[
 T=\eeone s+\kk H,\qquad 0\le H\le T,\qquad \rho=T-H,\qquad
 \sup_j m_j<\infty .
\]
The last condition excludes linear growth at frequency zero.
We use primes for the mass, reduced energy and Yang--Yang entropy
of a trial family. The functions $l,h$ always refer to equilibrium.

\begin{proposition}[Yang--Yang variational principle]\label{prop:varaxis}
For every admissible family,
\begin{equation}\label{eq:massaxis}
 \nu'=\sum_{j\ge1}j\int\rho_j=\frac{1-c_{\rm hole}}2,\qquad
 c_{\rm hole}=\lim_{j\to\infty}m_j\ge0 .
\end{equation}
The candidate pressure $P$ and the reduced energy are given by
\begin{equation}\label{eq:energyaxis}
 \begin{aligned}
 e_*&=-4\pi\ii\varphi(\eta)(s*a_1)(0),\qquad P=(s*h_1)(0)-be_*,\\
 e'&=-4\pi\ii\varphi(\eta)\sum_{j\ge1}\int a_j\rho_j
       =e_*+4\pi\ii\varphi(\eta)(s*H_1)(0).
 \end{aligned}
\end{equation}
For $z\le0$, with $H_{\rm bin}$ as in Theorem~\ref{thm:main},
\begin{equation}\label{eq:varaxis}
 S'_{\rm YY}-be'+z(\nu'-\tfrac12)\le P,\qquad
 S'_{\rm YY}=\sum_{j\ge1}\int T_j H_{\rm bin}(\rho_j/T_j).
\end{equation}
Equality holds precisely for the densities of Lemma~\ref{lem:halfline},
up to null sets. At equilibrium $e=-\partial_b P$ and
$\nu-\tfrac12=\partial_z P$ wherever the latter derivative exists.
\end{proposition}

\begin{proof}
Integration gives $m_{j+1}-2m_j+m_{j-1}=2\int\rho_j\ge0$.
Boundedness and convexity imply that $m_j$ decreases to
$c_{\rm hole}\ge0$ and that
$n(m_n-m_{n+1})\le2(m_{\lfloor n/2\rfloor}-m_n)\to0$.
Summation with weight $j$ gives
$2\sum_{j\le n}j\int\rho_j=1-m_n+n(m_{n+1}-m_n)$,
proving \eqref{eq:massaxis}. At equilibrium and $z=0$, a positive
$c_{\rm hole}$ would make this sum diverge since $\int T_j\ge c_{\rm hole}$
and $\targ_j\ge C'/(j+1)^2$ by \eqref{eq:bounds}.

Pair $(I-\kk)a=\eeone s$ with $H$ through row $n$. Moving $\kk$
to $H$ leaves the boundary term
$\langle a_n,s*H_{n+1}\rangle-\langle a_{n+1},s*H_n\rangle$,
where the brackets denote integration. This tends to zero since
$a_n$ tends uniformly to a constant and $m_n$ converges.
Using $(I-\kk)H=\eeone s-\rho$ proves \eqref{eq:energyaxis}.

The tangent to $H_{\rm bin}$ at the equilibrium filling bounds the
entropy from above, with zero contribution where $T_j=0$. By
\eqref{eq:axisNL} and the constraint on $T$,
\begin{equation}\label{eq:bdent}
 \begin{aligned}
 \sum_{j\le n}\int T_j H_{\rm bin}(\rho_j/T_j)
 &\le\sum_{j\le n}\int(T_jh_j-H_jl_j)\\
 &=(s*h_1)(0)+4\pi\ii b\varphi(\eta)(s*H_1)(0)+R_n^{\rm ent},\\
 R_n^{\rm ent}
 &=\langle H_{n+1},s*h_n\rangle-\langle H_n,s*h_{n+1}\rangle .
 \end{aligned}
\end{equation}
The contribution of $h_j^0=2\log\chi_{j+1}$ to $R_n^{\rm ent}$ tends
to $-|z|c_{\rm hole}/2$, since $h_{n+1}^0-h_n^0\to|z|$ and
$n(m_{n+1}-m_n)\to0$.

On the line $\Delta h_j=h_j-h_j^0$ tends uniformly to zero by
\eqref{eq:bounds}. On the circle, writing
$h_j=l_j+\log(1+\ee^{-l_j})$ and subtracting the equation at $b=0$
gives $\Delta h_j=(\kk\Delta h)_j+O(j^{-2})$ for $j>1$.
Convolution with $2s$ contracts oscillation by a factor at most
$1-2\pi\min(2s)<1$. Taking the upper limit of the oscillations
therefore gives zero. The bounded means of $\Delta h_j$ have
summable second differences, so their first differences tend to
zero. Since $m_n$ converges, the contribution of $\Delta h$ vanishes
in both cases.

By \eqref{eq:massaxis}, $z(\nu'-1/2)=|z|c_{\rm hole}/2$ cancels
the limiting remainder. This proves finiteness of the entropy and
\eqref{eq:varaxis}. Strict concavity forces $H=qT$ at equality.
The mass bound and convolution give a bounded $T$, so uniqueness
in Lemma~\ref{lem:halfline} applies. Conversely the equilibrium
fillings give equality in every tangent bound. Differentiating
$P$ in \eqref{eq:energyaxis} by \eqref{eq:bounds} gives the energy
identity. For $z<0$ the maximizer is admissible at nearby fields
$z'$, whence $P(b,z')\ge P(b,z)+(z'-z)(\nu-1/2)$.
At differentiability points this fixes $\partial_z P$. At $z=0$
use evenness and $c_{\rm hole}=0$.
\end{proof}

\subsection{The pressure and the normal derivatives for
\texorpdfstring{$\Delta\ge1$}{Delta at least one}}\label{sec:axisid}

Proposition~\ref{prop:column} expresses each Taylor coefficient at
$b=0$ through a finite family of pairs. To identify the resulting
pressure and normal derivatives, we need bounds uniform in the
fusion dimension $D$, which remains unbounded even at a fixed order.

\begin{lemma}\label{lem:collog}
Fix a configuration of Proposition~\ref{prop:column} with real
centres. At zero displacements, after the division in \eqref{eq:red},
a pair of dimension $d$ and centre $w$ contributes to
$\widetilde{\qtm}_D(x;0)$ the factor
\begin{equation}\label{eq:residual}
 \prod_{l=1}^{\min(d,D)-1}\prod_{\pm}
 \varphi\!\left(\frac{w-x\pm(d+D-2l)\eta}{2}\right).
\end{equation}
On a polydisc of displacements $\boldsymbol\lambda$ independent of
$D$, the reduced functions have no zeros in $|\im x|\le t$.
Writing $\Delta_0$ for subtraction of the value at
$\boldsymbol\lambda=0$, the logarithms
\[
 \Gamma_D(x)=\Delta_0\log\widetilde{\qtm}_D(x)
 =\log\frac{\widetilde{\qtm}_D(x;\boldsymbol\lambda)}
                 {\widetilde{\qtm}_D(x;0)}
\]
are analytic in the displacements and uniformly bounded in $D,x$.

For $j\ge1$ set $D=j+1$. After meromorphic cancellation define
\[
 \begin{aligned}
 \ee^{l_j^{\rm col}(x)}
 &=\frac{\qtm_{D-1}(x)\qtm_{D+1}(x)}
         {\qtm_1(x+D\eta)\qtm_1(x-D\eta)},\\
 \ee^{h_j^{\rm col}(x)}
 &=1+\ee^{l_j^{\rm col}(x)}
   =\frac{\qtm_D(x+\eta)\qtm_D(x-\eta)}
          {\qtm_1(x+D\eta)\qtm_1(x-D\eta)} .
 \end{aligned}
\]
Choose logarithms with initial values $l_j^0,h_j^0$. Let
$\mathcal R_j,\mathcal B_j$ be the contributions of the scalar
factors in \eqref{eq:red}, including the denominators, to
$\Delta_0 h_j^{\rm col},\Delta_0 l_j^{\rm col}$, respectively. Then
\begin{equation}\label{eq:axissource}
 \begin{aligned}
 \Gamma_D&=s*(\Delta_0 h_j^{\rm col}-\mathcal R_j),\qquad \Gamma_1=0,\\
 \Delta_0 l_j^{\rm col}&=\Gamma_{D-1}+\Gamma_{D+1}+\mathcal B_j,\\
 \Delta_0 l^{\rm col}&=\kk\Delta_0 h^{\rm col}+\mathcal B-\kk\mathcal R,\\
 \Delta_0\log\Lambda_{\rm col}
 &=(s*(\Delta_0 h_1^{\rm col}-\mathcal R_1))(0).
 \end{aligned}
\end{equation}
For one pair of centre $x_0$, dimension $d=k+1$ and displacement
$\lambda$, let
$(r_j,b'_j)=(\ii\pi)^{-1}\partial_\lambda
(\mathcal R_j,\mathcal B_j)|_0$. As functions of $x_0-x$ they satisfy
\begin{equation}\label{eq:massiver}
 \begin{aligned}
 r_j&=a_{j+k+1}-a_{|j-k|+1},\qquad
 b'_j=r_j-\id_{j=k}a_1,\\
 b'_j-(\kk r)_j&=-2\id_{j=k}s .
 \end{aligned}
\end{equation}
\end{lemma}

\begin{proof}
Removing the divisor in \eqref{eq:red} from \eqref{eq:vac} gives
\eqref{eq:residual}. All shifts there have modulus at least $2t$.
For finitely many $D$, compactness gives nonvanishing on the closed
strip for small displacements, after division on the line by the
leading power at infinity.

For large $D$ no factors are removed. Write $2M'=2\sum_i(d_i-1)$ for
the number of expanded spins and put $U_D=\ee^{Dt/2}$ on the circle,
$U_D=D+|\re x|$ on the line. Rescale the auxiliary basis in
\eqref{eq:L} so that the two opposite spin exchanges have coefficients
of modulus $\sqrt{|\varphi(j\eta)\varphi((D-j)\eta)|}$.
These and the diagonal entries are $O(U_D)$ uniformly on the strip
for bounded displacements. Each row and column has at most two
nonzero entries, so the same estimate holds in operator norm.
The trace weights are positive and sum to $\chi_D$. In
\eqref{eq:vac} each factor has imaginary shift $\pm Dt+O(1)$, giving
\[
 |\qtm_D(x;\boldsymbol\lambda)|\le\chi_D(C'U_D)^{2M'},\qquad
 |\qtm_D(x;0)|\ge\chi_D(c'U_D)^{2M'} .
\]
The spectral projection of $W$ onto the simple eigenline is analytic
on a fixed polydisc. The ratios defining $\Gamma_D$ are therefore
analytic and uniformly bounded there. On a smaller common polydisc
Cauchy's estimate puts all ratios within $1/2$ of one.

The expression for $\ee^{h_j^{\rm col}}$ follows from
\eqref{eq:plucker} with step one, and \eqref{eq:vac} gives the
initial values. By \eqref{eq:red},
\[
 \Delta_0 h_j^{\rm col}-\mathcal R_j
 =\Gamma_D(x+\eta)+\Gamma_D(x-\eta),\qquad
 \Delta_0\log\Lambda_{\rm col}=\Gamma_2(0).
\]
Applying \eqref{eq:shift} with half-width $t$ and using the
factorization of $\ee^{l_j^{\rm col}}$ gives \eqref{eq:axissource}.

To compute the scalar terms, let $\mathsf E$ denote translation
by $\eta$ and put
\[
 P_l=\frac{\mathsf E^l-\mathsf E^{-l}}{\mathsf E-\mathsf E^{-1}},
 \qquad P_l^+=\id_{l>0}P_l .
\]
The coefficient of $\mathsf E^n$ counts the factors shifted by
$n\eta$, with a minus sign in the denominator. For either member
of the pair the multiplicities in $\mathcal R_j$ are
\[
 (\mathsf E+\mathsf E^{-1})P_{d-D}^+
 -(\mathsf E^D+\mathsf E^{-D})P_{d-1}
 =-(\mathsf E^{\max(d,D)}+\mathsf E^{-\max(d,D)})P_{\min(j,k)} .
\]
For $\mathcal B_j$ the first term becomes
$P_{d-D+1}^++P_{d-D-1}^+$, adding one just at $j=k$.
The two sites have shifts $\pm(\eta+\lambda/2)$.
After cancellation the shifts at zero displacement stay at least
$t$ from the real axis, and for fixed $k$ the sum of absolute
multiplicities is bounded. Thus the scalar logarithmic differences
also have uniformly bounded Taylor coefficients.

Put $\psi_l(u)=\varphi'((u+l\eta)/2)/(2\varphi((u+l\eta)/2))$.
For $l>0$, $\psi_l-\psi_{-l}=-2\pi\ii a_l$. Differentiation in
$\lambda$ on the two sites multiplies the shifts by
$(\mathsf E-\mathsf E^{-1})/2$, leaving only the endpoints of
$P_{\min(j,k)}$. This gives $r_j,b'_j$ in \eqref{eq:massiver}.
Using $r_0=0$ and $2Ca_l=a_{l-1}+a_{l+1}$, the uncancelled term at
$j=k$ is $-2s$, with $a_0=\delta_0$.
\end{proof}

\begin{proposition}\label{prop:axisid}
For $\Delta\ge1$ and all real $b,z$,
\[
 p(b,z)=P(b,z)=(s*h_1)(0)-be_* .
\]
For $n\ge1$, the data of \eqref{eq:normal} satisfy
\begin{equation}\label{eq:axisX}
 \begin{aligned}
 f_{n+1}&=s*(a_n-a_{n+2})-2s*H_n,\\
 X_{n+1}&=a_{n+1}+f_{n+1}=\frac{a_n-H_n}{C},\qquad X_1=0,\\
 \partial_y\mathcal I_{n+1}(x,y)&=\pi C_yX_{n+1}(x),\qquad |y|\le t .
 \end{aligned}
\end{equation}
The values at $|y|=t$ are obtained by Fourier inversion of the
limiting functions.
\end{proposition}

For the periodic easy-axis chain the relation $H_n=a_n-CX_{n+1}$
expresses the hole density in terms of the charge with auxiliary
spin $n/2$. It was obtained under the string hypothesis
in the study of conserved charges~\cite{IDWCEP15,IMPZ16,IQDB}.
Here it follows from the Gibbs trace.

\begin{proof}
\emph{Step 1. The pressure.}
In configuration \textup{(i)} of Proposition~\ref{prop:column},
take $m$ temperature pairs with $\lambda_i=2\varphi(\eta)\mathsf b_i$.
Work modulo $(\mathsf b_1^2,\ldots,\mathsf b_m^2)$ and put
$\mathsf b_\Sigma=\sum_i\mathsf b_i$. Scalar logarithmic differences
add over pairs. With $k=1$, \eqref{eq:massiver} gives
\[
 \mathcal B-\kk\mathcal R
 =-4\pi\ii\varphi(\eta)\mathsf b_\Sigma\eeone s .
\]
Thus the third equation in \eqref{eq:axissource} is the increment
of \eqref{eq:axisNL} from zero to $\mathsf b_\Sigma$.
If the coefficients agree through the preceding degree, their
difference $v$ at the next degree satisfies $v=\kk q^0v$, with
$q^0$ evaluated at $b=0$. Lemmas~\ref{lem:halfline} and
\ref{lem:collog} give boundedness in the row index, so the
absorption argument forces $v=0$.

Since $s*(a_1+a_3)=a_2$ and $-2\pi\ii\varphi(\eta)a_2(0)=\Delta$,
\[
 (s*\mathcal R_1)(0)
 =-2\pi\ii\varphi(\eta)\mathsf b_\Sigma(s*(a_1-a_3))(0)
 =\mathsf b_\Sigma(e_*-\Delta).
\]
Also $(s*h_1^0)(0)=\log(2\cosh(z/2))$. Hence
$\log\Lambda_{\rm col}=P(\mathsf b_\Sigma,z)+\mathsf b_\Sigma\Delta$
in this quotient by \eqref{eq:axissource} and \eqref{eq:energyaxis}.
The coefficient of $\mathsf b_1\cdots\mathsf b_m$ in
$\mathsf b_\Sigma^m$ is $m!$, and \eqref{eq:cumulant} now identifies
all derivatives of $p$ and $P$ at zero. Real analyticity in
\eqref{eq:free-pressure} and Lemma~\ref{lem:halfline} gives $p=P$
for all real $b$.

\emph{Step 2. The normal derivatives.}
In configuration \textup{(ii)} append a test pair of dimension
$n+1$ and centre $x_0$. At zero displacement of this pair its
scalar logarithmic differences vanish, so the preceding comparison
still applies. Differentiating \eqref{eq:axissource} in its
displacement and dividing by $\ii\pi$ gives, by \eqref{eq:massiver},
\[
 u=\kk q u+\mathsf f,\qquad \mathsf f=-2\eeq_n s(x_0-\cdot).
\]
To bound $G|\mathsf f|$ for the series $G$ of Lemma~\ref{lem:halfline},
replace $q$ by one. The expected number of visits to $n$ from $j$
before absorption at $0,N$ is
$2\min(j,n)(N-\max(j,n))/N$ by the difference equation with unit
source at $n$. This remains bounded by $2n$ as $N\to\infty$.
For small complex increments of $b$,
$|\delta q|\le C'(1-q)|\delta b|$. Thus
$\|G\kk(1-q)\|_{\infty\to\infty}\le1$ permits a convergent expansion
in $G\kk\,\delta q$ about the real solution $G\mathsf f$.
At each degree the coefficient difference again satisfies
$v=\kk q^0v$ and is bounded. This identifies the coefficients
of $u$ with those of $G\mathsf f$.

For real $b$, symmetry of $\kk$ and $H=qG\eeone s$ give
\[
 \langle\eeone s,qG\mathsf f\rangle=\langle H,\mathsf f\rangle
\]
by termwise transposition, justified by the bound for $G|\mathsf f|$.
In the derivative of $\Delta_0\log\Lambda_{\rm col}$ this pairing
gives $-2s*H_n$, and the scalar term $-s*r_1$ gives
$s*(a_n-a_{n+2})$. Equation~\eqref{eq:cumulant} therefore yields
the asserted formula for $f_{n+1}=\im d_{n+1}/\pi$ at each Taylor
order at zero. Analyticity in \eqref{eq:local} and Lemma~\ref{lem:halfline}
extends it to all real $b$. The edge term in \eqref{eq:normal} is
$a_{n+1}$, and $a_{n+1}+s*(a_n-a_{n+2})=a_n/C$.

Finally $\mathcal I_{n+1}$ is harmonic and vanishes on $y=0$ by
\eqref{eq:limitAB}. Uniqueness for the harmonic Cauchy problem
gives the last line of \eqref{eq:axisX}. Each fixed $H_n=q_nT_n$
has bounded integrable derivatives of all orders by \eqref{eq:axisNL}
and \eqref{eq:axislin}, since the derivatives of $s$ are integrable
and $H_j\le a_j$. The bound $C_y/C\le1$ permits Fourier inversion
up to $|y|=t$ without a uniform estimate on the finite chains there.
\end{proof}

\subsection{String lengths and fusion dimensions in the easy plane}
\label{subsec:fus-euclidean}

Let $0<\alpha=t/\pi\le1/2$, $\varphi=\sinh$ and $\eta=\ii t$.
Successive angles in the fusion sum \eqref{eq:finite} differ by $2t$.
We call the step from $\theta-t$ to $\theta+t$ the edge at $\theta$,
with angles read modulo $2\pi$. At real rapidity $x$ the squared
modulus of the site factor in \eqref{eq:edge} is
$(\cosh x-\cos\theta)/2$, largest at $\theta=\pi$.
Thus the estimate in Section~\ref{sec:inversion} singles out arcs
whose two end edges are equidistant from $\pi$ and strictly closer
to it than every interior edge.

For instance, when $\alpha=3/7$ each step adds $6$ modulo $14$ in
units of $\pi/7$. The successive minima of the positive residues
of $-3m$ and $3m$ modulo $7$ give the steps of Definition~\ref{def:rows}
shown in Table~\ref{tab:residues-37}, with the larger residue first.
\begin{table}[!htb]
\centering
\caption{Residues, lengths and signs for $\alpha=3/7$}\label{tab:residues-37}
\(
 \begin{array}{c|c|c|c}
 \text{Residues}&\text{Lengths}&\text{Signs}&
       \text{New length and residue}\\ \hline
 (4,3)&(1,1)&(+,-)&(2,1)\\
 (3,1)&(1,2)&(-,+)&(3,2)\\
 (2,1)&(3,2)&(-,+)&(5,1)\\
 (1,1)&(5,2)&(-,+)&\text{stop}
 \end{array}
\)
\end{table}
The length-five arc runs from edge $6$ to edge $-6$ through
$-5,1,7,-1,5$. The vertex $7$ also belongs to the negative
length-one string. The root density at that height alone cannot
distinguish the two species.

At one step of Definition~\ref{def:rows} write
$U=(u,A,\sigma)$ and $V=(v,c,-\sigma)$, where
$A=\delta\ge c=\tilde\delta>0$. For a recorded triple $U$ put
\begin{equation}\label{eq:fus-row}
 \begin{gathered}
 t_U=\pi(1-\sigma A),\qquad \phi_U=t_U-ut\in\pi\Z,\\
 \theta_{U,k}=-t_U+(2k-1)t
 \equiv\phi_U+(2k-1-u)t,\qquad 1\le k\le u .
 \end{gathered}
\end{equation}
The arc $J_U$ runs from edge $-t_U$ to edge $t_U$, including
both edges, with the $u$ intervening vertices $\theta_{U,k}$.
For $A>c$ the recorded row is ordinary. At $A=c$ the two recorded
triples form the terminal pair.

Before an exact return, successive minima of $\{m\alpha\}$ and
$\{-m\alpha\}$ correspond to the best lower and upper approximations
of the second kind. Their denominators are those of convergents
and semiconvergents~\cite{HanclTurek}. We also need the first
closer edge in a specified direction and a bound on the strip width.

\begin{lemma}\label{lem:fus-arithmetic}
The arcs $J_U$ are precisely those with distinct end edges
equidistant from $\pi$ and all interior edges strictly farther
away. For $\alpha=p_\alpha/s$ in lowest terms, the terminal pair
gives complementary arcs of the orbit, with
$A=c=1/s$, $u+v=s$ and $up_\alpha\equiv-\sigma\pmod s$.

At an ordinary step, the first edge after $t_U$ in the forward
direction at least as close to $\pi$ as $t_U$ is
$g_U=t_U+2vt\equiv\pi(1-\sigma(A-2c))$. It is strictly closer.

For $D=u+v$ the interior edges of the new arc of length $D$ are
at distance at least $\pi(A+c)$ from $\pi$. Moreover,
\begin{equation}\label{eq:fus-width}
 \min_{0<j<D}\dist(jt,\pi\Z)=\pi c,\qquad
 1-(A-c)\ge2c ,
\end{equation}
with the minimum attained at $j=v$.
\end{lemma}

\begin{proof}
Starting at $-t_U$, the signed offset from $\pi$ after $m$ steps,
divided by $\sigma\pi$, is $A-2\mathfrak r_m$ modulo $2$, where
$\mathfrak r_m=\{-\sigma m\alpha\}$. Reaching $t_U$ with all
intermediate edges strictly farther away is equivalent to
$\mathfrak r_u=A$ and $\mathfrak r_m>A$ for $0<m<u$.
The two directions are related by the lattice identity
\begin{equation}\label{eq:fus-lattice}
 \{(m,r)\in\Z\times\R:r+\sigma m\alpha\in\Z\}
 =\Z(u,A)+\Z(v,-c).
\end{equation}
As in the proof of \eqref{eq:cond}, the two vectors form a basis
with $uc+vA=1$. If $m>0$ and $-c<r<A$, both coefficients in
$(m,r)=\mu_1(u,A)+\mu_2(v,-c)$ are positive. Thus the first
improvement occurs at $(u+v,A-c)$, proving the classification.
When $A=c$ this is the first exact return, so $s=u+v$ and
$A=c=1/s$. The congruence for $u$ follows from \eqref{eq:fus-lattice}.

An earlier return from $t_U$ would require $0<m<v$ and
$-A\le r<0$, since an exact return has already been excluded.
If $\mu_1\ge1$, then $\mu_2\le0$ and $r>0$. The case $\mu_1=0$
is impossible, and $\mu_1\le-1$ forces $r\le-A-c$.
Thus $g_U$ is first, and $|A-2c|<A$ gives strictness.

For $0<j<D$, applying the exclusion $-c<r<A$ to
$\mathfrak r_j$ and $\mathfrak r_j-1$ gives
$A\le\mathfrak r_j\le1-c$. The new arc starts at offset $A-c$,
so
\[
 -2+A+c\le A-c-2\mathfrak r_j\le-A-c .
\]
This proves the distance bound. The same interval for
$\mathfrak r_j$ gives the minimum in \eqref{eq:fus-width}, since
$\mathfrak r_v=1-c$. Finally
$1-(A-c)=(u+1)c+(v-1)A\ge2c$.
\end{proof}

\subsection{Equilibrium and the variational principle in the easy plane}
\label{sec:plane}

At step $j$ of Definition~\ref{def:rows} let $n_j$ be the recorded
length, $D_j=n_j+\tilde n_j$ the fusion dimension, $c_j$ the smaller
remainder and $d_j=A_j-c_j$ the new remainder. Within a step we
write $u=n_j$, $v=\tilde n_j$, $t_u=t_U$ and suppress the subscript
$j$ on $A,c,d,D,\sigma$. The phases and vertices modulo $2\pi$ are
\begin{align}
 \phi_u&=t_u-ut,\qquad \phi_v=\pi(1+\sigma c)-vt,\qquad
 \phi_D=\phi_u+\phi_v-\pi\in\pi\Z,\label{eq:angles}\\
 \theta_{j,k}&=-t_u+(2k-1)t\equiv\phi_u+(2k-1-u)t,
 \qquad 1\le k\le u .\label{eq:vertices}
\end{align}
For $d>0$ we record $u$ as ordinary row $j$, replace the first
triple by $(D,d,\sigma)$ and interchange the triples if $d<c$.
A run $[j_-,j_+]$ is a maximal interval of consecutive rows with
$c,v,\sigma$ fixed. At $d=0$ we record both triples in order as
$+,-$ with a common row index $J_*$ and stop. Then $D=s$, $c=1/s$.
The labels $+,-$ specify the order of the terminal species,
independently of the sign $\sigma$ of the first. The two length-one
species have phases $0,\pi$.

The end edges $\phi_D\pm Dt$ are at distance $\pi d$ from $\pi$.
By Lemma~\ref{lem:fus-arithmetic} all interior edges are at distance
at least $\pi(d+2c)$. In particular, for $0<k<D$,
\[
 2\cos\phi_D\sin(kt)\sin((D-k)t)
 =\cos(\phi_D+(D-2k)t)-\cos(\phi_D+Dt)>0 .
\]
This verifies \eqref{eq:cond} with strip half-width $\pi c$ by
\eqref{eq:fus-width}. Conversely, the lemma classifies the case
of distinct end edges. Coincident end edges of an arc of length
$K$ require $K\alpha\in\Z$, and strict separation of the interior
edges forces $K=s$. The edges are then spaced by $2\pi/s$, so the
common signed offset from $\pi$ has modulus less than $\pi/s$.
Removing this offset places both end edges at $\pi$.

In this subsection widths are measured in units of $\pi$. Thus
$s_c$ here is the kernel of Lemma~\ref{lem:strip} at half-width
$\pi c$. Put
\[
 C_c(\kappa)=\cosh(\pi c\kappa),\qquad
 S_c(\kappa)=\frac{\sinh(\pi c\kappa)}{\sinh(\pi\kappa)},\qquad
 s_c(x)=\frac1{4\pi c\cosh(x/(2c))}\quad(c>0).
\]
We have $\widehat s_c=1/(2C_c)$. For $|c|<1$ set
$K_c(x)=\sin(\pi c)/[2\pi(\cosh x+\cos(\pi c))]$.
The residues at $\pi\ii(1\pm c)$ in a rectangle of height $2\pi$ give
\begin{equation}\label{therm:ka-fourier}
 \widehat K_c(\kappa)=S_c(\kappa),
\end{equation}
with the values at $\kappa=0$ or $c=0$ taken by continuity.

An interchange after row $j$ adds a diagonal term there and
reverses the sign of the coupling to $h_j$ in row $j+1$.
Set $\epsilon_1=1$, $\epsilon_j=\sigma_j\sigma_{j-1}$ for $j>1$,
$\Sigma=\diag(\sigma_j)$, $\delta_j=\id_{0<d_j<c_j}$ and
$\widehat{\ddc}_{c,d}=C_{c-d}/(2C_cC_d)$. Omitting absent terms, put
\begin{align}
 (\kk h)_j&=\epsilon_j s_{c_j}*h_{j-1}+s_{c_{j+1}}*h_{j+1}
              +\delta_j\ddc_{c_j,d_j}*h_j,\label{eq:planeK}\\
 l&=4\pi b\sin t\,\eeone s_\alpha+\kk h,\qquad
 T=\eeone s_\alpha+\kk^{\mathsf T}H,\qquad H=qT .\label{eq:planeNL}
\end{align}
Here $\kk^{\mathsf T}=\Sigma\kk\Sigma$ and $q_j=\partial_{l_j}h_j$.
In ordinary rows $h_j=\log(1+\ee^{l_j})$,
$\rho_j=T_j\targ_j=T_j/(1+\ee^{l_j})$ and $H_j=T_j-\rho_j$.
The terminal species have a common total density $T=T_{J_*}$
and separate fillings $\rho_\pm=T\targ_\pm$. Writing $l=l_{J_*}$
and $\gamma=sz/2$, we have
\begin{equation}\label{eq:endtheta}
 \begin{aligned}
 h_{J_*}&=\log(1+2\cosh(\gamma)\ee^l+\ee^{2l}),&
 \targ_\pm&=(1+\ee^{\pm l-\gamma})^{-1},\\
 \partial_z h_{J_*}|_l&=\tfrac{s}{2}(\targ_++\targ_--1),&
 H_{J_*}&=T-\rho_++\rho_-.
 \end{aligned}
\end{equation}
Thus $H_{J_*}$ is the sum of the hole density of $+$ and the
particle density of $-$. These contributions coincide only at $z=0$.

At $b=0$ the constant solution is
\begin{equation}\label{eq:plane0}
 1+\ee^{l_j^0}=(\chi_{D_j}/\chi_{\tilde n_j})^2
 \quad(j\text{ ordinary}),\qquad
 \ee^{l_{J_*}^0}=\chi_{n_{J_*}}/\chi_{\tilde n_{J_*}} .
\end{equation}
Indeed, with the characters of \eqref{eq:vac},
$\chi_D^2-\chi_v^2=\chi_u\chi_{u+2v}$ and at termination
$\chi_u^2+\chi_v^2+2\cosh(\gamma)\chi_u\chi_v=\chi_s^2$.
In either case $h_j^0=2\log(\chi_D/\chi_v)$.

\begin{lemma}\label{lem:plane}
For rational $\alpha$, \eqref{eq:planeNL} has a unique solution
with $l-l^0\in(L^2\cap L^\infty)^{J_*}$ and $T\in(L^2)^{J_*}$.
It is real analytic in $(b,z)$, also in $L^1$ for $T,H$.
Every $T_j$ is strictly positive, and
\begin{equation}\label{eq:planebounds}
 \partial_b l=4\pi\sin t\,\Sigma T,\qquad
 \sup_j(\|T_j\|_{L^1\cap L^\infty}+\|H_j\|_{L^1\cap L^\infty})\le C .
\end{equation}
The bound is independent of $J_*$ on compact subsets of
$0<\alpha\le1/2$ and compact sets of real $(b,z)$.
Consequently $\|l_j-l_j^0\|_{L^1\cap L^\infty}\le C'|b|$.
\end{lemma}

\begin{proof}
\emph{Step 1. Coercivity and analyticity.}
Let $m_j=1$ except for $m_{J_*}=2$, and put
$\mathsf B_{\rm diag}=\diag(1/m_j)$. Then $0<q_j<m_j$, since
$q_{J_*}=1-\targ_++\targ_-$. For $0\le y<x$, the multiplier
$C_y/C_x$ represents the positive probability kernel
$s_x(\cdot+\ii\pi y)+s_x(\cdot-\ii\pi y)$.
Thus $\ddc_{c,d}$ is positive with mass $1/2$ for $0<d<c$.
The couplings between runs occur with opposite signs in adjacent
rows and cancel in the real part of the quadratic form. Within
each run the off-diagonal convolution norms are at most $1/2$.
It follows that
\begin{equation}\label{eq:gap}
 \re\langle Y,(\mathsf B_{\rm diag}-\kk)Y\rangle
 \ge \tfrac12\sum_{[j_-,j_+]}
 \left(\|Y_{j_-}\|_2^2+
   \sum_{i=j_-}^{j_+-1}(\|Y_i\|_2-\|Y_{i+1}\|_2)^2\right).
\end{equation}
For a fixed finite list the right side dominates $c_0\|Y\|_2^2$
for some $c_0>0$.

Write $Y=h-h^0$ and invert pointwise to obtain
$l-l^0=\mathsf B_{\rm diag}Y+\mathsf A(Y)$.
Since $q_j<m_j$, $\mathsf A$ is increasing and $\mathsf A(0)=0$.
The inverse of $l_j\mapsto h_j$ tends to $-\infty$ at zero and
to $+\infty$ at infinity. Hence $(I+\lambda\mathsf A)^{-1}$ is
defined on the whole real line in each coordinate and is nonexpansive.
For $0<\lambda<2c_0/\|\mathsf B_{\rm diag}-\kk\|^2$ the map
\[
 Y\longmapsto (I+\lambda\mathsf A)^{-1}
 \bigl(Y-\lambda(\mathsf B_{\rm diag}-\kk)Y+
       4\pi\lambda b\sin t\,\eeone s_\alpha\bigr)
\]
is a strict contraction in $L^2$ by \eqref{eq:gap}. Its fixed point
solves the nonlinear equation. Convolution gives $l-l^0\in L^\infty$,
so $\inf q_j>0$ on this finite list. The estimate \eqref{eq:gap}
for $q^{-1}-\kk$ and its adjoint gives invertibility on $L^2$.
The identity $u=f+\kk(qu)$ then gives invertibility of $I-\kk q$
on $L^2\cap L^\infty$. After subtracting the constant solution
at each $z$, the nonlinearities have locally convergent power
series in this space. The analytic implicit function theorem and
transposition give the two analytic solutions. Since
$\kk^{\mathsf T}=\Sigma\kk\Sigma$ and $\sigma_1=1$, differentiation
in $b$ gives the first identity in \eqref{eq:planebounds}.

\emph{Step 2. Positivity and uniform estimates.}
At the end of a nonterminal run the density equation has a negative
term,
\[
 T_{j_+}=s_c*H_{j_+-1}+\ddc_{c,d}*H_{j_+}-s_d*H_{j_++1},
 \qquad c=c_{j_-},\quad d=d_{j_+}=c_{j_++1},
\]
where $H_0=\delta_0$. Eliminate the runs from right to left.
After elimination of the later rows write the last two terms as
$\mathsf P_{\rm elim}H_{j_+}$. With $H_{j_--1}$ prescribed, write
$H_{j_-}=\mathsf W_{\rm elim}H_{j_--1}$. We prove inductively
that $0\le\mathsf P_{\rm elim}\le\ddc_{c,d}$ on nonnegative inputs,
starting with $\mathsf P_{\rm elim}=0$ in the terminal run.

For a run of length $\ell$ put $c_*=\ell c+d$. Replacing $q$ by
$m$ and $\mathsf P_{\rm elim}$ by its upper bound gives the solution
\[
 H_{j_-+i-1}^{\max}=\frac{C_{c_*-ic}}{C_{c_*}}H_{j_--1},
 \qquad 1\le i\le\ell .
\]
The interior equations follow by addition of hyperbolic cosines.
At the last row use $2C_c-C_{c-d}/C_d=C_{c+d}/C_d$, or
$C_cH_{j_+}^{\max}=H_{j_+-1}^{\max}$ at termination.
The matrix of norm bounds for the iteration within the run has row
sums at most one, strictly less at the left end, which is reachable
from every row. Thus some power has maximum row sum below one.
Positive iteration converges and yields the comparison
\[
 0\le s_c\mathsf W_{\rm elim}
 \le\frac{C_{c_*-c}}{2C_{c_*}C_c}=\ddc_{c_*,c}.
\]
The preceding run has width parameter $c_*$ and final remainder $c$.
Its effective diagonal operator is
$\ddc_{c_*,c}-s_c\mathsf W_{\rm elim}$, proving the induction.
Back substitution gives
\begin{equation}\label{eq:backsub}
 0<s_{c_j}*H_{j-1}\le T_j\le H_j^{\max}/m_j .
\end{equation}
The upper bound follows by comparing the equation for $T_j$
before multiplication by $q_j$, and the lower bound by
eliminating the subsequent runs. The multipliers in the first run
are bounded by $2\ee^{-\pi\alpha|\kappa|}$. Subsequent runs convolve
only with probability kernels. This proves \eqref{eq:planebounds}
and integration in $b$ gives the bound for $l-l^0$.
On a fixed finite list the same elimination, taking absolute values
of the inhomogeneous terms, gives a bounded inverse on $L^1$.
A local Neumann series gives real analyticity there.
\end{proof}

We give the root-of-unity closure relation for the six-vertex model
with diagonal twist in our normalization~\cite{FMP19}. We keep the
two endpoint contributions separate for Section~\ref{sec:endpoints}.

\begin{lemma}\label{lem:closure}
For $\alpha=p_\alpha/s$ in lowest terms, consider the fused
eigenvalues on the simple eigenline of $W$ in
Proposition~\ref{prop:columnfusion}. Put $M'=\sum_i(d_i-1)$,
$\epsilon_*=(-1)^{p_\alpha M'}$ and $\gamma=sz/2$. Then
\begin{equation}\label{eq:closure}
 \qtm_{s+k}(v)=\qtm_{s-k}(v)+2\epsilon_*\cosh(\gamma)\qtm_k(v+s\eta),
 \qquad 1\le k<s .
\end{equation}
\end{lemma}

\begin{proof}
On the $2M'$ expanded spins the simple eigenline has exactly $M'$
down spins, by the scalar vector at zero displacement and conservation
of total spin in the $z$ direction. First take $k=1$. On expanded spin
$p$ with shift $\xi_p^{\rm exp}$ put $w_p=(\xi_p^{\rm exp}-v-s\eta)/2$.
In $V_s$ the span of $\lvert j\rangle$, $1\le j<s$, is invariant
under \eqref{eq:L}, since the outgoing coefficients at either end
are $\varphi(s\eta)=0$. In the basis $\varphi(j\eta)\lvert j\rangle$
the restriction is $L_{s-2}(w_p+\eta)$ by
$\varphi((s-j)\eta)=(-1)^{p_\alpha+1}\varphi(j\eta)$.
The twist exponent $j-s/2=(j-1)-(s-2)/2$ is unchanged, so this
block contributes $\qtm_{s-1}(v)$. In the quotient, the line of
$\lvert0\rangle$ gives $\varphi(w_p)\diag((-1)^{p_\alpha},1)$ on
spin $p$, and the line of $\lvert s\rangle$ interchanges the diagonal
entries. Each spin orientation occurs $M'$ times, so both products equal
$\epsilon_*\qtm_1(v+s\eta)$ and the twist weights $\ee^{-\gamma}$
and $\ee^\gamma$, respectively, sum to $2\cosh\gamma$.

For general $k$ use the determinants
$\mathfrak d_{ij}(v)=\det(\mathbf v_i,\mathbf v_j)$ of
Proposition~\ref{prop:columnfusion}. By $2s\eta$-periodicity a
simultaneous shift of both indices by $s$ preserves all determinants.
Thus at generic $v$ there is a matrix $\mathcal M$ with
$\det\mathcal M=1$ and $\mathbf v_{i+s}=\mathcal M\mathbf v_i$.
The identity
\[
 \mathfrak d_{i,i+s+k}-\mathfrak d_{i+k,i+s}
 =(\tr\mathcal M)\mathfrak d_{i,i+k}
\]
at $k=1$ fixes $\tr\mathcal M=2\epsilon_*\cosh\gamma$.
Substitution and analytic continuation give \eqref{eq:closure}.
\end{proof}

\begin{proposition}\label{prop:planeP}
For $\alpha=p_\alpha/s$ in lowest terms and all real $b,z$, put
$e_*=4\pi\sin t\,(s_\alpha*K_{1-\alpha})(0)$. Then
\begin{equation}\label{eq:planeP}
 p=(s_\alpha*h_1)(0)-be_*,\qquad
 \partial_z p=\frac s2\int T_{J_*}(\targ_++\targ_--1).
\end{equation}
In Fourier variables the normal derivatives of \eqref{eq:normal}
are given by
\begin{equation}\label{eq:planeX}
 \begin{aligned}
 R_j^\flat&=\frac{S_\alpha}{C_\alpha}
   -\sum_{i<j}\frac{\delta_i\sigma_i H_i}{C_{c_i}C_{d_i}},&
 f_{D_j}&=C_{d_j}R_j^\flat-\frac{\sigma_j H_j}{C_{c_j}},\\
 X_{D_j}&=f_{D_j}+\sigma_j S_{d_j},&
 \partial_y \mathcal I_{D_j}(x,y)&=\pi C_{y/\pi}X_{D_j}(x).
 \end{aligned}
\end{equation}
The last identity holds up to $|y|=\pi c_j$. The initial values are
$f_{1,0}=-S_{1-\alpha}$ and $f_{1,\pi}=S_\alpha$, both with $X=0$.
\end{proposition}

\begin{proof}
\emph{Step 1. Integral equations for the fused eigenvalues.}
For an index $l$ at the indicated phase put
$F_l(x)=\qtm_l(x+\ii\phi_l)$. Define the functions of the
displacements by
\[
 \ee^{l_j^{\rm col}(x)}=\frac{F_u(x)F_{D+v}(x)}
 {F_v(x+\ii\pi d)F_v(x-\ii\pi d)}\quad(j<J_*),\qquad
 \ee^{l_{J_*}^{\rm col}(x)}=\epsilon_*\frac{F_u(x)}{F_v(x)} .
\]
By \eqref{eq:angles}, $\phi_u\pm vt\equiv\phi_D\pm\sigma\pi c$,
$\phi_u\pm Dt\equiv\phi_v\mp\sigma\pi d$ and $\phi_{D+v}\equiv\phi_u$.
Thus \eqref{eq:plucker} with step $v$ gives
\[
 \ee^{h_j^{\rm col}(x)}=
 \frac{F_D(x+\ii\pi c)F_D(x-\ii\pi c)}
      {F_v(x+\ii\pi d)F_v(x-\ii\pi d)} .
\]
The quotient is $1+\ee^{l_j^{\rm col}}$ on ordinary rows.
At termination \eqref{eq:closure} gives the quadratic in
\eqref{eq:endtheta}, as in the finite $Y$-system~\cite{KSS98,AeSakai}.
The initial values \eqref{eq:plane0} follow from \eqref{eq:vac}.

Cancel common scalar zeros by \eqref{eq:red} before taking
logarithms. In \eqref{eq:residual} with the two phases and
dimensions $D,d_{\rm pair}$, the angles compare the interior edges
for the smaller dimension with the endpoints for the larger one.
If $D\le d_{\rm pair}$ and $d>0$, Lemma~\ref{lem:fus-arithmetic}
bounds the distance below by $\pi(d+2c-\max(d,c))>\pi c$,
since all later remainders are at most $\max(d,c)$.
If $d=0$ both dimensions are $s$ and the distance is at least
$2\pi c$. For $d_{\rm pair}<D$, the reverse comparison gives
strict separation beyond the half-width when $d_{\rm pair}$ was
formed, which is at least $\pi c$.
By Proposition~\ref{prop:columnfusion} the extreme coefficients
of $\qtm_D$ are independent of the displacements. The same is
true of the scalar divisors since the two shifts in a pair sum
to zero. After division by the leading exponentials, compactness
at both ends of the strip gives nonvanishing of the reduced
functions for small displacements at each fixed Taylor order.
The differences
$\Gamma_l=\Delta_0\log\widetilde{\qtm}_l(\cdot+\ii\phi_l)$ and
their displacement derivatives decay exponentially as $|x|\to\infty$.

Use $\mathcal R_j,\mathcal B_j$ for the scalar contributions as in
Lemma~\ref{lem:collog} and set $w_j=\Delta_0 h_j^{\rm col}-\mathcal R_j$,
$w_0=0$. For $D$ and $v$ the permitted contour shifts are at least
$\pi c$ and $\pi d$, respectively. Indeed the half-width when
$v>1$ was formed is at least $\pi A$, and $\Gamma_1=0$. By
\eqref{eq:shift}, in Fourier variables,
\[
 \begin{aligned}
 w_j&=2C_c\Gamma_D-2C_d\Gamma_v,\\
 \Delta_0 l_j^{\rm col}-\mathcal B_j
 &=\begin{cases}
 \Gamma_u+\Gamma_{D+v}-2C_d\Gamma_v,&j<J_*,\\
 \Gamma_u-\Gamma_v,&j=J_*.
 \end{cases}
 \end{aligned}
\]
The preceding row gives
$2C_c\Gamma_u=\epsilon_j w_{j-1}+2C_A\Gamma_v$.
For $j<J_*$ the following row gives
\[
 \begin{aligned}
 2C_c\Gamma_{D+v}&=w_{j+1}+2C_{d-c}\Gamma_v &&(d\ge c),\\
 2C_d\Gamma_{D+v}&=w_{j+1}+2C_{c-d}\Gamma_D &&(0<d<c).
 \end{aligned}
\]
Substitution, $C_A+C_{c-d}=2C_cC_d$ and \eqref{eq:red} now give
\[
 \begin{aligned}
 \Delta_0 l^{\rm col}&=\kk\Delta_0 h^{\rm col}+
                  \mathcal B-\kk\mathcal R,\\
 \Delta_0\log\Lambda_{\rm col}
 &=(s_\alpha*(\Delta_0 h_1^{\rm col}-\mathcal R_1))(0) .
 \end{aligned}
\]

\emph{Step 2. The source from a test pair.}
For a pair of dimension $D_k$ centred at $x_0+\ii\phi_{D_k}$
set, as functions of $x_0-x$,
\[
 (r'_j,b'_j)=\left.\frac{1}{\ii\pi}\partial_\lambda
                  (\mathcal R_j,\mathcal B_j)\right|_0,
 \qquad \mathsf s_j^{(k)}=b'_j-(\kk r')_j .
\]
In Fourier variables put $M'_j=\sigma_j S_{1-A_j}$ and
$N'_j=-\sigma_j S_{1-c_j}$. We claim that
\begin{equation}\label{eq:planesource}
 \mathsf s_j^{(k)}=\begin{cases}
 -\sigma_k/C_{c_k},&j=k,\\
 -\sigma_j C_{d_k}/(C_{c_j}C_{d_j}),&j<k,\ \delta_j=1,\\
 0,&\text{otherwise}.
 \end{cases}
\end{equation}

Use $\mathsf E,P_l,P_l^+$ from the proof of Lemma~\ref{lem:collog}.
For a monomial $\mathsf E^n$ at phase $\theta$, the arguments of
$\varphi$ on the two sites are
\[
 \tfrac12\bigl(x_0-x+\ii\theta+(n\pm1)\eta\pm\lambda/2\bigr).
\]
Cancel equal shifts separately on each site. A phase change of
$2\pi$ gives a constant sign which drops out of the logarithmic
difference. At phase $\phi_{D_k}-\phi_u$ the multiplicities in
$\mathcal R_j$ from \eqref{eq:red} are
\[
 (\mathsf E^v+\mathsf E^{-v})P_{D_k-D}^+
 -(\mathsf E^D+\mathsf E^{-D})P_{D_k-v}^+ .
\]
For ordinary $\mathcal B_j$ the first term becomes
$P_{D_k-u}^++P_{D_k-D-v}^+$. At termination $\mathcal B_j$ has
$P_{D_k-u}^+$ at $\phi_{D_k}-\phi_u$ and $-P_{D_k-v}^+$ at
$\phi_{D_k}-\phi_v$. The denominator $F_v^2$ of
$\ee^{h_j^{\rm col}}$ becomes $F_v$ in $\ee^{l_j^{\rm col}}$,
halving its contribution.

For $j\le k$ the multiplicities in $\mathcal R_j$ reduce to
$-(\mathsf E^{D_k}+\mathsf E^{-D_k})P_u$. The two phases of $-P_u$ are therefore
$\phi_{D_k}-\phi_u\pm D_kt\equiv\pi-\phi_u\mp\sigma_k\pi d_k$.
For $j<k$ we have $D_k\ge D+v$, so the same cancellation holds
for $\mathcal B_j$. At $j=k$ the numerator of $\mathcal B_j$ adds $P_v$ at
$\phi_{D_k}-\phi_u\equiv\pi-\phi_v$.

Later in the same run $v=\tilde n_k$ and $u\ge D_k$. Only the denominator
survives in $\mathcal R_j$, giving $-P_{n_k}$ at each phase
$\phi_{D_k}-\phi_u\pm Dt\equiv\pi-\phi_{n_k}\mp\sigma_j\pi d_j$.
On the first row of the next run $u=\tilde n_k$ and $v\ge D_k$.
Only the numerator of $\mathcal B_j$ survives, giving $P_{n_k}$ at
$\pi-\phi_{n_k}$. Subsequently both lengths are at least $D_k$.

The remaining phases of $P_u$, the extra $P_v$ at $j=k$ and
the two occurrences of $P_{n_k}$ just described stay at distances
at least $\pi(A_j-d_k)$, $\pi c_k$, $\pi(A_k-d_j)$ and $\pi A_k$,
respectively, from $2\pi\Z$ by Lemma~\ref{lem:fus-arithmetic}.
All four bounds are positive, so the contour shifts cross no poles
of the logarithmic derivatives. Differentiation on the two sites gives
$(\mathsf E-\mathsf E^{-1})P_u/2=(\mathsf E^u-\mathsf E^{-u})/2$.
At phase $\pi-\phi_u$ the resulting difference is
\[
 \frac{\psi_{-\sigma_j\pi A_j}-\psi_{\sigma_j\pi A_j}}{2\ii\pi}
 =\sigma_j K_{1-A_j},\qquad
 \psi_\theta(x)=\tfrac12\coth((x+\ii\theta)/2).
\]
The additional opposite shifts give $2C_{d_k}$ or $2C_{d_j}$.
For $P_v$ the sign is reversed, giving $N'_k$. With $m_j=1$
except for $m_{J_*}=2$, we obtain the entries in Table~\ref{tab:pair-fourier}.
\begin{table}[!htb]
\centering
\caption{Contributions of a test pair in Fourier variables}\label{tab:pair-fourier}
\(
 \begin{array}{c|c|c}
 \text{Row}&r'_j&b'_j-r'_j/m_j\\ \hline
 j<k&-2C_{d_k}M'_j&0\\
 j=k&-2C_{d_k}M'_k&N'_k\\
 j>k\text{ in the same run}&-2C_{d_j}M'_k&0\\
 \text{First row of the next run, if present}&0&M'_k\\
 \text{All subsequent rows}&0&0
 \end{array}
\)
\end{table}
To subtract $\kk r'$ put $M'_0=0$ and use
\[
 2C_cM_j'=\epsilon_j M_{j-1}'+\sigma_j S_{1-d},\qquad
 C_cN_j'-C_A M_j'+\epsilon_j C_d M_{j-1}'=-\sigma_j .
\]
At $j=k$ the successor contributes $C_{c-d}M'_k/C_c$ after
subtraction if $d\ge c$. For $0<d<c$ the diagonal gives this
term, and at $d=0$ it comes from $m_k=2$. The second identity
then gives $-\sigma_k/C_{c_k}$. For $j<k$ without an interchange
the first identity gives zero. At an earlier interchange the successor
has width parameter $d$ and opposite sign, so $M'_{j+1}=-\sigma_j S_{1-c}$.
The first identity then gives
\[
 \frac{C_cC_d}{C_{d_k}}\mathsf s_j^{(k)}
 =-\sigma_j\bigl(C_d S_{1-d}+C_c S_{1-c}-C_{c-d}S_{1-c-d}\bigr)
 =-\sigma_j .
\]
For $j>k$ in the same run use $C_{d+c}+C_{d-c}=2C_cC_d$, with
the diagonal term supplying $C_{d-c}$ at an interchange and
$m_j=2$ at termination. In the first row of the next run
$\epsilon_j=-1$ cancels the extra $M'_k$. This proves
\eqref{eq:planesource}.

\emph{Step 3. Identification of the Taylor coefficients.}
For a temperature pair $k=1$. The normalization in \eqref{eq:pair}
multiplies $-\eeone/C_\alpha$ by $2\ii\sin t\cdot\ii\pi$, giving
$4\pi\sin t\,\eeone s_\alpha$. Since
$S_{1-\alpha}-C_{1-2\alpha}S_\alpha=C_\alpha S_{1-2\alpha}$
and $2\pi\sin t\,K_{1-2\alpha}(0)=\Delta$, the linear coefficient
of $(s_\alpha*\mathcal R_1)(0)$ is $e_*-\Delta$.
The scalar terms add over pairs. Modulo the squares of the
$\mathsf b_i$, Lemma~\ref{lem:plane} gives invertibility of the
linearization, so induction on the degree identifies the mixed
coefficients with those of \eqref{eq:planeNL} at $b=\mathsf b_\Sigma$.
Together with $(s_\alpha*h_1^0)(0)=\log(2\cosh(z/2))$,
\eqref{eq:cumulant} gives the Taylor coefficients of the asserted
pressure.

For the test pair set $u'=(I-\kk q)^{-1}\mathsf s^{(k)}$.
Pairing with the density equation gives
$\langle\eeone s_\alpha,qu'\rangle=\langle H,\mathsf s^{(k)}\rangle$.
Thus the same coefficient comparison gives
\[
 f_{D_k}=-s_\alpha*r'_1+\sum_j H_j*\mathsf s_j^{(k)} .
\]
Substituting $r'_1=-2C_{d_k}M'_1$ from the table in Step~2 and
$\mathsf s^{(k)}$ from \eqref{eq:planesource} gives $f_{D_k}$ in
\eqref{eq:planeX}. The edge term in \eqref{eq:normal} is
$\sigma_k S_{d_k}$. Real analyticity in \eqref{eq:free-pressure},
\eqref{eq:local} and Lemma~\ref{lem:plane} extends these identities
to all real $b$. For the field derivative,
$\partial_z l=\kk\partial_z h$ and the same pairing gives
\[
 \partial_z p=\langle T,\partial_z h\rangle
               -\langle H,\partial_z l\rangle
 =\int T_{J_*}\left.\partial_z h_{J_*}\right|_l .
\]
Here $\partial_z l$ is bounded and $T$ is integrable. The only
explicit dependence on $z$ occurs in \eqref{eq:endtheta}, proving
\eqref{eq:planeP}.

Harmonicity and $\mathcal I_D(x,0)=0$ in \eqref{eq:limitAB} give
the continuation in \eqref{eq:planeX}. At $|y|=\pi c_j$ the
multipliers $C_{c_j}S_{d_j}$ and $C_{c_j}C_{d_j}S_\alpha/C_\alpha$
decay exponentially since $c_j+d_j=A_j<1$. So do
$C_{c_j}C_{d_j}/(C_{c_i}C_{d_i})$ for earlier interchanges, since
$A_i>A_j$. Each $H_j$ has integrable derivatives of all orders
by \eqref{eq:planeNL}, giving a smooth extension to the closed strip.
\end{proof}

For the periodic chain at roots of unity, the charges even under
spin reversal determine only the difference of the terminal
particle densities~\cite{IMPZ16,IQDB}. The inversion under the
assumption that the particles of one terminal species are the
holes of the other uses $\rho_++\rho_-=T$~\cite{IQDB}. We keep
the two fillings separate.

An admissible family in the easy plane consists of densities
integrable in each row with $0\le\rho_j\le T_j$,
$T=\eeone s_\alpha+\kk^{\mathsf T}H$ and $H_j=T_j-\rho_j$ on
ordinary rows. At termination $T_\pm=T_{J_*}$ and
$H_{J_*}=T_{J_*}-\rho_++\rho_-$. Sums over species in the mass,
energy and entropy include both terminal species separately.

\begin{proposition}\label{prop:planemass}
Let $\alpha=p_\alpha/s$ in lowest terms. With $n_0=0$, the lengths
satisfy, on ordinary rows,
\begin{equation}\label{eq:lengthrec}
 n_{i+1}+\epsilon_i n_{i-1}=(2-\delta_i)n_i .
\end{equation}
For any admissible family and every ordinary row $j$,
\begin{equation}\label{eq:prefix}
 1-2\sum_{i\le j}n_i\int\rho_i
   =n_{j+1}\int H_j-\epsilon_{j+1}n_j\int H_{j+1}.
\end{equation}
The total mass satisfies
\begin{equation}\label{eq:massplane}
 1-2\nu'=s\int(T_{J_*}-\rho_+-\rho_-),\qquad
 \nu'=\sum_j n_j\int\rho_j .
\end{equation}
In particular $\nu=\tfrac12+\partial_z p$ at equilibrium.
The reduced energy and Yang--Yang entropy satisfy
\begin{align}
 e'&=4\pi\sin t\sum_j\sigma_j\int K_{A_j}\rho_j
     =e_*-4\pi\sin t\,(s_\alpha*H_1)(0),\label{eq:planeenergy}\\
 S'_{\rm YY}&-be'+z(\nu'-1/2)\le p(b,z) .\label{eq:planevar}
\end{align}
Equality in \eqref{eq:planevar} holds precisely for the equilibrium
densities of Lemma~\ref{lem:plane}, up to null sets, and then
$e=-\partial_b p$.

At equilibrium the normal derivatives on each ordinary row obey
\begin{equation}\label{eq:row}
 2C_cX_D-X_u-X_{D+v}=2\sigma\rho_j .
\end{equation}
At termination put $T=T_{J_*}$, $H=H_{J_*}$ and
$W=T-\rho_+-\rho_-$. Then
\begin{equation}\label{eq:endrow}
 \sigma S_c+C_c X_s-X_u=\sigma(2T-H),\qquad
 \sigma S_c-C_c X_s+X_v=\sigma H .
\end{equation}
After division by $2\sigma$ the right sides are
\begin{equation}\label{eq:commonW}
 T-H/2=\rho_++W/2,\qquad H/2=\rho_-+W/2 .
\end{equation}
\end{proposition}

\begin{proof}
\emph{Step 1. Mass.}
The two possible orders after a subtraction give
$\tilde n_i=n_i-\epsilon_i n_{i-1}$ and
$n_{i+1}=(1-\delta_i)n_i+\tilde n_i$.
Eliminating $\tilde n_i$ gives \eqref{eq:lengthrec}.
With $\int H_0=1$, the integrated density equation reads
\[
 2\int\rho_i=\int H_{i-1}-(2-\delta_i)\int H_i
                  +\epsilon_{i+1}\int H_{i+1}
\]
on each ordinary row. Multiplication by $n_i$ and summation
through $j$ cancel the interior terms by \eqref{eq:lengthrec},
giving \eqref{eq:prefix}. At termination
$2\int T_{J_*}=\int H_{J_*-1}$. Equal remainders leave the
updated triple first, so $n_{J_*-1}=u-v$ and $\epsilon_{J_*}=1$,
also for immediate termination at $u=v=1$. Subtracting the
contributions $2u\int\rho_++2v\int\rho_-$ from the last partial
mass formula gives \eqref{eq:massplane} since $u+v=s$.
The equilibrium mass follows from \eqref{eq:planeP}.

\emph{Step 2. Energy and entropy.}
Put $g'_j=\sigma_j K_{A_j}$, retaining only $+$ at termination.
Then $(I-\kk)g'=\eeone s_\alpha$. In Fourier variables this follows
from $2C_cS_A=S_{A+c}+S_{A-c}$ within runs and
$C_{c-d}S_{c+d}-C_cS_c=C_dS_d$ at interchanges. The first row
has $A+c=1$, giving the source. Pairing with $H$ gives
\[
 \langle g',T-H\rangle=(s_\alpha*K_{1-\alpha})(0)
                           -(s_\alpha*H_1)(0).
\]
At termination $T-H=\rho_+-\rho_-$, and the signs are opposite
with equal remainders. Thus this pairing counts both terminal
species with their own signs, proving \eqref{eq:planeenergy}.

For ordinary rows use the tangent bound in \eqref{eq:bdent}.
By \eqref{eq:endtheta} the two terminal tangents sum to
\[
 T_{J_*}h_{J_*}-H_{J_*}l_{J_*}
             +\gamma(T_{J_*}-\rho_+-\rho_-).
\]
The last term, integrated, cancels $z(\nu'-1/2)$ by
\eqref{eq:massplane}. Moving $\kk$ to $H$ in the remaining sum
gives $(s_\alpha*h_1)(0)-4\pi b\sin t\,(s_\alpha*H_1)(0)$.
Equations~\eqref{eq:planeenergy} and \eqref{eq:planeP} now give
\eqref{eq:planevar}. Strict concavity fixes the fillings at equality.
Convolution makes the integrable densities bounded, so
Lemma~\ref{lem:plane} fixes the densities. Conversely the equilibrium
fillings attain equality. Differentiating \eqref{eq:planeP} by
\eqref{eq:planebounds} gives $e=-\partial_b p$.

\emph{Step 3. The jumps.}
Induction in \eqref{eq:planeX}, starting at $H_0=\delta_0$, gives
\[
 f_v=C_cR_j^\flat,\qquad
 f_u=C_A R_j^\flat-\frac{\sigma H_{j-1}}{C_c}.
\]
At an interchange one subtracts $\sigma H_j/(C_cC_d)$ from
$R_j^\flat$, takes $v,D$ in that order and reverses the sign.
On substituting in \eqref{eq:row}, the $S$ terms cancel and
the left side becomes
\[
 \sigma\left(-2H_j+\frac{H_{j-1}}{C_c}+
 \begin{cases}
 H_{j+1}/C_c,&d\ge c,\\
 C_{c-d}H_j/(C_cC_d)-H_{j+1}/C_d,&0<d<c .
 \end{cases}\right)
\]
This is $2\sigma(T_j-H_j)$ by \eqref{eq:planeNL}.
At termination the same substitution with $2C_cT=H_{J_*-1}$
gives \eqref{eq:endrow}. The definitions of $H,W$ yield
\eqref{eq:commonW}.
\end{proof}

The difference of the two expressions in \eqref{eq:commonW}
determines $\rho_+-\rho_-$. The terminal strings together form
a complete orbit, so differences of potentials along it cannot
detect the common term $W/2$. Equation~\eqref{eq:planeP} fixes
its integral. The dependence on rapidity requires the further
identities of Sections~\ref{sec:res} and~\ref{sec:endpoints}.
Here $W$ denotes a density, distinct from the column transfer
matrix in \eqref{eq:W}.

\begin{proposition}\label{prop:irrational}
Let $\alpha\in(0,1/2)$ be irrational. All rows are ordinary.
Equation~\eqref{eq:planeNL} has a unique solution with admissible
densities and
\begin{equation}\label{eq:irrclass}
 \sup_j(\|l_j-l_j^0\|_\infty+\|l_j-l_j^0\|_2)<\infty .
\end{equation}
Along any sequence of rational numbers tending to $\alpha$, the
finite solutions $l,T,H,\rho$ converge locally uniformly in each
row to this solution, with convergence also in $L^1$ for $T,H,\rho$.

For $z\le0$ no mass is lost in the limit,
\begin{equation}\label{eq:irrmass}
 \sum_j n_j\int\rho_j=\tfrac12+\partial_z p .
\end{equation}
The pressure formula in \eqref{eq:planeP}, the normal derivatives
\eqref{eq:planeX}, the jump identity \eqref{eq:row} and the
variational formulas \eqref{eq:planeenergy}--\eqref{eq:planevar}
hold with the same equality criterion and $e=-\partial_b p$ at
equilibrium. No Diophantine condition is required.
\end{proposition}

\begin{proof}
\emph{Step 1. Compactness.}
Along any rational approximation $\alpha_m\to\alpha$, the lengths
and signs on every fixed initial set of rows eventually agree with
those at $\alpha$. The kernel parameters there stay in compact
subintervals of $(0,\infty)$. The bounds \eqref{eq:planebounds}
and equicontinuity from convolution give a subsequence converging
locally uniformly in each row. Uniform bounds control the convolution
tails, and Fatou's lemma preserves the integral bounds, giving
\eqref{eq:planeNL} and \eqref{eq:irrclass}. Starting from
$H_0=\delta_0$, iterate the majorant in \eqref{eq:backsub}
through the preceding runs. Each $H_j,T_j$ is dominated by a
finite convolution of probability kernels. For fixed $j$ their
Fourier transforms converge pointwise to a function continuous
at zero. The majorants are therefore tight, giving convergence
also in $L^1$ for $H_j,T_j,\rho_j$.

\emph{Step 2. Uniqueness.}
For two nonlinear solutions put $Y=h-\widetilde h$.
Since $(l-\widetilde l)Y\ge Y^2$ pointwise, the sum on the
right of \eqref{eq:gap} through a run end $j_+$ is at most the
boundary contribution $\|Y_{j_+}\|_2\|Y_{j_++1}\|_2/2$.
This is uniformly bounded by \eqref{eq:irrclass}, so the squared
norms at the starts of runs are summable. Since $j_++1$ starts
the next run, the boundary contribution tends to zero. Hence $Y=0$.

For the linear equation at fixed fillings, \eqref{eq:prefix} at
each interchange gives, for any admissible family,
\begin{equation}\label{eq:switch}
 0\le\tilde n_{j_+}\int H_{j_+}+n_{j_+}\int H_{j_++1}
 =1-2\sum_{i\le j_+}n_i\int\rho_i\le1 .
\end{equation}
Let $\Delta H$ be the difference of two hole densities. Fix a row
$j$ and $\psi\in C_c^\infty$. Solve the adjoint equation
\[
 (q^{-1}-\kk_{[1,j_+]})Y=\eeq_j\psi
\]
on the first $j_+$ rows, keeping the diagonal term at $j_+$.
By \eqref{eq:gap} the quadratic form is at most
$\|Y_j\|_2\|\psi\|_2$ and controls the squared norms on the fixed
run containing $j$, uniformly in $j_+$. Beyond this run $\Sigma Y$
satisfies the homogeneous hole equation. Apply the positive
majorant of Lemma~\ref{lem:plane} to absolute inputs, starting
the elimination with $\mathsf P_{\rm elim}=\ddc_{c_{j_+},d_{j_+}}$.
The first subsequent run convolves with a fixed $L^2$ kernel,
giving an $L^\infty$ bound. Later runs use only probability
kernels. Thus $\|Y_{j_+}\|_\infty\le C_{j,\psi}$.
Each integrable density is bounded in each row by convolution.
Pairing on the first $j_+$ rows leaves only the boundary term,
\[
 |\langle\psi,\Delta H_j\rangle|
 \le \tfrac12 C_{j,\psi}\|\Delta H_{j_++1}\|_1\longrightarrow0
\]
by \eqref{eq:switch} and $n_{j_+}\to\infty$.
This proves linear uniqueness and hence convergence along the
full sequence of rational approximations.

\emph{Step 3. Conservation of mass.}
For $z<0$, \eqref{eq:endtheta}--\eqref{eq:planebounds} give
$n_j\int\rho_j\le C_{b,z}n_j\ee^{-|z|n_j}$, counting the terminal
lengths $u,v$ separately. The sums $D_j$ increase strictly, though
the recorded lengths $n_j$ need not. Each sum is recorded at most
once. For $R>1$ take an interchange after which both lengths exceed
$R$. All sufficiently close rational approximants agree up to this
step, so the remaining mass is at most $C_{b,z}\sum_{m\ge R}m\ee^{-|z|m}$.
The norm bound on the change per bond in
\eqref{eq:model} gives continuity of $p$ in the anisotropy.
By convexity in $b,z$ and analyticity in \eqref{eq:free-pressure},
two-sided difference quotients give continuity of
$\partial_z p,\partial_b p$ in the anisotropy.
Thus \eqref{eq:massplane} and \eqref{eq:planeP} imply \eqref{eq:irrmass}.

At $z=0$ the exponential bound is unavailable.
Put $\nu_j=n_j\int\rho_j$. Equation~\eqref{eq:switch} bounds
the partial sums of these nonnegative masses by $1/2$.
After a run end $j_+$ the next two length pairs are
$(\tilde n_{j_+},D_{j_+})$ and $(\tilde n_{j_+}+D_{j_+},D_{j_+})$
or its reverse. Thus $\tilde n_i/(n_i+\tilde n_i)\ge1/3$ for
both rows. Their reference fillings are at least $1/9$ by
\eqref{eq:plane0}, so \eqref{eq:planebounds} bounds the actual
fillings away from zero. Integration of \eqref{eq:backsub} gives
\[
 \int H_{i-1}\le 2\int T_i\le C_b\int\rho_i,
 \qquad i=j_++1,j_++2 .
\]
Since $n_{j_++1}=\tilde n_{j_+}$ and
$n_{j_++2}\ge D_{j_+}\ge n_{j_+}$, \eqref{eq:switch} yields
\[
 0\le 1-2\sum_{j\le j_+}\nu_j
 =\tilde n_{j_+}\int H_{j_+}+n_{j_+}\int H_{j_++1}
 \le C_b(\nu_{j_++1}+\nu_{j_++2})\longrightarrow0 .
\]
The limit follows by summability, independently of the run
lengths. This proves \eqref{eq:irrmass} at zero field by evenness
of $p$ in $z$.

\emph{Step 4. Pressure, normal derivatives and the variational principle.}
For fixed $D$, \eqref{eq:cond} and the strict contraction on a finite
block in Lemma~\ref{lem:product} persist for nearby angles on compact
subsets of the strip. Thus \eqref{eq:local} and continuity of the microscopic
expectations give the first identity in \eqref{eq:planeP},
\eqref{eq:planeX} and \eqref{eq:row} in the limit on each fixed row.
For an arbitrary trial family the energy boundary terms vanish by \eqref{eq:switch}
since the $K_{A_j}$ are uniformly bounded.
The remainder in the tangent bound \eqref{eq:bdent} at a run end is
\[
 -\langle H_{j_++1},s_{c_{j_++1}}*h_{j_+}\rangle
 -\langle H_{j_+},s_{c_{j_++1}}*h_{j_++1}\rangle .
\]
For $z<0$, \eqref{eq:plane0} and \eqref{eq:planebounds} imply
$h_i=|z|n_i+O_{b,z}(1)$ uniformly. By \eqref{eq:switch} the
remainder tends to $-|z|(1-2\nu')/2$, cancelling the field term.
At $z=0$, $h_{j_+}=O_b(1+\log(1+n_{j_+}))$ and $h_{j_++1}=O_b(1)$.
Division by the respective weights $n_{j_+}$ and $\tilde n_{j_+}$
in \eqref{eq:switch} gives zero in the limit.
This proves \eqref{eq:planeenergy} and \eqref{eq:planevar}.
Strict concavity and linear uniqueness give the same equality
criterion. Finally the second expression in \eqref{eq:planeenergy}
passes to the limit by convergence of $H_1$ in $L^1$, giving
$e=-\partial_b p$ by continuity of $\partial_b p$.
\end{proof}

\section{The distribution of the Bethe roots}\label{therm:8}
\subsection{Differences of logarithmic potentials and subdivision in the easy plane}\label{sec:segments}
Fix $M/L\to\nu\in(0,1/2]$. To recover the zeros of $Q$ from the
limits of the fused eigenvalues, let $\mu$ be a weak subsequential
limit of \eqref{eq:measure} on the compactification. Its mass $\nu$
includes any loss of degree at infinity. Put
\begin{equation}\label{eq:pot}
 \begin{aligned}
 V_L(w)&=\int\mathcal L(w,w')\,\dd\mu_L(w'),\\
 \mathcal L(w,w')&=\log\bigl|\varphi\bigl((w-w')/2\bigr)\bigr|-c_{\rm sub}(w').
 \end{aligned}
\end{equation}
For $\varphi=\sinh$ and $\sin$ take $c_{\rm sub}(w')$ equal to
$|\re w'|/2-\log 2$ and $|\im w'|/2-\log 2$, respectively.
The limiting kernels at the two ends are then $\mp\re w/2$ and
$\mp\im w/2$, respectively. On the plane take
$c_{\rm sub}(w')=\log((1+|w'|)/2)$ and $\mathcal L(w,\infty)=0$.

Up to an additive constant, $V_L=(rL)^{-1}\log|Q|$. Indeed, if
$Q=\ee^{-Mw/2}P(\ee^w)$ and the extreme powers in $P$ are $j,k$,
the $j$ roots at the negative end and $M-k$ at the positive end
supply the missing linear term. For the sine replace $w$ by
$-\ii w$. For open chains the identity
\[
 \varphi(w/2)^2-\varphi(w'/2)^2
 =\varphi\bigl((w-w')/2\bigr)\varphi\bigl((w+w')/2\bigr)
\]
accounts for both reflected roots, counted with multiplicity even
at a branch point. Each missing degree likewise contributes two lifts.

The kernel depends continuously on $w'$ in $W^{1,p}_{\rm loc}$,
$1\le p<2$, by continuity of translations of the logarithm and its
gradient in $L^p_{\rm loc}$ and the asymptotics at the ends.
A finite partition of unity in $w'$ therefore gives, away from infinity,
\begin{equation}\label{eq:lap}
 V_L\longrightarrow V=\int\mathcal L\,\dd\mu
 \quad\text{in }W^{1,p}_{\rm loc},\qquad \Delta_w V=2\pi\mu .
\end{equation}
The same holds under convergent translations. By the real structure
in Lemma~\ref{lem:Q}, $V(x+\ii y)=V(x-\ii y)$.

We use convergence in measure for the product of the conditional
law and area on compact sets. Isolated zeros and poles may be
omitted. An identically vanishing denominator counts as a failure,
whose probability is controlled by Proposition~\ref{prop:p}.
From any subsequence, diagonal extraction on a compact exhaustion
makes the measures of the failure sets summable for each length,
shift and positive rational tolerance. By Borel--Cantelli and Fubini
all comparisons then hold for almost every sample sequence at almost
every point. Along any weakly convergent subsequence of such a sequence,
\eqref{eq:lap} gives almost everywhere convergence after further
extraction. Uniqueness of $\mu$ then gives weak convergence in probability.

With $u_l=w_0/2+l\eta$ and $\varpi_l$ as in \eqref{eq:edge}, call
a segment $(i,j)$ \emph{strict} if both end values of
$H_l^{\rm edge}=\log|\varphi(u_l)|$ exceed every interior value.
We disregard ties of measure zero, allowing repetitions after a
full period. For $D=j-i>1$ and $\Delta\ge1$ the end heights
$y\pm Dt$ give the condition $|y|<t$. In the easy plane write the
end angles relative to $\pi$ as $y\pm\theta_{\rm off}\in[-\pi,\pi]$.
Subtracting $y$ preserves strictness, since the larger end distance
is $|y|+|\theta_{\rm off}|$ and each interior distance decreases by
at most $|y|$. By Lemma~\ref{lem:fus-arithmetic},
$|\theta_{\rm off}|=\pi d$ and the nearest interior offsets are
$\pm\pi(d+2c)$, possibly on the same edge. Translating back gives
precisely $|y|<\pi c$. Thus $u_i+u_j=x+\ii(\phi_D+y)$ lies in the
strip of \eqref{eq:limitAB}. We omit $x=0$ and, on the circle,
$x=\pi$.

For the three fused eigenvalues in \eqref{eq:pD} write
$A_{ij}=F_{ij}$, $B_{ij}=F_{i+1,j+1}$, $C_{ij}=F_{i+1,j}$.
Set $[U]_L=(rL)^{-1}\log|U|$ and
\[
 Z_{ij}=\frac{A_{ij}Q_{i+1}}{\varpi_iQ_j},\qquad
 W_{ij}=\frac{B_{ij}Q_j}{\varpi_jQ_{i+1}},\qquad
 Z_{ij}W_{ij}=\pp_{ij}=\pp_D .
\]
For periodic chains the derivation of the conserved charges retains
an end term of the fusion sum~\cite{IMPZ16,IQDB}. Here $Z_{ij}$
compares $A_{ij}/\varpi_i$ with its first term $Q_j/Q_{i+1}$
in \eqref{eq:finite}. The identity to be proved for every fixed
strict segment, almost everywhere in its strip, is
\begin{equation}\label{eq:diff}
 V(2u_j-\eta)-V(2u_i+\eta)=\mathcal I_D(x,y).
\end{equation}
At $D=1$ the arguments coincide and $\mathcal I_1=0$. At $D\ge2$
it suffices by \eqref{eq:limitAB} to show $[Z_{ij}]_L\to0$.

The limit $Z_{ij}W_{ij}\to1$ still allows either factor to grow
exponentially. Split $(i,j)$ at the interior maximum $k$ of
$H^{\rm edge}$ into two shorter strict segments. For
$Y_h=\varpi_h/(Q_hQ_{h+1})$, $S_{\rm L}=\sum_{i<h<k}Y_h$ and
$S_{\rm R}=\sum_{k<h<j}Y_h$ we have
\[
 (S_{\rm L}+Y_k)(Y_k+S_{\rm R})
 =Y_k(S_{\rm L}+Y_k+S_{\rm R})+S_{\rm L}S_{\rm R}.
\]
Put
\[
 \xi=\frac{C_{ik}C_{kj}}{B_{ik}A_{kj}},\qquad
 a_{\rm L}=\frac{C_{ik}A_{ij}}{A_{kj}\varpi_i},\qquad
 a_{\rm R}=\frac{C_{kj}B_{ij}}{B_{ik}\varpi_j}.
\]
Dividing the preceding identity by its left side and using
\eqref{eq:finite} gives the first of the following identities.
The others follow from the same sums, with
$1+a_{\rm L}/Z_{ij}=(S_{\rm L}+Y_k+S_{\rm R})/(Y_k+S_{\rm R})$
and its reflection.
\begin{equation}\label{eq:children}
\begin{aligned}
 \varpi_k C_{ij}&=B_{ik}A_{kj}(1-\xi), & a_{\rm L}a_{\rm R}&=\pp_{ij}\xi,\\
 1+a_{\rm L}&=\pp_{ik}(1-\xi), & 1+a_{\rm R}&=\pp_{kj}(1-\xi),\\
 Z_{ik}&=\frac{1+a_{\rm L}}{1+a_{\rm L}/Z_{ij}},&
 W_{kj}&=\frac{1+a_{\rm R}}{1+a_{\rm R}/W_{ij}} .
\end{aligned}
\end{equation}

\begin{lemma}\label{lem:xi}
For $0\le\Delta<1$ and each fixed strict segment of length $D\ge2$,
$|\xi|+|a_{\rm L}|+|a_{\rm R}|$ is exponentially small in $L$
with probability tending to one.
\end{lemma}
\begin{proof}
Eliminating $a_{\rm L},a_{\rm R}$ from \eqref{eq:children} gives
\[
 [\pp_{ik}(1-\xi)-1][\pp_{kj}(1-\xi)-1]=\pp_{ij}\xi .
\]
By Proposition~\ref{prop:p} the coefficients approach those of
$\xi(\xi-1)=0$ exponentially fast with probability tending to one.
Both roots are simple, so $\xi$ is exponentially close to $0$ or
$1$, with a common rate on compact parameter paths.

We determine the root at $b=z=0$. The conjugations in
\eqref{eq:local} preserve the normalized trace by \eqref{eq:adjoint}.
With $u_l=(\zeta-D\eta)/2+l\eta$, \eqref{eq:K} and \eqref{eq:fus-K}
give
\[
 \mathsf K(\lambda)\mathbf e
 =\frac{G_D(\zeta-\lambda/2)}{G_D(\zeta)}
 L_m(u_1+\lambda/4)L_m(u_1-\lambda/4)^{-1}.
\]
Differentiate at zero and take the trace over both spaces divided by
$2D$. The $D-1$ two-dimensional blocks of $L_m(u_1)$ have determinant
$G_D(\zeta)$, and both extreme entries equal $\varphi(u_D)$.
Thus, with primes denoting $\zeta$ derivatives,
\[
 d_D=\frac{(\log\det L_m(u_1))'}{2D}-\frac{G_D'}{2G_D}.
\]
By \eqref{eq:split} and the normalization on the midline,
\[
 [A_{ij}]_L\longrightarrow
 (1-\beta_D)H_i^{\rm edge}+\beta_DH_j^{\rm edge},
 \qquad \beta_D=\frac{D-1}{2D}.
\]
For $B_{ij}$ interchange the ends. Inductively $C_{ij}$ is
exponentially smaller than both. Indeed $C_{ij}=0$ at length one,
and the two shorter bounds make $\xi$ exponentially small. For
$u=k-i$, $v=j-k$, the first identity in \eqref{eq:children} then
gives the limit of $[A_{ij}/C_{ij}]_L$ as
\[
 (1-\beta_D-\beta_u)(H_i^{\rm edge}-H_k^{\rm edge})
 +(\beta_D-\beta_v)(H_j^{\rm edge}-H_k^{\rm edge})>0 .
\]
Reflection gives the other inequality.

Join $(0,0)$ to $(b,z)$ by a path in $z\le0$, taking
$M/L\to1/2+\partial_z p$ and the matching field $z_L$ of
\eqref{eq:localclt} at each point. Again induct on length. If
either shorter segment has length one, $\xi=0$. Otherwise let
$\ell,n$ maximize $H^{\rm edge}$ in the interiors of $(i,k)$ and
$(k,j)$, respectively. By \eqref{eq:children},
\[
 C_{ik}=\frac{B_{i\ell}A_{\ell k}}{\varpi_\ell}(1-\xi_{ik}),\qquad
 C_{kj}=\frac{B_{kn}A_{nj}}{\varpi_n}(1-\xi_{kj}).
\]
Both parenthetical factors tend to one by induction. Substitution
in $\xi$ leaves only shorter segments and edge weights. Hence
\eqref{eq:limitAB} determines the limit of $[\xi]_L$ independently
of $V$. This limit is continuous along the path by \eqref{eq:local}.
The quadratic confines it to $(-\infty,-\gamma]\cup\{0\}$ for a
fixed $\gamma>0$. By the trace calculation it starts in the negative
interval and hence stays there. Equation~\eqref{eq:children} now
gives the bounds for $a_{\rm L},a_{\rm R}$.
\end{proof}

\begin{proposition}\label{prop:segments}
In the easy plane, for rational and irrational $\alpha$ alike,
\eqref{eq:diff} holds for every fixed strict segment almost everywhere
in its strip.
\end{proposition}
\begin{proof}
For $\alpha=p_\alpha/s$ start a full period at the edge closest to
$\pi$. By \eqref{eq:cycle},
\[
 Z_{0s}=1+\epsilon_Q C_{0s}/\varpi_0,\qquad
 W_{0s}=1+\epsilon_Q C_{0s}/\varpi_s .
\]
Both are exponentially close to one by Proposition~\ref{prop:p}.
By \eqref{eq:children}, Lemma~\ref{lem:xi} and $ZW=\pp$, this
property passes to both shorter segments at each split. Every strict
segment occurs up to period shifts, since neither of its ends can
be separated from the other by a split at an interior edge of lower
weight. This proves \eqref{eq:diff}.

For irrational $\alpha$, impose the estimates of Lemma~\ref{lem:xi}
and Proposition~\ref{prop:p} on the finite subdivision of a fixed
strict segment. Call a segment exceptional if
$|Z-1|+|W-1|>\ee^{-\sqrt L}$. Since $ZW=\pp$, at least one of
$|Z|,|W|$ exceeds $1/2$. In the first case \eqref{eq:children}
makes $Z$ exponentially close to one on the left segment, and
hence $W$ as well. This excludes exceptions throughout its
subdivision. The second case excludes them on the right. Thus all
exceptional segments are nested.

Fix $N$ and extend the block $0,\ldots,N+D$ in each direction to
the first edge closer to $\pi$ than every edge in the block. For
almost every starting angle, density of the rotation gives a finite
strict segment. Let $\chi_L(x,\theta)$ indicate a strict exceptional
segment of length $D$ starting at angle $\theta$. Since distinct
segments of equal length cannot be nested, the sum of
$\chi_L(x,\theta+2jt)$ over $0\le j<N$ is at most one on this event
and at most $N$ otherwise. Averaging over the angle and a compact
$x$-interval with normalized area gives $N\limsup_L\int\E_M\chi_L\le1$
by translation invariance and dominated convergence for the failure
probabilities. Letting $N\to\infty$ proves
$[Z_{ij}]_L\to0$ in measure on strict segments, which gives
\eqref{eq:diff} by the subsequence argument above.
\end{proof}

\subsection{The easy-axis regime and the XXX chain}\label{sec:axisroots}
For $\Delta\ge1$ there is no outermost segment to subdivide.
A failure of \eqref{eq:diff} at one length forces a lower bound on
the increments of $V$ at every sufficiently large length. Write
$V_x(u)=V(x+\ii u)$, $\mathcal H(x,u)=\log|\varphi((x+\ii u)/2)|$
and put
\[
 E_n(y)=\mathcal I_{n+1}(x,y)-V_x(nt+y)+V_x(nt-y),\qquad n\ge1 .
\]
This discrepancy is odd in $y$. For $0<y<t$ the interior maximum
of a segment of length $n+1$ is at $k=j-1$. Thus $C_{kj}=0$ and
\eqref{eq:children} gives $\xi=0$, $a_{\rm L}=\pp_{ik}-1$.
By \eqref{eq:limitAB}, $[Z_{ij}]_L\to E_n(y)$. For $n\ge2$,
$C_{ik}=F_{i+1,i+n}$ has length $n-1$ and offset $y$. Applying the
same limit to $C_{ik}$ and $A_{ij}$ gives
$[a_{\rm L}]_L\to-G_n(y)$, where
\begin{equation}\label{eq:gn}
 G_n(y)=\mathcal H(x,(n-1)t+y)-\mathcal H(x,(n-1)t-y)
           -\mathcal I_{n+1}(x,y)-\mathcal I_{n-1}(x,y)>0 .
\end{equation}
Indeed, Proposition~\ref{prop:p} on $(i,k)$ at offset $y-t$
gives $[\pp_{ik}-1]_L\le-\gamma/r$ with probability tending to one
for some $\gamma>0$.

\begin{lemma}\label{lem:propagate}
For $n\ge2$ and almost every $(x,y)$ with $0<y<t$,
\[
 E_{n-1}(t-y)\ne0\quad\Longrightarrow\quad E_n(y)\le-G_n(y),
\]
with equality if $E_{n-1}(t-y)<0$.
\end{lemma}
\begin{proof}
The offset of $(i,k)$ is $y-t$, so $[Z_{ik}]_L\to-E_{n-1}(t-y)$.
In \eqref{eq:children} the numerator $1+a_{\rm L}$ tends to one.
The denominator $1+a_{\rm L}/Z_{ij}$ tends to one for $E_n>-G_n$
and grows exponentially in modulus for $E_n<-G_n$. The respective
limits of $[Z_{ik}]_L$ are zero and a strictly negative number.
A nonzero limit excludes the first case, and a positive limit
excludes both.
\end{proof}

Suppose $E_{n_0}\ne0$ on a set of positive area. By oddness we
can take a bounded subset $\mathcal B$ of positive area on which
$\delta<y<t-\delta$ for some $\delta>0$. Put $y_{n_0}=y$ and
$y_{n+1}=t-y_n$. Lemma~\ref{lem:propagate} gives
$E_{n_0+1}(y_{n_0+1})<0$, so equality holds at every subsequent
step. Since reflection preserves null sets, almost everywhere on
$\mathcal B$ we have simultaneously for all $n\ge n_0+2$
\begin{equation}\label{eq:wrong}
 V_x(nt+y_n)-V_x(nt-y_n)=\mathcal I_{n+1}(x,y_n)+G_n(y_n).
\end{equation}
Extend \eqref{eq:axisK} to real indices, so that
$\partial_u\mathcal H(x,u)=\pi a_{u/t}(x)$ for $u>0$. On the right
of \eqref{eq:wrong}, $\mathcal I_{n+1}$ cancels by \eqref{eq:gn}.
Differentiating and using \eqref{eq:axisX} and $2Ca_{n-1}=a_n+a_{n-2}$
gives, with $H_0=a_0=\delta_0$ and $X_1=0$,
\begin{equation}\label{eq:wrongX}
 \partial_y(\mathcal I_{n+1}+G_n)
 =2\pi C_y a_{n-1}-\pi(C_y/C)(a_{n-2}-H_{n-2})
 =\pi(C_y/C)(a_n+H_{n-2}) .
\end{equation}
At half filling the $a_n$ term accounts for the leading growth.
The kernel of $C_y/C$ is $s(x+\ii y)+s(x-\ii y)$, periodized on
the circle. It is positive and has uniformly positive mass near zero
for $|y|\le t-\delta$. By Lemma~\ref{lem:lower} on a slightly larger
compact interval, the contribution of $H_{n-2}$ is at least $c/n$
on the circle and $c/n^2$ on the line.

The derivative of
$\tfrac12(\mathcal H(x,nt+y)-\mathcal H(x,nt-y))$ is $\pi C_y a_n$.
Replacing $C_y$ by $C_y/C$ costs $O(\ee^{-nt})$ on the circle and
$O(n^{-3})$ on the line by \eqref{eq:axisK}, since
$1-1/C=O(\kappa^2)$ as $\kappa\to0$. For bounded $x$, $\partial_u\mathcal H$
at large $u$ is respectively $1/2+O(\ee^{-u})$ and
$1/u+O(u^{-3})$. Put
\begin{equation}\label{eq:comparison}
 f_x(u)=V(x+\ii u)-\nu
 \begin{cases}u/2,&\Delta>1,\\ \log u,&\Delta=1,\end{cases}
 \qquad u>0 .
\end{equation}
Integrating \eqref{eq:wrongX} from zero to $y_n$ and using
$\nu\le1/2$, we obtain on $\mathcal B$ for large $n$
\begin{equation}\label{eq:lowerwrong}
 f_x(nt+y_n)-f_x(nt-y_n)\ge
 \begin{cases}c/n,&\Delta>1,\\ c/n^2,&\Delta=1.\end{cases}
\end{equation}
If $\Delta>1$, write
\[
 \log|2\sin((x+\ii u)/2)|=|u|/2+\log|1-\ee^{-|u|+\ii x}|.
\]
The first term has slope at most $1/2$, also for the limiting
kernels at the ends. Its net contribution to the increment of $f_x$
is therefore nonpositive. The remainder is integrable on the cylinder
and vanishes at the ends. The strips sampled at $nt\pm y_n$ have
bounded overlap, so the integrals of the absolute remainders over
$\mathcal B$ are summable, contradicting \eqref{eq:lowerwrong}.

On the plane $t=1$ and the lower bound $c/n^2$ is summable. We
weight each increment by $n$. Extend the alternation to $n=0$ and
put $b_n=n+y_n$, so that $n-y_n=b_{n-1}$.

\begin{lemma}\label{lem:logquad}
For the planar potential of any conjugation-invariant positive
measure of mass $\nu$ including infinity, and any bounded interval
$K\subset\R$, we have uniformly in $N\ge2$
\begin{equation}\label{eq:logquad}
 \int_K\!\int_0^1
 \left(\sum_{n=1}^N n[f_x(b_n)-f_x(b_{n-1})]\right)_+
                  \dd y\,\dd x\le C_K\nu .
\end{equation}
\end{lemma}
\begin{proof}
Per unit mass a conjugate pair $x'\pm\ii v$, $v\ge0$, contributes,
up to a constant,
$F(u)=\frac12\log|u-\zeta_0|+\frac12\log|u+\zeta_0|-\log u$ with
$\zeta_0=v+\ii|x-x'|$. Integrating $uF'(u)=\re(\zeta_0^2/(u^2-\zeta_0^2))$ gives
\begin{equation}\label{eq:logprim}
 RF(R)-\int_0^R F(u)\dd u
 =\tfrac12\re\left(\zeta_0\log\frac{R-\zeta_0}{R+\zeta_0}\right)
          -\tfrac\pi2\im\zeta_0\le0 .
\end{equation}
The ratio has modulus at most one and argument in $[-\pi,0]$,
starting at $-\pi$. Take real $\zeta_0$ by a limit. Infinity contributes
$F=-\log u$ and gives $-R$.

By summation by parts the discrete expression before taking the
positive part is $NF(b_N)-\sum_{n=0}^{N-1}F(b_n)$ for this pair.
Subtracting the left side of \eqref{eq:logprim} at $R=b_N$ leaves
\begin{equation}\label{eq:quaddiff}
 \sum_{n=0}^{N-1}\left(\int_n^{n+1}F(u)\dd u-F(b_n)\right)
      +\int_N^{b_N}(F(u)-F(b_N))\dd u .
\end{equation}
Since \eqref{eq:logprim} is nonpositive, it suffices to bound
this error. For a single logarithm $\log|u-\xi_0|$ pair consecutive intervals.
On $[2m,2m+2]$ the two sample points sum to $4m+2$, so the error
vanishes on affine functions. At distance $d\ge1$ from $\re\xi_0$
Taylor's formula bounds the error by
$C\sup\big|\partial_u^2\log|u-\xi_0|\big|\le C/d^2$, summable over the pairs.
On the remaining bounded number of intervals, any unpaired interval
and the last partial interval, use the bounded first derivative
at distance at least one from $\xi_0$. Closer in, use uniformity of
$b_n$ in its unit interval under $\dd y$ and
$\sup_{|v'|\le1}\int_{-4}^4|\log|u+\ii v'||\dd u<\infty$.
Thus the absolute integral of \eqref{eq:quaddiff} in $y$ is uniformly
bounded. Constants cancel before integration over the measure.
Convexity of the positive part and Tonelli's theorem give the claim.
\end{proof}

\begin{proposition}\label{prop:axisroots}
For $\Delta\ge1$, \eqref{eq:diff} holds almost everywhere for every
strict segment. Write $\mu^{(k)}$ for the restriction of $\mu$ to
height $kt$, initially away from the excluded real parts. Then for
$j\ge1$,
\begin{equation}\label{eq:axisjump}
 \mu^{(j-1)}-\mu^{(j+1)}
 =\tfrac12(2C X_{j+1}-X_j-X_{j+2})\,\dd x=\rho_j\,\dd x .
\end{equation}
These identities determine $\mu$ uniquely and give \eqref{eq:target}
of Theorem~\ref{thm:main}(1) in the sector $M/L\to\nu$.
\end{proposition}
\begin{proof}
For $\Delta=1$, \eqref{eq:lowerwrong} gives a lower bound $c/n$
for each sufficiently late weighted increment on $\mathcal B$.
The initial terms are integrable. Taking $K$ to contain the projection
of $\mathcal B$ on the real axis contradicts \eqref{eq:logquad}.
Together with the cylinder argument this proves $E_n=0$ almost
everywhere for all $n$.

Apply \eqref{eq:diff} twice.
For $y<0$ insert the intermediate value $V_x((j-1)t-y)$, and for
$y>0$ insert $V_x((j+1)t-y)$. At $j=1$ use $V_x(y)=V_x(-y)$ and $\mathcal I_1=0$.
For each $j\ge1$ this gives
\[
 V_x((j-1)t+y)-V_x((j+1)t+y)=
 \begin{cases}
 \mathcal I_j(x,y)-\mathcal I_{j+1}(x,t+y),&-t<y<0,\\
 -\mathcal I_{j+2}(x,y)-\mathcal I_{j+1}(x,t-y),&0<y<t .
 \end{cases}
\]
By \eqref{eq:lap} the distributional Laplacian is a measure, so only
the jump in the normal derivative contributes on the line. Both boundary
traces of $\partial_y\mathcal I_{j+1}$ equal $\pi C X_{j+1}$ by
\eqref{eq:axisX}, giving the first equality in \eqref{eq:axisjump}.
The second follows
from $2CT_j=H_{j-1}+H_{j+1}$ in \eqref{eq:axislin}, with
$H_0=a_0=\delta_0$ and $X_1=0$. For the periodic easy-axis chain
this is the string--charge relation~\cite{IMPZ16,IQDB}.
In the rapidity $x=2\lambda$ the logarithmic derivative for auxiliary
spin $j/2$ is $X_{j+1}/2$, and the sum of the shifts by $\pm\ii t$
acts by $2C$.

For $k\ge0$ telescoping \eqref{eq:axisjump} gives
\[
 \mu^{(k)}-\mu^{(k+2n)}=\sum_{h=0}^{n-1}\rho_{k+1+2h}\dd x .
\]
The positive measures at disjoint heights have summable masses,
so $\mu^{(k+2n)}\to0$ in total variation. Including the reflected
lines, $\rho_j$ occurs at $-(j-1)t,-(j-3)t,\ldots,(j-1)t$.
Their total mass is $\sum_j j\int\rho_j=\nu$ by
Propositions~\ref{prop:varaxis} and~\ref{prop:axisid}. Positivity
leaves no mass at the excluded real parts, at infinity or off these
lines. The uniqueness argument in Section~\ref{sec:segments} proves
\eqref{eq:target}.
\end{proof}

\subsection{Variation of the boundary parameter at a root of unity}\label{sec:res}
For $\alpha=p_\alpha/s$ a complete orbit cancels from \eqref{eq:diff}.
To determine the common term $W/2$ in \eqref{eq:commonW} we need
$Q'/Q$ at a single argument. For periodic chains, perturbations
of the anisotropy have been used to locate complete strings~\cite{FM01b,MLP}.
Here the perturbation displaces the argument after $s$ steps. At
resonance the coefficient of the resulting derivative vanishes, so
we also vary the boundary at the prescribed angle.

Fix $L$, the sector $N=M$ and the physical boundary parameters.
Let $\eta_0=\ii\pi p_\alpha/s$, $w=x+\ii(\pi+y)$, $|y|<\pi/s$,
$x\ne0$. Take $w_0=w$, put $D_{0s}=F_{0,s+1}$ and write
$\varpi=\varpi_0$. At $\eta_0$, $\varpi_s/\varpi=\mathfrak m$ by
\eqref{eq:edge} and \eqref{eq:multiplier}. Fix the parity of $L$
when necessary.

Set $\eta=\eta_0+\delta_\eta/(2s)$ and use a subscript $\delta_\eta$
for this variation. At a nonresonant boundary we complexify the real
analytic branches of Proposition~\ref{p:selection}\textup{(1)} from
imaginary $\delta_\eta$. Since
$2s\eta=2\pi\ii p_\alpha+\delta_\eta$,
\[
 Q_{\delta_\eta}(w+2s\eta)=\epsilon_Q Q_{\delta_\eta}(w+\delta_\eta),
 \qquad q_{\delta_\eta}(w)=Q_{\delta_\eta}(w-\eta).
\]
Put $P_Q=q_0'/q_0$ and $J_\varpi=\varpi'/\varpi$. Primes denote
$\partial_w$ at fixed angle and boundary, and $[\delta_\eta]$ denotes
$\partial_{\delta_\eta}|_0$ at fixed $w$ and boundary, including
all shifts in the arguments. Define
\begin{equation}\label{eq:M}
\begin{aligned}
 \mathbf M_{\delta_\eta}&=
 \frac{\mathbf D_{0s,\delta_\eta}(w-\delta_\eta)
       -\mathbf C_{0s,\delta_\eta}(w-\delta_\eta)}
 {\epsilon_Q\sqrt{\varpi_{\delta_\eta}(w)\varpi_{\delta_\eta}(w-\delta_\eta)}},
 \qquad \mathbf M_1'=[\delta_\eta]\mathbf M_{\delta_\eta},\\
 \lambda_\partial&=[\delta_\eta]\frac{\varpi_{s,\delta_\eta}(w-\delta_\eta)}
 {\varpi_{\delta_\eta}(w)}=O(1).
\end{aligned}
\end{equation}
Here $\varpi_{\delta_\eta}=\varpi_{0,\delta_\eta}$, the square root
starts at $\varpi$, and the site powers cancel in the last ratio.

\begin{lemma}\label{lem:identity}
We have $\mathbf M_0=(1+\mathfrak m)I$. Put
\begin{equation}\label{eq:N}
\begin{aligned}
 \mathbf p&=\frac{\mathbf A_{0s}\mathbf B_{0s}}{\varpi\varpi_s},
 \qquad
 \mathbf U=\frac{\mathbf B_{0s}\,\partial_w\mathbf A_{0s}}{\varpi\varpi_s},\\
 \mathbf N_*&=\mathbf p\left(\mathbf M_1'
     -\big((1+\mathfrak m)J_\varpi/2+\lambda_\partial\big)I
     -\epsilon_Q\,\partial_w\mathbf C_{0s}/\varpi\right)\\
 &\quad+\mathbf U(I+\epsilon_Q\mathbf C_{0s}/\varpi).
\end{aligned}
\end{equation}
In the orthonormal basis of Proposition~\ref{p:selection},
$\mathbf N_*$ is diagonal with eigenvalues
\begin{equation}\label{eq:NP}
 N_*=(1-\mathfrak m)\pp_s P_Q .
\end{equation}
In particular $\mathbf N_*=0$ at resonance.
\end{lemma}
\begin{proof}
First fix a nonresonant boundary and write $\delta=\delta_\eta$. Separating
the first or last summand in \eqref{eq:finite} gives
\begin{align*}
 A_{0s,\delta}(w)q_\delta(w+2\eta)
 &=\epsilon_Q\varpi_\delta(w)q_\delta(w+\delta)
    +C_{0s,\delta}(w)q_\delta(w),\\
 D_{0s,\delta}(w-\delta)q_\delta(w)
 &=\epsilon_Q\varpi_{s,\delta}(w-\delta)q_\delta(w-\delta)\\
 &\quad +A_{0s,\delta}(w-\delta)q_\delta(w+2\eta).
\end{align*}
At $\delta=0$ subtraction gives $D_{0s}-C_{0s}=
\epsilon_Q(\varpi+\varpi_s)$ on each eigenline. Since $\mathbf M_0$
is scalar, the eigenvector derivatives cancel in the differentiated
eigenvalue equation. Thus $\mathbf M_1'$ is diagonal in this basis,
with eigenvalues $[\delta]M_\delta$.

Multiply the second identity by $A_{0s,\delta}(w)$ and eliminate
$q_\delta(w+2\eta)$ using the first. This avoids division by
$A_{0s}$, which may vanish identically. In both quotients
\[
 \frac{q_\delta(w\pm\delta)}{q_\delta(w)}
     =1\pm\delta P_Q+O(\delta^2),\qquad
 \sqrt{\frac{\varpi_\delta(w-\delta)}{\varpi_\delta(w)}}
     =1-\delta J_\varpi/2+O(\delta^2)
\]
the derivatives at fixed argument cancel. Using
$A_{0s,\delta}(w-\delta)-A_{0s,\delta}(w)=-\delta A_{0s}'+O(\delta^2)$
and the same expansion for $C_{0s}$ gives
\begin{multline*}
 A_{0s}\left([\delta]M_\delta-(1+\mathfrak m)J_\varpi/2-\lambda_\partial
             -\epsilon_Q C_{0s}'/\varpi\right)\\
 =(1-\mathfrak m)A_{0s}P_Q-A_{0s}'(1+\epsilon_Q C_{0s}/\varpi).
\end{multline*}
Multiplication by $B_{0s}/(\varpi\varpi_s)$ proves \eqref{eq:NP}.

At resonance fix $L,t_0$ and pass to the common limit of
Proposition~\ref{p:selection}\textup{(2)} as the boundary perturbation
vanishes. By continuity $\mathbf M_0$ remains scalar and $\mathbf M_1'$
diagonal. Off the limiting zeros of $q_0$ and the poles of the
coefficients, $\pp_s P_Q$ stays bounded while $1-\mathfrak m\to0$.
Thus by \eqref{eq:N} and \eqref{eq:NP}, $\mathbf N_*$ annihilates
the limiting basis and vanishes by meromorphic continuation.
\end{proof}

To evaluate $\mathbf M_1'$, order the auxiliary heights $0,s$
before $1,\ldots,s-1$ in the single-site matrix
\[
 \mathcal U(\delta_\eta)=
 \frac{L_s((w-\delta_\eta)/2)}
 {\sqrt{\varphi((w-\delta_\eta)/2)\varphi(w/2)}},\qquad
 \mathcal U(0)=
 \begin{pmatrix}
  \diag(\mathsf D_0,\mathsf D_s)&0\\
  \mathcal B_0&\mathcal Q_{\rm int}
 \end{pmatrix},
\]
where $\mathsf D_0=\diag((-1)^{p_\alpha},1)$ and
$\mathsf D_s=(-1)^{p_\alpha}\mathsf D_0$. By \eqref{eq:L} the
interior block is similar to $L_{s-2}(w/2+\eta_0)/\varphi(w/2)$.
By Proposition~\ref{prop:p} at $D=s$, an ordered product
$\mathcal Q_{\rm int}^{[l]}$ of $l$ such blocks and its adjoint are
uniformly bounded in operator norm and exponentially small in mean
square. Write $\dot{\mathcal U}=[\delta_\eta]\mathcal U(\delta_\eta)$.
For $a=0,s$ and the bulk state $\omega=\omega_{b,z}$ of
\eqref{eq:cluster} define
\begin{equation}\label{eq:mu}
\begin{aligned}
 E_{a,1}&=\dot{\mathcal U}_{aa},&
 E_{a,l}&=\dot{\mathcal U}_{a,\rm int}
      \mathcal Q_{\rm int}^{[l-2]}(\mathcal B_0)_{{\rm int},a}
       \quad(l\ge2),\\
 O_{a,l}&=E_{a,l}\mathsf D_a^{\otimes l},&
 \mu_a(w;b,z)&=\sum_{l\ge1}\omega(O_{a,l}).
\end{aligned}
\end{equation}
For $l\ge2$ a path leaves $a$, stays in the interior for $l-2$
sites and returns at the differentiated step. Each return preserves
particle number. By \eqref{eq:cut} the series converges exponentially,
giving holomorphy in $w$ and real analyticity in $b$ as in
\eqref{eq:local}. Reflection gives the same mean on the reverse
pass, and spin reversal gives $\mu_s(w;b,z)=\mu_0(w;b,-z)$.

\begin{proposition}\label{prop:m1}
In the basis of Lemma~\ref{lem:identity}, for
$M/L\to1/2+\partial_z p(b,z)$ and $w=x+\ii(\pi+y)$ with $x\ne0$,
$|y|<\pi/s$, we have
\begin{equation}\label{eq:m1limit}
 \E_M\left|\frac{M_1'}{rL}-(\mathfrak m\mu_0+\mu_s)\right|\longrightarrow0 .
\end{equation}
For normalized sector density matrices $\rho,\rho'$ with different
boundaries, uniformly in $L$,
\begin{equation}\label{eq:sand}
 \|\rho^{1/2}\hat A\rho^{1/2}\|_1
 \le C\|(\rho')^{1/2}\hat A(\rho')^{1/2}\|_1 .
\end{equation}
Write
\[
 j_\varpi=\frac{\varphi'(w/2)}{2\varphi(w/2)}
          =\lim_{L\to\infty}\frac{J_\varpi}{rL},\qquad
 U_{\rm lim}=\lim_{L\to\infty}\frac{A_{0s}'}{rLA_{0s}},
\]
where the second limit is the boundary-independent limit in
\eqref{eq:split}. In the weighted trace norm on the left of
\eqref{eq:sand},
\begin{equation}\label{eq:Nav}
 \frac{\mathbf N_*}{rL}-(1-\mathfrak m)\mathcal P(w) I\longrightarrow0 .
\end{equation}
The endpoint means and $\mathcal P$ satisfy
\begin{equation}\label{eq:sum}
 \mu_0+\mu_s=j_\varpi-U_{\rm lim},
\end{equation}
\begin{equation}\label{eq:targetP}
 \mathcal P(w)=\tfrac12(U_{\rm lim}+\mu_s-\mu_0).
\end{equation}
\end{proposition}
\begin{proof}
The site powers in \eqref{eq:M} normalize each pass of
\eqref{eq:fuse} by $\mathcal U$. Both exits from the interior contain $\varphi(s\eta_0)=0$.
Thus a path leaving an endpoint can return only at the differentiated
step. Reaching the opposite endpoint would preclude closing the
trace even on a second pass, since the boundary matrices are diagonal.

For the periodic chain ($r=1$) the physical signs at the endpoints are
$(-1)^{p_\alpha(L-M)},(-1)^{p_\alpha M}$. Multiplication by $\ee^{\ii s\phi},1$
and division by $\epsilon_Q$ give $\mathfrak m,1$. For open ends ($r=2$) the signs square
to one. Put $u_j=w/2+j\eta_0$. At heights $0,s$,
respectively, \eqref{eq:fuse} gives the weights
\[
 \mathfrak m\,\frac{\varphi(2u_0+s\eta_0)}{\varphi(2u_0)}
     \frac{b_+(u_s)}{b_+(u_0)}=\mathfrak m,\qquad
 \mathfrak m\prod_{j=0}^{s-1}\frac{B(-u_j)}{B(u_j)}=1 .
\]
The two ratios in the first weight both equal $(-1)^{p_\alpha}$.
The second equality follows from \eqref{eq:multiplier}.

For a pass from $a$ back to $a$ the derivative acts at $a$ or on
the last step of the return. Right multiplication by $\mathsf D_a^{\otimes L}$
cancels the signs outside the return, giving the sum of translates
of $O_{a,l}$ in \eqref{eq:mu}.
For $\|\cdot\|_{2,0}$ use the unconditioned free state at $(b,z_L)$ of \eqref{eq:localclt}.
The bounds on $\mathcal Q_{\rm int}$ hold in both directions for entries and
adjoints. Truncating at
$R=C_0\log L$ thus costs $O(L^{-3})$ in both norms for large $C_0$.
By \eqref{eq:cluster} and \eqref{eq:covariance},
\[
 \left\|\sum_{l\le R,i}O_{a,l}^{(i)}-L\mu_a(w;b,z_L) I\right\|_{2,0}
   \le C\sqrt L(1+\log L)^C
\]
and likewise for the adjoint. Pairs within a sufficiently
large multiple of $R$ of one another or of the boundary use the
operator bound, and the remaining covariances are summable.
Replacing $L-l+1$ by $L$ in the mean costs $O(1)$.

For the error in conditional absolute mean, a pass staying in the interior has an uninterrupted segment
of length at least $(L-1)/2$ even after one differentiation.
Its exponential decay in either mean square norm absorbs every
polynomial cost in \eqref{eq:CS}, including the operator norm
of the other pass. This norm grows at most polynomially because
only a bounded number of changes between endpoints and the
interior can occur. The derivative of the normalized $\mathbf C_{0s}$
has the same bound, also for $s=2$.

An undifferentiated pass from an endpoint into the interior
has bounded mean square norms by summation over the final interior
length. A differentiated pass from the interior to an endpoint
uses the initial length instead. For a pass starting and ending
inside and visiting an endpoint, both lengths are summable by
\eqref{eq:cut}. These estimates hold also for adjoints. Such a
single pass costs $O(L^{1/4})$ by \eqref{eq:CS}. For two such passes
$X,Y$, conditioning by \eqref{eq:localclt} and Cauchy--Schwarz give
\[
 \E_M\bigl|\langle\psi\rvert XY\lvert\psi\rangle\bigr|
 \le C\sqrt L\,\|X^\dagger\|_{2,0}\|Y\|_{2,0}=O(\sqrt L).
\]
For the centred sum above the other pass, when present, is
bounded in operator norm. Equation~\eqref{eq:CS} costs a further
$L^{1/4}$, giving $O(L^{3/4}(1+\log L)^C)=o(L)$.
Boundary derivatives contribute $O(1)$. Each of the $r$ passes
gives the same bulk mean by reflection. Division by $rL$ and $z_L\to z$ prove \eqref{eq:m1limit}.

By \eqref{eq:cut}, $\rho\le C\rho'$ within the sector, whence
$\|\rho^{1/2}(\rho')^{-1/2}\|\le\sqrt C$. This proves \eqref{eq:sand}
without requiring a common eigenbasis across boundaries. At a fixed
boundary the weighted trace norm of a diagonal operator in the joint
eigenbasis is the Gibbs mean of its absolute eigenvalues.

The eigenvalue of $\mathbf U/(rL)$ is
$\pp_s A_{0s}'/(rLA_{0s})$, interpreted after cancellation.
With $\pp_s$ retained, \eqref{eq:split} and the accompanying bounds
give a uniform operator norm bound and convergence to $U_{\rm lim}I$
in the weighted trace norm. Proposition~\ref{prop:p} and Cauchy's
estimate give exponential smallness of $\mathbf C_{0s}/\varpi$ and
its derivative in conditional absolute mean, with bounded operator
norm. Using
$\mathbf C_{0s}'/\varpi=(\mathbf C_{0s}/\varpi)'+
J_\varpi\mathbf C_{0s}/\varpi$ in \eqref{eq:N}, we obtain from
\eqref{eq:m1limit} in the same norm
\[
 \frac{\mathbf N_*}{rL}
 -\left[\mathfrak m\mu_0+\mu_s-\frac{1+\mathfrak m}{2}j_\varpi
       +U_{\rm lim}\right]I\longrightarrow0 .
\]
For free ends $\mathfrak m=1$ and $\mathbf N_*=0$ by
\eqref{eq:multiplier} and \eqref{eq:NP}. The bulk quantities are
unchanged, so the bracket gives \eqref{eq:sum}. Substitution for
$j_\varpi$ reduces it to $(1-\mathfrak m)\mathcal P(w)$ with
$\mathcal P$ as in \eqref{eq:targetP}, proving \eqref{eq:Nav}.
\end{proof}

\begin{corollary}\label{cor:Qlimit}
Fix $w=x+\ii(\pi+y)$ with $x\ne0$ and $|y|<\pi/s$ such that
$Q(w-\eta_0)\ne0$ for every chain length $L$ and every eigenstate
in the sample space at that length. For both resonant and
nonresonant boundaries we have in probability
\begin{equation}\label{eq:Pconv}
 \frac{1}{rL}\frac{Q'(w-\eta_0)}{Q(w-\eta_0)}
 \longrightarrow\mathcal P(w).
\end{equation}
The derivative is with respect to rapidity at the prescribed angle
and boundary.
\end{corollary}
\begin{proof}
For open ends put $t_\ell=-2g_\ell/\varphi(\eta_0)$.
The coefficients of Section~\ref{sec:spectrum} then read
$A_\pm=\frac14\prod_{\ell=\pm}(1\pm t_\ell)$.
Invariance under $w\mapsto w+2\eta_0$
leaves only powers $0,\pm s$ of $\ee^w$ in the product. Comparing
extreme coefficients gives
\begin{equation}\label{eq:periodprod}
 \prod_{j=0}^{s-1}B(u_j)-\prod_{j=0}^{s-1}B(-u_j)
 =(-1)^{p_\alpha(s-1)}(A_+^s-A_-^s)(\ee^{sw}-\ee^{-sw}).
\end{equation}
Since $t_\ell$ is purely imaginary, $1\pm t_\ell\ne0$.
For $x\ne0$, nonresonance thus gives $\mathfrak m\ne1$.
For a twist the same implication follows from \eqref{eq:multiplier}.
Thus off resonance \eqref{eq:Pconv} follows from \eqref{eq:NP},
\eqref{eq:Nav} and $\pp_s\to1$.

At a resonant value $\lambda_0$, fix $w,\eta=\eta_0$ and vary only
$\lambda$, taking $\phi$ for a twist and $g_-$ at fixed $g_+$ for
open ends. We have $\partial_\lambda\mathfrak m(\lambda_0)\ne0$.
Indeed, for a twist $\partial_\lambda\mathfrak m=\ii s\mathfrak m$,
and for open ends use \eqref{eq:periodprod} and
\[
 \partial_{g_-}\log\frac{1+t_-}{1-t_-}
 =-\frac4{\varphi(\eta_0)(1-t_-^2)}.
\]
To differentiate at resonance we interpolate the matrices at fixed
length in a single norm. Put
\[
 E_L(\lambda)=\mathbf N_*(\lambda)/(rL)-(1-\mathfrak m(\lambda))\mathcal P I ,
 \qquad
 \|X\|_{\rho_0}=\|\rho_0^{1/2}X\rho_0^{1/2}\|_1 ,
\]
where $\rho_0$ is the normalized sector state at $\lambda_0$.
By Lemma~\ref{lem:identity}, $\mathbf N_*(\lambda_0)=0$ and
$\mathfrak m(\lambda_0)=1$, so $E_L(\lambda_0)=0$.
The factors with powers proportional to $L$ in \eqref{eq:edge} and
the site matrices in \eqref{eq:fuse} are independent of $\lambda$.
For fixed $s$ only bounded powers of $\ee^{-\ii\phi}$ or boundedly
many linear boundary factors and their inverses remain.
The first coefficient of the square root in \eqref{eq:M} is
rational by the expansion above. Thus, after multiplication by a
common denominator $\Delta_{\rm den}(\lambda)$ with $\Delta_{\rm den}(\lambda_0)\ne0$, $\Delta_{\rm den}E_L$ is
a matrix polynomial in $\ee^{-\ii\phi}$ or $g_-$. The denominator
and a degree bound $d$ are independent of $L$.

Choose $d+1$ nearby nonresonant physical values $\lambda_i$,
distinct in the polynomial variable. By \eqref{eq:Nav} and
\eqref{eq:sand}, $\|E_L(\lambda_i)\|_{\rho_0}\to0$ at every node.
By Lagrange interpolation in $\ee^{-\ii\phi}$ or $g_-$,
$\partial_\lambda(\Delta_{\rm den}E_L)(\lambda_0)$ is a linear
combination of the node values with coefficients independent of $L$.
Since $E_L(\lambda_0)=0$ and $\Delta_{\rm den}(\lambda_0)\ne0$,
$\|\partial_\lambda E_L(\lambda_0)\|_{\rho_0}\to0$.

At fixed $L$ specialize the angle at the perturbed boundary and
divide \eqref{eq:NP} by $\lambda-\lambda_0$ on each eigenline.
Along the common subsequence of Proposition~\ref{p:selection}, choose
polynomial representatives converging to nonzero polynomials.
Their logarithmic derivatives converge locally uniformly away from
the limiting zeros. Since $\mathbf N_*(\lambda_0)=0$, passing to
the limit on the converging vectors gives the meromorphic identity
\[
 \partial_\lambda E_L(\lambda_0)\lvert\psi\rangle
    =-\partial_\lambda\mathfrak m(\lambda_0)
       \left(\pp_s\frac{P_Q}{rL}-\mathcal P\right)\lvert\psi\rangle .
\]
In this limiting basis the weighted trace norm equals the conditional
mean of the absolute eigenvalues. Letting $L\to\infty$ and using
$\partial_\lambda\mathfrak m(\lambda_0)\ne0$ and $\pp_s\to1$ by
Proposition~\ref{prop:p} proves \eqref{eq:Pconv} for each parity.
\end{proof}

\subsection{Separating the two terminal string densities}\label{sec:endpoints}
Equation~\eqref{eq:sum} determines $\mu_0+\mu_s$. To evaluate
\eqref{eq:targetP} it remains to compute $\mu_0-\mu_s$, which is
odd in $z$ by spin reversal. For the periodic chain at $t=\pi/s$,
charges odd under spin reversal distinguish the two terminal densities
under the string hypothesis~\cite{DCDN17,MLP}. Let
$w=x_0+\ii(\pi+y)$, $|y|<\pi/s$, $x_0\ne0$,
$\widetilde w=w-\ii\pi$ and $W=T_{J_*}-\rho_+-\rho_-$ as in
\eqref{eq:commonW}.

At the fixed angle $\eta=\eta_0$, add a site
$E=\operatorname{span}\{\lvert0\rangle,\ldots,\lvert s-1\rangle\}$
to the column transfer matrix of \eqref{eq:W}. On $E$ we use the
highest-weight representation at a root of unity~\cite{P14}.
Varying the highest weight reproduces the returns in \eqref{eq:mu}
to first order.
In \eqref{eq:L} replace $m\eta$ by $\nu_*\eta=\epsilon/2$.
For an up spin the two weights become $\sinh(v+\epsilon/2-j\eta)$
and $\sinh(\epsilon/2+(1-j)\eta)$. Those for a down spin are
unchanged, and $\varphi(s\eta)=0$ blocks the step from $s-1$ to $s$.
Write $A_{\rm ex}(v)=\sinh(v+\epsilon/2)$, $B_{\rm ex}(v)=\sinh v$
and define
\[
 \mathcal R_l(v)=
 \left.L_{\nu_*}^{(1)}(v)\cdots L_{\nu_*}^{(l)}(v+(l-1)\eta)
 \right|_{V_l\otimes E}.
\]
The superscripts label auxiliary spins, and all factors act on $E$,
rightmost first.

For the column transfer matrix take $w=x_0+\ii\pi$ and add $E$ to
the $k$ pairs of \eqref{eq:W} with
$\xi_{2i-1}=\eta+\lambda_i/2=-\xi_{2i}$,
$\lambda_i=2\varphi(\eta)\mathsf b_i$. Put
$u_j=v_{\rm col}+(l+1-2j)\eta$, and let $\Pi_l$ project the
auxiliary spins onto $V_l$. Define
\[
 \begin{aligned}
 M_j(u_j)&=\left(\prod_{i=1}^{2k}
  L_1^{(i,j)}\bigl((\xi_i-u_j-\eta)/2\bigr)\right)
  L_{\nu_*}^{(j)}\bigl((w-u_j-\epsilon)/2\bigr),\\
 U_l(v_{\rm col};\epsilon,z)&=
 \tr_{V_l}\!\left(\left.\Pi_l\mathsf Z_z^{\otimes l}
 M_1(u_1)\cdots M_l(u_l)\right|_{V_l}\right).
 \end{aligned}
\]
The site index increases from left to right. Regrouping disjoint
factors leaves the extra factors in the order of $\mathcal R_l$.
Put
\[
 \delta_*F=\left.\partial_\epsilon
   \bigl(F(\epsilon,z)-F(\epsilon,-z)\bigr)\right|_{\epsilon=0},
 \qquad
 \partial_{[k]}=\left.\prod_{i=1}^k\partial_{\mathsf b_i}\right|_{\mathsf b=0}.
\]

\begin{lemma}\label{lem:extra}
\begin{enumerate}[label=\textup{(\arabic*)}]
\item
Let $V_{\rm int}=\operatorname{span}\{\lvert1\rangle,\ldots,\lvert s-1\rangle\}$
in $V_s$, and define $J\colon V_{\rm int}\to V_{s-2}$ by
$J\lvert j\rangle=\varphi(\eta)\lvert j-1\rangle/\varphi(j\eta)$.
Then $\mathcal R_s(v)$ preserves $V_{\rm int}\otimes E$ and
\[
 (J\otimes I)\mathcal R_s(v)\big|_{V_{\rm int}\otimes E}
 =B_{\rm ex}(v+(s-1)\eta)A_{\rm ex}(v)\,
    \mathcal R_{s-2}(v+\eta)(J\otimes I),
\]
with $\mathcal R_0=I$ for $s=2$. On the quotient, at height $n$ in
$E$, the weights of $\lvert0\rangle,\lvert s\rangle$ are respectively
\[
 (-1)^{p_\alpha n}\prod_{j=0}^{s-1}A_{\rm ex}(v+j\eta),\qquad
 (-1)^{p_\alpha n}\prod_{j=0}^{s-1}B_{\rm ex}(v+j\eta).
\]
\item
At zero displacements and $\epsilon=0$,
$U_1(0)/(\varphi(w/2)\prod_{\rm pair}G_2(0))$ has a simple dominant
eigenvalue $2\cosh(z/2)$ in total occupation $k$. Write
$\Lambda_{\rm imp}$ for its analytic continuation. All $U_l$ preserve
this eigenline. Using $U_l$ also for the eigenvalue there, set
$\mathcal T_1=\qtm_1$ and, for $D\ge2$,
\[
 \mathcal T_D(v_{\rm col};\epsilon,z)=
 \frac{U_{D-1}(v_{\rm col};\epsilon,z)}
 {\displaystyle\prod_{i=1}^{2k}Q_{D-2}^*(\xi_i-v_{\rm col})
       \prod_{j=1}^{D-1}\varphi\bigl((w-v_{\rm col}-(D-2j)\eta)/2\bigr)} .
\]
Then $\mathcal T_D(v_{\rm col};0,z)=\qtm_D(v_{\rm col})$ is even in $z$,
and for every $k\ge0$,
\begin{equation}\label{eq:oddtaylor}
 \partial_{[k]}\delta_*\log\mathcal T_2(0)
       =\left.\partial_b^k(\mu_0(w;b,z)-\mu_s(w;b,z))\right|_{b=0}.
\end{equation}
\end{enumerate}
\end{lemma}
\begin{proof}
Start with integer highest weights $m$ at generic $\eta$. For fixed
input heights the products in the Yang--Baxter identities cannot
reach the upper cutoff for large $m$. Their entries are Laurent
polynomials in $\ee^{m\eta}$, so equality at infinitely many values
gives equality at $\ee^{\epsilon/2}$. Only then specialize
$\eta=\eta_0$ and restrict to $E$. By \eqref{eq:fus-RLL}
this gives invariance of $V_l$ and, for $r_1-r_2=v+(l-1)\eta$,
\[
 \mathcal R_l(v)L_{\nu_*}(r_1)L_l(r_2)
 =L_l(r_2)L_{\nu_*}(r_1)\mathcal R_l(v).
\]
Here reversing the labels on symmetric tensors gives the order
in \eqref{eq:fus-RLL} without permuting operators on $E$.

For input $\lvert j\rangle\otimes\lvert i\rangle$ the all-up output has extra height $i+j$
and coefficient
\[
 \left(\prod_{b'=1}^j\frac{\varphi\bigl((l-j+b')\eta\bigr)}{\varphi(b'\eta)}\right)
 \prod_{b'=1}^j\varphi\bigl((i+b')\eta\bigr)\,
 \prod_{a'=0}^{l-j-1}A_{\rm ex}(v+(a'-i)\eta).
\]
The first product is one for $j=0,l$ after cancellation. The formula
follows by splitting off the leftmost input spin and inducting on $l$ with
\[
 \varphi(m\eta)\sinh(u+n\eta)+\varphi(n\eta)\sinh(u-m\eta)
 =\varphi((m+n)\eta)\sinh u .
\]
Spin reversal at integer highest weight followed by continuation
gives the all-down formula. For $l=s$ and $0<j<s$ the first product
vanishes for both outputs, proving invariance of the interior.
The endpoints cannot mix since no two heights in $E$ differ by $s$.
At height $n$ in $E$ the shifts $\mp n\eta$ permute the $s$
diagonal factors with sign $(-1)^{p_\alpha n}$, giving both weights.

As in the proof of Lemma~\ref{lem:closure}, conjugation by $J$
on $V_{\rm int}$ takes $L_s(r_2)$ to $L_{s-2}(r_2+\eta)$. Put
$X=(J\otimes I)\mathcal R_s(v)|_{V_{\rm int}\otimes E}(J^{-1}\otimes I)$
and $Y=\mathcal R_{s-2}(v+\eta)$. For $r_1-r_2=v+(s-1)\eta$ we have
$r_1-(r_2+\eta)=(v+\eta)+(s-3)\eta$. Thus for $Z=X,Y$,
\[
 Z L_{\nu_*}(r_1)L_{s-2}(r_2+\eta)
 =L_{s-2}(r_2+\eta)L_{\nu_*}(r_1)Z .
\]
For generic $v$ the entries of
$L_{\nu_*}(r_1)L_{s-2}(r_2+\eta)$ generate $V_{s-2}\otimes E$ from
$\lvert 0\rangle\otimes\lvert 0\rangle$. Indeed the
entry taking $\lvert\downarrow\rangle$ to $\lvert\uparrow\rangle$
sends $\lvert j\rangle\otimes\lvert i\rangle$ to the
two possible successors $j+1$ and $i+1$ with coefficients
\[
 \varphi((j+1)\eta)\sinh(r_1+\epsilon/2-i\eta),\qquad
 \varphi((i+1)\eta)\sinh(r_2+(j+1)\eta).
\]
Under a common translation of $r_1,r_2$ these are independent when
both targets exist, since the arguments differ by
$v+(s-2-i-j)\eta+\epsilon/2\notin\ii\pi\Z$ generically.
Two suitable translations separate the successors. If only one
successor exists, its coefficient does not vanish identically.
Induction on $i+j$ proves cyclicity.

It therefore suffices to compare the images of $\lvert 0\rangle\otimes\lvert 0\rangle$,
which are multiples of this vector by conservation. For $X$ the
original input is $\lvert 1\rangle\otimes\lvert 0\rangle$. Select the output with only
the last spin down. This spin acts first and must have started
down since the extra height is zero. The coefficients for $X,Y$
are respectively
\[
 B_{\rm ex}(v+(s-1)\eta)\prod_{j=0}^{s-2}A_{\rm ex}(v+j\eta),\qquad
 \prod_{j=1}^{s-2}A_{\rm ex}(v+j\eta).
\]
Cancel the common factors at generic $v$ and extend by analyticity.
For $s=2$ the second product is empty.

For the second assertion, each temperature site contributes
$Q_{l-1}^*(\xi_i-v_{\rm col})$ by symmetric restriction.
At zero displacements and $\epsilon=0$ all blocks involving a
temperature quotient vanish as in the proof of \eqref{eq:cumulant}.
On the tensor product of scalar lines the normalized $U_1(0)$ has
diagonal entries
\[
 \ee^{-z/2}\frac{\varphi((w-2j\eta)/2)}{\varphi(w/2)}
 +\ee^{z/2}\frac{\varphi((w+2j\eta)/2)}{\varphi(w/2)} .
\]
Both ratios for $1\le j<s$ have modulus strictly less than one since
$|\cosh(x_0/2+\ii jt)|^2=\cosh^2(x_0/2)-\sin^2(jt)$. Hence
$2\cosh(z/2)$ is simple and strictly dominant, and its line has total
occupation $k$. For fixed $k$ the gap persists at small displacements.
Write $P_{\rm imp}$ for the analytic spectral projection.

The fundamental transfer matrices commute by the continued
Yang--Baxter relation and conservation of occupation. The fusion
recursion derived below expresses every $U_l$ through these matrices
and scalars at generic arguments. By continuation each $U_l$ preserves
the simple eigenline. At $\epsilon=0$ the return $1\to0$ vanishes,
so the positive heights span an invariant subspace of $E$. On the
height-zero quotient the factors $\varphi((w-u_j)/2)I$ cancel
the second denominator in $\mathcal T_D$. The simple eigenline
projects nontrivially onto the original line at zero displacements
and hence nearby. This gives $\mathcal T_D(v_{\rm col};0,z)=
\qtm_D(v_{\rm col})$, even in $z$ by spin reversal.

Project $E$ onto height zero by $P_0$ to select returns to zero.
The spectral gap gives
\[
 \Tr\!\left[P_0
   \left(\frac{U_1(0)}{\varphi(w/2)\prod_{\rm pair}G_2(0)}\right)^L\right]
 =\Lambda_{\rm imp}^L\bigl(\Tr(P_0P_{\rm imp})+O(\ee^{-\gamma_0 L})\bigr).
\]
At zero displacements $\Tr(P_0P_{\rm imp})=1$ by the diagonal block
above. It stays nonzero nearby and contributes $O(L^{-1})$ to fixed
derivatives of the logarithm per site by Cauchy's estimate.
The ratio of $\Lambda_{\rm imp}$ to $\mathcal T_2(0)$ and the
change to the square root normalization of $\mathcal U$ are
independent of $z$ and cancel in $\delta_*$.

Trace over $E$ first with $v=(w-\epsilon)/2$. At $\epsilon=0$
the normalized weights on $E$ agree with $\mathcal U(0)\mathsf D_0$ of
Section~\ref{sec:res}, since $\varphi((s-j+1)\eta)=(-1)^{p_\alpha}\varphi((1-j)\eta)$.
At order zero the operator from height zero back to zero is $I$. Only the diagonal
at zero and the return from height one contribute at first order.
Before normalization the return has weight $\sinh(\epsilon/2)$,
compared with $(-1)^{p_\alpha}\varphi(s\eta_0+\delta_\eta/2)=\sinh(\delta_\eta/2)$
after multiplication by $\mathsf D_0$. Both derivatives equal $1/2$.
The diagonal weights at zero are $\varphi(w/2),\varphi((w-\epsilon)/2)$,
with $\delta_\eta$ replacing $\epsilon$ for the anisotropy variation.
Thus the linear coefficient is the sum of translates in \eqref{eq:mu}.
Each temperature derivative costs $O(L)$ at most, so the mean
square bound there permits truncation at $C_k\log L$.
The connected terms in \eqref{eq:cumulant} give the bulk
coefficients, and spin reversal takes $-z$ to endpoint $s$.
\end{proof}

\begin{proposition}\label{prop:odd}
For $w=x_0+\ii(\pi+y)$, $x_0\ne0$, $|y|<\pi/s$, the following hold.
\begin{enumerate}[label=\textup{(\arabic*)}]
\item For every real $z$,
\begin{equation}\label{eq:odd}
 \mu_0(w;b,z)-\mu_s(w;b,z)=
 \frac{s}{2}\int_{\R}W(x)
              \tanh\!\left(\frac{s(\widetilde w-x)}2\right)\dd x .
\end{equation}
In particular
\[
 W(x;0,z)=-\tanh(z/2)\,
 \frac{\sin(\pi/s)}{2\pi(\cosh x+\cos(\pi/s))}.
\]
\item Put $\mathcal H(w)=\log|\varphi(w/2)|$ and
\begin{equation}\label{eq:primitive}
 G(\widetilde w)=\frac12\int_{\R}W(u)
 \log\left|\frac{\cosh(s(\widetilde w-u)/2)}{\cosh(su/2)}\right|\dd u .
\end{equation}
On each side of $x_0=0$, up to an additive constant,
\begin{equation}\label{eq:abs}
 V(w\mp\eta_0)=
 \tfrac12(\mathcal H(w)\pm\mathcal I_s(x_0,y))-G(\widetilde w)
 +\text{constant}.
\end{equation}
\end{enumerate}
\end{proposition}
\begin{proof}
First let $w=x_0+\ii\pi$. In the product of fundamental and fused
transfer matrices contract the first two spins in $V_1\otimes V_{D-1}$
with the antisymmetric form. Its kernel is $V_D$, and its image
is $V_{D-2}$ by dimension. At the extra site the first two factors
have arguments $v,v+\eta$. Applying the antisymmetric form to the
image of $\lvert\downarrow\uparrow\rangle$ at height $j$ gives the
quotient scalar $B_{\rm ex}(v)A_{\rm ex}(v+\eta)$, independent of $j$.
For $D\ge2$ put $r_{\rm sp}=w-v_{\rm col}$,
$2v=r_{\rm sp}-(D-1)\eta-\epsilon$. The extra denominators cancel
on $V_D$. On the quotient $A_{\rm ex}(v+\eta)$ cancels the second
factor and $B_{\rm ex}(v)$ leaves a ratio in the first. The other
$D-2$ spins give $\mathcal T_{D-1}(v_{\rm col}-2\eta)$. Since
$\det\mathsf Z_z=1$, the temperature sites contribute the factors
of \eqref{eq:threeterm}. Suppressing $\epsilon,z$, we obtain
\begin{multline*}
 \mathcal T_D(v_{\rm col}-\eta)\mathcal T_2(v_{\rm col}+(D-1)\eta)
 =\mathcal T_{D+1}(v_{\rm col})\qtm_1(v_{\rm col}+(D-2)\eta)\\
 +\frac{\varphi((r_{\rm sp}-(D-1)\eta-\epsilon)/2)}
       {\varphi((r_{\rm sp}-(D-1)\eta)/2)}
      \mathcal T_{D-1}(v_{\rm col}-2\eta)\qtm_1(v_{\rm col}+D\eta).
\end{multline*}
This recursion holds at matrix level. It expresses each fused
matrix through the commuting fundamental matrices at generic
arguments, and the identity extends by continuation.

For $\mathcal T_{s+1}$ put $2v=r_{\rm sp}-(s-1)\eta-\epsilon$ and
\[
 F(r_{\rm sp})=\prod_{j=0}^{s-1}
       \varphi\bigl((r_{\rm sp}+(2j+1-s)\eta)/2\bigr).
\]
In Lemma~\ref{lem:extra}(1) the $A_{\rm ex}$ product equals the
denominator $F(r_{\rm sp})$, while the $B_{\rm ex}$ product gives
$F(r_{\rm sp}-\epsilon)$. In the interior block $A_{\rm ex}(v)$
cancels the first factor and $B_{\rm ex}(v+(s-1)\eta)$ leaves
a ratio in the last. The signs from all sites multiply to
$\epsilon_*=(-1)^{p_\alpha k}$ since the total occupation is $k$.
With $\gamma=sz/2$ this gives
\begin{align*}
 \mathcal T_{s+1}(v_{\rm col})
 &=\frac{\varphi((r_{\rm sp}+(s-1)\eta-\epsilon)/2)}
         {\varphi((r_{\rm sp}+(s-1)\eta)/2)}
    \mathcal T_{s-1}(v_{\rm col})\\
 &\quad+\epsilon_*\left(\ee^{-\gamma}+
     \ee^\gamma\frac{F(r_{\rm sp}-\epsilon)}{F(r_{\rm sp})}\right)
        \qtm_1(v_{\rm col}+s\eta).
\end{align*}
In both recursions the ratios multiplying the shorter fused
eigenvalues start at one, with $\epsilon$ derivatives independent
of $z$. These derivatives multiply even functions of $z$ and
cancel under $\delta_*$. Only the second endpoint contributes
to the variation of the coefficient of $\qtm_1(v_{\rm col}+s\eta)$.
The result is $-2\epsilon_*\sinh\gamma\,\mathcal J(r_{\rm sp})$, where
\[
 \mathcal J(r_{\rm sp})=\frac{F'(r_{\rm sp})}{F(r_{\rm sp})}
             =\frac{s}{2}\coth\frac{s(r_{\rm sp}+(s-1)\eta)}2 .
\]
Indeed $\ee^{2\eta}$ has order $s$, so $F$ is proportional to
$\sinh(s(r_{\rm sp}+(s-1)\eta)/2)$.

Work modulo $\epsilon_{\rm nil}^2$ and put
$P_D=\qtm_D+\epsilon_{\rm nil}\,\delta_*\mathcal T_D$.
Since $\qtm_D$ is even in $z$, the product rule gives
\eqref{eq:threeterm} and hence \eqref{eq:plucker} for $P_D$,
with $P_1=\qtm_1$. Under translation by $2\pi\ii$ the extra sign at
$D=2$ cancels against the denominator, and periodicity propagates.
Set $D_{ij}=P_{j-i}(\zeta+(i+j-1)\eta)$. At generic $\zeta$ the
adjacent determinants have nonzero constant term and are invertible.
The period matrix argument of Lemma~\ref{lem:closure} thus applies.
Let $u_*,v_*$ be the terminal lengths, $u_*+v_*=s$. For segments
starting at the same edge the trace of the period matrix is fixed.
If the segment of length $s+v_*$ has midpoint $v_{\rm col}$, that
of length $s+1$ has midpoint $v_{\rm col}-(v_*-1)\eta$. Hence
\begin{multline*}
 P_{s+v_*}(v_{\rm col})=P_{s-v_*}(v_{\rm col})\\
 +2\epsilon_*\bigl(\cosh\gamma-\epsilon_{\rm nil}\sinh\gamma\,
      \mathcal J(r_{\rm sp})\bigr)P_{v_*}(v_{\rm col}+s\eta),
 \qquad r_{\rm sp}=w-v_{\rm col}+(v_*-1)\eta .
\end{multline*}
At $v_{\rm col}=x+\ii\phi_{u_*}$ the angle of $v_{\rm col}+s\eta$
is $\phi_{v_*}$ modulo $2\pi$. In the quotient for $\ee^{h_{J_*}}$
of Proposition~\ref{prop:planeP}, the sign $\epsilon_*$ is absorbed
in $\ee^{l}=\epsilon_*F_{u_*}(x)/F_{v_*}(x)$, $l=l_{J_*}$. At fixed
$l$ the quotient becomes
\[
 1+2\cosh(\gamma)\ee^l+\ee^{2l}
      -2\epsilon_{\rm nil}\sinh(\gamma)\ee^l\mathcal J(r_{\rm sp}).
\]
Choose $\phi_{u_*}=\pi-\sigma\pi/s-u_*t$. Then
\[
 \frac{s}{2}(r_{\rm sp}+(s-1)\eta)
 =\frac{s}{2}(x_0-x)+\ii\pi\big((s-1)p_\alpha+\sigma/2\big),
\]
so the half-period changes $\coth$ to $\tanh$.

To eliminate the shifts we need strip estimates for the reduced
functions at levels $D$ and $v$. At the terminal row the preceding
calculation has already eliminated $P_{s+v_*}$.
By \eqref{eq:angles} the arguments in the extra denominators
correspond to the interior edges, at angular distance at least
$\pi(d+2c)>\pi c$ from $\pi$ on the midline. The common factors
in \eqref{eq:red} were removed at matrix level. The extra factors have
matching exponential degrees at both ends, so their logarithmic
variations are bounded on the closed strips. This suffices for
\eqref{eq:shift}. Apply the elimination in Step~1 of the proof of
Proposition~\ref{prop:planeP} to the variations. For $0<d<c$ the
diagonal multiplier is again $C_{c-d}/(2C_cC_d)$. Only the last row
has an inhomogeneous term, the variation $B_*$ of $h_{J_*}$ at fixed $l$,
\begin{align*}
 \delta_* l&=\kk\delta_* h,\qquad
 \delta_* h=q\,\delta_*l+\eeq_{J_*}B_*,\\
 B_*(x)&=\frac{-2\sinh(\gamma)\ee^l}{1+2\cosh(\gamma)\ee^l+\ee^{2l}}
           \frac{s}{2}\tanh\frac{s(x_0-x)}2\\
 &=(1-\targ_+-\targ_-)\frac{s}{2}\tanh\frac{s(x_0-x)}2 .
\end{align*}
The function $B_*$ is bounded but need not decay. By
Lemma~\ref{lem:plane}, $T,H$ are integrable, so pairing with
the density equation in \eqref{eq:planeNL} gives absolutely
convergent integrals. Since $H=qT$, we obtain
\begin{align*}
 \delta_*\log\mathcal T_2(0)
 &=(s_\alpha*\delta_*h_1)(0)\\
 &=\langle T,\delta_*h\rangle-\langle H,\kk\delta_*h\rangle\\
 &=\int_{\R}T_{J_*}(x)B_*(x)\,\dd x
 =\frac{s}{2}\int_{\R}W(x)\tanh\frac{s(x_0-x)}{2}\,\dd x .
\end{align*}
Here $T_{J_*}(1-\targ_+-\targ_-)=W$ by \eqref{eq:endtheta}.
These identities hold modulo each $\mathsf b_i^2$. By
\eqref{eq:oddtaylor} all Taylor coefficients in $b$ agree at zero.
Real analyticity in $b$ and then holomorphy in $w$ on each side
of $x_0=0$ prove \eqref{eq:odd}.

On the midline write $\Delta_\mu(X)=\mu_0(X+\ii\pi;b,z)-
\mu_s(X+\ii\pi;b,z)$. Since $|W|\le T_{J_*}\in L^1$,
\eqref{eq:odd} and \eqref{eq:planeP} give
$\Delta_\mu(+\infty)=\tfrac{s}{2}\int W=-\partial_z p$.
At $b=0$ the state is a product and each longer return contains
a spin flip at the first site, of zero expectation. The one-site
return at zero has diagonal entries
$\pm\varphi'(w/2)/(4\varphi(w/2))$ in the order up, down. Spin
reversal thus gives $\Delta_\mu(X)=-\tfrac12\tanh(z/2)\tanh(X/2)$.
With $g(X)=\tfrac14\sech^2(X/2)$, differentiation of \eqref{eq:odd}
on the midline gives
\[
 s^2g(s\,\cdot)*W=-\tanh(z/2)g,\qquad
 \widehat g(\kappa)=\int_0^\infty\frac{u^{\ii\kappa}}{(1+u)^2}\,\dd u
 =\frac{\pi\kappa}{\sinh(\pi\kappa)}.
\]
Thus $\widehat W(\kappa)=-\tanh(z/2)\widehat g(\kappa)/(s\widehat g(\kappa/s))
=-\tanh(z/2)S_{1/s}$, including $\kappa=0$ by continuity. Inverting
by \eqref{therm:ka-fourier} gives the stated formula for $W(x;0,z)$.

The denominator in \eqref{eq:primitive} keeps the logarithm bounded
as $|u|\to\infty$. With $\partial=\partial_{x_0}-\ii\partial_y$,
\eqref{eq:odd} gives $\partial G=(\mu_0-\mu_s)/2$. Equations
\eqref{eq:split} and \eqref{eq:limitAB} give
$U_{\rm lim}=\partial(\mathcal H+\mathcal I_s)$, while
\eqref{eq:lap} and \eqref{eq:Pconv} imply
$\partial V(w-\eta_0)=\mathcal P(w)$ almost everywhere along the
extracted subsequence. By \eqref{eq:targetP} this determines
$V(w-\eta_0)$ up to a constant on each side of $x_0=0$.
Equation~\eqref{eq:diff} for the full period then gives the other
sign in \eqref{eq:abs}.
\end{proof}

\subsection{Counting roots on horizontal lines in the easy plane}\label{sec:matching}
Let $0<\alpha=t/\pi\le1/2$ and write $\mu^{(\theta)}$ for the
restriction of $\mu$ to height $\theta$ modulo $2\pi$, omitting
$x=0$ for now. Across the edge at $\theta_{\rm e}$ compare
\[
 \mathcal D_{\rm pot}(x,\theta_{\rm e})
 =V(x+\ii(\theta_{\rm e}-t))-V(x+\ii(\theta_{\rm e}+t)).
\]
If edge $k$ is at $\theta_{\rm e}$, let $i_-,i_+$ index the first
edges closer to $\pi$ on either side, whenever they exist. Subtract
\eqref{eq:diff} for $(i_-,i_+)$ from the sum for $(i_-,k)$ and
$(k,i_+)$. This gives
\begin{equation}\label{eq:edgejump}
 \mathcal D_{\rm pot}
 =\mathcal I_{k-i_-}+\mathcal I_{i_+-k}-\mathcal I_{i_+-i_-}.
\end{equation}
For $D=j-i>1$ evaluate $\mathcal I_D$ at $x$ and
$\im(u_i+u_j)-\phi_D$ in the strip of \eqref{eq:limitAB}, and take
$\mathcal I_1=0$. This difference is harmonic until a comparison
changes.

\begin{proposition}\label{prop:matching}
In the easy plane, for $M/L\to\nu\in(0,1/2]$, the following hold.
\begin{enumerate}[label=\textup{(\arabic*)}]
\item For an ordinary row $U=(u,A,\sigma)$ of index $j$ with exit
edge $t_U$,
\begin{equation}\label{eq:jump}
\begin{aligned}
 \mu^{(t_U-t)}-\mu^{(t_U+t)}
 &=\frac{[\partial_y\mathcal D_{\rm pot}(x,t_U+y)]_{0^-}^{0^+}}
         {2\pi}\,\dd x\\
 &=\tfrac{\sigma}{2}(2C_c X_D-X_u-X_{D+v})\,\dd x=\rho_j\,\dd x .
\end{aligned}
\end{equation}
The entrance $-t_U$ has the opposite jump.
\item For $\alpha=p_\alpha/s$ and the terminal edge
$t_U=\pi(1-\sigma/s)$,
\begin{equation}\label{eq:terminal}
\begin{aligned}
 (\mu^{(t_U-t)},\mu^{(t_U+t)})
 &=\bigl((T_{J_*}-H_{J_*}/2,H_{J_*}/2)-\tfrac12(W,W)\bigr)\,\dd x\\
 &=(\rho_+,\rho_-)\,\dd x .
\end{aligned}
\end{equation}
\item For rational and irrational $\alpha$ these identities determine
$\mu$ uniquely and give \eqref{eq:target} of Theorem~\ref{thm:main}(1).
\end{enumerate}
\end{proposition}
\begin{proof}
For an ordinary row put $g_U=t_U+2vt\equiv\pi(1-\sigma(A-2c))$
and $\theta_{\rm e}=t_U+y$. By Lemma~\ref{lem:fus-arithmetic},
\[
\begin{array}{c|c|c|c}
 &\theta_{i_-}&\theta_{i_+}&(k-i_-,i_+-k)\\ \hline
 \sigma y<0&-t_U+y&g_U+y&(u,v)\\
 \sigma y>0&-g_U+y&g_U+y&(D,v).
\end{array}
\]
A tie between $\pm t_U$ changes a comparison only if no intervening
edge is closer to $\pi$. The tied edges then bound one of the arcs
of Lemma~\ref{lem:fus-arithmetic}. Across the tie the $v$ terms in
\eqref{eq:edgejump} cancel. The two $D$ terms are at offsets
$\pm\pi c$ and the other terms on their midlines. Taking the jump
in the normal derivative now gives \eqref{eq:jump} by
\eqref{eq:lap}, \eqref{eq:planeX} and \eqref{eq:row}. Conjugation
gives the opposite jump at the entrance.

For the terminal pair put $T=T_{J_*}$, $H=H_{J_*}$, $c=1/s$ and
$t_U=\pi(1-\sigma/s)$. When $\sigma y>0$ the edge at $t_U+y$ is
closest to $\pi$, so \eqref{eq:abs} gives both potentials. On the
other side start at $-t_U+y$, denoting evaluation there by a
superscript $(-)$. Applying \eqref{eq:diff} for lengths $u,v$ gives
the two potentials, up to constants,
\begin{align*}
 &\tfrac12(\mathcal H(x+\ii(-t_U+y))-\mathcal I_s^{(-)})
      +\mathcal I_u(x,y)-G^{(-)},\\
 &\tfrac12(\mathcal H(x+\ii(-t_U+y))+\mathcal I_s^{(-)})
      -\mathcal I_v(x,y)-G^{(-)} .
\end{align*}
First omit $-G$. With $K_c$ from \eqref{therm:ka-fourier},
$\partial_\theta\mathcal H(x+\ii\theta)|_{\theta=t_U}=\pi\sigma K_c(x)$,
and the traces of $\partial_y\mathcal I_s$ on both strip edges equal
$\pi C_c X_s$ by \eqref{eq:planeX}. The two jumps of the normal
derivative divided by $2\pi$ are therefore
\[
 \tfrac12(K_c+\sigma C_cX_s-\sigma X_u),\qquad
 \tfrac12(K_c-\sigma C_cX_s+\sigma X_v).
\]
By \eqref{eq:endrow} these are $T-H/2$ and $H/2$, giving
$(\rho_+,\rho_-)+(W/2,W/2)$ by \eqref{eq:commonW}.
For $-G$ the two sides use $\widetilde w=x+\ii(y\mp\sigma\pi/s)$.
Both give the same logarithmic singularity in \eqref{eq:primitive},
since
\[
 \left|\cosh\frac{s(\widetilde w-u)}2\right|
 =\left|\sinh\frac{s(x-u+\ii y)}2\right|.
\]
Each simple zero contributes $2\pi$ to the Laplacian of the log
modulus. Thus $-G$ contributes $-\pi W(x)\,\dd x$ at each vertex,
or $-W/2$ to each density, proving \eqref{eq:terminal}.

For a candidate height $\theta$ let
$\mu_{\rm str}^{(\theta)}=\sum_{\theta_{j,k}=\theta}\rho_j\dd x$,
with heights from \eqref{eq:vertices} modulo $2\pi$. At coincident heights count
every pair $(j,k)$ in this sum. Each string contributes equally
to the vertices on both sides of any of its interior edges.
Hence only the entrance and exit contribute to the difference
of the proposed measures. This gives exactly \eqref{eq:jump} and
its reflection at ordinary endpoints, and zero wherever the
comparison in \eqref{eq:edgejump} is unchanged.

For $\alpha=p_\alpha/s$ the grid $\pi\Z/s$ modulo $2\pi$ splits into
two orbits of length $s$ under translation by $2t$. On the orbit
containing $t_U-t$, start with $\rho_+\dd x,\rho_-\dd x$ at
$t_U-t,t_U+t$ by \eqref{eq:terminal}, and reflect to $-t_U\pm t$.
These are the proposed values because the terminal arcs are
complementary and no ordinary arc meets the edges $\pm t_U$.
On the orbit containing $\pi-t$, start with zero at both
$\pi-t,\pi+t$. Here \eqref{eq:abs} is harmonic near $y=0$ and
no arc meets the edge $\pi$. On each orbit apply \eqref{eq:jump}
and its reflection successively, with zero difference at unchanged
comparisons. Thus $\mu^{(\theta)}=\mu_{\rm str}^{(\theta)}$ on both orbits.

For irrational $\alpha$ the candidate heights can be dense.
Outside any neighbourhood of $\pi$, the first closer edge in
each direction occurs within a bounded number of steps, by density
of the rotation and compactness. Thus only finitely many comparisons
can change there. On each orbit $\mathcal O$ of candidate heights set
$\Delta_\theta=\mu^{(\theta)}-\mu_{\rm str}^{(\theta)}$, taking an empty
sum to be zero. The preceding differences give
$\Delta_{\theta_{\rm e}-t}=\Delta_{\theta_{\rm e}+t}$ except possibly at the
edge $\theta_{\rm e}=\pi$. The vertices of the orbit are distinct, so
\[
 \sum_{\theta\in\mathcal O}\|\Delta_\theta\|_{\rm TV}
 \le \nu+\sum_j n_j\int\rho_j=2\nu .
\]
On any infinite tail a nonzero common measure would make this
sum infinite. Thus $\Delta_\theta=0$ on both tails even if the
edge at $\pi$ separates them.
The line masses sum to $\nu$ by \eqref{eq:massplane} and
\eqref{eq:planeP} in the rational case and \eqref{eq:irrmass} in the
irrational case. Positivity leaves no mass at $x=0$, at infinity or
off the indicated lines. The argument of Section~\ref{sec:segments}
proves \eqref{eq:target} at fixed density.
\end{proof}

Weak convergence alone gives disjoint strings without a prescribed
rate. For $0<\delta<1$ retain finitely many types and compact intervals
away from reflection boundaries carrying physical root mass above
$\nu-\delta$. Partition these intervals, up to endpoints, into disjoint
open intervals $I$ of length below $\delta$. Take disjoint strips of
half-width below $\delta$ about the distinct retained heights.
For type $j$ request $\lfloor(1-\delta)L\int_I\rho_j^{\rm phys}\rfloor$
strings over $I$, with $\rho_j^{\rm phys}=\rho_j$ for periodic chains
and $2\rho_j$ on the positive half for open ends. Sum the requests at
each shared height. The factor $1-\delta$ and the open-set lower bound
in \eqref{eq:target} then ensure enough roots in every rectangle with
probability tending to one. Taking midpoints as centres gives deviation
at most $2\delta$. Exhaust the types and intervals as $\delta\downarrow0$ slowly
enough that both the failure probability and the rounding loss per site
vanish. The midpoint sums then give the limiting centre measures. Theorem~\ref{thm:strong} uses common contours to construct
a new assignment at the rate required in Theorem~\ref{thm:main}(2).

\section{Exponential accuracy of the string positions}\label{therm:13}
\subsection{Counting zeros on common contours}\label{sec:precision}

Translating the roots on one horizontal line by half a spacing
preserves the weak limit \eqref{eq:target} but may destroy the
pairing with roots on other lines. We translate all the heights of
a string to the real axis and count zeros at these heights inside
the same contour.

Fix finitely many rows, taking all of them at a rational easy-plane
angle. Fix a compact real interval $K$ avoiding $0$ and, on the
circle, $\pi$, and enlarge it slightly within the same set.
In the easy plane use the notation of \eqref{eq:angles} for row $j$,
with $u=n_j$, $v=\tilde n_j$ and $D=u+v$. For $\Delta\ge1$ put
$t_U=jt$, $u=j$, $v=1$ and $\sigma=1$. For $w=x+\ii y$ take
the spectral parameters in \eqref{eq:edge} to be
\[
 \zeta_i=(w-\ii t_U)/2+i\eta,\qquad Q_i=Q(2\zeta_i-\eta),
 \qquad i\in\Z .
\]
The weight $\varpi_i$ contains the factor $\varphi(\zeta_i)^{rL}$.
Edge $i$ joins vertices $i$ and $i+1$. The interior vertices
$1,\ldots,u$ of the arc $U=[0,u]$ are at the ideal string heights.
In particular the heights of $0,1,u,u+1$ relative to $w$ are
$-t_U-t,-t_U+t,t_U-t,t_U+t$, respectively, modulo any period.

The first and last terms in the sum for $F_{0,u+1}$ have ratio
\[
 \frac{Y_0}{Y_u}
 =\frac{\varpi_0}{\varpi_u}\frac{Q_u}{Q_1}\frac{Q_{u+1}}{Q_0}.
\]
This ratio may have poles at the very roots we wish to count.
To approximate it on the contour by a holomorphic function, put
$L_U=F_{0,u}$. The first term of $L_U/\varpi_0$ is $Q_u/Q_1$.
For an ordinary row extend $U$ by $v$ edges at each end to
$Z=[-v,u+v]$, with end heights $\pm g_U$, $g_U=t_U+2vt$. Set
\[
 \begin{gathered}
 L_Z=F_{-v,u+v},\qquad W_+=B_{u,u+v}=F_{u+1,u+v+1},
 \qquad W_-=A_{-v,0}=F_{-v,0},\\
 \Psi_U=\frac{L_U L_Z W_+}{\varpi_u\varpi_{u+v} W_-}.
 \end{gathered}
\]
The leading terms of the three additional sums will supply
$Q_{u+1}/Q_0$. For a terminal pair the complementary arc is $V=[u,s]$.
By \eqref{eq:multiplier} and \eqref{eq:cycle},
$Q_{i+s}=\epsilon_QQ_i$ and $\varpi_{i+s}=\mathfrak m\varpi_i$.
In this case set
\[
 L_V=F_{u,s},\qquad \Psi_U=\epsilon_Q L_U/L_V .
\]
Starting at edge $u$ gives $\Psi_U\Psi_V=1/\mathfrak m$.

On a rectangle where $\Psi_U$ is holomorphic and zero-free define
\begin{equation}\label{eq:position}
 p_U=\frac{\sigma}{2\pi\ii rL}\log\Psi_U .
\end{equation}
A real point $x$ is an \emph{available position} for $U$ if
$rL\re p_U(x)\in\Z+1/2$. A change of branch adds an integer to
$rL\re p_U(x)$. Equivalently, $\Psi_U(x)$ is negative real,
with any removable singularity filled in.
A position is \emph{occupied} if the assignment
uses it as the centre of a string of type $U$.

\begin{lemma}\label{lem:phase}
With probability tending to one, $\Psi_U$ is holomorphic and
zero-free in a rectangular neighbourhood of the enlarged interval,
and the following assertions hold.
\begin{enumerate}[label=\textup{(\arabic*)},leftmargin=*]
\item Available positions are separated by at least $c_2/L$.
Their counting measures divided by $rL$ converge in probability
to $T_j(x)\dd x$ on the interval.
\item Each available position in the enlarged interval is
exponentially close to a unique simple zero of $1+\Psi_U$.
These zeros exhaust those in a smaller rectangle about $K$.
\item In the smaller rectangle, at distance at least $\delta_L$
from all zeros of $1+\Psi_U$, for $0<\delta_L<L^{-2}$,
\begin{equation}\label{eq:separate}
 |1+\Psi_U|\ge c_3\delta_L\max(1,|\Psi_U|).
\end{equation}
\end{enumerate}
\end{lemma}

\begin{proof}
For real $w$, $L_U,L_Z$ or $L_U,L_V$ lie on their respective
midlines. When $v>1$ the factors $W_\pm$ have opposite offsets
$\pm\pi d$, where $d=A-c$, in a strip of half-width at least
$\pi A$ by the construction in Section~\ref{sec:plane}.
For $v=1$ they reduce to edge weights. Choose the rectangle with
closure inside all the required strips. By Proposition~\ref{prop:p}
each product $A_{ij}B_{ij}/(\varpi_i\varpi_j)$ is uniformly
exponentially close to one with probability tending to one.
Its factors are therefore zero-free. On the real interval,
$\overline{\varpi_{u-i}}/\varpi_i$ is independent of $i$ and has
modulus one by \eqref{eq:edge} and $\overline{B(v)}=B(-\bar v)$.
Reflection interchanges the two factors on each midline and
interchanges $W_+$ and $W_-$ up to factors of modulus one.
Since also $|\mathfrak m|=1$ on this interval, we obtain
$|\Psi_U|=1+O(\ee^{-c_0L})$ there.

Write $\mathfrak D F=(\pi rL)^{-1}\partial_y\log|F|\big|_{y=0}$.
Using \eqref{eq:limitAB} and the Fourier multipliers of Section~\ref{therm:5},
we obtain locally uniformly in probability
\begin{equation}\label{eq:psi}
 \lim\mathfrak D\Psi_U=
 \begin{cases}
 -2\sigma S_A+X_u+X_{D+v}-2C_dX_v & \text{ordinary, easy plane},\\
 -2\sigma S_c+X_u-X_v & \text{terminal},\\
 -2a_j+X_j+X_{j+2} & \Delta\ge1
 \end{cases}
 =-2\sigma T_j .
\end{equation}
Indeed, the two offsets of $W_\pm$ give $-2C_d X_v$ by
\eqref{eq:planeX}. In the first line, \eqref{eq:row} replaces
$X_u+X_{D+v}$ by $2C_cX_D-2\sigma\rho_j$, and
\eqref{eq:planeX} gives
\[
 C_cX_D-C_dX_v
 =\sigma(C_cS_d+C_dS_c-H_j)=\sigma(S_A-H_j).
\]
In the second line add the two identities in \eqref{eq:endrow}.
In the last line use \eqref{eq:axisX} and \eqref{eq:axislin} with
$2Ca_j=a_{j-1}+a_{j+1}$, $2CT_j=H_{j-1}+H_{j+1}$ and
$a_0=H_0=\delta_0$.

Since $\mathfrak D\Psi_U=-2\sigma\re p_U'$, we have
$\re p_U'\to T_j>0$ locally uniformly on the real interval.
Integration gives the assertion on counting measures.
By \eqref{eq:split}, after shrinking the rectangle we have
$\re p_U'\ge c_1>0$ and $|p_U'|\le C$ throughout. Apply
Lemma~\ref{lem:phase-zeros} with $P=p_U$, $n=rL$, $b_0=c_1$,
$M_0=C$ and $E=O(\ee^{-c_0L}/L)$, taking $R=\delta_L$ in
\eqref{eq:fus-away}.
\end{proof}

For an edge at height $\theta$, the limit of $(rL)^{-1}\log|Y_i|$
up to an additive constant common to all edges is represented by
\[
 \mathcal L_\theta(x)=
 \log\bigl|\varphi\bigl((x+\ii\theta)/2\bigr)\bigr|
 -V\bigl(x+\ii(\theta-t)\bigr)-V\bigl(x+\ii(\theta+t)\bigr).
\]
At $w=x+\ii y$ the edge heights are shifted by $y$.
We use the continuous representatives of differences of these
functions.

\begin{lemma}\label{lem:dominance}
For an ordinary row, the value of $\mathcal L$ at either end of
each of the four intervals
\[
 [0,u],\qquad [-v,0],\qquad [u,u+v],\qquad [-v,u+v]
\]
strictly exceeds every interior value, including when the end
values coincide. For a terminal pair the same assertion holds on
$[0,u]$ and $[u,s]$. For each fixed finite list the inequalities
hold with a common positive margin on a thin rectangular
neighbourhood of the real interval.
\end{lemma}

\begin{proof}
Adjacent differences of $\mathcal L$ involve, besides the explicit
logarithms, $-\mathscr D(x,\theta)-\mathscr D(x,\theta+2t)$ for
the difference starting at height $\theta$. They are continuous
and piecewise harmonic by \eqref{eq:diff}, \eqref{eq:edgejump}
and Proposition~\ref{prop:axisroots}. At height zero in the latter
calculation use $-\mathcal I_2$. At an irrational angle the
finitely many edges under consideration avoid $\pi$, so only
finitely many comparisons are needed locally. At a rational angle
use \eqref{eq:abs} at the edge closest to $\pi$.

First suppose there are no ties apart from periodic repetitions.
Split a strict segment $(i,j)$ at the interior edge $k$ maximizing
$H^{\rm edge}$, and repeat on either side. For this calculation
subscript $\mathcal L$ by the edge index and put
$V_i=V(2\zeta_i-\eta)$, so that
$H_i^{\rm edge}=V_i+V_{i+1}+\mathcal L_i$.
By \eqref{eq:limitAB} and \eqref{eq:diff},
$[A_{ij}]_L\to V_i+V_j+\mathcal L_i$ and
$[B_{ij}]_L\to V_{i+1}+V_{j+1}+\mathcal L_j$.
Hence \eqref{eq:children} gives $[C_{ij}]_L\to V_{i+1}+V_j+\mathcal L_k$.
If $e$ is the next maximum on the left, applying these formulas to
the two shorter segments cancels all the $V$-terms in
\[
 [a_{\rm L}]_L=[C_{ik}]_L+[A_{ij}]_L-[A_{kj}]_L-[\varpi_i]_L
 \longrightarrow \mathcal L_e-\mathcal L_k<0 .
\]
The strict bound follows from Lemma~\ref{lem:xi} in the easy plane
and from Proposition~\ref{prop:p} for $a_{\rm L}=\pp_{ik}-1$
when $\Delta\ge1$ and the right segment has length one.
The right-hand calculation is identical. The bounds are locally
uniform away from ties, hence pass from almost everywhere to the
continuous representatives.

To include the ends of a given finite interval in this comparison,
extend it on each side to the first edge with $H^{\rm edge}$ larger
than every value on the interval. Such edges exist by increasing
absolute height when $\Delta\ge1$ and by density of the rotation
at irrational angles. At a rational angle start a full period at the
closest edge to $\pi$. Proposition~\ref{prop:p} gives exponential
decay of $C_{0s}/\varpi_0$, which compares that edge with the first
interior maximum by periodicity of $V$. In the successive subdivisions
the first maximum in any subinterval precedes all its competitors.
Applying this to each end together with the intervening edges gives
the desired strict inequalities away from ties.

At a tie continuity gives only weak inequalities. We prove strictness
by induction on the length of an arc, starting with length one.
For a length $m+n$ in the easy plane, the interior edges closest to
$\pi$ occur after $m$ and $n$ steps by Lemma~\ref{lem:fus-arithmetic}
and \eqref{eq:vertices}. If $m>n$, the preceding replacement took
$u=m-n$ to $m=u+v$ and kept $v=n$. Writing the preceding pair
as $(u,A,\sigma),(v,c,-\sigma)$ gives the order
\[
 -g_U\ \xrightarrow{\ v\ }\ -t_U\ \xrightarrow{\ u\ }\ t_U
 \ \xrightarrow{\ v\ }\ g_U,\qquad
 t_U=\pi(1-\sigma A),\quad g_U=t_U+2vt .
\]
The outer and inner distances from $\pi$ are $\pi|A-2c|$ and
$\pi A$, respectively. Interchange $m,n$ if $m<n$. Equality of
these coprime lengths occurs only at $m=n=1$. For $\Delta\ge1$
the same order holds with $u=j$, $v=1$.
At length two put $u=0$, $v=1$, $t_U=0$, $g_U=2t$.
The inner edges then coincide, as do the outer ones for a full
period in the easy plane.

Consider the continuous function
\[
 B_{\rm sup}(x,y)=
 \min(\mathcal L_{g_U+y},\mathcal L_{-g_U+y})
 -\max(\mathcal L_{t_U+y},\mathcal L_{-t_U+y}).
\]
For small $y\ne0$ the preceding comparisons give $B_{\rm sup}>0$.
For distinct ends of $U$, summing \eqref{eq:diff} in the expression
for $\Psi_U$ gives
\[
 (rL)^{-1}\log|\Psi_U|\longrightarrow
 \mathcal L_{-t_U+y}-\mathcal L_{t_U+y}.
\]
Indeed, the terms besides the two end weights are
$\mathcal I_u+\mathcal I_{D+v}
 -\mathcal I_v(x,y-\sigma\pi d)-\mathcal I_v(x,y+\sigma\pi d)$
for an ordinary easy-plane row, $\mathcal I_u-\mathcal I_v$ for
a terminal row and $\mathcal I_j+\mathcal I_{j+2}$ for $\Delta\ge1$,
with unshifted arguments $(x,y)$ suppressed.
By \eqref{eq:psi} the differences for the inner and outer pairs have
normal derivatives of absolute values $2\pi T_U$ and $2\pi T_Z$
at the tie. For a coincident pair set the corresponding $T$ to
zero. The ordering within each pair is thus fixed on either side
of the line, where $B_{\rm sup}$ is harmonic.

Write $M_\theta$ for the limiting root density at height $\theta$.
The potential difference for the segment from $u$ to $u+v$
is harmonic by \eqref{eq:diff}, giving $M_{t_U+t}=M_{g_U-t}$.
By \eqref{eq:lap} and reflection, the normal derivative jump for
the difference of the two arithmetic means, divided by $2\pi$, is
\[
 M_{t_U-t}+M_{t_U+t}-M_{g_U-t}-M_{g_U+t}.
\]
To obtain $B_{\rm sup}$ we subtract half the absolute difference
for each pair. Each subtraction contributes $-2\pi T$ to the jump.
Consequently
\[
 \frac{[\partial_y B_{\rm sup}]}{2\pi}
 =(M_{t_U-t}-M_{t_U+t}-T_U)+(M_{g_U-t}-M_{g_U+t}-T_Z)\le0 .
\]
By \eqref{eq:axisjump}, \eqref{eq:jump} and \eqref{eq:terminal}
each density difference is a particle density, a difference of
terminal particle densities or zero, and is bounded above by the
corresponding total density. For a coincident pair it vanishes by
reflection. Thus $B_{\rm sup}$ is superharmonic across the line.
The minimum principle and positivity off the line give
$B_{\rm sup}(x,0)>0$.

For $v>1$ let $\theta$ be an intervening edge on the way from
$t_U$ to $g_U$. By Lemma~\ref{lem:fus-arithmetic} it is strictly
farther from $\pi$ than $t_U$. It cannot be an endpoint of a
recorded arc, since the path to its reflected partner would pass
through a closer edge, at $\pm t_U$ or, on a periodic orbit,
at $\pm g_U$. Proposition~\ref{prop:matching} therefore gives
$M_{\theta-t}=M_{\theta+t}=M_{t_U+t}$ throughout this interval.
The difference
$D_{{\rm sup},\theta}(x,y)=\mathcal L_{t_U+y}-\mathcal L_{\theta+y}$
is positive and harmonic on either side of the line, with
\[
 \frac{[\partial_y D_{{\rm sup},\theta}]}{2\pi}
 =M_{t_U+t}-M_{t_U-t}=-\rho_U\le0 .
\]
The minimum principle again gives strictness on the line.
Reflection treats the left interval. The induction hypothesis
on the middle arc, these two side comparisons and $B_{\rm sup}>0$
prove all four assertions. At length two only the last comparison
is needed. This also proves the inequalities for the terminal arcs.
Continuity and compactness give the common margin.
\end{proof}

\begin{theorem}\label{thm:strong}
Under the conditional Gibbs law of Theorem~\ref{thm:main}, with
$M/L\to\nu$, the following assertions hold.
\begin{enumerate}[label=\textup{(\arabic*)},leftmargin=*]
\item For every deterministic sequence $\mathsf h_L\to\infty$ with
$\mathsf h_L=o(L)$ one can choose disjoint strings of deviation
at most $\ee^{-\mathsf h_L}$ leaving $o(L)$ physical roots
unassigned in probability.
\item At a rational easy-plane angle the same choice can satisfy
the bound $\ee^{-cL}$ on each fixed compact interval avoiding $0$,
where $c>0$ depends on the interval and the parameters.
\item For each fixed type $j$, the counting measures of available
and occupied positions divided by $rL$ converge weakly in probability
on the whole space of physical centres to $T_j(x)\dd x$ and
$\rho_j(x)\dd x$, respectively. For open ends these measures
are restricted to the positive half and the densities per $L$
are doubled.
The two terminal types may share an available position.
\end{enumerate}
\end{theorem}

\begin{proof}
We first bound the number of available positions near the points
excluded in Lemma~\ref{lem:phase} and at infinity. The mass in
\eqref{eq:target} controls the occupied positions only. Fix one
type and put $n=rL$. By Lemma~\ref{lem:negative} we may take
$\Delta\ge0$. Near a finite excluded point $a$ use $\xi=x-a$,
with $a=0$ on the line and $a=0,\pi,2\pi$ when the circle is
represented by $(0,2\pi]$. At infinity use $\xi=1/x$ for
$\Delta=1$ and $\xi=\ee^{\mp x/2}$ as $x\to\pm\infty$ in the
easy plane.

Put $\chi=1$ at a finite point and $\chi=\xi$ at infinity.
Multiply each fusion determinant and edge weight in $\Psi_U$
and in the inversion products of Lemma~\ref{lem:phase} by
$\xi^k\chi^n$. For a common fixed $k$ the resulting functions are
holomorphic on a neighbourhood of $|\xi|\le R$ and bounded there
by $\ee^{Cn}$, uniformly in the eigenvector and $L$. Indeed,
multiplication by $\chi$ makes each of the $n$ local matrices
in \eqref{eq:fuse} holomorphic and bounded near zero by
\eqref{eq:L}, and $\xi^k$ clears the poles of the fixed boundary
factors. The multipliers cancel in the ratios. Write the resulting
quotient as $\Psi_U=P/H$ and set
\[
 f^*(\xi)=\overline{f(\bar\xi)},\qquad G=PH^*-P^*H .
\]
Every available position gives a zero of $G$ in this coordinate,
even at a common zero of $P$ and $H$.

Fix $0<\delta<R/12$ and a nondegenerate compact interval on
which $\delta/2\le|\xi|\le\delta$. On this interval the scaled
edge weights have modulus at least $\ee^{-Cn}$ for large $L$,
with $C$ independent of $\delta$. To see this, the site factors
$\chi\varphi((x+\ii\theta)/2)$ in \eqref{eq:edge} are nonzero at
$\xi=0$. At infinity this follows by taking the limit. At finite
points the edge heights are $\pm jt,\pm(j+2)t$ for $\Delta\ge1$.
In the easy plane they are $\pm t_U$ and, for ordinary rows,
$\pm g_U$, with $t_U=\pi(1-\sigma A)$ and
$g_U\equiv\pi(1-\sigma(A-2c))\pmod{2\pi}$, where $0<c\le A<1$.
The remaining factor has a positive minimum in modulus on the
chosen interval. This minimum affects only how large $L$ must be.
By Proposition~\ref{prop:p} the normalized inversion products
differ from one by at most $1/2$ there with probability tending to
one. The upper bound on either factor now gives a lower bound on
the other, hence $|PH|\ge\ee^{-C'n}$ throughout the interval.

By \eqref{eq:psi}, $\re p_U'\to T_j>0$ uniformly in probability
on this fixed interval. Thus with probability tending to one
$n\re p_U$ varies by at least one there. At some point $\xi_*$
we therefore have $\re\Psi_U=0$ and $|G(\xi_*)|=2|PH|$.
Since $|G|\le\ee^{C''n}$ on $|\xi|\le R$ and
$|\xi-\xi_*|\le 2\delta$ for $|\xi|\le\delta$, Jensen's formula
centred at $\xi_*$ with radii $3\delta$ and $R/2$ bounds the
number $N_U(\delta)$ of available positions in this chart with
$|\xi|\le\delta$ by
\[
 \frac{N_U(\delta)}{rL}
 \le \frac1{rL}+\frac{C'+C''}{\log(R/(6\delta))}.
\]
The first term allows for the point $\xi=0$ itself. Thus the
count is finite with probability tending to one, and we may set
the measure to zero on the exceptional event of an infinite count.
Taking $L\to\infty$ and then $\delta\downarrow0$ in these finitely many
charts proves tightness in probability for both counts, since
every occupied position is available. It remains to compute the
occupied densities on the intervals of Lemma~\ref{lem:phase} and
to prove the deviation bounds.

At a rational angle the count for a terminal arc requires the
multiplicity of a zero of $Q_i$ in $F_{i,i+s}$. For nonresonant
boundary parameters, \eqref{eq:wrons} excludes common zeros of
$Q_i,Q_{i+1}$ off $\re w=0$. Separating the first summand in
\eqref{eq:finite} gives
\begin{equation}\label{eq:divisible}
 F_{i,i+s}Q_{i+1}=(\epsilon_Q\varpi_i+F_{i+1,i+s})Q_i .
\end{equation}
Thus each zero of $Q_i$ off $\re w=0$ occurs in $F_{i,i+s}$ with
at least the same multiplicity. At resonance apply Rouch\'e's theorem
on small circles avoiding the limiting zeros in the fixed-$L$ limit
of Proposition~\ref{p:selection}. The inequality persists even if
$Q_i,Q_{i+1}$ acquire common zeros. The contours below exclude
$F_{i,i+s}\equiv0$ whenever we use this bound.

For each required vertex height $\theta$ translate the roots by
$-\ii\theta$. In a slightly larger rectangle take all the zeros of
the resulting $Q_i$ and of the functions $1+\Psi_U$, in total
$O(L)$ points with multiplicities by Lemma~\ref{lem:phase}.
Use disjoint strips about distinct heights modulo the period and,
for open ends, restrict to the positive half. Refine the subsequence
in Section~\ref{sec:segments} by taking summable failure probabilities
also for the uniform estimates of Lemma~\ref{lem:phase} on a
countable compact exhaustion. We work almost surely along this
subsequence.

For the fixed rows and enlarged interval take $L\to\infty$ first,
then let the truncation radius $r_0$ and the tolerance $\lambda$
for moving the sides of the counting rectangle tend to zero in that order.

To compare the $Y_i$ on moving contours, truncate the local
singularity $\log|w-w'|$ in \eqref{eq:pot} at $\log r_0$ from below,
leaving the harmonic part unchanged. At fixed $r_0$ the differences
converge uniformly by continuity of the truncated kernels.
Truncation takes a circular mean in $w$, so the limiting differences
are the circular means of continuous functions. Their uniform
error tends to zero with $r_0$. Put
\[
 b_L=\mathsf h_L+\log^2(L+1),\qquad
 \delta_L=\ee^{-2b_L},\qquad m_L=\sqrt{L/b_L}.
\]
Consider all discs of radii $\delta_L\le R\le r_0<\ee^{-2}$
containing more than $L/\log^2(1/R)+m_L$ points.
By the $5r$-covering lemma, the fivefold dilations of a disjoint
subfamily cover all these discs.
There are $O(L/m_L)=o(L)$ selected discs, and their total radius
is $O(r_0\log^2(1/r_0))$ by monotonicity of $R\log^2(1/R)$.

Enlarge the dilations by $2\delta_L$ and add a disc of radius
$\delta_L$ around each point. Merge coincident centres, keeping
multiplicities, and increase the radii by less than $\delta_L$ to
avoid tangencies and triple intersections. Mark the connected
components of the union meeting the dilations. The remaining
components have diameter $O(L\delta_L)$. No boundary point belongs
to a disc of the original family, and every such point is at
distance at least $\delta_L$ from all the zeros. Integrating the
number of points within distance $R$ bounds the cost of removing
the truncation in the normalized logarithms by
\[
 \frac{C}{L}\int_{\delta_L}^{r_0}
 \left(\frac{L}{\log^2(1/R)}+m_L\right)\frac{\dd R}{R}
 \le\frac C{\log(1/r_0)}+2C\sqrt{\frac{b_L}{L}} .
\]
Take $r_0$ small and then $L$ large to make the combined error
less than half the margin of Lemma~\ref{lem:dominance}. Each
comparison of an end edge $k$ with an interior edge $\ell$ now
gives $|Y_\ell/Y_k|=O(\ee^{-\gamma L})$ on the boundaries for
some $\gamma>0$.

In each component let $q_i$ and $N_U$ count the zeros of $Q_i$
and $1+\Psi_U$, respectively, with multiplicities. For an ordinary
row the four comparisons of Lemma~\ref{lem:dominance} allow us
to apply Lemma~\ref{lem:local-count}. Thus
$q_1=q_u=\min_{1\le i\le u}q_i$ and
\begin{equation}\label{eq:alloc}
 m_U:=q_u-q_{u+1}=q_1-q_0\ge0 .
\end{equation}
Writing $\simeq$ for equality up to a relative error
$O(\ee^{-\gamma L})$ on the boundary, the leading terms give
\[
 \frac{L_U}{\varpi_0}\simeq\frac{Q_u}{Q_1},\quad
 \frac{L_Z}{\varpi_{-v}}\simeq\frac{Q_{u+v}}{Q_{1-v}},\quad
 \frac{W_+}{\varpi_{u+v}}\simeq\frac{Q_{u+1}}{Q_{u+v}},\quad
 \frac{W_-}{\varpi_{-v}}\simeq\frac{Q_0}{Q_{1-v}} .
\]
The factors $Q_{u+v}$ and $Q_{1-v}$ cancel in $\Psi_U$, giving
$\Psi_U\simeq Y_0/Y_u$. Since $\ee^{-\gamma L}=o(\delta_L)$,
\eqref{eq:separate} gives the relative bound required in
Lemma~\ref{lem:local-count}, hence $m_U\le N_U$.

For a terminal pair, the minimum formula in the proof of
Lemma~\ref{lem:local-count}, applied separately to $[0,u]$ and $[u,s]$,
gives $m_U:=q_1=q_u$ and $m_V:=q_{u+1}=q_s=q_0$. Since
$L_V/\varpi_u\simeq\epsilon_QQ_0/Q_{u+1}$, again
$\Psi_U\simeq Y_0/Y_u$. In the sum over $[0,s-1]$ all other
terms are exponentially small relative to $Y_0$ or $Y_u$.
By \eqref{eq:separate} the quotient
$F_{0,s}/(\epsilon_QQ_0^2Y_u)$ has winding number $N_U$.
Its denominator has winding number $2q_0-q_u-q_{u+1}=q_0-q_u$.
The multiplicity bound from \eqref{eq:divisible} therefore gives
\begin{equation}\label{eq:winding}
 q_0\le\#\{F_{0,s}=0\}=N_U+q_0-q_u .
\end{equation}
Hence $m_U\le N_U$. Starting at $u$ gives $m_V\le N_V$, even
when the two types share an available position.

At each distinct translated vertex in the component number the
zeros, with multiplicity, from $1$ to their count, once for all
arcs. Write $a_U$ for the minimum count at the interior vertices
and $e_U$ for the common count at the two adjacent exterior
vertices of an ordinary arc. Put $e_U=0$ for a terminal arc.
For every $e_U<k\le a_U$ use copy $k$ at each interior vertex
of $U$ to form one string. This gives $a_U-e_U=m_U$ strings.

On each orbit, intersecting sets of interior vertices are nested.
Indeed, crossing arcs would each have an end edge strictly inside
the other, contrary to strict dominance. The terminal arcs are
outermost since their end edges are closest to $\pi$ on their
orbit. If $U$ lies strictly inside $V$, at least one adjacent
exterior vertex of $U$ lies inside $V$, whence $a_V\le e_U$.
Thus no copy is used twice. Pair the $m_U$ strings with distinct
zeros of $1+\Psi_U$ in the component and use the corresponding
available positions as centres.

To compute the occupied densities, move the real endpoints of
the interval by less than $\lambda$ and take horizontal sides at
heights between $\lambda$ and $2\lambda$ in absolute value.
For $r_0$ small enough the four sides can avoid all the discs.
Bound each count between the counts in fixed inner open and
outer closed rectangles. As $\lambda\downarrow0$, both bounds
after normalization tend to the same line mass by finiteness
and the absence of endpoint atoms, even when the heights are
dense. The differences in \eqref{eq:alloc} and the terminal
counts yield $\rho_j$ by \eqref{eq:axisjump}, \eqref{eq:jump}
and \eqref{eq:terminal}.

The marked components project onto $o(L)$ intervals of total
length $O(r_0\log^2(1/r_0))+o(1)$. By the spacing bound and
$m_U\le N_U$, discarding them costs at most
$O(Lr_0\log^2(1/r_0))+o(L)$ positions per row. Each remaining
component contains at most one phase zero per row, and the
deviation is bounded by
$O(L\delta_L)+O(\ee^{-c_0L})\le\ee^{-\mathsf h_L}$.
Let $r_0\downarrow0$ and exhaust the intervals and rows by a
deterministic diagonal choice. The mass identity \eqref{eq:target}
leaves $o(L)$ physical roots unassigned. The endpoint estimates
extend both local limits to bounded continuous test functions on
the whole space of physical centres. For the almost sure argument
one may take a further subsequence for a countable choice of
$\delta\downarrow0$. Since every subsequence
admits such an almost sure further subsequence, the conclusions
hold in probability.

For a rational angle discard also the components still containing
unassigned translated roots on a slightly larger interval. This
costs $o(L)$ positions since the table is finite and each unmarked
component uses at most one position per row. In a remaining
component the number of translated roots is bounded by
$\sum_j n_j$ times the largest repetition of a translate. Including
the phase zeros gives a bound $C_s$ depending only on the finite
table.

Shrink the small discs to generic radii in
$[\ee^{-c_*L},2\ee^{-c_*L}]$. Each new boundary lies inside its
old unmarked component, outside the enlarged dilations. The
truncation estimate down to $\delta_L$ therefore still applies.
Any zero within $\delta_L$ of a new boundary point belongs to
the old component since its old disc reaches that point.
The additional cost below $\delta_L$ is thus at most
\[
 C_s L^{-1}\log(\delta_L\ee^{c_*L})\le C_s c_* .
\]
Choose $(C_s+1)c_*<\gamma$. The remaining margin
$\gamma-C_s c_*>c_*$ gives an error $o(\ee^{-c_*L})$, so
\eqref{eq:separate} permits the same counts on the new components.
Additivity of $q_i$ and $m_U$ preserves the totals, and the
uniqueness of the position per row in each old component preserves
the occupied positions. The new diameters are $O_s(\ee^{-c_*L})$.
Decreasing the exponent absorbs the constant and the error in the
phase zeros. In the compact exhaustion use the margin of the first
enlarged interval containing the component.
\end{proof}

\subsection{Exponential accuracy for each type in an infinite table}\label{sec:collision}

For an infinite table the bound on the number of roots in a
component can grow with the number of rows retained. To isolate a
fixed type it suffices to show that for any two distinct types only
$o(L)$ pairs of available positions lie within $o(1/L)$ of each
other. A positive fraction of such pairs would force the ratio of
the total densities to approach one of finitely many rational values
on a set of positive measure. We distinguish the densities by their
singularities, using an extra site in the periodic chain to continue
them in the rapidity.

For $d\ge1$ let
$g_d(y)=\varphi((-y+d\eta)/2)\varphi((-y-d\eta)/2)$.
On $R\ge3$ ordinary sites take $\mathsf K(\lambda)$ from
\eqref{eq:K} with $D=2$, $\zeta=0$ and auxiliary spins $a_1,a_2$.
At an impurity site $V_{d-1}$ take
\begin{equation}\label{eq:defsite}
 B_d(y,\lambda)=
 \frac{L_{d-1}^{(a_1)}(v+\eta+\lambda/4)
       L_{d-1}^{(a_2)}(v-\lambda/4)}{g_d(y)},\qquad
 v=\frac{-y-d\eta}{2}.
\end{equation}
Here $L$ acts on the impurity and the indicated auxiliary spin,
in that order. Put
\[
 P_R^d(\lambda)=\tr_{a_1a_2}
 \bigl(B_d(y,\lambda)\mathsf K_R(\lambda)\cdots\mathsf K_1(\lambda)\bigr),
 \qquad J_R^d=2\varphi(\eta)\partial_\lambda P_R^d(0).
\]
Without the impurity the corresponding operator is
$J_R=R\Delta I-\bH_R^{\per,0}$ by \eqref{eq:pair}.

Evaluate the factors at $\lambda=0$, with dots denoting
$\lambda$ derivatives there. For the auxiliary singlet
$\lvert e\rangle=\lvert\uparrow\downarrow\rangle-
\lvert\downarrow\uparrow\rangle$ one has
$B_d\lvert e\rangle=\lvert e\rangle\otimes I$. Indeed, the
parallel components cancel and
\[
 \varphi(v+k\eta)\varphi(v+(d-k)\eta)
 -\varphi(k\eta)\varphi((d-k)\eta)=\varphi(v)\varphi(v+d\eta).
\]
Each $\mathsf K_i$ maps into the singlet line and fixes it by
the calculation of \eqref{eq:pair}. Hence
$\mathsf K_R\cdots\mathsf K_1=\mathsf K_1$ and $P_R^d(0)=I$.
Subtracting the derivative without the impurity gives
$J_R^d=J_R\otimes I+V_d(y)$, where
\[
 \frac{V_d(y)}{2\varphi(\eta)}
 =\tfrac12\langle e\rvert\mathsf K_1\dot B_d\lvert e\rangle
 +\tfrac12\langle e\rvert\mathsf K_1(B_d-I)
                \dot{\mathsf K}_R\lvert e\rangle .
\]
For a derivative at any earlier ordinary site the next factor
restores the singlet, which $B_d-I$ annihilates. Thus $V_d$
acts only on the impurity and sites $R,1$.

With $Q_R=N_R-R/2$ and
$D_d\lvert k\rangle=(k-(d-1)/2)\lvert k\rangle$, define the
ratio of partition functions
\begin{equation}\label{eq:defimp}
 Z_d(y,b,z)=\lim_{R\to\infty}
 \frac{\Tr\exp\bigl(bJ_R^d+z(Q_R+D_d)\bigr)}
      {\Tr\exp(bJ_R+zQ_R)} .
\end{equation}

\begin{lemma}\label{lem:imp}
The limit \eqref{eq:defimp} exists locally uniformly for $g_d(y)\ne0$.
It is holomorphic in $y$, real analytic in real $b$ and not
identically zero as a function of $y$. In configuration \textup{(i)}
of Proposition~\ref{prop:column}, with $k$ thermal pairs and no
other pairs,
\begin{equation}\label{eq:impseries}
 \frac{\qtm_d(y)}{g_d(y)^k}
 \equiv Z_d\left(y,\sum_{i=1}^k\mathsf b_i,z\right)
 \pmod{(\mathsf b_1^2,\ldots,\mathsf b_k^2)} .
\end{equation}
\end{lemma}

\begin{proof}
Since $Q_R+D_d$ is conserved, the finite ratio is the periodic
Gibbs expectation on the ordinary spins of
\[
 \Tr_{V_{d-1}}\bigl(\ee^{zD_d}\ee^{-bJ_R}\ee^{b(J_R+V_d)}\bigr).
\]
This identity also holds for non-self-adjoint $V_d$.
In the differential equation for the product of exponentials,
\eqref{eq:comm-tail} bounds the error in truncating
$\ee^{-uJ_R}V_d\ee^{uJ_R}$ at distance $l$ by $C^{l+1}/l!$
on bounded complex $u$ sets. Iteration of the integral equation
preserves the bound after increasing $C$. For real $b$ each
local expectation converges to its bulk value. Indeed, average
its translates, omit the bounded number of terms crossing the
cut and apply mean-square convergence in the free state and
\eqref{eq:cut}. The factorial bound gives uniform convergence on
compact subsets of $g_d\ne0$ and absorbs the exponential growth
in \eqref{eq:cluster} for complex $b$ near the real axis.

Let $y\to+\infty$, or $y\to+\ii\infty$ in the sine case.
On each $\lvert k\rangle$, \eqref{eq:defsite} tends to a product
of two identical diagonal matrices of determinant one, independent
of $\lambda$. In the hyperbolic case their entries are
$\exp(\mp(d-1-2k)\eta/2)$. This inserts a diagonal twist on one
bond. At each fixed Taylor order in $b$ about zero and for $R$
large, move the twist by diagonal conjugation to a bond unused by
the given monomial. The conjugation preserves the trace and commutes
with the field weight. The Taylor coefficients of the ratio are
therefore those of the constant $\chi_d(z)=\Tr\ee^{zD_d}$ in this
limit. The local estimates remain uniform, so analyticity gives
the limit $\chi_d(z)>0$ for every real $b$.

Finally compute the coefficients in the two orders of taking traces.
Modulo the indicated ideal,
\[
 \prod_{i=1}^k P_R^d(2\varphi(\eta)\mathsf b_i)
 =\exp\Bigl(\Bigl(\sum_{i=1}^k\mathsf b_i\Bigr)J_R^d\Bigr).
\]
As in Step~3 of the proof of Proposition~\ref{prop:column}, components
disjoint from the impurity cancel in the trace ratio, leaving at most
$k$ further bonds at order $k$. Taking the physical traces first gives
$W$ at each ordinary site by \eqref{eq:W}. At the impurity the arguments
$(\xi_\pm-y-(d-1)\eta)/2$, with $\xi_\pm=\pm(\eta+\lambda/2)$,
are precisely those in \eqref{eq:defsite}. The trace over $V_{d-1}$
with weight $\ee^{zD_d}$ thus inserts the fused column transfer matrix
divided by $g_d(y)^k$. After division by $\Tr W^R$, the spectral gap
in Step~2 of the same proof selects the dominant eigenline as
$R\to\infty$, giving \eqref{eq:impseries}.
\end{proof}

Put $Z_0=0$, suppress $b,z$ and define the antisymmetric coordinates
\[
 \mathfrak F_{ij}(\delta)=Z_{j-i}(\delta+(i+j)\eta)\qquad (i<j).
\]
The two factors of $g_{j-i}(\delta+(i+j)\eta)$ are
$\varphi(-\delta/2-i\eta)$ and $\varphi(-\delta/2-j\eta)$.
Thus every pairing in a Pl\"ucker relation has the same four
normalizing factors. By \eqref{eq:impseries} the relations of
Proposition~\ref{prop:columnfusion} hold for $\mathfrak F$ at
every Taylor order in $b$ and hence for all real $b$. In particular
\eqref{eq:threeterm} gives
\begin{equation}\label{eq:plimp}
 \mathfrak F_{-1,1}\mathfrak F_{0,d}
 =\mathfrak F_{-1,d}\mathfrak F_{0,1}
 +\mathfrak F_{1,d}\mathfrak F_{-1,0},\qquad d\ge2 .
\end{equation}
For $d=1$ direct differentiation of \eqref{eq:defsite} gives
\begin{equation}\label{eq:Zone}
 Z_1(y)=\exp(bf(y)),\qquad
 f(y)=\frac{\varphi(\eta)}2
 \left(\frac{\varphi'((y+\eta)/2)}{\varphi((y+\eta)/2)}
       -\frac{\varphi'((y-\eta)/2)}{\varphi((y-\eta)/2)}\right).
\end{equation}

For an ordinary row of an infinite table put $\xi=x+\ii\phi_u$,
$D=u+v$. When $\Delta\ge1$ take $u=j$, $v=1$, $\phi_u=0$ and
$\sigma_j=1$. We have
\begin{equation}\label{eq:Yimp}
 \ee^{l_j(x)}=
 \frac{Z_u(\xi)Z_{u+2v}(\xi)}
      {Z_v(\xi+D\eta)Z_v(\xi-D\eta)},\qquad
 -4\pi\ii\varphi(\eta)\sigma_jT_j(x)=\partial_b l_j(x).
\end{equation}
Indeed, the same endpoint factors cancel in the quotients for
$\ee^{l_j}$ in Sections~\ref{sec:axisid} and~\ref{sec:plane}.
In the easy plane use $\phi_{D+v}\equiv\phi_u$ and
$\phi_u\pm Dt\equiv\phi_v\mp\sigma\pi d$ modulo $2\pi$ with
$d=A-c$. Apply \eqref{eq:impseries} after cross multiplication
and continue in $b$. The second identity follows from
\eqref{eq:bounds} and \eqref{eq:planebounds}. At an irrational
angle take rational approximants with the given initial rows,
using local uniformity in \eqref{eq:defimp} and the convergence
in Proposition~\ref{prop:irrational}. Integrate the second identity
in $b$ before taking the limit and then differentiate by continuity
of the limiting densities.

\begin{lemma}\label{lem:different}
If $\Delta\ge1$ or the easy-plane angle $t/\pi$ is irrational,
the total densities of any two distinct types are not proportional
on any nonempty open interval.
\end{lemma}

\begin{proof}
For row $j$ put $d=u+2v$ and $\xi=d\eta+\delta$. The quotient in
\eqref{eq:Yimp} becomes
\[
 \frac{\mathfrak F_{v,D}\mathfrak F_{0,d}}
      {\mathfrak F_{D,d}\mathfrak F_{0,v}} .
\]
At $\delta=0$ only an index zero gives a vanishing endpoint factor
$\varphi(-\delta/2)$, by irrationality or the absence of an imaginary
period. For distinct nonzero indices $\mathfrak F_{ij}$ is
holomorphic there and is a nonzero germ by Lemma~\ref{lem:imp}.
It remains to exclude cancellation in the logarithmic derivative
of $\mathfrak F_{0,d}/\mathfrak F_{0,v}$.

Write $f_\pm=f(\delta\pm\eta)$. Equations~\eqref{eq:plimp}
and \eqref{eq:Zone} give
\[
 \mathfrak F_{0,d}=c_d^+\ee^{bf_+}+c_d^-\ee^{bf_-},\qquad
 c_d^+=\frac{\mathfrak F_{-1,d}}{\mathfrak F_{-1,1}},\qquad
 c_d^-=\frac{\mathfrak F_{1,d}}{\mathfrak F_{-1,1}} .
\]
For $d=1$ take $c_1^+=1$, $c_1^-=0$. For $d>1$ both coefficients
are nonzero meromorphic germs, and $f_\pm$ have opposite nonzero
residues.

Suppose first that $b\ne0$. Since $f_+-f_-$ has a simple pole,
$X=\exp(b(f_+-f_-))$ grows faster than every power of $1/|\delta|$
along a suitable ray. Thus $X$ is transcendental over the field of
meromorphic germs at $\delta=0$. Over this field we have
\[
 \partial_b\log\mathfrak F_{0,d}
 =\frac{(\partial_b c_d^++f_+c_d^+)X+\partial_b c_d^-+f_-c_d^-}
       {c_d^+X+c_d^-}.
\]
For $d>1$ this derivative can be meromorphic at $\delta=0$ only if
the pole in $X$ at $-c_d^-/c_d^+$ cancels, which requires
\begin{equation}\label{eq:stationary}
 \partial_b\log\mathfrak F_{-1,d}+f_+
 =\partial_b\log\mathfrak F_{1,d}+f_- .
\end{equation}

For $d>2$ continue this identity off the discrete set of endpoint
singularities. Isolated zeros cause at most poles in the logarithmic
derivatives. Near $\delta=-2\eta$ we have
\[
 \mathfrak F_{-1,d}(-2\eta+\epsilon)=\mathfrak F_{-2,d-1}(\epsilon),
 \qquad
 \mathfrak F_{1,d}(-2\eta+\epsilon)=\mathfrak F_{0,d-1}(\epsilon).
\]
Both indices of $\mathfrak F_{-2,d-1}$ are nonzero, so its
logarithmic derivative is meromorphic at $\epsilon=0$, as are
$f_\pm$ after the shift. Equation~\eqref{eq:stationary} would
therefore make $\partial_b\log\mathfrak F_{0,d-1}$ meromorphic
at zero. Iterating reduces to $d=2$, where \eqref{eq:stationary}
and \eqref{eq:Zone}, with $x=\delta+\eta$, give
\[
 \partial_b\log
 \frac{Z_3(x)Z_1(x)}{Z_1(x+2\eta)Z_1(x-2\eta)}=0 .
\]
Continuation to real $x$ contradicts the first row of
\eqref{eq:Yimp}, for which this derivative is
$-4\pi\ii\varphi(\eta)T_1(x)>0$.

Thus the pole in $X$ is genuine for every $d>1$. For $v>1$ the two
poles are distinct by the Pl\"ucker relation
\[
 c_d^+c_v^--c_v^+c_d^-=-\mathfrak F_{v,d}/\mathfrak F_{-1,1}\ne0 .
\]
For $v=1$ we have $\partial_b\log\mathfrak F_{0,1}=f_+$.
In either case $\partial_b\log(\mathfrak F_{0,d}/\mathfrak F_{0,v})$
is nonconstant in $X$ and hence is not meromorphic at $\delta=0$.

At $b=0$, $\mathfrak F_{ij}=\chi_{j-i}$ for $i<j$.
Differentiating \eqref{eq:plimp} and taking residues gives
\[
 \Res_{\delta=0}\partial_b\log\mathfrak F_{0,d}
 =\bigl(\Res_{\delta=0}f_+\bigr)
   \frac{\chi_{d+1}-\chi_{d-1}}{\chi_2\chi_d}.
\]
For $d=1$ use \eqref{eq:Zone} with $\chi_0=0$.
The ratio equals $1/d$ at $z=0$ and
$\tanh(|z|/2)\coth(d|z|/2)$ otherwise. Both expressions decrease
strictly with $d$, so the residues for $d=u+2v$ and $v$ cannot
cancel.

By \eqref{eq:Yimp}, $T_j$ is meromorphic away from
$\pm u\eta-\ii\phi_u$ and $\pm(u+2v)\eta-\ii\phi_u$ modulo periods.
At $b=0$ it is holomorphic there since the denominators are
nonzero constants. In the easy plane the next pair is $(u+v,v)$
or $(v,u+v)$, so $u+2v$ increases by $v$ or $u+v$. Since
$\phi_u\in\pi\Z$, coincidence of $(u+2v)\eta-\ii\phi_u$ with an
earlier endpoint would force $t/\pi$ to be rational. For
$\Delta\ge1$ the new endpoint is $(j+2)\eta$. At this point
$T_j$ has a nonmeromorphic singularity for $b\ne0$ and a pole of
nonzero residue for $b=0$. Analytic continuation excludes
proportionality to any earlier density.
\end{proof}

\begin{theorem}\label{thm:fixed}
Under the hypotheses of Theorem~\ref{thm:strong}, suppose that
$\Delta\ge1$ or that $t/\pi$ is irrational in the easy plane.
One can choose the same disjoint strings so that, simultaneously
for each fixed type $j$ and each fixed compact interval $K$
avoiding $0$ and, on the circle, $\pi$, the deviation of the
strings of type $j$ with centres in $K$ is at most
$\exp(-c_{j,K}L)$ for some $c_{j,K}>0$.
\end{theorem}

\begin{proof}
Fix $j$ and enlarge $K$ slightly within the allowed set.
For another fixed row $k$ order the pairs $(x,x')$ of available
positions on the enlarged interval with
$|x-x'|\le d_L=o(1/L)$. By Lemma~\ref{lem:phase} this
pairing is one-to-one and order preserving. Write $m,n$ for the
increments of the half-integers $rL\re p_j(x)$ and $rL\re p_k(x')$
between successive pairs. For fixed $B\ge1$ at most $CL/B$ gaps
have $m>B$, since the total increase on row $j$ is $O(L)$.
Otherwise $1\le n\le C'B$ by the derivative bounds. Between the
two successive positions of row $j$, the phase $rL\re p_k$ advances
by $n+O(Ld_L)$. The mean value theorem and \eqref{eq:psi}
give, uniformly for fixed $B$ at the first position,
\[
 \frac{T_j(x)}{T_k(x)}=\frac mn+o(1).
\]
By Lemma~\ref{lem:different} and real analyticity in a neighbourhood
of the compact interval, the preimages of the finitely many possible
ratios form a finite set. Shrinking neighbourhoods of this set
contain only $o(L)$ positions by the spacing bound. Letting
$B\to\infty$ proves that the number of close pairs is $o(L)$.

Put $b_L=\mathsf h_L+\log^2(L+1)$ and apply
Theorem~\ref{thm:strong} with $10b_L$ in place of $\mathsf h_L$.
Keep the copies and centres of this assignment, whose deviations
are at most $\ee^{-10b_L}$. For the new contours set
$\delta_L=\ee^{-2b_L}$.

Fix the translates required for row $j$ alone, the comparison
margin $\gamma>0$ after truncation for all sufficiently small
$r_0$ on the enlarged interval, and an exponent $c_0>0$ for the
distance from a phase zero to its position. If only the assigned
string and its phase zero occur within $10\delta_L$ of a position,
the local count is at most $n_j$ times the number of translates
plus one. As in the finite case, shrinking the discs from
$\delta_L$ to $\ee^{-cL}$ then costs at most $C_jc$ in the
normalized logarithms. Choose $C_j$ also at least $r$ times the
number of translates. These constants are independent of all
other rows. Fix
\[
 0<c<c_0,\qquad (C_j+1)c<\gamma,\qquad c_{j,K}=c/2 .
\]

For any $\varepsilon>0$ choose a finite list containing $j$ with
$\sum_{k\ \mathrm{omitted}}n_k\int\rho_k<\varepsilon$ by
\eqref{eq:target}. For open ends count both lifts and keep the
enlarged interval in the positive half. If a translated root of
another retained string lies within $10\delta_L$ of an occupied
position of row $j$ in $K$, its real centre lies in the enlarged
interval within $11\delta_L$ of that position. For each fixed
list the close-pair estimate and spacing within a row exclude only
$o(L)$ positions in this way. Omitted strings and unused roots
contain at most $r\varepsilon L+o(L)$ lifts. Each lift excludes
at most one position per translate by spacing. Thus the upper
limit of the additional loss divided by $L$ is at most
$C_j\varepsilon$. Let $\varepsilon\downarrow0$ with $j,K,c_{j,K}$
fixed.

Exclude also the positions within $10\delta_L$ of the enlarged
discs selected in the truncation estimate for row $j$, at a cost
of $O(Lr_0\log^2(1/r_0))+o(L)$ positions. For each remaining
position take discs of generic radii in
$[\ee^{-cL},2\ee^{-cL}]$ about its translated roots and its unique
phase zero. They lie within $\delta_L$ of the position.
On their boundaries the estimate down to $\delta_L$ and the
additional cost $C_jc$ leave a margin $\gamma-C_jc>c$.
Thus \eqref{eq:separate} allows us to apply
Lemma~\ref{lem:local-count} and \eqref{eq:alloc} in each component.

The vertices of the row are distinct, so the component containing
the first member has $q_1=1$ and $q_0=0$, hence $m_U=1$.
The minimum count forces a copy at every interior vertex, and
$m_U\le N_U$ forces a phase zero. By isolation these are exactly
the copies and the phase zero originally selected. The component
has diameter $O_j(\ee^{-cL})$, giving deviation at most
$\ee^{-c_{j,K}L}$ from the original centre for large $L$.

Let $r_0\downarrow0$. For fixed $(j,K)$ the exceptional strings
contain $o(L)$ roots since $n_j$ is fixed. Enumerate the rows and a
countable exhaustion by compact intervals, fixing each exponent on
a slightly larger interval. At each finite stage discard the union
of the exceptional strings from the same assignment. By the subsequence
argument of Theorem~\ref{thm:strong} this costs $o(L)$ roots in probability.
A sufficiently slow diagonal choice preserves all earlier exponents
and the limiting centre measures. A finite cover gives the result on
any allowed compact interval.
\end{proof}

\section{Thermodynamic limits and scattering phases}\label{therm:15}
The distribution of the roots and their assignment to strings have
so far been obtained along sequences of fixed sectors. We pass to
the full Gibbs state by conditioning on the number of down spins.
For the assertion about deviations, the assignment must satisfy
the bounds for all the chosen types at once.

\subsection{Fixed sectors and the full Gibbs state}\label{sec:limits}

\begin{proof}[Proof of Theorem~\ref{thm:main}]
Propositions~\ref{prop:axisroots} and~\ref{prop:matching} give
\textup{(1)} along every sequence $M/L\to\nu$. Take the matching field
$z$ of Proposition~\ref{prop:pressure}. By \eqref{eq:prob} the limiting
log moment generating function of $N-L/2$ per site is
$p(b,z+\delta)-p(b,z)$. Differentiability and the Chernoff bound give
exponential concentration of $N/L$ at $\nu=\tfrac12+\partial_z p(b,z)$.
Thus a sufficiently slowly shrinking interval about $\nu$ contains
$N/L$ with probability tending to one.

Consider finitely many tests of the measures and finitely many
bounds from Theorems~\ref{thm:strong} and~\ref{thm:fixed}, imposed
on the same assignment. For each row and enlarged interval used in
Section~\ref{therm:13}, the strict inequalities in the comparison
and the phase bounds persist in a closed neighbourhood of $z$ by
compactness. This neighbourhood contains the matching fields $z_L$
eventually along every sequence of sectors under consideration.
Fix the exponents there before enlarging the finite collection.
Take their minimum over the relevant spin orientations and parities
of $L$, since the transformed twist can depend on both. At half
filling both orientations must be included.

The conditional failure probabilities tend to zero uniformly on
this interval. Indeed, a sequence of maximizing sectors has minority
spin density tending to $\nu$, and on any subsequence of fixed
orientation and parity the fixed-sector result applies. Averaging
over the sectors gives the assertion under the full Gibbs law.

For \textup{(2)} let $\mathsf h_L\to\infty$ and $\mathsf h_L=o(L)$.
At stage $n$ choose finitely many types and compact intervals avoiding
$0$ and, on the circle, $\pi$, with limiting physical root mass above
$\nu-1/(3n)$ by \eqref{eq:target}. For open ends double the densities
on the positive half. Since the endpoints have zero mass, the centre
counts and convergence of the minority spin fraction to $\nu$ leave
at most $L/n$ roots outside these strings with probability tending to one.
Impose the exponential bounds for these types and intervals, the first
$n$ bounds in the exhaustion and the first $n$ tests from a countable
determining family for the centre measures, with tolerance $1/n$.
Choose strictly increasing deterministic lengths $L_n$ so that for
$L\ge L_n$ a single assignment meets these requirements and the bound
$\ee^{-\mathsf h_L}$ with probability at least $1-1/n$ under either law.
Set $\varepsilon_L=1/n$ for $L_n\le L<L_{n+1}$ and take the empty
assignment on failure. The choice is measurable on the finite sample space.

For \textup{(3)}, Proposition~\ref{prop:pressure} gives the
fixed-sector pressure $p(b,z)-z(\nu-\tfrac12)$. At fixed $\nu$
the terms from differentiating $z$ cancel since
$\partial_z p(b,z)=\nu-\tfrac12$. The derivative in $b$ is thus
$\partial_b p(b,z)=-e$. Convexity gives convergence of the mean
reduced energy per site, and the Chernoff bound gives concentration
at $e$ under both laws. The identification and uniqueness of the
equilibrium densities, the variational inequality and
\eqref{eq:therm} now follow from
Propositions~\ref{prop:varaxis}, \ref{prop:axisid}, \ref{prop:planeP},
\ref{prop:planemass} and~\ref{prop:irrational}, with
Lemma~\ref{lem:negative} for negative anisotropy.
\end{proof}

\begin{proof}[Proof of Corollary~\ref{cor:fraction}]
In the proof of Theorem~\ref{thm:main}\textup{(2)} take $\mathsf h_L=\sqrt L$
and fix $n$ with $1/n<\varepsilon\nu$. For the finitely many types
and intervals chosen at this stage, take $c_\varepsilon$ to be the
minimum of the exponents from Theorems~\ref{thm:strong} and~\ref{thm:fixed}.
With probability tending to one under either law these strings leave
at most $L/n<\varepsilon M$ roots uncovered, since the minority spin
count $M$ satisfies $M/L\to\nu$ in probability.
\end{proof}

The sector pressure also determines the number of typical
eigenstates. To express their energy in terms of the roots we must
allow for the poles of the bare energy.

\begin{proposition}[Typical eigenstates and bare energy]\label{prop:typical}
Fix $M/L\to\nu$ and let $E_\psi$ be the eigenvalue of $\bH_L$ on a
sampled basis vector $\psi$. Write $S_{\rm YY}$ for the equilibrium
entropy per site in \eqref{eq:therm}.
\begin{enumerate}[label=\textup{(\arabic*)},leftmargin=*]
\item Intersect any event of conditional probability tending to one
with $|E_\psi/L-e|\le\varepsilon_L$, where $\varepsilon_L\downarrow0$
sufficiently slowly. The intersection still has probability tending
to one. Each joint eigenline in it has conditional probability
$\exp[-L(S_{\rm YY}+o(1))]$ uniformly. The logarithm of the number
of such states, counted with multiplicities, divided by $L$ tends
to $S_{\rm YY}$.
\item For $\Delta>-1$ define the bare energy of a single rapidity by
\begin{equation}\label{eq:bareE}
 \mathcal E(w)=\varphi(\eta)\left(
 \frac{\varphi'((w+\eta)/2)}{\varphi((w+\eta)/2)}
 -\frac{\varphi'((w-\eta)/2)}{\varphi((w-\eta)/2)}\right).
\end{equation}
In the easy-plane, easy-axis and isotropic cases this is
$2\sin^2t/(\cosh w-\cos t)$, $2\sinh^2t/(\cosh t-\cos w)$ and
$4/(1+w^2)$, respectively. For $\Delta\le-1$ use the coordinates
at $-\Delta$ and take the negative of \eqref{eq:bareE} evaluated
at $-\Delta$. Thus $E_\psi$ always refers to the original chain.
For each $\varepsilon>0$,
\[
 \lim_{\delta\downarrow0}\limsup_{L\to\infty}
 \Prob\left(\left|\frac{E_\psi}{L}
 -\int_{\dist(\re w,0)\ge\delta}\mathcal E(w)\,\dd\mu_L(w)\right|
 >\varepsilon\right)=0 .
\]
Here the distance is taken on the circle when appropriate, and
the integrand is set to zero at infinity.
\end{enumerate}
\end{proposition}

\begin{proof}
By \eqref{eq:therm} the sector partition function is
$\exp[L(S_{\rm YY}-be+o(1))]$. On the specified energy interval the
weights are uniformly $\exp[-L(be+o(1))]$, proving \textup{(1)}.

For \textup{(2)} first take $\Delta\ge0$. For regular solutions,
logarithmic differentiation in \eqref{eq:TQ}
after dividing by the vacuum eigenvalue gives \eqref{eq:bareE}
with weight $1/r$ per root in \eqref{eq:measure}. For open ends
the vacuum contributes $g_-+g_+$, and at $\Delta=0$ one first
cancels the common factor $u$ as in the proof of Lemma~\ref{lem:Q}.

For fixed $\delta>0$ the truncated integrand is bounded, and the
two boundary lines have zero limiting mass by \eqref{eq:target}.
The cutoff retains or discards each limiting string as a whole.
Successive rapidities differ by $2\eta$, so the interior terms in
\eqref{eq:bareE} cancel. The sum along a string is
$4\pi\sin t\,\sigma_jK_{A_j}$ in the easy plane and
$-4\pi\ii\varphi(\eta)a_j$ for $\Delta\ge1$. The formulas following
\eqref{eq:axisK} and preceding \eqref{therm:ka-fourier} bound these kernels
uniformly in $j$, since $A_j\le1-\alpha$ in the reduced easy plane.
By \eqref{eq:target} we may now let $\delta\downarrow0$ by dominated
convergence. Equations \eqref{eq:energyaxis} and \eqref{eq:planeenergy}
give the limit $e$. Together with concentration of $E_\psi/L$
this proves \textup{(2)}. Taking the limits in this order includes
singular solutions for which the untruncated sum need not exist.

For $\Delta<0$ apply Lemma~\ref{lem:negative} with the indicated
change of twist or end fields. The transformation
$(b,z,E_\psi)\mapsto(-b,z,-E_\psi)$ preserves the Gibbs weights
in each sector. For $-1<\Delta<0$, writing the anisotropy as a
subscript, we have
$\mathcal E_{-\Delta}(\ii\pi-w)=-\mathcal E_\Delta(w)$.
The cutoff is unchanged, so \eqref{eq:bareE} already has the
correct sign in the original coordinate.
\end{proof}

\subsection{The Bethe--Takahashi equations and two-body scattering phases}\label{sec:scattering}

The Bethe--Takahashi equations couple every pair of string types
through derivatives of their two-body scattering phases.
To pass from the nearest-neighbour equations of Section~\ref{therm:5}
to this form we invert the convolution operator $I-\kk$.
In the easy plane the usual rapidity $v_{\rm T}=x/t$ differs from
$x$ by a change of scale, so densities and kernels in the variable
$x$ acquire a factor $1/t$.

For $\Delta<0$ we write the equations at $(-\Delta,-b,z)$
as in Lemma~\ref{lem:negative}.
Index all types separately, including the two terminal types $+,-$
at a rational angle. In the easy plane use the lengths, phases and
signs of \eqref{eq:angles}, writing $\phi_i$ for the phase of type $i$.
For $\Delta\ge1$ put $n_i=i$, $\phi_i=0$ and $\sigma_i=1$.
For $n\in\Z$ and $\phi\in\pi\Z$ put
\begin{align}
 a(n,\phi;x)&=-\frac1{2\pi\ii}\frac{\dd}{\dd x}
 \log\frac{\varphi\bigl((x+\ii\phi+n\eta)/2\bigr)}
          {\varphi\bigl((x+\ii\phi-n\eta)/2\bigr)},\qquad
 a_i=a(n_i,\phi_i;\cdot),\label{eq:rawak}\\
 B_{ij}&=\sum_{l=0}^{m}w_{m,l}\,
 a(|n_i-n_j|+2l,\phi_i+\phi_j;\cdot),\qquad m=\min(n_i,n_j).
 \label{eq:rawB}
\end{align}
Here $w_{m,0}=w_{m,m}=1$ and $w_{m,l}=2$ for $0<l<m$.
These are the multiplicities in the scattering phase of two ideal
strings, with $\phi_i-\phi_j\equiv\phi_i+\phi_j$ modulo $2\pi$~\cite{TS72,Tak99}.
We cancel common factors meromorphically before differentiating.
In particular $a(0,\phi)=0$, whereas $a_0=\delta_0$ in \eqref{eq:axisK}.

In the easy plane take $\theta=\phi+nt\bmod 2\pi$ in $[0,2\pi)$.
With the Fourier convention of Lemma~\ref{lem:strip} and the
multipliers $C_c,S_c$ of Section~\ref{sec:plane}, \eqref{therm:ka-fourier}
gives
\begin{equation}\label{eq:rawtheta}
 a(n,\phi;x)=\frac{\sin\theta}{2\pi(\cosh x-\cos\theta)},\qquad
 \widehat a(n,\phi;\kappa)=
 \begin{cases}
 S_{1-\theta/\pi}(\kappa),&0<\theta<2\pi,\\
 0,&\theta=0.
 \end{cases}
\end{equation}
At $\theta=0$ the quotient in \eqref{eq:rawak} is constant after
cancellation and its logarithmic derivative vanishes even at $x=0$.
A one-sided limit would introduce a Dirac mass.
Thus $a_i=\sigma_iK_{A_i}$ in the easy plane. For $\Delta\ge1$
we recover the kernels of \eqref{eq:axisK}.

For the inversion retain every ordinary row and combine the two
terminal types, keeping $+$ at row $J_*$. Write
$\ell_i=\log((T_i-\rho_i)/\rho_i)$ and $R_i=\log(1+\ee^{-\ell_i})$
for the equilibrium densities. On the retained rows use the vectors
$U=(n_i)_i$, $\widetilde R=(R_i)_i$ and $\widetilde\rho=(\rho_i)_i$
with the terminal entries of the last two vectors replaced by
\[
 \widetilde R_{J_*}=R_++R_-,\qquad
 \widetilde\rho_{J_*}=\rho_+-\rho_-,\qquad
 \ell_\pm=\pm l_{J_*}-sz/2 .
\]
By \eqref{eq:endtheta}, $h_i=\ell_i+\widetilde R_i$ and
$H_i=T_i-\widetilde\rho_i$ on all retained rows. On these rows let
$a=(a_i)_i$ be the vector of kernels, $B=(B_{ij})$ the matrix of
scattering kernels and $\Sigma=\diag(\sigma_i)$. Put
$M_{ij}=\sigma_i\delta_{ij}\delta_0+B_{ij}$ and take $s_0=s_\alpha$
in the easy plane and $s_0=s$ otherwise.

\begin{lemma}[Inversion of the nearest-neighbour equations]\label{lem:scatterinv}
On the retained rows,
\begin{equation}\label{eq:scatterinv}
 (I-\kk)M=\Sigma,\qquad M(I-\kk^{\mathsf T})=\Sigma,\qquad
 s_0*M_{1j}=a_j .
\end{equation}
\end{lemma}

\begin{proof}
For $\Delta\ge1$, summing \eqref{eq:rawB} gives
$\widehat M_{ij}=2C\sinh(i\,t\kappa)\ee^{-jt|\kappa|}/\sinh(t\kappa)$
for row indices $i\le j$, with the value at zero taken by continuity.
Applying \eqref{eq:axisK} to adjacent rows gives \eqref{eq:scatterinv}.

In the easy plane we use the convolution identities of Takahashi and
Suzuki for the scattering kernels~\cite{TS72}. With $p_0=\pi/t$ and
$x=t v_{\rm T}$, their successive remainders divided by $p_0$ give
$c$ on each run and $d$ at its last row. The signs start at $+1$ and
alternate between runs. For irrational $\alpha$ their identities read
$(I-\kk)B=\kk\Sigma$, whence $(I-\kk)M=\Sigma$.

For retained rows $i\le j$ write the angles in \eqref{eq:rawB} as
$\pi(1-\sigma_j A_j)+\gamma_{i,l}$, where $\gamma_{i,l}$ represents
$\phi_i+(n_i-2l)t$ in $(-\pi,\pi)$ for $0\le l\le n_i$.
If $n_i>n_j$ the extra terms cancel by $a(-n,\phi)=-a(n,\phi)$.
By the edge bound following \eqref{eq:angles},
$|\gamma_{i,l}|\le\pi(1-A_i)$ with equality only at the endpoints.
Since $A_i>A_j$ for $i<j$, only the identically zero diagonal term
$a(0,2\phi_i)$ has angle in $2\pi\Z$. At a rational angle take
irrational approximants with the same initial rows through $+$.
Thus \eqref{eq:rawtheta} passes to the limit on the retained rows,
giving $(I-\kk)M=\Sigma$ except possibly in the last row $J_*$.

For all easy-plane angles \eqref{eq:rawtheta} in the first row gives
$\widehat M_{1j}=2C_\alpha\widehat a_j$, hence $s_0*M_{1j}=a_j$.
For a finite table put $\mathcal D=\Sigma(I-\widehat\kk)\widehat M-I$
at each frequency. Its first column vanishes by symmetry of $M$, the
first-row formula and $(I-\kk)a=\eeone s_0$ from the proof of
\eqref{eq:planeenergy}. Since $\Sigma(I-\widehat\kk)$ and $\widehat M$
are symmetric, so is $\widehat M\mathcal D$. Its first row therefore
vanishes. This row is the last row of $\mathcal D$ multiplied by
$\widehat M_{1J_*}=\widehat a_{J_*}/\widehat s_0\ne0$. Thus
$\mathcal D=0$. Transposition gives the second identity in \eqref{eq:scatterinv}.

At termination $a_-=-a_+$. The two complementary arcs form a full
orbit, so their scattering factors against each rapidity telescope
to a constant. Differentiating after cancellation gives
\begin{equation}\label{eq:scend}
 B_{-,j}=-B_{+,j}\qquad\text{for every species }j .
\end{equation}
\end{proof}

\begin{theorem}[Bethe--Takahashi equations]\label{thm:coupled}
Take $z\le0$, reversing spins if necessary. For the equilibrium
densities of Theorem~\ref{thm:main} and all string types, including
both terminal types when present, we have
\begin{align}
 \sigma_i T_i&=a_i-\sum_j B_{ij}*\rho_j,\label{eq:coupledD}\\
 \ell_i&=-4\pi\ii b\varphi(\eta)\,a_i-zn_i+\sum_j\sigma_j B_{ij}*R_j,\label{eq:coupledL}\\
 p(b,z)&=-z/2+\sum_j\sigma_j\int_{\mathcal X}a_j(x)R_j(x)\dd x .
 \label{eq:coupledP}
\end{align}
For fixed $i$ the series in \eqref{eq:coupledD} and \eqref{eq:coupledL}
converge absolutely in $L^1$ and $L^\infty$, respectively.
The scalar series in \eqref{eq:coupledP} converges absolutely in $\R$.
For positive, rowwise integrable densities these equations are
equivalent to the nearest-neighbour equations in the classes of
Lemma~\ref{lem:halfline} for $\Delta\ge1$, Lemma~\ref{lem:plane}
for rational $\alpha$, and \eqref{eq:irrclass} for irrational $\alpha$.
For open ends \eqref{eq:measure} includes the reflected contributions.
\end{theorem}

For example, at $t=\pi/2$ ($\Delta=0$) both lengths are one, $a_-=-a_+$ and
all $B_{ij}=0$. Thus $T_\pm=(2\pi\cosh x)^{-1}$ and
$\ell_\pm=\pm2b/\cosh x-z$. The field has the same sign in both rows.

\begin{proof}
\emph{Step 1. Reduction and the finite system.}
By \eqref{eq:lengthrec} (or $n_i=i$ for $\Delta\ge1$),
$(I-\kk)U=0$ except for $s/2$ at termination since
$n_{J_*-1}=u-v$ when $J_*>1$ and $u=v=1$ when $J_*=1$. Thus the vector $y=h+zU$ removes the linear growth on an
infinite table and cancels the terminal constant $-sz/2$ on a
finite one. In both cases
\begin{equation}\label{eq:reduceK}
 (I-\kk)y=-4\pi\ii b\varphi(\eta)\,\eeone s_0+\widetilde R,\qquad
 (I-\kk^{\mathsf T})H=\eeone s_0-\widetilde\rho .
\end{equation}
For a finite list of types multiply the equations by $M\Sigma$ and
$\Sigma M$, respectively. Equation~\eqref{eq:scatterinv} gives
\begin{equation}\label{eq:MH}
 y=-4\pi\ii b\varphi(\eta)\,a+M\Sigma\widetilde R,\qquad H=\Sigma a-\Sigma M\widetilde\rho .
\end{equation}
Removing the diagonal
masses gives \eqref{eq:coupledD} and \eqref{eq:coupledL}. For $-$
use \eqref{eq:scend} and $\ell_++\ell_-=-sz$.
Convolve the first row for $y$ with $s_0$ at zero. This gives
\eqref{eq:coupledP} by \eqref{eq:planeP} or \eqref{eq:energyaxis}, since
$-4\pi\ii\varphi(\eta)(s_0*a_1)(0)=e_*$ and $\int s_0=1/2$.

\emph{Step 2. Absolute convergence and boundary terms.}
For infinitely many types we use convexity for the equally spaced lengths
at $\Delta\ge1$ and estimate the boundary terms at interchanges for
irrational $\alpha$. For $\Delta\ge1$,
$\|M_{ij}\|_{\rm TV}=2\min(i,j)$ and
$\|R_j\|_\infty=O((j+1)^{-2})$ by \eqref{eq:bounds}.
Thus \eqref{eq:massaxis} gives absolute convergence in \eqref{eq:MH},
with row norms $O(1+\log(1+i))$ in $L^\infty$ and $O(1)$ in $L^1$,
respectively. Since $\|a_j\|_1=1$, the pressure series also converges
absolutely. The right sides of \eqref{eq:MH} solve \eqref{eq:reduceK}.
The norms $d_i$ of their differences from the original solutions
obey $d_0=0$, $2d_i\le d_{i-1}+d_{i+1}$ and $d_i=o(i)$.
Convexity gives $d_i\le i d_n/n\to0$ for fixed $i$.

For irrational $\alpha$, fixing $i$ gives for sufficiently large $j$
\begin{equation}\label{eq:scbound}
 \|M_{ij}\|_1\le C_i A_j .
\end{equation}
With $\gamma_{i,l}$ as in the proof of Lemma~\ref{lem:scatterinv},
the angles $\pi+\gamma_{i,l}$ stay at least $\pi A_i$
from $2\pi\Z$. For $\pi A_j<\pi A_i/2$ the angular derivative
of \eqref{eq:rawtheta} has a common integrable majorant there.
At $A_j=0$ the paired kernels cancel. Integrating the derivative
over the angular displacement $\pi A_j$ gives \eqref{eq:scbound}.
For the densities use $\sum_j\|\rho_j\|_1\le1/2$ by \eqref{eq:irrmass}.
On a run starting at length $u_0$, $n_jc_j+vA_j=1$ gives $A_j\le1/v$.
By \eqref{eq:plane0}, \eqref{eq:planebounds} and
$\chi_v/\chi_{n_j+v}\le v/(n_j+v)$ from \eqref{eq:vac},
\[
 \|R_j\|_\infty\le C_{b,z}\left(\log\left(1+\frac v{n_j}\right)
                -\log\left(1+\frac v{n_j+v}\right)\right).
\]
Since $n_j$ increases by $v$, the sum over the run telescopes to at
most $C_{b,z}\log(1+v/u_0)$. Each new $v$ is at least the sum of its
two predecessors, so $\sum_v\log(1+v)/v$ over the runs converges.
Thus $\sum_j A_j\|R_j\|_\infty<\infty$, which also controls the
pressure since $\|a_j\|_1=A_j$.

For the two equations in \eqref{eq:reduceK} take $f=y$ and $f=\Sigma H$,
respectively. By \eqref{eq:scatterinv} and $\Sigma\kk\Sigma=\kk^{\mathsf T}$
we have $M\Sigma(I-\kk)=I$ entrywise. In row $i$ truncate the sum in
$M\Sigma[(I-\kk)f]$ at a run end $n\ge i$. Only the two terms crossing
$(n,n+1)$ contribute to the error. Each crossing kernel has mass $1/2$
in modulus, so \eqref{eq:scbound} bounds the error by
$C_i(A_n\|f_{n+1}\|+A_{n+1}\|f_n\|)$, in $L^\infty$ for $y$ and
$L^1$ for $\Sigma H$. By \eqref{eq:planebounds} the latter norms are bounded, while
$\|y_{n+1}\|_\infty=O_{b,z}(1)$,
$\|y_n\|_\infty=O_{b,z}(1+\log(1+n_n))$ by \eqref{eq:plane0} and \eqref{eq:irrclass}.
Since $A_n\to0$ and $A_{n+1}\le1/n_n$, the errors vanish.
Thus \eqref{eq:MH} holds throughout. The calculation for a finite list
now applies to each row.

\emph{Step 3. The converse.}
For a finite list of types \eqref{eq:scend} first recovers
$T_+=T_-$ and $\ell_++\ell_-=-sz$ from the coupled equations.
In all cases reassemble \eqref{eq:MH} and apply the local operators
row by row. Only finite combinations are needed to recover
\eqref{eq:reduceK} and the original equations.
\end{proof}

\appendixwithnumericequations
\section{Counting zeros}\label{app:fus-roots}

For the fusion determinants $F_{ij}$ of Lemma~\ref{lem:determinant},
put $Y_i=\varpi_i/(Q_iQ_{i+1})$ on the edge joining vertices $i$
and $i+1$. Fix integers $u,v\ge1$.
The domains and functions below may depend on $L$. We say that
edge $k$ dominates edge $\ell$ on a contour if
$|Y_\ell/Y_k|\le\varepsilon$ uniformly there, with $\varepsilon=o(1)$.

\begin{lemma}\label{lem:local-count}
Let $\mathcal C$ be a bounded domain with piecewise smooth boundary.
Assume that $Q_i,\varpi_i,1/\varpi_i$ and the sums $F_{ij}$ for
$[i,j-1]\subsetneq[-v,u+v]$ are holomorphic in a neighbourhood of
$\overline{\mathcal C}$ and that no $Q_i$ vanishes on $\partial\mathcal C$.
On $\partial\mathcal C$ suppose that in each of the intervals
\[
 [0,u],\qquad [-v,0],\qquad [u,u+v],\qquad [-v,u+v]
\]
both end edges dominate every interior edge.
Write $q_i$ for the number of zeros of $Q_i$ in $\mathcal C$,
counted with multiplicity. For sufficiently small $\varepsilon$,
\[
 q_1=q_u=\min_{1\le i\le u}q_i,\qquad
 q_0=q_{u+1}\le q_u,\qquad m_U:=q_u-q_{u+1}=q_1-q_0 .
\]
Suppose further that $\Psi$ is holomorphic near $\overline{\mathcal C}$
and satisfies, on $\partial\mathcal C$,
\[
 \Psi=\frac{Y_0}{Y_u}(1+O(\varepsilon)),\qquad
 1+\Psi\ne0,\qquad \varepsilon\max(1,|\Psi|)=o(|1+\Psi|).
\]
If $1+\Psi$ has $N_U$ zeros in $\mathcal C$, then $F_{0,u+1}$ has
exactly $N_U-m_U$ zeros there, with multiplicities. In particular
$m_U\le N_U$.
\end{lemma}

\begin{proof}
If edge $k$ dominates all others in $[i,j-1]$, then
$F_{ij}/(Q_iQ_jY_k)=1+O(\varepsilon)$ on $\partial\mathcal C$.
The argument principle gives
\begin{equation}\label{eq:fus-arg}
 \#\{F_{ij}=0\}=q_i+q_j-q_k-q_{k+1}\ge0 .
\end{equation}
For any of the four intervals $[a,b]$ and $a<l\le b$, the end edges give
the counts $q_l-q_{a+1}$ and $q_l-q_b$ for $F_{a,l}$ and $F_{l,b+1}$.
Hence $q_{a+1}=q_b=\min_{a<l\le b}q_l$. This yields the asserted minimum
and $q_0=q_{1-v}=q_{u+v}=q_{u+1}$. Since edge $u+v$ dominates
even $u$ on $[-v,u+v]$, \eqref{eq:fus-arg} for $F_{u,u+v+1}$
gives $q_u\ge q_{u+v}$.

Finally, on $\partial\mathcal C$ the hypotheses give
$F_{0,u+1}/(Q_0Q_{u+1}Y_u)=(1+\Psi)(1+o(1))$ uniformly.
The quotient has winding number $N_U$ and its denominator
$\varpi_uQ_0/Q_u$ has winding number $q_0-q_u=-m_U$.
Hence $F_{0,u+1}$ has $N_U-m_U$ zeros.
\end{proof}

\begin{lemma}\label{lem:phase-zeros}
Let $\Psi=\exp(2\pi\ii\sigma nP)$, where $\sigma=\pm1$ and $n>0$.
Suppose $P$ is holomorphic on an open rectangle about a real interval,
with $\re P'\ge b_0>0$, $|P'|\le M_0$ there and $|\im P|\le E$
on the real slice. Put $S_n=(\Z+1/2)/n$.
\begin{enumerate}[label=\textup{(\arabic*)}]
\item The real positions $x$ with $\re P(x)\in S_n$ are separated
by at least $1/(nM_0)$.
\item Each such $x$ at distance greater than $E/b_0$ from the
boundary of the rectangle determines a unique simple zero $w$ of
$1+\Psi$ with $P(w)=\re P(x)$, and $|w-x|\le E/b_0$.
Conversely, if the real part of a zero $w$ is farther than
$M_0E/b_0^2$ from the ends of the real slice, then
$P(w)=\re P(x)$ for a unique real position $x$.
\item If the closed disc of radius $R$ about $w$ lies in the
rectangle and its interior contains no zero of $1+\Psi$, then
for an absolute constant $c>0$
\begin{equation}\label{eq:fus-away}
 \frac{|1+\Psi(w)|}{\max(1,|\Psi(w)|)}
 \ge c\min(1,nb_0R).
\end{equation}
\end{enumerate}
\end{lemma}

\begin{proof}
The zeros of $1+\Psi$ form $P^{-1}(S_n)$. Integration along segments gives
\[
 b_0|w-z|\le |P(w)-P(z)|\le M_0|w-z| .
\]
Thus $P$ is injective, and $b_0\le(\re P)'\le M_0$ on the real
slice gives \textup{(1)}. By Rouch\'e's theorem the image of any
disc of radius $R$ with closure in the rectangle contains the disc
of radius $b_0R$ about the image of its centre. For a disc about $x$
with $R>E/b_0$ this gives a zero $w$ with $P(w)=\re P(x)$ and
hence $|w-x|\le E/b_0$. It is simple since $P'\ne0$. Conversely, at any zero
$w$, vertical integration of $\partial_y\im P\ge b_0$ gives
$|\im w|\le E/b_0$. Thus $|P(w)-\re P(\re w)|\le M_0E/b_0$,
and the lower slope bound gives \textup{(2)}.

By periodicity, simplicity of the zeros and uniform convergence
of the quotient to one as $|\im z|\to\infty$,
\[
 \frac{|1+\ee^{2\pi\ii z}|}{\max(1,|\ee^{2\pi\ii z}|)}
 \asymp \min\bigl(1,\dist(z,\Z+1/2)\bigr).
\]
In \textup{(3)} the disc inclusion gives $\dist(P(w),S_n)\ge b_0R$.
Taking $z=\sigma nP(w)$ gives \eqref{eq:fus-away}.
\end{proof}

\endgroup

\section*{Acknowledgements}
This work was supported by Australian Research Council Grant~DP240100838.
OpenAI provided a grant of model access through the ChatGPT for Academic
Researchers program.

\subsection*{AI use declaration.} During our study of the non-Hermitian XXZ model, ChatGPT
suggested applying the same approach to the string hypothesis. Over a period of nearly a year we formulated the mathematical problems and directed the research in collaboration with successive generations of large language models from OpenAI, Anthropic and Google. Successive versions of GPT, from GPT-5 to GPT-6.3 Astra, worked out most of the technical details of the proofs in Sections 2–7 and Appendix A, including the finite-chain constructions, Gibbs-state estimates, thermodynamic equations, reconstruction of the Bethe-root measures and the establishment of exponential string accuracy. We reviewed and rewrote the manuscript, with assistance from Gemini Neon and GPT-6.2–6.3 Astra in language editing.

We formalized the results in Lean~4.36.0 with GPT-6.2--6.3 Astra
and Claude Opus~5.5--5.6 and compared the definitions and statements
with the paper. After a clean build, the Lean kernel rechecked all project modules. The
only axioms used were propositional extensionality, choice and
quotient soundness. The complete Lean source code, together with a
chapter-by-chapter index linking the mathematical statements to
their corresponding Lean declarations, is publicly available in the GitHub repository
\url{https://github.com/YuguanLiYuGuan/The-string-hypothesis-for-the-XXZ-chain}.
The authors take full responsibility for the paper, including
the proofs and references.

\begingroup
\bibliographystyle{xxzams}
\bibliography{references}
\endgroup
\end{document}